\documentclass[11pt,letterpaper]{article}

\newcommand*{\AuthorOne}{Tianyan Long}
\newcommand*{\AffiliationOne}{Peking University}
\newcommand*{\EmailOne}{romeolong@stu.pku.edu.cn}

\newcommand*{\AuthorTwo}{Xiaotie Deng}
\newcommand*{\AffiliationTwo}{Peking University}
\newcommand*{\EmailTwo}{xiaotie@pku.edu.cn}

\usepackage[T1]{fontenc}
\usepackage[utf8]{inputenc}
\usepackage[margin=1in,footskip=30pt]{geometry}
\usepackage{amsmath,amssymb,mathtools,amsthm}
\usepackage{libertinus}
\usepackage[final]{microtype}
\usepackage{graphicx,booktabs,enumitem,tikz}
\usepackage[font=small,labelfont=bf,labelsep=period]{caption}
\usepackage[authoryear,round]{natbib}
\usepackage{xurl}
\usepackage{etoolbox}
\usepackage{needspace}
\usepackage{xcolor}
\definecolor{linkink}{HTML}{1F4F70}
\usepackage[unicode,colorlinks=true,allcolors=linkink,bookmarksnumbered=true,
            bookmarksopen=true,bookmarksopenlevel=1,pdfdisplaydoctitle=true]{hyperref}
\usepackage{bookmark}
\hypersetup{pdftitle={The Cost of Incentives in Sequential Allocation with Noisy Feedback},
  pdfkeywords={Sequential decision-making, mechanism design, information elicitation, noisy feedback}}
\ifdefempty{\AuthorOne}
  {\hypersetup{pdfauthor={\AuthorTwo}}}
  {\ifdefempty{\AuthorTwo}{\hypersetup{pdfauthor={\AuthorOne}}}
  {\hypersetup{pdfauthor={\AuthorOne, \AuthorTwo}}}}
\allowdisplaybreaks[1]

\theoremstyle{plain}
\newtheorem{theorem}{Theorem}[section]
\newtheorem{proposition}[theorem]{Proposition}
\newtheorem{lemma}[theorem]{Lemma}
\newtheorem{corollary}[theorem]{Corollary}
\theoremstyle{definition}
\newtheorem{definition}[theorem]{Definition}
\newtheorem{assumption}[theorem]{Assumption}
\theoremstyle{remark}

\newcommand{\AuthorBlock}[3]{%
  \begin{minipage}[t]{.475\textwidth}\centering
    {\large #1\par}%
    \ifdefempty{#2}{}{\vspace{2pt}{\small #2\par}}%
    \ifdefempty{#3}{}{\small\ttfamily\expandafter\detokenize\expandafter{#3}\par}%
  \end{minipage}%
}
\newcommand{\PrintAuthors}{%
  \ifdefempty{\AuthorOne}{%
    \ifdefempty{\AuthorTwo}{}{\vspace{1em}\AuthorBlock{\AuthorTwo}{\AffiliationTwo}{\EmailTwo}\par}%
  }{%
    \vspace{1em}\AuthorBlock{\AuthorOne}{\AffiliationOne}{\EmailOne}%
    \ifdefempty{\AuthorTwo}{}{\hfill\AuthorBlock{\AuthorTwo}{\AffiliationTwo}{\EmailTwo}}\par
  }%
}

\begin{document}
\begin{center}
  {\LARGE\bfseries The Cost of Incentives in Sequential Allocation\\[3pt]
     with Noisy Feedback\par}
  \PrintAuthors
\end{center}
\begin{abstract}
How much can a firm gain by eliciting private information from
departments competing for traffic? We study allocation with
noisy profits and weak feedback from traffic to future
productivity.
Under interiority and margin conditions, rewarding truthful
reports with future traffic alone reduces expected profit
loss relative to full information over $N$ periods from
$\Theta(N)$ without reports to the optimal $\Theta(\log N)$.
If $V$ bounds each department's cumulative charge variance
and $e$ its expected gain from deviating, the minimum loss
under truth is $\Theta(\log(1+N/(1+V+e^2)))$ for
$V+e^2\le cN$ with $c>0$ sufficiently small.
Our orthogonality argument resolves Blanchard and Jaillet's
Open Question~1 by proving a matching logarithmic lower bound
on cumulative welfare loss for two agents with i.i.d.\ uniform
values. In a two-agent example with i.i.d.\ binary
demand, we adapt our upper-bound construction to reduce the
gap between optimal welfare and the sum of individual utility
guarantees from $\Theta(\sqrt N)$ under the best threshold
in the mechanism of Cs{\'o}ka et~al.\ to the optimal
$\Theta(\log N)$.
For $e=O(\sqrt N)$, a single transfer-free mechanism makes
truth an exact equilibrium and attains the optimal rates under
both favorable and unfavorable equilibrium selection.
At $e=\sqrt N$, its best $e$-approximate Bayes--Nash equilibrium
costs $\Theta(1)$, every exact equilibrium costs $\Theta(\log N)$,
and its worst approximate equilibrium costs $\Theta(\sqrt N)$.
\end{abstract}

\section{Introduction}\label{sec:intro}

The people who know best where a firm's resources would be most
valuable are often the very people competing for them. The more
weight headquarters gives a business unit's assessment, the more
the unit may gain by overstating what it could earn with a larger
share \citep{groves1973,harris1982}.

We encountered this problem in the internal advertising market of
a large technology company. Business units compete for advertising
impressions. Each bid combines the expected direct return from an
impression with an estimate of its longer-term value. An online
marketplace, for example, earns a commission on each sale. To
account for the future business that a sale may generate, the
marketplace assigns an additional value to each dollar of gross
merchandise value (GMV). The higher the weight it submits for
GMV, the more likely it is to win traffic. Since commissions on
additional sales count toward the marketplace's own financial
performance, the team has an incentive to overstate the
longer-term value of GMV.

Although realized profits give headquarters evidence about the
accuracy of past reports, even the full history of profits and
allocations cannot reliably tell it where traffic is most
valuable today. Each day brings new information that the units
observe before headquarters allocates traffic. Two situations
that look the same to headquarters may call for very different
allocations. We compare the best policy without reports with
that of a planner who sees current conditions before each
decision. We show that the gap in expected cumulative operating
profit grows linearly with the horizon.

How, then, can headquarters use this imperfect evidence to
discourage misreporting? One option is to debit a unit's
performance account when profits fall short of what its report
would predict. Yet a shortfall may reflect bad luck, and a
debit can reduce individual employees' bonuses even when their
unit reported honestly. A rule that charges an honest unit
nothing on average can still impose substantial penalties.
We therefore measure this financial risk by the \emph{variance
of each unit's cumulative charge} under truthful reporting.

Alternatively, headquarters can adjust the unit's future share
of traffic. Firms routinely redirect traffic to support a new
business or give priority to a strategic initiative. Headquarters
could use the same discretion to reduce a unit's share when
its reports consistently imply higher profits than the unit
earns. This changes the unit's earning opportunities without directly
adjusting employees' bonuses. The firm forgoes operating profit
whenever it diverts traffic from a more productive use.

\emph{How much operating profit must a firm forgo to elicit
private information while limiting the financial risk it imposes
on honest units? How much of this cost can it avoid by tolerating
a limited gain from misreporting?}

\subsection{Research questions and related work}
\label{sec:related}

\paragraph{Can experimentation replace reports?}
Headquarters could give the marketplace extra traffic today
to estimate its profit per impression more precisely. If new
buyers return tomorrow, the experiment also changes the demand
that headquarters wants to predict. Can a firm that knows the
profit functions and demand dynamics eventually dispense with
reports by choosing when and where to experiment? We show that
even the best such policy leaves a persistent daily loss.

\paragraph{From payment risk to operating loss.}
Monetary transfers can implement efficient dynamic allocations
\citep{bergemann2010,athey2013}. How little payment risk does a
given allocation rule require? \citet{le2026} minimizes total
transfer variance subject to a fixed allocation rule, fixed
interim transfers and budget balance. \citet{csoka2026} minimize
transfer risk among budget-balanced implementations of a fixed
efficient dynamic policy with individual utility guarantees.

We start with a limit on payment risk and ask how much
operating profit the firm must give up to respect it.
Headquarters can change the allocation itself, substituting
future traffic for money, and absorb any net balance of
internal charges. Even with no charges and exact incentives,
the minimum cumulative loss grows only logarithmically with
the horizon in our model.

\paragraph{Allocation without monetary transfers.}
Future entitlements can motivate an agent with a persistent
private type \citep{guo2020}. With i.i.d.\ types, artificial
currencies can make both welfare loss and the gain from
manipulation vanish on average \citep{gorokh2021}. How much
loss must still accumulate over a finite horizon?

For repeated allocation of an indivisible good to two agents
with i.i.d.\ uniform values, \citet{blanchard2026} achieve
logarithmic cumulative welfare loss. Their lower bound leaves
open whether a constant loss might suffice. A common obstacle
in their model and ours is that a single future allocation
can reward reports made on many different days. By bounding
how much one allocation can accomplish across those days, we
show that their logarithmic upper bound is tight, resolving
their Open Question~1.

\paragraph{Who selects the equilibrium?}
Headquarters chooses the allocation mechanism, but departments
choose how to respond. Even when truth is an equilibrium, the
departments may settle on other strategies from which they
have little left to gain by deviating. We call a profile an
$e$-approximate Bayes--Nash equilibrium ($e$-BNE) if each
department can gain at most $e$ in ex ante expectation by
unilaterally changing its entire reporting strategy.

\citet{csokaGUE2025} and \citet{csokaLiu2026} show how
individual utility guarantees protect against unfavorable
equilibria. Suppose each participant can secure a given
expected utility regardless of how the others play. At any
$e$-BNE, each earns at least its guarantee less $e$. If the
guarantees sum to within $R$ of optimal welfare, the loss
across $n$ participants is at most $R+ne$. For example, in
a repeated virtual first-price auction with equal budgets
and i.i.d.\ values drawn from a finite set, the guarantees
of \citet{csokaAuction2026} imply $R=O(\log N)$ for fixed $n$.

What can headquarters guarantee when it chooses only the
mechanism? Does protecting the firm against unfavorable
equilibria require sacrificing the efficiency attainable at
favorable ones? A single mechanism attains both optimal rates
while making truthful reporting an exact equilibrium.

\subsection{Contributions}
\label{sec:contributions}

\paragraph{Truthful reports cut loss from linear to logarithmic.}
Over $N$ days, the best policy without reports loses
$\Theta(N)$ in expected operating profit relative to full
information. We use future traffic to give each unit an
incentive to reveal how valuable traffic is to it today.
This reduces the loss to $\Theta(\log N)$. We prove that
no transfer-free mechanism that makes truth an equilibrium
can improve on this rate
(Theorems~\ref{thm:public} and~\ref{thm:zero}).

\paragraph{A sharp trade-off between risk and incentives.}
Let $V$ cap the variance of each unit's cumulative charge
under truth and $e$ cap its expected gain from deviating.
Under weak feedback, interior efficient allocations and a
positive margin on the value of traffic
(Assumptions~\ref{ass:base} and~\ref{ass:weak}), we prove
that the minimum operating loss satisfies
\[
 \mathcal L_N(V,e)\asymp
 \log\!\left(1+\frac{N}{1+V+e^2}\right)
\]
for large $N$ and $V+e^2\le\bar v N$ with $\bar v>0$
sufficiently small (Theorem~\ref{thm:characterization}).
Thus the charge standard deviation $\sqrt V$ and the gain
$e$ are substitutes up to constant factors.

\paragraph{Orthogonality resolves an open question.}
We use orthogonality to bound the incentives a single
allocation can provide across many earlier reports
(Lemma~\ref{lem:harmonic-lower-bound}). Adapting this argument
to two agents with i.i.d.\ uniform values gives a matching
logarithmic lower bound on cumulative welfare loss, resolving
Open Question~1 of \citet{blanchard2026}
(Proposition~\ref{prop:bj-uniform}).

\paragraph{Stronger utility guarantees without transfers.}
In a two-unit example with i.i.d.\ binary demand, even the
best threshold in the mechanism of \citet{csokaLiu2026}
leaves a gap of $\Theta(\sqrt N)$ between optimal welfare and
the sum of individual utility guarantees. We reduce this gap
to $\Theta(\log N)$ and prove that no transfer-free mechanism
can do better in this example (Proposition~\ref{prop:gup-comparison}).

\paragraph{Equilibrium separation in one mechanism.}
Our zero-charge mechanism makes truth an exact equilibrium.
Every exact equilibrium costs $\Theta(\log N)$. This guarantee
extends to all $e$-BNE for $e=O(\log N)$, and we prove that
this threshold is sharp. At $e=\sqrt N$, each unit has at most
$1/\sqrt N$ left to gain per day on average. Yet in the same
mechanism the best $e$-BNE costs $\Theta(1)$ and the worst
costs $\Theta(\sqrt N)$. Both rates are optimal among
zero-charge mechanisms that make truth an exact equilibrium
(Theorem~\ref{thm:equilibrium-extremes}).

\section{Sequential Allocation with Private States}
\label{sec:model}

\subsection{Traffic, private information, and noisy feedback}

We model the firm's daily supply of advertising impressions
as a divisible pool of traffic. At each date \(t=0,\ldots,N-1\),
headquarters divides the pool among \(n\ge2\) departments,
choosing shares \(x_t\in\Delta_n=\{x\in\mathbb R_+^n:\sum_i x_i=1\}\).

\paragraph{What a department knows.}
The marketplace in Section~\ref{sec:intro} may see a surge
in product searches before it translates into sales.
We summarize the private information behind department \(i\)'s
bid by a state \(h_{i,t}\in\mathbb R\), observed by the department
before headquarters allocates traffic. At state \(h\), its
expected operating profit from share \(x\) is
\begin{equation}
 \begin{gathered}
 F_i(h,x)=(A+u(h))x-c_i(x),\\
 u(h)=b\tanh h.
 \end{gathered}
 \label{eq:profit}
\end{equation}

The common baseline return \(A\) captures the value of access
to the firm's existing audience. Since \(\sum_i Ax_i=A\),
raising \(A\) leaves the firm's efficient split unchanged.
Yet it raises every department's marginal return to winning
more traffic.

Private information shifts marginal profit by \(u(h)\) at
every share. This shift is smooth and approximately linear
near zero, where \(u(h)\approx bh\), and saturates at
\(\pm b\) in extreme states. The strongly convex cost
\(c_i\) lets marginal returns decline at different rates
across departments. A marketplace, for instance, may reach
its most likely buyers first.

\paragraph{How traffic changes future productivity.}
The vector of private states evolves according to
\begin{equation}
 h_{t+1}=\rho h_t+d+Bx_t+\tau_h\omega_{t+1}.
 \label{eq:state}
\end{equation}
The vector \(d\) allows for drift. Holding later allocations
fixed, a shock's effect decays by a factor of \(\rho\) per date.
The entries of \(B\in\mathbb R^{n\times n}\) may have either
sign. Extra traffic can attract repeat buyers (\(B_{ii}>0\))
or cause exposure fatigue (\(B_{ii}<0\)). For \(i\ne j\),
traffic to \(j\) may generate referrals for \(i\) (\(B_{ij}>0\))
or divert demand from it (\(B_{ij}<0\)). Moving a share
\(\delta\) from \(k\) to \(j\) changes department \(i\)'s
expected next state by
\(\delta(B_{ij}-B_{ik})\). These differences determine how
strongly a reallocation affects future productivity.

\paragraph{Two sources of profit uncertainty.}
Department \(i\)'s realized operating profit is
\begin{equation}
 \begin{aligned}
 R_{i,t}={}&F_i(h_{i,t},x_{i,t})+\sigma\sqrt{x_{i,t}}\,\xi_{i,t}\\
 &+\tau_r x_{i,t}\omega_{i,t+1}.
 \end{aligned}
 \label{eq:revenue}
\end{equation}
An impression may generate no sale, a small order or a large
purchase. For i.i.d.\ impression-specific shocks with finite
variance, the variance of their sum grows in proportion to
the number of impressions. The standard deviation therefore
scales as \(\sqrt{x_{i,t}}\). With many impressions, the
central limit theorem motivates a Gaussian approximation
to their sum.

A demand shock shared by all of a department's impressions
on the same day has an aggregate effect proportional to
\(x_{i,t}\). A surge in demand may also carry over to tomorrow.
We capture this link by using the same innovation
\(\omega_{i,t+1}\) in~\eqref{eq:state} and~\eqref{eq:revenue}.

\begin{assumption}[Base environment (B)]
\label{ass:base}
The number of departments and all primitives are common knowledge
and fixed as \(N\) grows. We assume \(0<\rho<1\),
\(b,\sigma,\tau_h>0\) and \(\tau_r\ge0\).
The costs \(c_i\in C^3([0,1])\) have \(c_i(0)=0\) and curvature bounds
\(\underline\kappa=\min_{i,x}c_i''(x)>0\) and
\(\overline\kappa=\max_{i,x}c_i''(x)\).
The entries of \(B,d\) and the common return \(A\) are finite.
All \(\xi_{i,t},\omega_{i,t+1}\) are mutually independent
standard normals across departments and dates, independent
of mechanism randomization and of
\begin{equation}
 h_{i,0}\overset{\mathrm{ind}}{\sim}N(0,\tau_0^2),
 \qquad \tau_0^2=\frac{\tau_h^2}{1-\rho^2}.
 \label{eq:initial}
\end{equation}
\end{assumption}

The variance in~\eqref{eq:initial} makes the Gaussian autoregressive
component stationary. The controlled state need not be stationary.

\paragraph{What traffic reveals.}
Headquarters knows the profit and transition laws and
observes realized profits. Given state \(h\), report \(a\)
and share \(x>0\), the forecast error per unit of traffic
satisfies
\[
 \frac{R_{i,t}-F_i(a,x)}{x}
 \sim N\!\left(u(h)-u(a),\,\frac{\sigma^2}{x}+\tau_r^2\right).
\]
More traffic reduces the term \(\sigma^2/x\). The shared
shock contributes \(\tau_r^2\) at every positive share.
When \(\tau_r>0\), today's profit also carries information
about the shock to tomorrow's state. At \(x=0\), profit is
zero and provides no evidence about the report.

Traffic thus generates operating profit and determines how
precisely headquarters can assess a report. By promising
future traffic, headquarters can also give departments an
incentive to report truthfully.

\subsection{Information and mechanisms}

Before departments observe their initial states, headquarters
commits to a direct mechanism \(M\in\mathcal M_N\). It may use
its entire observed history and independent randomization.
Promises of future traffic are binding.

At date \(t\), departments privately observe their states
\(h_{i,t}\) and simultaneously submit sealed reports
\(a_{i,t}\in\mathbb R\). Headquarters chooses \(x_t\) and
announces the full split and any public signals to all
departments. Profits and next states are then realized.
Headquarters verifies all profits. Only headquarters and
department \(i\) observe \(i\)'s raw report and profit.

Each risk-neutral department maximizes the expectation of
\begin{equation}
 \Pi_i=\sum_{t=0}^{N-1}R_{i,t}-D_i.
 \label{eq:payoff}
\end{equation}
Headquarters settles \(D_i\) at the end of the horizon.
Charges may have either sign and any magnitude. We impose
no budget balance, participation or exit constraints
(Appendix~\ref{app:mechanism-class}).

A strategy profile \(s=(s_i)_i\) allows each department to
condition reports on its full observable history and private
randomization independent across departments. Write
\(\mathrm{tr}\) for truthful reporting, \(a_{i,t}=h_{i,t}\).

\subsection{Benchmark and performance criteria}

\paragraph{Full-information benchmark.}
The planner observes \(h_t\) before choosing \(x_t\) and faces
the same initial law, dynamics and uncertainty about future
shocks as headquarters. Let \(\pi^{\mathrm{FI}}\) attain
\[
 \operatorname{OPT}_N^{\mathrm{FI}}
 =\max_{\pi\ \mathrm{causal}}
   E_\pi\!\left[\sum_{t=0}^{N-1}\sum_i R_{i,t}\right].
\]
Each policy induces its own state trajectory through
\(Bx_t\) (Appendix~\ref{app:benchmark}).

\paragraph{Loss, charge risk, and manipulation.}
We evaluate \(M\) at profile \(s\) before departments learn
their initial states. Define
\begin{align}
 L^s(M)&=\operatorname{OPT}_N^{\mathrm{FI}}
       -E_{M,s}\sum_{t,i}R_{i,t},
 \label{eq:loss}\\
 V^s(M)&=\max_i\operatorname{Var}_{M,s}(D_i),
 \label{eq:risk}\\
 e_i^s(M)&=\sup_{\beta_i}\big\{
 E_{M,(\beta_i,s_{-i})}\Pi_i-E_{M,s}\Pi_i\big\}.
 \label{eq:manipulation}
\end{align}
The expectation and variance include all shocks and
randomization. Department \(i\) can switch to any adaptive
strategy \(\beta_i\) over all \(N\) dates. Rivals retain their
strategies and respond to the resulting history. A profile is
an ex ante \(e\)-approximate Bayes--Nash equilibrium if
\(e^s(M)=\max_i e_i^s(M)\le e\).

Under truth, write \(L(M)=L^{\mathrm{tr}}(M)\),
\(V(M)=V^{\mathrm{tr}}(M)\) and
\(\varepsilon(M)=e^{\mathrm{tr}}(M)\).
\begin{definition}[Exact incentive compatibility]
\label{def:ic}
A mechanism is ex ante Bayesian incentive compatible (IC) if
\(\varepsilon(M)=0\), so truth is a Bayes--Nash equilibrium.
\end{definition}

\paragraph{Why charge variance?}
A debit to a team's performance account can reduce its bonus
even when bad luck alone caused a shortfall. Redirecting
traffic to support a business priority changes earning
opportunities without a direct debit. Even with risk-neutral
departments, headquarters may wish to limit the risk of
large penalties for honest teams.

Subtracting each charge's truthful mean preserves incentives.
After centering, \(V(M)\le V\) bounds each department's
root-mean-square charge under truth by \(\sqrt V\).
Appendix~\ref{app:charge-risk} bounds the probability of
a large debit.

\paragraph{The firm's objective.}
We minimize operating loss given risk and manipulation budgets,
or manipulation gain given risk and loss budgets. For
\(V,e,\ell\ge0\), define
\begin{align}
 \mathcal L_N(V,e)
 &=\inf_{\substack{M\in\mathcal M_N:\\V(M)\le V,\ \varepsilon(M)\le e}}
       L(M),
 \label{eq:frontier-l}\\
 \mathcal E_N(V,\ell)
 &=\inf_{\substack{M\in\mathcal M_N:\\V(M)\le V,\ L(M)\le\ell}}
       \varepsilon(M),
 \label{eq:frontier-e}
\end{align}
and write \(\mathcal L_N^{\mathrm{IC}}(V)=\mathcal L_N(V,0)\).

\paragraph{Zero risk and zero charges.}
After centering, \(V(M)=0\)
implies \(D_i=0\) almost surely under truth. Our zero-charge
mechanisms impose \(D_i=0\) on every path, including deviations.

Let \(L_N^{\mathrm{pub}}\) be the infimum loss when headquarters
ignores reports and charges nothing. Such policies may use
all past allocations, verified profits and independent
randomization. Comparing \(L_N^{\mathrm{pub}}\) with
\(\mathcal L_N^{\mathrm{IC}}(0)\) measures the value of
eliciting current information at zero charge risk.

\subsection{Weak feedback and the value of traffic}
\label{sec:weak-feedback}

Weak feedback concerns how much future demand changes when
headquarters \emph{reallocates} a fixed pool of traffic.
An ad for either the marketplace or the messaging service
may bring users back to the firm's app tomorrow. The overall
effect on engagement can be large even if it depends little
on which service the ad promotes. We allow arbitrarily large
effects common to all allocations.

\begin{assumption}[Weak feedback (W)]
\label{ass:weak}
The primitives satisfy the four inequalities
in~\eqref{eq:weak} of Appendix~\ref{sec:parameters}.
\end{assumption}

\noindent\textbf{(W1) Diminishing returns.}
As a department receives more traffic, it reaches customers
with progressively lower conversion probabilities. We assume
that diminishing returns today outweigh any increasing
returns from repeat purchases and referrals.

\noindent\textbf{(W2) Interior allocations.}
Each established business serves a core group of customers.
Even on a slow day, reaching these customers can be more
profitable than extending another department's reach to
less interested users. Under efficient allocation, every
department receives a uniformly positive share of traffic.

\noindent\textbf{(W3) Temporary advantages fade.}
A surge in demand may attract more traffic, which can
prolong the surge by generating repeat business. Even
with this feedback, the effect of the initial shock fades
at a geometric rate under efficient allocation.

\noindent\textbf{(W4) Direct value of traffic.}
Although marginal returns decline, each department earns
positive expected profit on additional traffic throughout
the feasible range. This direct benefit is large enough
to outweigh any adverse effect on its future profit
relative to other departments.

Under these conditions, a small, one-day shift of traffic
between two departments at the efficient split changes
their relative expected profits to first order while
reducing the firm's expected profit only to second order.

\section{The Loss Frontier}
\label{sec:results}

A small shift in traffic can reward one department at little
cost to the firm. But new reports arrive every day, and each
day leaves fewer opportunities to deliver promised rewards.
How much cumulative profit must the firm forgo to elicit
private information over the entire horizon?

The final charge and the last traffic split can each depend
on every report. Our lower bound tests deviations at different
dates and asks how much of each deviation's gain the same
charge or allocation can offset. Orthogonality lets us bound
these effects jointly.

We measure loss under truth, with caps \(V\) on each
department's charge variance and \(e\) on its expected gain
from deviating. Section~\ref{sec:equilibrium-selection}
considers other reporting strategies.

\subsection{The joint loss frontier}
\label{sec:joint-frontier}

Assumption~\ref{ass:base} holds throughout. Write
\[
 f_N(s)=\log\!\left(1+\frac{N}{1+s}\right),\qquad s\ge0.
\]
Comparison constants may depend on the fixed operating
primitives. They are uniform in the horizon and budgets
within each stated range.

\begin{theorem}[Joint loss frontier at low budgets]
\label{thm:characterization}\label{cor:joint-low-budget}
Under (W1)--(W3), there exist \(\bar v,c>0\) and \(N_0\) such that
for every \(N\ge N_0\) and all \(V,e\ge0\) with \(V+e^2\le\bar v N\),
\begin{equation}
 \mathcal L_N(V,e)\ge c f_N(V+e^2).
 \label{eq:result-joint-low-budget}
\end{equation}
If (W4) also holds, \(\bar v\) and \(N_0\) can be chosen so that,
for some \(C>0\) and all such \(N,V,e\),
\[
 \mathcal L_N(V,e)\le C f_N(V+e^2).
\]
\end{theorem}

At \(V=e=0\) the optimal loss grows logarithmically.
The frontier puts a charge standard deviation of \(\sqrt V\)
and a deviation gain of \(e\) on the same scale.

\paragraph{Proof sketch of the lower bound.}
In the quadratic approximation, spreading a payoff
adjustment \(z\) evenly over \(r\) remaining dates costs
\(z^2/r\). Summing over \(r=1,\ldots,N\) suggests a
logarithmic lower bound. However, a single allocation can
deter misreports at many earlier dates. Simply adding
these costs could count the same allocation many times.

Fix any mechanism \(M\) with exact IC and zero charge risk.
Each \emph{test} is a counterfactual comparison we make in
the proof. We compare the distribution of the firm's record
under truthful reporting with the distribution induced by a
unilateral deviation. Headquarters follows the same rules
in both scenarios and never needs to observe the private
states.

In test \(b\), department \(i\) may shift a single report
within block \(b\) by a fixed nonzero amount. The probability
of doing so depends on its own states and past public
allocations. It reports truthfully at all other dates, and
its rivals always report truthfully. We test different blocks
separately. Exact IC requires \(M\) to deter every test.

Under (W1)--(W3), we can choose a single department and
regularly spaced blocks so that the tests have two key
properties. First, if headquarters allocated traffic
efficiently given the reports and imposed no charges,
each deviation would earn the department an expected gain
of at least \(g>0\). Second, the centered likelihood ratios
of different tests are mutually orthogonal
(Lemmas~\ref{lem:signed-experiment}--\ref{lem:harmonic-lower-bound}).

To measure the reward or penalty that an allocation delivers,
take the reports \(a_t\) at face value. The benchmark is
\(\pi_t^{\mathrm{FI}}(a_t)\), the efficient split given those
reports. Let \(Y_t\) be the change in \(i\)'s expected remaining
operating profit from using the actual split \(x_t\) in place
of this benchmark. We assume efficient allocation resumes
tomorrow in both cases, so \(Y_t\) includes the effect of
today's traffic on future profits (Appendix~\ref{app:benchmark}).

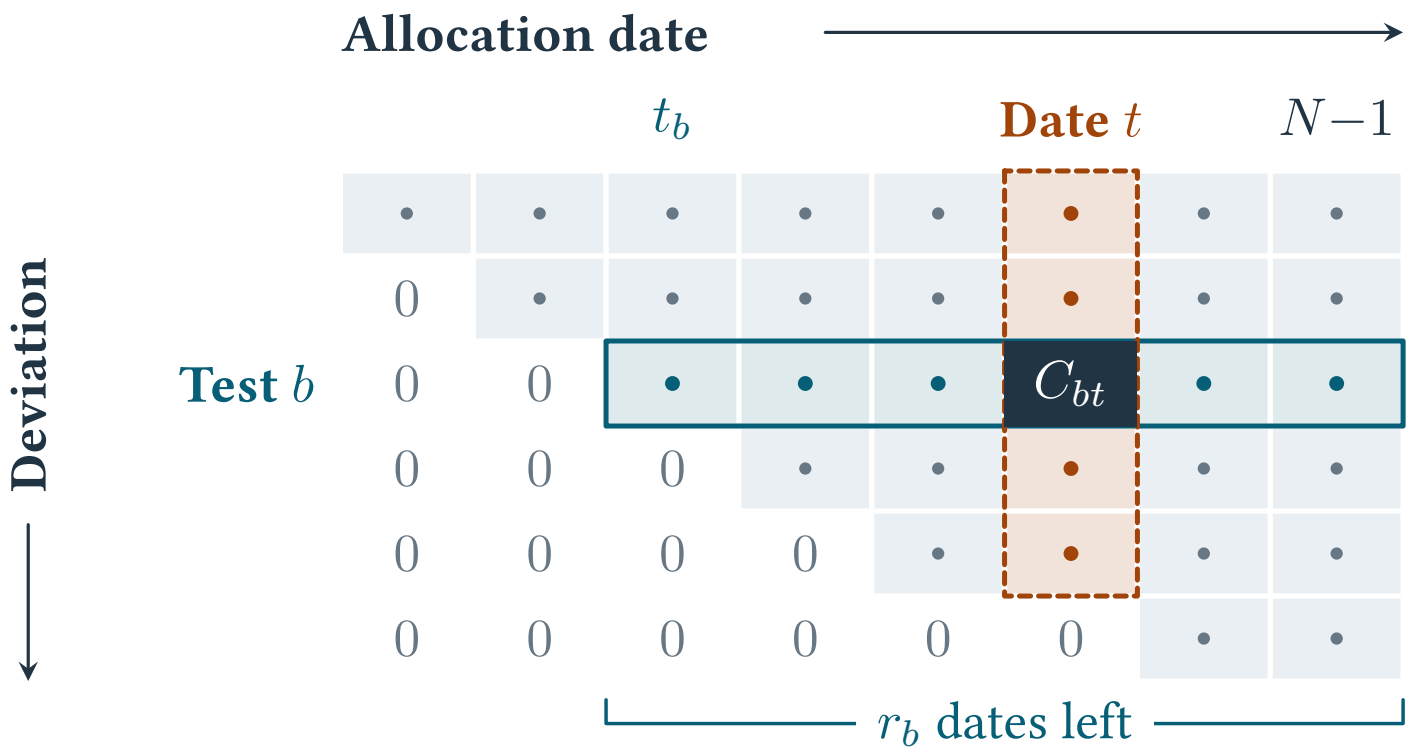
\begin{figure}[htbp]
\centering
\captionsetup{width=.88\linewidth}
\begin{tikzpicture}[x=25pt,y=-16pt,
    every node/.style={inner sep=0pt,font=\small},
    line cap=round,line join=round]
  \definecolor{rowink}{HTML}{075F77}
  \definecolor{colink}{HTML}{A14409}
  \definecolor{ink}{HTML}{203444}
  \definecolor{tile}{HTML}{E9EFF3}
  \definecolor{quiet}{HTML}{677784}
  \foreach \i/\first in {0/0,1/1,2/2,3/3,4/4,5/6}{
    \foreach \j in {0,...,7}{
      \ifnum\j<\first
        \node[text=quiet] at (\j+.5,\i+.5) {\(0\)};
      \else
        \fill[tile] (\j,\i) rectangle ++(1,1);
        \fill[quiet] (\j+.5,\i+.5) circle[radius=1.15pt];
      \fi
    }
  }
  \fill[rowink!13] (2,2) rectangle (8,3);
  \fill[colink!15] (5,0) rectangle (6,5);
  \foreach \i in {0,...,6}
    \draw[white,line width=1pt] (0,\i) -- (8,\i);
  \foreach \j in {0,...,8}
    \draw[white,line width=1pt] (\j,0) -- (\j,6);
  \foreach \j in {2,3,4,6,7}
    \fill[rowink] (\j+.5,2.5) circle[radius=1.4pt];
  \foreach \i in {0,1,3,4}
    \fill[colink] (5.5,\i+.5) circle[radius=1.4pt];
  \draw[rowink,line width=.95pt] (2,2) rectangle (8,3);
  \draw[colink,dash pattern=on 2.1pt off 1.5pt,line width=.95pt]
    (5,0) rectangle (6,5);
  \fill[ink] (5,2) rectangle (6,3);
  \node[text=white] at (5.5,2.5) {\(C_{bt}\)};

  \node[anchor=west,text=ink] at (0,-1.63) {\textbf{Allocation date}};
  \draw[->,>=stealth,ink,line width=.6pt] (3.65,-1.63) -- (8,-1.63);
  \node[text=rowink] at (2.5,-.61) {\(t_b\)};
  \node[text=colink] at (5.5,-.61) {\textbf{Date} \(t\)};
  \node[text=ink] at (7.5,-.61) {\(N{-}1\)};
  \node[rotate=90,text=ink] at (-2.35,2.4) {\textbf{Deviation}};
  \draw[->,>=stealth,ink,line width=.6pt] (-2.35,4.16) -- (-2.35,6);
  \node[anchor=east,text=rowink] at (-.19,2.5) {\textbf{Test} \(b\)};
  \draw[rowink,line width=.65pt] (2,6.22) -- (2,6.5) -- (8,6.5) -- (8,6.22);
  \node[fill=white,inner xsep=4pt,text=rowink] at (5,6.5)
    {\(r_b\) dates left};
\end{tikzpicture}
\caption{One deviation per row, one allocation per column.
Zeros mark past decisions and dots mark possible responses
(selected dates shown). Across the solid row, Cauchy--Schwarz
gives a lower bound for deterring test \(b\). Down the dashed
column, Bessel's inequality bounds how much the allocation
at \(t\) can contribute across tests.}
\label{fig:response-matrix}
\end{figure}

Figure~\ref{fig:response-matrix} arranges the responses in a
matrix with one row per test \(b\) and one column per allocation
date \(t\).

The highlighted cell \(C_{bt}\) measures how much deviation
\(b\) changes the
expected reward to \(i\) from the traffic adjustment at date \(t\).
\[
 C_{bt}=
 \underbrace{\mathbb E_b[Y_t]}_{\text{deviation in }b}
 -
 \underbrace{\mathbb E_0[Y_t]}_{\text{truth}}.
\]
A negative entry helps deter the deviation, a positive entry
makes it more attractive, and a zero leaves the expected
adjustment unchanged. The matrix has three properties.

\noindent\textbf{1. Causality} (Lemma~\ref{lem:deviation-identity}).
A deviation starting at \(t_b\) cannot affect earlier
allocations. Thus \(C_{bt}=0\) for \(t<t_b\), leaving only
\(r_b=N-t_b\) possible responses in row \(b\).

\noindent\textbf{2. The cost of deterring deviations.}
Departures from efficient allocation before or during
block \(b\) can make the misreport less profitable.
Let \(E_b\ge0\) bound the resulting shortfall from the
benchmark gain \(g\). At zero charge risk, these tests
leave the expected charge unchanged. Exact IC therefore
requires traffic adjustments across the row to offset
the remaining gain
(Lemmas~\ref{lem:deviation-identity} and~\ref{lem:experiment-likelihood}--\ref{lem:experiment-stability}).
\[
 -\sum_{t\ge t_b}C_{bt}\ge g-E_b.
\]
As in Section~\ref{sec:weak-feedback}, the effect of a small
reallocation on private payoffs is at most linear in its
size, while the firm's operating loss is quadratic.
Under (W3), the effect on future states decays. This
extends the comparison across blocks and yields
\(\sum_b E_b^2\lesssim L(M)\)
(Lemmas~\ref{lem:regularity} and~\ref{lem:experiment-stability}).

\noindent\textbf{3. Orthogonality}
(Lemma~\ref{lem:experiment-likelihood}).
Let \(Z_b\) be the likelihood ratio of the record under test
\(b\) relative to truth, minus one. The \(Z_b\) have uniformly
bounded second moments. With inner products under truth,
\[
 C_{bt}=\langle Y_t,Z_b\rangle,\qquad
 \langle Z_b,Z_{b'}\rangle=0\quad(b\ne b').
\]
The firm's loss controls the size of the adjustments,
\(\sum_t\|Y_t\|_2^2\lesssim L(M)\)
(Lemmas~\ref{lem:bellman-identities}--\ref{lem:regularity}).

\emph{Across the solid row}, the first two properties give
\(g\le E_b-\sum_{t\ge t_b}C_{bt}\).
Cauchy--Schwarz applied to these \(1+r_b\) terms yields
\[
 \frac{g^2}{1+r_b}\le E_b^2+\sum_t C_{bt}^2.
\]
\emph{Down the dashed column}, each entry measures the
response of the same \(Y_t\) to a different deviation.
By orthogonality and Bessel's inequality,
\[
 \sum_b C_{bt}^2
 =\sum_b\langle Y_t,Z_b\rangle^2
 \lesssim \|Y_t\|_2^2.
\]
Summing the row bounds and regrouping the same cells by
column gives
\[
 g^2\sum_b\frac{1}{1+r_b}
 \le \sum_b E_b^2+\sum_t\sum_b C_{bt}^2
 \lesssim L(M).
\]
The rows give a lower bound on the sum of squared responses
required for incentive compatibility, allowing for the
shortfalls \(E_b\). The columns give an upper bound on the
same sum for a given operating loss. A single allocation
can deter many earlier deviations, yet its cost enters
the bound only once. Counting backward, \(r_b\) increases
by a fixed number of dates per test, so the left side
grows as \(\log N\).

For general budgets, the terminal charge adds one column
with squared norm \(O(V)\). To obtain a benchmark gain
above the tolerance \(e\), we use tests spanning
\(\Theta(1+e^2)\) dates. The same counting argument gives
the stated lower bound (Lemma~\ref{lem:harmonic-lower-bound}
and Appendix~\ref{sec:pooling-lower}).

Appendix~\ref{app:bj-uniform} adapts this orthogonality
argument to resolve Open Question~1 of \citet{blanchard2026}
for two agents with i.i.d.\ uniform values.

\paragraph{Proof sketch of the upper bound.}
The lower bound suggests spreading each payoff adjustment
evenly over the remaining dates. The challenge is that new
adjustments arise every day, and many must be delivered
through the same traffic allocation.

We first construct a reporting game without monetary charges.
Each day, headquarters starts from the efficient split given
the reports and reallocates traffic to honor earlier promises.
Under (W1)--(W4), the firm can deliver small changes in
relative departmental payoffs at a quadratic cost
(Lemma~\ref{lem:local-realization}).

Once profits are realized, headquarters uses the forecast
errors to compensate other departments, in expectation, for
the adverse effects of a potential misreport. The reporting
department receives the balancing adjustment, thereby
internalizing the externality it imposes on others.
Headquarters keeps a separate account for each department
to record the adjustments generated by its reports.

Suppose headquarters records a new adjustment \(Z\) after
observing today's profit, with \(r\ge1\) future allocation
dates remaining. It schedules an installment of \(Z/r\) on
\emph{each} of those dates. On any given date, it adds up the installments
due from all previous adjustments. Even when installments
overlap, every entry is settled in full by the last date.

Why is this inexpensive? Consider the account of an honest
department. Even truthful reports generate random adjustments
because realized profits are noisy. With \(k\) dates left,
including today, the earliest adjustment was spread over
\(N-1\) dates, the next over \(N-2\), and the most recent
over \(k\). The noise components of successive adjustments
are conditionally centered with bounded second moments,
so their variances add. The total adjustment \(v(k)\) due
today from this account therefore satisfies
\[
 \mathbb E\|v(k)\|^2
 \lesssim \sum_{r=k}^{N-1}\frac{1}{r^2}
 =O\!\left(\frac{1}{k}\right).
\]
Lemma~\ref{lem:source-moments} shows that the same bound
survives the corrections needed for feasibility. Since the
cost of delivering these adjustments is quadratic, the
cumulative expected cost is \(O(H_N)=O(\log N)\), where
\(H_N=\sum_{k=1}^N 1/k\).

Keeping separate accounts lets the firm assign the quadratic
cost of each account to the department whose reports generated
it. Even against arbitrary rival strategies, an honest
department can therefore secure its full-information expected
profit up to an \(O(\log N)\) loss
(Lemma~\ref{lem:source-security}). In equilibrium, each department
must earn at least this much. Summing these guarantees bounds
the firm's operating loss. We then implement a selected
equilibrium through a truthful direct mechanism
(Appendix~\ref{sec:account-upper}).

With a positive charge risk budget, the firm can settle part
of its obligations in money at the terminal date while
retaining exact incentives. A positive incentive
tolerance allows it to waive a hypothetical settlement bounded
on every path. Both constructions reduce the cost of delivering
adjustments near the end of the horizon
(Appendix~\ref{sec:budget-proof}).

\subsection{The value of eliciting current information}
\label{sec:information-value}\label{sec:truth-price}

How much do reports add to optimal experimentation?
Under (W1)--(W4), eliciting truthful reports at zero charge
risk cuts the firm's loss from linear to logarithmic
(Theorems~\ref{thm:public} and~\ref{thm:zero}).
\[
 L_N^{\mathrm{pub}}=\Theta(N),\qquad
 \mathcal L_N^{\mathrm{IC}}(0)=\Theta(\log N).
\]
Even given yesterday's true state, past profits reveal only
part of today's demand shock. Two demand patterns can fit the
same history yet call for very different traffic splits.
Without reports, even optimal traffic experiments leave a
positive expected loss each day (Lemma~\ref{lem:public-gap}).

With reports, setting \(V=e=0\) in
Theorem~\ref{thm:characterization} gives the logarithmic rate.
Our mechanism attains it with zero charges on every path.
Direct observation of current states would improve on the best
report-free policy by \(L_N^{\mathrm{pub}}\). The fraction of
this gain recovered under exact IC at zero charge risk is
\[
 1-\frac{\mathcal L_N^{\mathrm{IC}}(0)}{L_N^{\mathrm{pub}}}
 =1-\Theta\!\left(\frac{\log N}{N}\right).
\]
Thus future traffic alone recovers almost all the value of
current information.

\subsection{Charge risk and manipulation}
\label{sec:substitution}

\paragraph{Charge risk and manipulation as substitutes.}
Headquarters can require exact IC and cap the standard
deviation of each department's cumulative charge at \(s\).
To shield employee bonuses from forecast errors, it can
instead impose no charges and tolerate an expected gain of
at most \(s\) per department from misreporting over the horizon.
Under (W1)--(W4), both policies attain the same optimal loss
rate for large \(N\) and
\(s^2\le\bar v N\) (Theorems~\ref{thm:characterization},
\ref{thm:exact-risk-frontier} and~\ref{thm:zero-risk-frontier}).
\[
 \mathcal L_N(s^2,0)\asymp\mathcal L_N(0,s)
 \asymp f_N(s^2).
\]
In the low-budget range, using the larger of \(\sqrt V\)
and \(e\) alone attains the joint optimal rate.

\paragraph{The cost of insisting on full efficiency.}
The firm can keep cumulative loss bounded exactly when
\(V_N+e_N^2=\Omega(N)\). Without charges, a tolerance of
\(1/\sqrt N\) in expected gain per date on average suffices
for bounded loss. Eliminating the loss entirely requires
a tolerance of constant order per date
(Theorems~\ref{thm:zero-risk-frontier} and~\ref{thm:firstbest}).
\[
 \mathcal L_N(0,\sqrt N)=\Theta(1),\qquad
 \mathcal E_N(0,0)=\Theta(N).
\]
At zero loss, headquarters must implement the efficient split
almost surely at every date under truth. It then has no room
to reward reports by shifting traffic on those paths.

\emph{From One Equilibrium to All Equilibria.}
At \(e=\sqrt N\), truthful reporting is \emph{one} \mbox{\(e\)-BNE}
with bounded loss in our zero-charge construction. If headquarters
controls only the mechanism, what loss can it guarantee across
\emph{all} \mbox{\(e\)-BNE}?

\section{Equilibrium Selection}
\label{sec:equilibrium-selection}

The frontier in Section~\ref{sec:results} also applies when
headquarters chooses both a mechanism and one of its
$e$-approximate Bayes--Nash equilibria ($e$-BNE). With charge
risk capped at $V$ at the chosen equilibrium, the infimum loss
remains $\mathcal L_N(V,e)$ (Proposition~\ref{prop:profile-frontier}).
Headquarters can simulate the chosen strategies using reported
states and verified profits. Truth then reproduces the same
outcome distribution without increasing any department's gain
from deviating.

In practice, headquarters can commit to a mechanism, but
departments ultimately decide how to respond. Even when truthful
reporting is an equilibrium, they may settle on other strategies
with substantially different consequences for the firm's
operating profit.

\subsection{What can headquarters guarantee across equilibria?}
\label{sec:equilibrium-extremes}

Suppose headquarters rules out monetary charges and recommends
truthful reporting to every department. We require this
recommendation to be credible. If its rivals report truthfully,
a department should have no way to raise its ex ante expected
profit by misreporting. We therefore restrict attention
to the class $\mathcal C_N$ of direct mechanisms that make truth
an exact Bayes--Nash equilibrium and impose zero charges on
every path.

This distinction changes the role of $e$. In Section~\ref{sec:results},
headquarters could relax incentive compatibility by allowing
each department to gain up to $e$ in expectation from deviating
from truth. Here, truthful reporting remains an exact equilibrium
throughout. The tolerance $e$ measures how much a department
could still gain by unilaterally changing its \emph{actual}
reporting strategy. A department may have gained substantially
from misreporting and yet have little left to gain from changing
its behavior.

Formally, for a fixed mechanism $M\in\mathcal C_N$, let
\[
 \mathcal S_M(e)=\{s:e^s(M)\le e\}
\]
denote the set of ex ante $e$-BNE. As $e$ increases, we expand
the set of behaviors under consideration while keeping the
mechanism and its incentive guarantees unchanged.

We ask two questions.

\noindent\textbf{How much can headquarters guarantee against
unfavorable equilibrium selection?}
If departments can settle on any $e$-BNE, what is the smallest
worst-case operating loss that headquarters can achieve?
In particular, how large can $e$ be before the firm loses
its logarithmic efficiency guarantee?

\noindent\textbf{Does protection against unfavorable equilibria
come at the expense of favorable ones?}
Section~\ref{sec:results} shows that allowing $e=\sqrt N$ can
reduce cumulative loss to a constant. Can a mechanism that makes
truth an exact equilibrium retain this efficiency at a favorable
approximate equilibrium while simultaneously providing the best
possible protection against unfavorable ones?

The best and worst equilibrium losses of $M$ are
\[
 \underline L_M(e)=\inf_{s\in\mathcal S_M(e)}L^s(M),\quad
 \overline L_M(e)=\sup_{s\in\mathcal S_M(e)}L^s(M).
\]
Our next theorem shows that a single mechanism, chosen
independently of $e$, simultaneously attains the optimal
rates for both criteria over their respective ranges.

\Needspace{12\baselineskip}
\begin{theorem}[Simultaneous optimality under equilibrium selection]
\label{thm:equilibrium-extremes}
Under (W1)--(W4), there are mechanisms $M_N\in\mathcal C_N$,
chosen independently of $e$, with the following properties.
For all $N\ge1$ and $e\ge0$,
\[
 \overline L_{M_N}(e)
 \asymp \inf_{M\in\mathcal C_N}\overline L_M(e)
 \asymp H_N+\min\{e,N\}.
\]
For every fixed $A_0>0$, the same mechanisms satisfy
\[
 \underline L_{M_N}(e)
 \asymp_{A_0} \inf_{M\in\mathcal C_N}\underline L_M(e)
 \asymp_{A_0} f_N(e^2)
\]
uniformly for $0\le e\le A_0\sqrt N$ and all sufficiently
large $N$.
\end{theorem}

\begin{table}[!htbp]
\captionsetup{width=.87\linewidth}
\centering
\caption{Cumulative operating loss in the same exactly IC,
zero-charge mechanism $M_N$ at $e=a\sqrt N$ for fixed $a>0$.
The first and last rows take the infimum and supremum over
the same set of approximate equilibria.}
\label{tab:equilibrium-extremes}
\begin{tabular*}{.78\linewidth}{@{\extracolsep{\fill}}lr@{}}
\toprule
Equilibrium criterion & Operating loss\\
\midrule
Best $e$-BNE & $\Theta_a(1)$\\
Every exact BNE, including truth & $\Theta(\log N)$\\
Worst $e$-BNE & $\Theta_a(\sqrt N)$\\
\bottomrule
\end{tabular*}
\end{table}

\paragraph{Robustness to unfavorable equilibria.}
Every exact equilibrium of $M_N$, including truth, incurs
$\Theta(\log N)$ loss. For $e=O(\log N)$, the best and worst
losses remain of this order, so the guarantee extends to
\emph{every} $e$-BNE. This threshold is sharp. If
$e/\log N\to\infty$, no mechanism in $\mathcal C_N$ can keep
worst-case loss logarithmic, even if headquarters knows $e$
in advance.

\paragraph{Does robustness sacrifice efficiency?}
For $e=O(\sqrt N)$, Theorems~\ref{thm:equilibrium-extremes}
and~\ref{thm:zero-risk-frontier} give
$\underline L_{M_N}(e)\asymp\mathcal L_N(0,e)$.
Thus $M_N$ preserves exact incentives for truth and provides
optimal worst-case protection while matching the zero-risk
frontier of Section~\ref{sec:results} up to constant factors
at favorable equilibria. At $e=a\sqrt N$, each department has
at most $a/\sqrt N$ left to gain per date on average. Yet in
the same mechanism, some approximate equilibria have bounded
loss and outperform every exact equilibrium, while others
cost the firm order $\sqrt N$
(Table~\ref{tab:equilibrium-extremes}).

\Needspace{12\baselineskip}
\subsection{Why the two rates differ}
\label{sec:equilibrium-logic}

\paragraph{A default rule and unanimous agreement.}
Headquarters offers a menu of allocation rules. Under the default
rule, each department can protect its expected income regardless
of how its rivals behave. The alternatives use smaller traffic
adjustments, improving efficiency while leaving more room for
profitable deviations. After observing their initial private
states, departments simultaneously select a rule. Headquarters
adopts an alternative only if all departments choose the same
one. Otherwise, it implements the default. When all departments
choose the default, no unilateral deviation can activate an
alternative. An exact equilibrium of the default game therefore
remains an equilibrium of the combined game. Our direct mechanism
implements this equilibrium through truthful reporting.

\Needspace{10\baselineskip}
\paragraph{Why both guarantees are attainable.}
By insisting on the default and following its securing strategy,
each department can guarantee its full-information expected profit
up to an $O(\log N)$ loss. At any $e$-BNE it must earn at least
this guarantee less $e$, or it could profitably deviate by more
than $e$. Summing across departments bounds the firm's loss by
$O(\log N+e)$. Meanwhile, unanimous agreement lets departments
choose a more efficient rule. A department that opts out after
seeing its private state can force a return to the default, but
cannot select a third rule. Appendix~\ref{app:profile-choice}
bounds the value of this choice and shows how a suitable
$e$-BNE recovers the optimal loss rate from Section~\ref{sec:results}
throughout the stated range. The menu is fixed in advance.
Only the choice of equilibrium depends on $e$.

\paragraph{Why the worst-case bound is unavoidable.}
Consider any exactly IC mechanism without charges. One department
privately flips a coin at the outset. With probability $p$ it
sends a constant report throughout the horizon. Otherwise it
reports truthfully. Its rivals always report truthfully. The
argument from Section~\ref{sec:information-value} extends to the
loss of just one department's current information, which costs
the firm order $N$ conditional on the constant report. Since
truth is an exact equilibrium and expected payoffs are $O(N)$,
each department can gain at most $O(pN)$ by deviating ex ante.
Taking $p$ to be a sufficiently small multiple of $\min\{e/N,1\}$
gives an $e$-BNE with loss $\Omega(\min\{e,N\})$. Truth itself
supplies the logarithmic lower bound. Ex ante approximate
equilibrium thus permits rare but persistent failures of
information elicitation.

\section{Discussion}\label{sec:discussion}
The frontiers quantify the efficiency cost of eliciting fresh private information in a controlled stochastic system. Future allocations can fulfill incentive obligations at a quadratic operating cost. Their remaining capacity shrinks with the horizon, and noisy evidence limits the speed at which obligations can be resolved. The matching bounds identify the resulting logarithmic cost and its dependence on charge risk and manipulation tolerance.

Equilibrium selection matters even when the gain left to each
department vanishes per date. With no charges, a single mechanism
keeps loss logarithmic at every exact equilibrium and at every
approximate equilibrium with total tolerance \(O(\log N)\).
Larger tolerances can improve the best outcome while worsening
the guarantee across equilibria. Whether one can obtain equally
sharp worst-case guarantees with a positive charge-risk budget
is open.

The characterization fixes the number of departments and all operating
primitives. Its constants can depend on how rarely a profitable reporting
opportunity arises and on the size of its gain. The three-date argument uses
public disclosure of the entire allocation, persistence of private
states and independent Gaussian innovations. When several rival states can produce the same public split, an
earlier allocation can change their relative likelihoods. How much of the
allocation must be disclosed for a department to identify such an
opportunity remains open. Other questions concern the computation
of the equilibria used for exact incentives and the sharp rates under
strong feedback.

\label{body:end}

\clearpage
\phantomsection
\pdfbookmark[1]{References}{references}
\bibliographystyle{plainnat}
\bibliography{references}

\clearpage
\appendix
\section{Additional Results and Assumption Dependencies}
\label{app:additional-results}

This appendix collects the remaining frontier statements. Assumption~\ref{ass:base}
holds throughout, and constants depend on the fixed operating primitives.
Table~\ref{tab:assumption-dependencies} records the sufficient conditions for
each bound. Lemma~\ref{lem:signed-experiment} supplies a profitable
experiment of at most three dates under (W1)--(W3).
At full efficiency and at fixed positive risk, repeating this experiment
over a single long block gives the lower bounds in
Theorems~\ref{thm:firstbest} and~\ref{thm:interior}.
Appendix~\ref{sec:proofs} explains the main proof ideas.
In particular, Theorem~\ref{thm:joint} in Appendix~\ref{sec:pooling-lower}
gives a lower bound for all admissible history-dependent allocations
and cumulative charges. Appendix~\ref{sec:technical} contains the full proofs.

\begin{table}[ht]
\caption{Additional sufficient conditions for the main results.
``None'' means Assumption~\ref{ass:base} alone. A dash marks a direction
not asserted in that row.}
\label{tab:assumption-dependencies}
\centering
\small
\begin{tabular}{@{}lll@{}}
\toprule
Result & Upper bound & Lower bound \\
\midrule
Theorem~\ref{thm:characterization} & (W1)--(W4) & (W1)--(W3) \\
Theorem~\ref{thm:public} & None & \(s_*>0\) \\
Theorem~\ref{thm:zero}, all horizons & (W1)--(W4) & (W1)--(W3), \(m_r>0\) \\
Theorem~\ref{thm:exact-risk-frontier} & (W1)--(W4) & (W1)--(W3) \\
Theorem~\ref{thm:zero-risk-frontier} & (W1)--(W4) & (W1)--(W3) \\
Theorem~\ref{thm:firstbest}, including endpoints & None & (W1)--(W3) \\
Theorem~\ref{thm:interior} & (W1)--(W4) & (W1)--(W3) \\
Theorem~\ref{thm:joint} & --- & (W1)--(W3) \\
Corollary~\ref{cor:polynomial} & (W1)--(W4) & (W1)--(W3) \\
Theorem~\ref{thm:general}: general upper rate & None & --- \\
Theorem~\ref{thm:general}: square-root upper rate & (W1), (W2) & --- \\
Theorem~\ref{thm:general}: terminal inequality & --- & \(s_*>0,\ m_r>0\) \\
\bottomrule
\end{tabular}
\end{table}

\subsection{The value of eliciting current information}
\label{app:information-value}

The comparison in Section~\ref{sec:information-value} uses
(W1)--(W4) for both policies. The report-free lower bound
holds for any fixed feedback matrix \(B\) under a weaker
interiority condition. Across departments and productivity
profiles, let \(s_*\) be the smallest share at the
current-profit optimum and \(m_r\) the lowest current marginal
profit over all feasible shares (Appendix~\ref{sec:parameters}).

\begin{theorem}[Loss without reports]
\label{thm:public}
Under Assumption~\ref{ass:base} and \(s_*>0\), there are
\(0<c_{\mathrm{pub}}\le C_{\mathrm{pub}}<\infty\) such that
\begin{equation}
 c_{\mathrm{pub}}N\le L_N^{\mathrm{pub}}\le C_{\mathrm{pub}}N,
 \qquad N\ge1.
 \label{eq:result-public}
\end{equation}
\end{theorem}

\begin{theorem}[Optimal logarithmic loss without charge risk]
\label{thm:zero}
Under (W1)--(W4), there are \(0<c\le C<\infty\) such that
for all \(N\ge1\),
\begin{equation}
 cH_N\le\mathcal L_N^{\mathrm{IC}}(0)\le CH_N,
 \qquad H_N=\sum_{k=1}^N\frac1k.
 \label{eq:result-zero}
\end{equation}
The upper bound is attained by ex ante Bayesian IC direct
mechanisms with \(D_i\equiv0\) on every path. The lower bound
applies to every exactly IC mechanism with zero truthful
charge variance. It requires only (W1)--(W3) for sufficiently
large \(N\), and additionally \(m_r>0\) to cover all horizons.
\end{theorem}

For the proofs of Theorems~\ref{thm:public} and~\ref{thm:zero},
see Appendices~\ref{proof:additional} and~\ref{proof:common},
respectively.

\subsection{Loss with one budget set to zero}
\label{app:boundary-frontiers}

The two policies compared in Section~\ref{sec:substitution} each set
one budget to zero. The following bounds give the ranges of the two
constructions used in the proof of Theorem~\ref{thm:characterization}.

\begin{theorem}[Exact-incentive risk frontier]
\label{thm:exact-risk-frontier}
Under (W1)--(W4), there are \(v,c,C>0\) and \(N_0\) such that,
for \(N\ge N_0\),
\begin{equation}
 c f_N(V)\le\mathcal L_N(V,0)\le C f_N(V),
 \quad 0\le V\le vN.
 \label{eq:result-exact-risk}
\end{equation}
The lower bound requires only (W1)--(W3).
\end{theorem}

\begin{theorem}[Zero-risk manipulation frontier]
\label{thm:zero-risk-frontier}
Under (W1)--(W4), for every fixed \(A_0>0\), there are
\(c_{A_0},C_{A_0}>0\) and \(N_{A_0}\) such that, for
\(N\ge N_{A_0}\),
\begin{equation}
 \begin{gathered}
 c_{A_0}f_N(e^2)\le\mathcal L_N(0,e)\le C_{A_0}f_N(e^2),\\
 0\le e\le A_0\sqrt N.
 \end{gathered}
 \label{eq:result-zero-risk-frontier}
\end{equation}
The upper bound uses \(D_i\equiv0\) on every path.
The lower bound requires only (W1)--(W3) and applies to
all mechanisms with zero truthful charge variance.
\end{theorem}

The second theorem covers every fixed multiple of \(\sqrt N\).
Theorem~\ref{thm:characterization} alone covers only sufficiently
small multiples. For larger multiples, the full-horizon test in
Appendix~\ref{sec:full-efficiency-test} gives a positive lower bound
where the additive constant in Theorem~\ref{thm:joint} could otherwise
obscure it.

\subsection{The cost of full efficiency}
\label{sec:cost-of-full-efficiency}

We now fix the loss budget and minimize the gain from manipulation
as in~\eqref{eq:frontier-e}. At zero loss the firm must attain the
full-information optimum in expectation.

\begin{theorem}[Risk and manipulation at full efficiency]
\label{thm:firstbest}
The upper bounds below hold under (B) alone. We prove the lower
bounds under (W1)--(W3). There exist
\(v\in(0,1)\), \(c,C>0\), and \(N_0\) such that, for all \(N\ge N_0\)
and \(0<V\le vN\),
\begin{equation}
 c\,T_N(V)\le\mathcal E_N(V,0)\le C\,T_N(V),
 \qquad
 T_N(V)=\min\left\{N,\sqrt{N\log(N/V)}\right\}.
 \label{eq:result-firstbest}
\end{equation}
Moreover,
\begin{equation}
 \mathcal E_N(0,0)=\Theta(N),\qquad
 \inf_{\substack{M\in\mathcal M_N:\\
                 L(M)=0,\ \varepsilon(M)=0}}V(M)=\Theta(N).
 \label{eq:result-firstbest-endpoints}
\end{equation}
There is a team mechanism attaining \(L=\varepsilon=0\) with
\(V\le C_BN\) for a fixed \(C_B<\infty\).
\end{theorem}

With zero charge risk, any fixed \(a>0\) gives
\(\mathcal L_N(0,a\sqrt N)=\Theta_a(1)\) under (W1)--(W4).
The constant may depend on \(a\). At zero loss the minimum gain from manipulation
is linear in \(N\). Thus even
the average gain per date stays bounded away from zero.

Under (W1)--(W4) and exact incentives, bounded loss and zero loss
both require variance budgets of order \(N\) at a minimum. The constants
matter here. A sufficiently small fixed fraction of \(N\) forces a
positive loss by Theorem~\ref{thm:characterization}, while a sufficiently
large fraction permits full efficiency. The precise transition remains open.

\subsection{Near efficiency at fixed positive charge risk}
\label{app:near-efficiency}

Fix a charge variance budget \(V_0>0\). We compare full efficiency
with allowing the firm to forgo a total of \(\ell\) over all \(N\)
dates. Inverting a loss comparison up to multiplicative constants
puts those constants inside an exponential. To obtain the rate
for small \(\ell\), Appendix~\ref{sec:full-efficiency-test} instead
tests a deviation over the entire horizon.

\begin{theorem}[Interior tradeoffs at fixed positive risk]
\label{thm:interior}
Fix \(V_0>0\). The upper bounds below hold under (W1)--(W4),
and the lower bounds under (W1)--(W3).
There is a sufficiently small \(\ell_*>0\), depending only on the
operating primitives, such that, for all sufficiently large \(N\),
\begin{equation}
 \mathcal E_N(V_0,\ell)
 \asymp_{V_0}
 \sqrt{N\log\left(1+\frac1{\ell+V_0/N}\right)}
 \quad\text{uniformly for }0\le\ell\le\ell_*.
 \label{eq:result-interior-small}
\end{equation}
For every fixed \(\ell_0>0\),
\begin{equation}
 \mathcal E_N(V_0,\ell_0)=\Theta_{V_0,\ell_0}(\sqrt N).
 \label{eq:result-interior-fixed}
\end{equation}
Conversely, for each fixed \(A_0>0\),
\begin{equation}
 \mathcal L_N(V_0,e)
 \asymp_{V_0,A_0}
 \log\left(1+\frac{N}{1+e^2}\right)
 \quad\text{uniformly for }0\le e\le A_0\sqrt N.
 \label{eq:result-interior-inverse}
\end{equation}
The comparison constants may also depend on the fixed operating
primitives.
\end{theorem}

The reverse frontier measures cumulative gain, so a tolerance \(e\)
allows a gain of at most \(e/N\) per date on average. The loss
comparison in~\eqref{eq:result-interior-inverse} has the same order
as in Theorem~\ref{thm:zero-risk-frontier}. At fixed positive risk,
the construction uses future traffic to adjust cumulative profit
differences and a terminal charge beyond a threshold.

\begin{corollary}[Full and near efficiency at fixed charge risk]
\label{cor:near-efficiency}
Under (W1)--(W4), for every fixed \(V_0>0\) and every fixed
\(\ell_0>0\), as \(N\to\infty\),
\[
\begin{aligned}
 \mathcal E_N(V_0,0)
    &\asymp \sqrt{N\log N},\\
 \mathcal E_N(V_0,1/\log N)
    &\asymp \sqrt{N\log\log N},\\
 \mathcal E_N(V_0,\ell_0)
    &\asymp \sqrt N.
\end{aligned}
\]
Constants may depend on \(V_0\) and, in the last line, on
\(\ell_0\).
\end{corollary}

\begin{proof}
Theorems~\ref{thm:firstbest} and~\ref{thm:interior} give the
first and last lines. For sufficiently small \(\ell\ge0\),
Theorem~\ref{thm:interior} gives the uniform comparison
\[
 \mathcal E_N(V_0,\ell)
 \asymp_{V_0}
 \sqrt{N\log\!\left(1+\frac{1}{\ell+V_0/N}\right)}.
\]
Setting \(\ell=1/\log N\) gives the middle line.
\end{proof}

Allowing a fixed loss in total operating profit removes a
factor of order \(\sqrt{\log N}\) from the minimum manipulation
tolerance the firm needs. Even a concession that vanishes in total
can change the rate. Its speed of decay matters. For example,
\(\ell=O(1/N)\) leaves the full-efficiency rate unchanged,
while \(1/\log N\) gives the intermediate rate above.

\paragraph{What does a small loss allowance buy?}
Over a block of order \(N\) dates, unexpected changes in
relative profit accumulate on the scale of \(\sqrt N\).
What would it cost to offset a fluctuation of that size?
In the quadratic calculation of Section~\ref{sec:joint-frontier},
spreading \(\sqrt N\) over \(N\) dates costs just
\(N(1/\sqrt N)^2=1\). If the loss allowance is small,
headquarters can let fluctuations within a sufficiently
large multiple of \(\sqrt N\) pass and use future traffic
to correct the excess up to capacity.

At zero loss, strict Bellman concavity pins down the
efficient split at every date almost surely under truth.
The firm loses this means of controlling relative profit.
At fixed positive charge risk, the additional factor
\(\sqrt{\log N}\) in Corollary~\ref{cor:near-efficiency}
measures the resulting increase in the required tolerance
for manipulation.

The guarantee for every prescribed \(\ell_0>0\) in
Corollary~\ref{cor:near-efficiency} uses strictly positive \(V_0\).
At zero risk, Theorem~\ref{thm:zero-risk-frontier} bounds the
loss for each given \(a\sqrt N\) without specifying how small
the constant can be made.

\subsection{Polynomial Budgets}

\begin{corollary}[A uniform polynomial-budget region]
\label{cor:polynomial}
The upper bound holds under (W1)--(W4), and the lower bound under
(W1)--(W3). For every fixed \(\alpha\in(0,1)\),
\begin{equation}
 \mathcal L_N(V,e)=\Theta_\alpha(\log(1+N))
 \quad\text{uniformly for }V,e\ge0,\quad
                  V+e^2\le N^{1-\alpha}.
 \label{eq:result-polynomial}
\end{equation}
\end{corollary}

The lower bound follows from Theorem~\ref{thm:joint}. The zero-charge
exactly IC mechanism in Theorem~\ref{thm:zero} gives the upper bound.
This fixed-power consequence is strengthened by
Theorem~\ref{thm:characterization}, which distinguishes different
sublinear total budgets.

\subsection{Arbitrary Fixed Feedback and Scope}

Even with arbitrary fixed finite feedback, truthful information and
zero charges suffice for sublinear loss.

\begin{theorem}[Zero-charge mechanisms under general feedback]
\label{thm:general}
There is a sequence of ex ante
Bayesian IC direct mechanisms with \(D_i\equiv0\) on every path and
\begin{equation}
 \mathcal L_N^{\mathrm{IC}}(0)
       \le C N^{4/5}\log^{1/5}(2+N).
 \label{eq:result-general}
\end{equation}
If in addition (W1) and (W2) hold, then
\begin{equation}
 \mathcal L_N^{\mathrm{IC}}(0)
       \le C\sqrt{N\log(2+N)}.
 \label{eq:result-interior-feedback}
\end{equation}
If \(s_*>0\) and \(m_r>0\), there are \(g_s,C_1,C_2>0\) such that
every admissible mechanism satisfies
\begin{equation}
 \varepsilon(M)+C_1\sqrt{L(M)}+C_2\sqrt{V(M)}\ge g_s.
 \label{eq:result-terminal}
\end{equation}
\end{theorem}

Conditions (W1) and (W2) provide the strong concavity and interiority
used for the square-root rate.
For arbitrary fixed feedback, randomized verification and smoothing of
the allocation rule give the \(N^{4/5}\) bound. Both rates are sublinear. When \(s_*>0\), Theorem~\ref{thm:public}
gives a strict order improvement over report-free allocation.
Equation~\eqref{eq:result-terminal} gives a positive constant lower bound
on zero-risk exactly IC loss, but does not match either upper rate outside
the parameter region of Theorem~\ref{thm:zero}.

Together, the results characterize two boundary curves, the joint
low-total-budget loss region, the full-efficiency slice, and a
near-efficient slice at every fixed positive risk budget. The
logarithmic dependence on \(V+e^2\) is uniform within the stated region.
Outside these ranges, the precise full-efficiency transition and optimal
rates under strong feedback remain unresolved.
The constants are for fixed operating primitives and a fixed number of
departments. No uniformity is asserted when these parameters vary with
\(N\).

\subsection{What does the truthful frontier measure?}
\label{sec:profile-frontier}

For a mechanism $M$, let $\mathcal S_M(e)$ be the set of ex ante
$e$-BNE defined in Section~\ref{sec:equilibrium-selection}.
When headquarters selects a profile $s$, the risk constraint applies
to the charges realized under $s$.

\begin{proposition}[The frontier at arbitrary profiles]
\label{prop:profile-frontier}
For every finite horizon and finite nonnegative budgets,
\[
\begin{aligned}
 \mathcal L_N(V,e)
 &=\inf_{\substack{M,s:\,V^s(M)\le V\\s\in\mathcal S_M(e)}} L^s(M),\\
 \mathcal E_N(V,\ell)
 &=\inf_{\substack{M,s:\,V^s(M)\le V\\L^s(M)\le\ell}} e^s(M).
\end{aligned}
\]
Both identities hold without (W1)--(W4). Under (W1)--(W3),
every mechanism and every admissible profile satisfy
\[
 L^s(M)\ge c f_N\!\left(V^s(M)+(e^s(M))^2\right)-C,
\]
where $c,C>0$ are independent of $N,M,s$.
\end{proposition}

Appendix~\ref{app:profile-simulation} gives the proof by simulation.

\section{Model Interpretation and Additional Details}
\label{app:model-details}

This appendix records the interpretation and implementation distinctions
behind the model in Section~\ref{sec:model}. Appendix~\ref{sec:parameters} checks the operating conditions and gives examples.

\subsection{Operating conditions and statistical evidence}

Taking the transition and profit laws as known isolates the cost of eliciting
current states. As \(N\) grows, we hold the firm and these laws fixed.
Since \(\sum_i x_i=1\), raising \(A\) by one adds one unit to the
firm's profit at every split and leaves its efficient policy unchanged.
Department \(i\), however, earns an extra \(x_i\), so the same change
can alter its incentive to seek more traffic.
The normalization \(c_i(0)=0\) fixes the
level of each department's operating income.

Independence applies to primitive shocks. Past allocations can induce
dependence between departments' states. Bounded allocation effects and
\(\rho<1\) yield uniform state moments. Gaussian innovations support
smoothing, likelihood comparisons and concentration. The argument in
Lemma~\ref{lem:signed-experiment} also uses the tail bound
\(u'(h)\le 4b e^{-2|h|}\).

For a share \(x>0\), suppose headquarters flags a report when the
absolute forecast error per unit exceeds \(2\sqrt{\sigma^2/x+\tau_r^2}\).
Under truth the false alarm probability is independent of \(x\).
For a fixed nonzero gap \(u(h)-u(a)\), the probability of a flag rises
strictly with \(x\). This illustrates the information in one observation.
The mechanisms may use the full history of observed profits.

\subsection{Charges and the performance criterion}
\label{app:charge-risk}

A charge debits or credits the performance account used to determine
bonuses. Consider two rules under truthful reporting. One always charges
zero. The other assigns a debit or credit of \(a>0\) with equal probability.
Both have mean zero, but the second exposes an honest team to a charge
variance of \(a^2\). Even with zero charges, operating profit and hence
total payoffs can fluctuate.

For finite truthful charge risk, let \(\bar D_i=E_{M,\mathrm{tr}}D_i\).
Replacing \(D_i\) by \(D_i-\bar D_i\) changes department \(i\)'s payoff by
the same constant \(\bar D_i\) under every strategy profile. This preserves
allocations, equilibria and \(L,V,\varepsilon\). If \(V(M)\le V\),
Cantelli's inequality bounds the probability of a debit at least
\(z>0\) above its truthful mean,
\[
 \Pr_{M,\mathrm{tr}}\!\left(D_i-\bar D_i\ge z\right)
 \le \frac{V}{V+z^2}
 \qquad\text{for every }i.
\]
A positive variance budget imposes no cap on a realized debit.
At zero variance, the centered charge vanishes almost surely under
truth. Our zero-charge constructions impose zero charges on every path.

Because the firm values operating profit before these internal
adjustments, its constrained objective is equivalently
\begin{equation}
 \sup_{\substack{M\in\mathcal M_N:\\V(M)\le V,\ \varepsilon(M)\le e}}
 E_{M,\mathrm{tr}}\sum_{t,i}R_{i,t}
 =\operatorname{OPT}_N^{\mathrm{FI}}-\mathcal L_N(V,e).
 \label{eq:firm-objective}
\end{equation}
The quantity \(\ell\) is a total loss budget and \(e\) a total expected
deviation-gain budget over the entire horizon. Their per-period
averages are \(\ell/N\) and \(e/N\). A positive \(e\) can express a
tolerance for deviations, but this tolerance alone does not select
truthful behavior. In particular, the infimum
\(\mathcal E_N(V,\ell)=0\) does not establish existence of an exactly
IC mechanism. Existence is proved for the mechanisms that attain the
upper bounds.

\subsection{Mechanisms and information}
\label{app:mechanism-class}

The class \(\mathcal M_N\) consists of measurable causal direct mechanisms
with well-defined expected payoffs. For finite risk budgets we require
square-integrable charges under truthful reporting. Headquarters commits
before departments observe their initial states. It can condition allocations,
disclosures, continuous account updates and final charges on its entire
observed history and fresh independent randomization. It cannot condition on
unreported states, future innovations or unrealized counterfactual profits.
A positive \(D_i\) is a debit and a negative \(D_i\) is a credit.
A single final charge can depend jointly on all dates.

Each department has perfect recall and can retain its private randomization
across dates. Before reporting again, it observes its profit and next state.
Since the entire allocation vector is public, department \(i\) can recover
its innovation from \(h_{i,t+1}-\rho h_{i,t}-d_i-(Bx_t)_i\). Past splits
can also help it infer rivals' states, as in Lemma~\ref{lem:signed-experiment}.
In the definition of \(\varepsilon(M)\), a deviator may use this information
while all rivals remain truthful. Exact IC requires optimality against
truthful rivals in ex ante expectation. It does not require a dominant
strategy or optimality at every zero-probability private history.

The source-account constructions use finite indirect report alphabets
and finite public allocation and mode sets at each fixed horizon.
These sets can become finer with \(N\), while private states, observed
profits, and company accounts remain continuous. A selected behavioral
equilibrium is simulated to obtain a direct exactly IC mechanism.
The basic simulation guarantees the performance of that selected
equilibrium. For Theorem~\ref{thm:equilibrium-extremes}, we additionally
reserve a finite set of first reports through which each department
can send its own messages in the underlying game. This preserves all
unilateral payoff opportunities and transfers the guarantees to every
equilibrium of the direct mechanism
(Appendix~\ref{app:profile-implementation}). Neither implementation
provides an efficient algorithm for computing the initial equilibrium.

The tail-contract, fixed-positive-risk, and larger-budget zero-risk
constructions instead bound unilateral deviations directly. The
fixed-positive-risk construction permits continuous reports and exact
continuous allocations. Optional quantization adds a controlled error.
Finite alphabets do not restrict the general mechanism class or its
lower bounds. The report-free benchmark likewise allows all causal
policies based on past allocations, verified profits, and firm
randomization. Its superscript \(\mathrm{pub}\) denotes absence of
private reports, without requiring public disclosure of all profits.

\subsection{Full-information values and the effect of a reallocation}
\label{app:benchmark}

The full-information planner maximizes expected operating profit over the
\(N\) dates with no discounting or terminal salvage value. Its policy may
use the current state and all past observations. Conditional on \(h_t\) and
\(x_t\), the distribution of the next state is independent of this earlier
history. Hence a Markov policy suffices.

Let \(W_t^{\mathrm{FI}}(h)\) be the firm's
maximum expected remaining operating profit at state \(h\).
For \(Z\sim N(0,I_n)\) and \(W_N^{\mathrm{FI}}=0\), the Bellman recursion is
\begin{align}
 J_{t+1}(s)&=E W_{t+1}^{\mathrm{FI}}(s+\tau_h Z),\nonumber\\
 Q_t(h,x)&=\sum_iF_i(h_i,x_i)+J_{t+1}(\rho h+d+Bx),\nonumber\\
 W_t^{\mathrm{FI}}(h)&=\max_{x\in\Delta_n}Q_t(h,x),\nonumber\\
 \pi_t^{\mathrm{FI}}(h)&\in\arg\max_{x\in\Delta_n}Q_t(h,x).
 \label{eq:bellman}
\end{align}
In \(Q_t\), the indirect value of traffic comes from how
today's split changes future operating profits through \(Bx\).
These profits enter the objective once, when earned.
Fix a measurable optimal policy \(\pi^{\mathrm{FI}}\) and write
\(\operatorname{OPT}_N^{\mathrm{FI}}=E W_0^{\mathrm{FI}}(h_0)\)
for the firm's ex ante operating profit.

\paragraph{Who gains from a reallocation?}
Let \(U_{i,t}(h)\) be department \(i\)'s expected remaining
operating profit under \(\pi^{\mathrm{FI}}\), with \(U_{i,N}=0\).
Choosing \(x\) today and resuming \(\pi^{\mathrm{FI}}\) tomorrow
from the resulting state changes this profit by the
\emph{private Bellman residual},
\begin{equation}
 \begin{split}
 K_{i,t}(h,x)={}&F_i(h_i,x_i)-U_{i,t}(h)\\
 &+E U_{i,t+1}(\rho h+d+Bx+\tau_h Z).
 \end{split}
 \label{eq:private-residual}
\end{equation}
A department may gain even though the firm cannot, since
\[
 \sum_i K_{i,t}(h,x)=Q_t(h,x)-W_t^{\mathrm{FI}}(h)\le0.
\]

Thus the cost to the firm of changing today's split and then resuming
efficient allocation is the sum of the departments' expected profit losses,
including effects on future states. Appendix~\ref{sec:parameters} bounds
this cost and the corresponding relative gains. Lemma~\ref{lem:bellman-identities}
sums these one-date comparisons along the state path of any causal policy.

\section{Weak Feedback Conditions and Examples}
\label{sec:parameters}

The four inequalities in~\eqref{eq:weak} specify Assumption~\ref{ass:weak}
in terms of the operating primitives. They can be checked without solving
the dynamic program. Lemma~\ref{lem:regularity} proves the bounds used
below uniformly over dates and horizons.

\paragraph{The effect of a reallocation.}
Since the firm allocates the entire pool, \(x'-x\) belongs to
\(\mathcal T=\mathbf1^\perp\). Let \(P=I-\mathbf1\mathbf1^\top/n\)
be the orthogonal projection onto \(\mathcal T\) and set
\(k_B=\|BP\|_{\mathrm{op}}\). We use Euclidean norms and their
induced operator norms. Holding the current state fixed, the change
in the expected next state satisfies
\[
 \|B(x'-x)\|=\|BP(x'-x)\|\le k_B\|x'-x\|.
\]
Only the choice of recipient matters for this comparison. If all
columns of \(B\) coincide, \(k_B=0\) however large the common effect.

\paragraph{Current returns and the smallest static share.}
At productivities \(z\in[-b,b]^n\), the common return \(A\) adds
the same amount to total profit at every split. The allocation that
maximizes current expected profit and its smallest possible share are
\begin{equation}\label{eq:static-program}
 S(z)=\arg\max_{x\in\Delta_n}\Big\{z^\top x-\sum_j c_j(x_j)\Big\},
 \qquad s_*=\min_{z\in[-b,b]^n}\min_i S_i(z).
\end{equation}
For each \(i\), set \(z_i^{(i)}=-b\) and \(z_j^{(i)}=b\) for \(j\ne i\).
It suffices to solve \(n\) static problems,
\begin{equation}\label{eq:static-share-check}
 s_*=\min_i S_i(z^{(i)}).
\end{equation}
At a multiplier \(\nu\) for total traffic, \(i\)'s share maximizes
\((z_i-\nu)y-c_i(y)\) over \(0\le y\le1\). It is continuous and
nondecreasing in \(z_i-\nu\). Raising a rival's productivity weakly
increases aggregate demand at the old multiplier. A clearing multiplier
can then be chosen at least as high, so \(i\)'s share cannot rise.
Lowering \(z_i\) is equivalent to raising all rival productivities by
the same amount, since a common shift preserves the optimum.
This proves~\eqref{eq:static-share-check} even at the boundary.

For a department, the common return matters because its share varies.
The lower bound \(m_r\) on marginal profit and the upper bound \(R\)
on its absolute value follow from monotonicity in productivity and traffic,
\[
 m_r=A-b-\max_i c_i'(1),\qquad
 R=\max_i\max\big\{|A-b-c_i'(1)|,\ |A+b-c_i'(0)|\big\}.
\]

\paragraph{From current returns to continuation values.}
A unit change in the state changes current expected profit by at most
\(b\) at a fixed split. Comparing the same action at two states in the
Bellman recursion gives the geometric bound \(L_W=b/(1-\rho)\) on the
sensitivity of the firm's value. Gaussian smoothing then bounds the
curvature of \(J_{t+1}\) by \(H_W\). Define
\begin{equation}\label{eq:weak-basic}
\begin{aligned}
 L_W&=b/(1-\rho),&
 H_W&=\sqrt{2/\pi}\,L_W/\tau_h,\\
 m&=\underline\kappa-k_B^2H_W,&
 \underline x&=s_*-k_BL_W/\underline\kappa,\\
 L_\pi&=(b+\rho k_BH_W)/m,&
 \lambda&=\rho+k_BL_\pi,\\
 L_U&=(b+R L_\pi)/(1-\lambda).
\end{aligned}
\end{equation}
Use \(L_\pi\) and \(\lambda\) when \(m>0\), and \(L_U\) when also
\(\lambda<1\). The four conditions are
\begin{equation}\label{eq:weak}
 \text{(W1)}\ m>0,\qquad \text{(W2)}\ \underline x>0,\qquad
 \text{(W3)}\ \lambda<1,\qquad \text{(W4)}\ m_r>k_BL_U.
\end{equation}

Along any unit direction of reallocation, current marginal profit
falls at a rate of at least \(\underline\kappa\), while future marginal
profit can rise at a rate of at most \(k_B^2H_W\). Their difference
gives the strong concavity bound \(m\) in (W1). The effect of future
profit on the split satisfies
\(\|\pi_t^{\mathrm{FI}}(h)-S(u(h))\|\le k_BL_W/\underline\kappa\),
where \(u(h)\) acts coordinatewise. Subtracting this bound from \(s_*\)
gives the uniform share floor in (W2).

The efficient split changes by at most \(L_\pi\) per unit change in
state. Under common shocks this response adds at most \(k_BL_\pi\)
to the persistence \(\rho\), giving the contraction bound in (W3).
The vector of current private profits under efficient control changes by
at most \(b+R L_\pi\) per unit change in state. Summing over subsequent
dates gives \(L_U\) for the vector of private values. Thus \(k_BL_U\)
bounds the effect of a reallocation on private continuation values in (W4).

At \(k_B=0\), (W1) and (W3) hold automatically. By continuity,
\(s_*>0\) and \(m_r>0\) suffice for all four conditions at sufficiently
small positive \(k_B\), holding the other primitives fixed.

\paragraph{Relative rewards and operating loss.}
Under (W1)--(W4), start at \(p=\pi_t^{\mathrm{FI}}(h)\) and set
\(x=p+\delta(e_i-e_j)\) for \(0<\delta\le p_j\), where \(e_i\)
is the \(i\)th coordinate vector. The current profit difference in
favor of \(i\) rises by at least \(2m_r\delta\). The vector of
continuation values changes in norm by at most
\(k_BL_U\|x-p\|=\sqrt2 k_BL_U\delta\). By Cauchy--Schwarz,
the continuation difference can fall by at most \(2k_BL_U\delta\).
Let \(M_K=R+k_BL_U\) and \(M_Q=\overline\kappa+k_B^2H_W\).
The residual bound \(|K_{i,t}(h,x)|\le M_K\|x-p\|\) and the
curvature bounds of Lemma~\ref{lem:regularity} give
\[
\begin{aligned}
 2(m_r-k_BL_U)\delta
 &\le K_{i,t}(h,x)-K_{j,t}(h,x)\le 2\sqrt2 M_K\delta,\\
 m\delta^2 &\le W_t^{\mathrm{FI}}(h)-Q_t(h,x)\le M_Q\delta^2 .
\end{aligned}
\]
The second line uses interior optimality and \(\|x-p\|^2=2\delta^2\).
The following examples keep dynamics, shocks and cost curvatures fixed.
Changing one department's direct return suffices to eliminate interiority.

\subsection{An interior split with nonzero feedback}
\label{app:conditions-hold}

Take \(n=2\), \(b=\sigma=\tau_h=\tau_r=1\), \(\rho=1/4\),
\(d=0\), \(B=0.20 I_2\), \(A=12\), and \(c_i(x)=4x^2\).
The marginal profit \(12+z_i-8x_i\) is at least \(11\) at zero
traffic and at most \(5\) at full traffic. Equating marginal profits gives
\[
 S_i(z)=\frac12+\frac{z_i-z_j}{16},\qquad s_*=\frac38,\qquad
 m_r=3,\qquad R=13.
\]
Here \(\underline\kappa=\overline\kappa=8\), \(k_B=1/5\),
\(L_W=4/3\), and \(H_W=(4/3)\sqrt{2/\pi}\).
Substitution into~\eqref{eq:weak-basic} verifies all four conditions,
\[
 \underbrace{m>7.957}_{\mathrm{(W1)}}\,,\qquad
 \underbrace{\underline x=\tfrac38-\tfrac1{30}=\tfrac{41}{120}>0}_{\mathrm{(W2)}}\,,\qquad
 \underbrace{\lambda<0.277}_{\mathrm{(W3)}}\,,\qquad
 \underbrace{k_BL_U<0.753<3=m_r}_{\mathrm{(W4)}}\,.
\]
By Lemma~\ref{lem:regularity}, future profit shifts the split by at most
\(k_BL_W/\underline\kappa=1/30\) in norm. Since each static share
can approach both \(3/8\) and \(5/8\), the efficient split varies with
demand while guaranteeing each department at least \(41/120\).

\subsection{A constant allocation when only (W2) fails}
\label{app:conditions-corner}

Change only \(A\) and the second cost function, setting \(A=23\)
and \(c_2(x)=4x^2+11x\). The extra cost exactly offsets the higher
common return for department 2. Department 1 gains \(11x_1\).
The curvatures are unchanged, so the same bounds on \(m\) and
\(\lambda\) verify (W1) and (W3). Now \(R=24\) and \(m_r=3\), so
\(k_BL_U<1.155<3\) verifies (W4).

The marginal gain in current profit from moving traffic from department
2 to department 1 satisfies
\[
 11+u(h_1)-u(h_2)-8x_1+8x_2\ge1
\]
throughout the simplex. Thus the static split is \((1,0)\), \(s_*=0\) and
\(\underline x=-1/30\), violating (W2). Moving \(0<\delta\le x_2\)
raises current expected profit by at least \(\delta\) and changes the next-state
mean by \(\sqrt2\,\delta/5\) in norm. The \(L_W\)-Lipschitz bound
in Lemma~\ref{lem:regularity} holds under (B) alone, so
\[
 Q_t(h,(x_1+\delta,x_2-\delta))-Q_t(h,x)
 \ge (1-4\sqrt2/15)\delta>0.
\]
Hence \((1,0)\) is uniquely efficient at every date, state and horizon.
Always choosing this allocation and charging nothing gives
\(L(M)=V(M)=\varepsilon(M)=0\). Thus dropping (W2) can invalidate the logarithmic lower bound.

\clearpage
\section{Proof Overview and Key Ideas}
\label{sec:proofs}\label{sec:proof-ideas}

Suppose an unexpectedly low profit on the marketplace leads
headquarters to revise the traffic it has promised the two
departments. The same revision can be inexpensive in January
and costly in the last week of December if the allocation
program ends on December 31. What changes is the number of
opportunities left to carry it out.

We start with the cost of a single adjustment. The lower bound
asks how much one mechanism can economize by using the same
future allocations to discipline many past reports. The upper
bound shows how to share those allocations while protecting a
department that reports honestly. We then explain why the two
incentive budgets enter the frontier as \(V+e^2\) and why the
cost of full efficiency requires a different comparison.
Appendix~\ref{sec:technical} gives the full proofs.
Its \ref{part:profiles} uses the individual guarantees to compare
equilibria of the same mechanism. The final part
(\ref{app:assemble}) assembles the loss frontiers.

\subsection{The value of time for providing incentives}
\label{sec:time-incentives}

\paragraph{One adjustment.}
Suppose headquarters wants to raise one department's expected
profit relative to another's by a small amount. Write
\(w\in\mathcal T=\mathbf1^\perp\) for the vector of desired
changes relative to the departmental average. Under (W1)--(W4),
Lemma~\ref{lem:local-realization} lets the firm implement \(w\)
near the efficient split at a cost of order \(\|w\|^2\).
For intuition, consider a single obligation \(z\in\mathcal T\)
and \(k\) future allocations. In the corresponding quadratic
problem,
\[
 \min_{\substack{w_1,\ldots,w_k\in\mathcal T\\
                   \sum_{s=1}^k w_s=z}}
       \sum_{s=1}^k\|w_s\|^2
   =\frac{\|z\|^2}{k}.
\]
Cauchy--Schwarz gives the lower bound, and \(w_s=z/k\)
attains it. With ten dates left, spreading the adjustment
evenly costs one tenth as much in this calculation as settling
it in one date. The local implementation applies when the
individual adjustments are small enough.

\paragraph{Many adjustments.}
New reports arrive every day. If each generated an obligation
of comparable size and we could add their separate costs, we
would pay on the scale of
\[
 1+\frac12+\frac13+\cdots+\frac1N=H_N.
\]
Each doubling of the remaining time roughly halves the cost
per obligation and doubles the number of dates on which one
can arise. Each such range of dates would therefore contribute
a comparable amount.

There is a problem with adding these costs. Two promised
adjustments could cancel. Others could reinforce each other
and call for more traffic than headquarters has available.
A general mechanism might never record an individual obligation
at all. The proof must explain both why cancellation cannot
eliminate the logarithm and why overlapping demands need not
make the loss grow faster.

\paragraph{Measuring the actual cost.}
Let \(\pi_t=\pi_t^{\mathrm{FI}}\) and write \(\mathbb E_0\) for
expectation under truth. Define
\[
 \alpha_t=\mathbb E_0\|x_t-\pi_t(h_t)\|^2.
\]
The comparison uses the state reached by the mechanism.
Replacing that state by one generated under the benchmark
would miss the future effect of today's allocation. The
Bellman identity and curvature bounds in
Lemmas~\ref{lem:bellman-identities} and~\ref{lem:regularity}
give, under (W1)--(W3),
\[
\begin{aligned}
 L(M)&=\mathbb E_0\sum_{t<N}
       [W_t^{\mathrm{FI}}(h_t)-Q_t(h_t,x_t)]\\
     &\asymp\sum_{t<N}\alpha_t,\\
 |K_{i,t}(h,x)|&\le M_K\|x-\pi_t(h)\|.
\end{aligned}
\]
The firm's loss therefore controls the sum of the squared
private payoff adjustments. This fact applies to any mechanism,
including one that uses no accounts.

\subsection{Why pooling reports cannot eliminate the cost}
\label{sec:pooling-lower}

Assume (W1)--(W3). We test a single mechanism against
deviations starting on different dates. Each test must offer a genuine opportunity
to gain, leave limited statistical evidence, and expose
how much of the mechanism's response must come from decisions
still available when the deviation starts.

\paragraph{Finding a profitable change of report.}
Use the stationary efficient policy \(\bar\pi\) from
Lemma~\ref{lem:stationary-benchmark}, applied to reports with no charges.
For this experiment only, draw the initial state and any observed past
from the stationary truthful process. The finite-horizon problem retains
the law in~\eqref{eq:initial}. Let \(\bar r_i\) and \(\bar U_i\) denote
department \(i\)'s stationary mean profit and relative value. Against
truthful rivals, using \(\alpha_i\) for \(k\) dates and then returning
to truth yields expected gain
\begin{equation}\label{eq:experiment-gain}
 G_{i,k}(\alpha_i)=\mathbb E\!\left[
 \sum_{t<k}\big(F_i(h_{i,t},x_{i,t})-\bar r_i\big)
 +\bar U_i(h_k)-\bar U_i(h_0)\right].
\end{equation}
The relative value difference accounts for subsequent profits and
normalizes the expected gain under truth to zero.

If \(m_r>0\), each department can gain by sometimes raising its second
report after observing the first allocation
(Lemma~\ref{lem:profitable-experiment}). Allowing marginal profits of either
sign, consider the derivative of expected remaining profit with respect
to today's report, holding the state fixed and resuming truth tomorrow.
If no small shift on any observable event helps, the conditional mean
of this derivative given own states and past public splits must vanish.
Lemma~\ref{lem:signed-experiment} follows this restriction to extreme
states, where productivity saturates and continuation gradients vanish.
At a common limiting state the efficient split equalizes current marginal
profits, yet the restrictions force opposite signs for two departments.
At most two past splits suffice to obtain both restrictions, even when
several rival state profiles produce the same split.

\paragraph{How much evidence does a deviation leave?}
The department can preserve a strictly positive gain while
randomizing its final report change with a Lipschitz probability
(Lemma~\ref{lem:finite-menu}). This regularity lets us carry
the stationary experiment over to dates away from both ends
of a long horizon. Fix its length \(d\le3\) and form a block
of \(q\) windows, each consisting of \(d\) experimental dates
and one extra date of truthful reporting. In each window the
department independently activates the experiment with
probability \(p\).

Why randomize? For a single window, write \(Z\) for the
likelihood ratio under activation relative to truth. The
randomized likelihood ratio is \(1+p(Z-1)\). Its conditional
mean is one, so its conditional second moment is
\[
 1+p^2\mathbb E_0[(Z-1)^2\mid\text{past}]
 \le 1+Cp^2.
\]
The Gaussian likelihood comparison gives the uniform bound
even for an adaptive allocation rule. The truthful date between
experiments separates the innovations affected by consecutive
report shifts. With the firm's record augmented for analysis
by the terminal state, the block likelihood ratio \(\Lambda_b\)
therefore satisfies
\[
 \mathbb E_0\Lambda_b^2\le \exp(Cqp^2)
 \qquad\text{(Lemma~\ref{lem:experiment-likelihood}).}
\]
The gain from activating the experiment is first order in
\(p\), whereas this measure of statistical evidence grows
with \(p^2\). Choosing \(p=\eta/\sqrt q\) for a small fixed
\(\eta>0\) yields a benchmark gain of order \(\sqrt q\)
with a bounded second moment of the likelihood ratio.

\paragraph{From the benchmark to an arbitrary mechanism.}
Test each disjoint block \(b\) as a separate deviation,
beginning at \(t_b\). Write \(\mathbb E_b\) for expectation
under that deviation and let \(Z_b=\Lambda_b-1\).
For the same implemented allocation, define the correction
for replacing a reported state by the true state,
\[
 \Gamma_b=\mathbb E_b\sum_{t\in b}
 \big[K_{i,t}(h_t,x_t)-K_{i,t}(a_t,x_t)\big].
\]
This is one component of the gain. It depends on which
allocations the mechanism actually chooses. By (W3), errors
in earlier allocations have a diminishing effect on the
state from which the experiment starts. The stability estimate
in Lemma~\ref{lem:experiment-stability} gives
\[
 \Gamma_b\ge c_0\sqrt q-E_b,\qquad
 E_b\ge0,\qquad \sum_b E_b^2\le C L(M).
\]
A mechanism can thus reduce these opportunities by moving
away from efficient allocations, but the squared reductions
are controlled by its operating loss.

The remaining component measures the response of the firm's
allocation and charge rules to the changed record. Put
\[
\begin{aligned}
 T_b&=\mathbb E_0[D_iZ_b],\\
 C_{bt}&=\mathbb E_0[K_{i,t}(a_t,x_t)Z_b].
\end{aligned}
\]
By Lemma~\ref{lem:deviation-identity}, the expected net gain is
\[
 \Delta\Pi_i(b)=\Gamma_b+\sum_{t\ge t_b}C_{bt}-T_b.
\]
Earlier allocations drop out because a deviation cannot
change the distribution of a record that precedes it.
The terminal charge can respond to every test.

\paragraph{How often can the same response count?}
The centered likelihood ratios \(Z_b\) are orthogonal within
the odd blocks and within the even blocks. This follows from
conditional centering and separation of the affected innovations.
Applying Bessel's inequality to the centered charge and then
to each date's private residual gives
\[
 \sum_b T_b^2\le C V(M),\qquad
 \sum_b C_{bt}^2\le C\alpha_t .
\]
The same adjustment can deter several deviations, but these
inequalities limit the sum of its squared responses across
all the tests. This is the step that justifies aggregating
the incentive constraints.

\paragraph{Counting the remaining dates.}
Take \(V=V(M)\) and \(\varepsilon=\varepsilon(M)\) finite,
since otherwise the lower bound is trivial. Choose
\(q\asymp1+\varepsilon^2\) large enough that
\(c_0\sqrt q\ge2\varepsilon\). Each test must satisfy
\(\Delta\Pi_i(b)\le\varepsilon\). If \(r_b=N-t_b\) dates
remain, this leaves \(r_b\) possible allocation responses and
one charge response. For some \(c>0\),
\[
 (c\sqrt q-E_b)_+\le |T_b|+\sum_{t\ge t_b}|C_{bt}|.
\]
Weight the charge by \(1+V\) in Cauchy--Schwarz to obtain
\[
 \frac{(c\sqrt q-E_b)_+^2}{1+V+r_b}
 \le \frac{T_b^2}{1+V}+\sum_{t\ge t_b}C_{bt}^2.
\]
Summing over blocks and using the preceding squared bounds
gives the key inequality
\[
 q\sum_b\frac{1}{1+V+r_b}\le C(1+L(M)).
\]
For example, the entire contribution of the charge to the
right-hand side is bounded by \(CV/(1+V)\), independent of
how many different reports enter that charge.

To see the logarithm, reserve \(K_0\) dates at each end
and count complete blocks backward. Put \(s=(d+1)q\).
Then \(r_b=K_0+bs\) for \(b=1,\ldots,J\), where
\(J=\lfloor(N-2K_0)/s\rfloor\) when \(N\ge2K_0\).
Write \(A_V=1+V+K_0\). Integrating the decreasing summand
from \(1\) to \(J+1\) gives
\[
 q\sum_{b=1}^J\frac1{A_V+bs}
 \ \ge\ \frac{q}{s}\log\!\left(1+\frac{Js}{A_V+s}\right).
\]
The ratio \(q/s=1/(d+1)\) is constant. Whenever the blocks
cover a fixed fraction of the horizon, \(Js\asymp N\) and
\(A_V+s\asymp1+V+\varepsilon^2\). Thus the logarithm records
how many times the remaining time can double beyond the scale
set by the two budgets. An additive constant covers short
horizons and oversized blocks
(Lemma~\ref{lem:harmonic-lower-bound}).

\begin{theorem}[Joint lower bound]
\label{thm:joint}
Under (W1)--(W3), there are \(c,C>0\) such that every admissible
mechanism and every horizon satisfy
\begin{equation}
 L(M)\ge c f_N\bigl(V(M)+\varepsilon(M)^2\bigr)-C.
 \label{eq:result-joint}
\end{equation}
\end{theorem}

Choosing \(\bar v\) sufficiently small makes the logarithm
large enough to absorb the additive constant throughout the
low-budget range of Theorem~\ref{thm:characterization}.
At zero charge risk and larger fixed multiples of \(\sqrt N\)
in manipulation tolerance, a separate test over the whole
horizon supplies the positive loss bound. We return to it
in Appendix~\ref{sec:full-efficiency-test}.

\subsection{How future traffic attains the harmonic bound}
\label{sec:account-upper}

We now impose (W4) and first require exact incentives without
charges. Consider a disappointing sales figure on the
marketplace. The firm wants that observation to affect how
much traffic it sends to the marketplace later. Even an
accurate report can lead to a disappointing outcome. The
problem is to make the adjustment informative about the
report while keeping the cost of reacting to noise small.

\paragraph{Keep track of which report generated the cost.}
A single account for all departments would make it hard to
protect an honest department against strategic rivals. Suppose
only the messaging service has generated a large adjustment.
Implementing it near the efficient split costs the firm
operating profit. If part of that loss falls on the marketplace,
the marketplace's payoff guarantee now depends on what its
rival chose to report.

The indirect mechanism keeps a vector \(v^j\in\mathcal T\)
for each reporting department \(j\). Its component \(v_i^j\)
is the change in daily payoff scheduled for \(i\) because of
past audits of \(j\). Near the efficient split at the effective
reports \(a\), the firm can choose the relative payoff vector
\(PK_t(a,x)\) by Lemma~\ref{lem:local-realization}. It adjusts
the target \(\sum_j v^j\) by giving the other departments
credits proportional to \(\|v^j\|^2\) and assigning the
balancing debit to \(j\). These are adjustments through
traffic. The resulting allocation on a grid of precision
\(\eta\) satisfies
\[
 K_{i,t}(a,x)\ge\sum_j v_i^j-C\|v^i\|^2-C\eta
 \qquad\text{(Lemma~\ref{lem:source-cost}).}
\]
Only department \(i\)'s own account appears in the quadratic
cost of its guarantee.

\paragraph{Use verified profit to check the reports.}
Headquarters has already allocated today's traffic when
profit arrives. For a department \(j\) still reporting, write
\(Y_j\) for its profit per visit minus the forecast based on
its report. Conditional on states, reports and the allocation,
\[
\begin{aligned}
 \mathbb E[Y_j\mid h,a,x]&=u(h_j)-u(a_j),\\
 \mathbb E[Y_j^2-s_j^2\mid h,a,x]&=(u(h_j)-u(a_j))^2,
\end{aligned}
\]
where \(s_j^2=\sigma^2/x_j+\tau_r^2\). Why does the firm need both
statistics? Write \(\Delta_j=u(h_j)-u(a_j)\). For a rival
\(i\ne j\), the first-order effect of replacing \(a_j\) by
\(h_j\) in the private residual is \(c_{ij}\Delta_j\), where
\[
 c_{ij}=\frac{\partial_{h_j}K_{i,t}(a,x)}{u'(a_j)}.
\]
This coefficient includes the effect on continuation profit.
Lemma~\ref{lem:source-weighted-correction} bounds the possible
shortfall beyond the linear term by \(D_1r_j^2\Delta_j^2\)
for \(r_j=(b-|u(a_j)|)^{-1}\) and a suitable constant \(D_1\).
The weight grows as productivity approaches saturation, where
a small productivity error can mask a large state error.

The firm therefore enters the following amount for \(i\)
in the account generated by \(j\),
\[
 Z_i^j=-c_{ij}Y_j+D_1r_j^2(Y_j^2-s_j^2).
\]
In expectation the first term cancels the linear effect,
and the second covers the possible shortfall. Subtracting
\(s_j^2\) keeps an accurate report from generating a systematic
credit for rivals. Department \(j\) receives the balancing
entry \(Z_j^j=-\sum_{i\ne j}Z_i^j\).

\paragraph{Spread the audit over the dates still available.}
With \(k=N-t\) dates left including today, an audit can affect
only the next \(k-1\) allocations. The firm clips the new
zero-sum entry to a feasible size and updates
\[
 v_{t+1}^j=v_t^j+\frac{\widehat Z_t^j}{k-1},
 \qquad k\ge2.
\]
This is the equal division from our opening calculation.
If an account crosses a fixed threshold, the firm preserves
the scheduled adjustments, freezes new entries, and replaces
the reporting source with a simulated state process. On the
last date it delivers the scheduled adjustments and records
no new entry.

The outstanding obligation is \(B_t^j=kv_t^j\), with
\(B_0^j=B_N^j=0\). Its recursion
\[
 B_{t+1}^j=B_t^j-v_t^j+\widehat Z_t^j
\]
shows that \(\sum_{t<N}v_t^j=\sum_{t<N}\widehat Z_t^j\)
on every path. This identity deals with overlapping promises.
Their cost depends on how large the daily accounts become.

\paragraph{Why the guarantee survives strategic reporting.}
For a department that reports its state honestly on the grid,
the centered part of each audit contributes a variance on the
scale of the squared update weight. With \(k\) dates left,
these weights satisfy \(\sum_{r=k}^{N-1}r^{-2}=O(1/k)\).
Lemma~\ref{lem:source-moments} controls the remaining effects
of discretization, clipping and replacement. Against arbitrary
opponent strategies it gives
\[
 \mathbb E\|v_{N-k}^i\|^2\le C/k .
\]
The bound concerns the honest department's account. We do
not assume that every department reports honestly in the
indirect game.

In the one-date guarantee~\eqref{eq:audited-guarantee}, the
linear terms enter as \(\sum_j(v_i^j-\widehat Z_i^j)\).
They cancel over the horizon by the account identity. The
expected quadratic cost left to \(i\) sums to at most
\(C\sum_{k=1}^N1/k\). Applying the private Bellman identity
and accounting for replacements shows that \(i\) can secure
\[
 u_{0,i}-CH_N,\qquad u_{0,i}=\mathbb E U_{i,0}(h_0)
\]
against every opponent profile (Lemma~\ref{lem:source-security}).
Each department must earn at least this much at any equilibrium
of the indirect game, since it could switch to its securing
strategy. The \(u_{0,i}\) sum to \(\operatorname{OPT}_N^{\mathrm{FI}}\).
The firm therefore loses at most \(CH_N\) in equilibrium,
absorbing the fixed number of departments into \(C\).

Finally, the firm simulates a selected equilibrium of this
finite-message game using direct state reports and verified
profits. Any profitable adaptive deviation in the direct game
could be reproduced in that equilibrium. This gives exact
Bayesian IC and transfers the loss guarantee to truthful play
without charging any department
(Lemmas~\ref{lem:direct-implementation} and~\ref{lem:zero-charge-upper}).

For the comparison across equilibria, a department must retain the
option of using its own securing strategy even after the firm has
chosen which equilibrium to simulate. Appendix~\ref{app:profile-implementation}
preserves this option through a finite set of reserved reports.
Theorem~\ref{thm:equilibrium-extremes} uses the same idea with a
choice among the zero-charge rules described next.

\subsection{Why the budgets enter as \texorpdfstring{\(V+e^2\)}{V + e²}}
\label{sec:budget-proof}

The lower bound gives the two budgets different roles. The
charge can respond to all the tests with a total squared
response of order at most \(V\). In the harmonic sum this
adds \(V\) to the number of dates available for adjustment.
A deviation must yield more than \(e\) before it requires a
response. Our randomized test produces a benchmark gain of
order \(\sqrt q\) while keeping the likelihood ratio bounded
in second moment. We therefore use blocks of length
proportional to \(1+e^2\). The first term in the
sum thus has denominator of order \(1+V+e^2\). Subsequent
denominators increase by a block length at a time.

The constructions reach the same rate through two different
uses of the terminal date. For an integer \(1\le K\le N\),
write \(\Lambda_N(K)=1+\log(1+N/K)\).

\paragraph{Settle part of the account in money.}
To retain exact incentives, let the firm divide a new audit
entry by \(k+K-1\) instead of \(k-1\). This schedules part of
the adjustment over the remaining \(k-1\) allocations and
reserves \(K\) equal parts for monetary settlement. The firm
can now audit even the last report. The sum of the resulting
account costs is \(O(\Lambda_N(K))\).

The difficulty is to bound charge risk in the equilibrium
that the firm actually implements. An account estimate for
one honest source against arbitrary opponents does not by
itself give that bound. Write \(C^j\) for the terminal
settlement vector due to source \(j\), including compensation
for replacing that source. The charge is
\[
 D_i=-\sum_j C_i^j+\frac{\|C^i\|^2}{K}.
\]
The last term makes department \(i\) bear a cost for the
entire settlement generated by its own reports. When we sum
the departments' guarantees at an indirect equilibrium
\(\sigma\), the zero-sum settlements cancel and these costs
remain. Thus
\[
 L^\sigma+\frac1K\sum_i\mathbb E_\sigma\|C^i\|^2
 \le C\Lambda_N(K).
\]
Since \(L^\sigma\ge0\) and \(\|C^j\|\le CK\) on every path,
this also controls the second moment of the quadratic fee.
Lemma~\ref{lem:settlement-risk} gives charge variance
\(O(K\Lambda_N(K))\) under the implemented equilibrium.

For \(0<V\le vN\), choose \(K\) proportional to
\[
 \frac{V}{1+\log(1+N/V)}
\]
with a sufficiently small constant and round down. This meets
the risk budget and yields loss \(O(f_N(V))\). When this choice
falls below the lemma's minimum \(K\) of order
\(\sqrt{\log(2+N)}\), the zero-charge exact-IC construction
already has the required rate.

\paragraph{Leave a bounded incentive to deviate.}
To dispense with charges, one might try simply omitting the
preceding settlement. The available pathwise bound on the
charge is only \(O(K)\). A variance bound under truth cannot
control what a deviating department saves on other paths.
The zero-charge mechanism instead constructs an auxiliary
settlement bounded by \(C\sqrt K\) on \emph{every} path.

The firm divides the horizon into blocks, each using about
half the remaining dates. For a block of length \(m\ge K\),
it spreads the audit balance over the next block at expected
operating cost \(O(1)\) under truth. There are
\(O(\Lambda_N(K))\) such blocks. For a shorter nonterminal
block, it retains the part of the balance inside a ball of
radius \(2(Km)^{1/4}\) and uses traffic to settle only the
excess. Fourth-moment bounds keep the total expected cost
on these shorter blocks bounded.

The retained amounts sum to \(O(\sqrt K)\) because block
lengths decrease geometrically. The auxiliary settlement
also covers the last audit and replacement adjustments.
Omitting that settlement changes a comparison of truthful
and deviating payoffs by at most \(2C\sqrt K\). The resulting
direct mechanism charges nothing and satisfies
\[
 \begin{aligned}
 L(M)&\le C\Lambda_N(K),\\
 \varepsilon(M)&\le C_1\Lambda_N(K)+C_2\sqrt K
 \end{aligned}
\]
for \(\lceil C_0\log(2+N)\rceil\le K\le N\)
(Lemma~\ref{lem:zero-charge-family}).
For \(D\log(2+N)\le e\le A_0\sqrt N\), take
\(K=\lfloor\delta e^2\rfloor\) with \(\delta\) small and
\(D\) large. For smaller \(e\), exact incentives at zero
charges again suffice. Together with the choice between
the two mechanisms in Section~\ref{sec:substitution}, this
proves the matching order throughout the joint range.

\subsection{Why the last bit of efficiency is costly}
\label{sec:full-efficiency-test}

The logarithmic bound captures how many opportunities
headquarters has to spread its incentive obligations.
It loses precision once the firm's entire loss budget is
small. To see what happens there, test one deviation with
\(q\asymp N\) windows and let its activation probability \(p\)
vary. The department can now trade a larger potential gain
against a greater chance of leaving statistical evidence.

\paragraph{A test over the entire horizon.}
The total reported-state residual has second moment under
truth at most \(CNL(M)\), by Cauchy--Schwarz and the
Bellman loss bound. Its standard deviation and that of the
charge limit how strongly the mechanism can respond to the
test. Writing \(L=L(M)\) and \(V=V(M)\),
Lemma~\ref{lem:full-horizon-lower-bound} gives, for all
sufficiently large \(N\) and \(0<p\le p_0\),
\[
 \varepsilon(M)\ge cNp-
 (\sqrt V+C\sqrt{NL})\sqrt{\exp(CNp^2)-1}.
\]
The two terms inside the parentheses have different sources.
The first comes from the financial adjustments available to
the firm. The second comes from its freedom to change
allocations. Exact efficiency sets this second term to zero.

At \(V=L=0\), a fixed positive \(p\le p_0\) yields a gain
of order \(N\). At \(V=0\) and \(e\le A_0\sqrt N\), take
\(p=a/\sqrt N\) with \(ca>A_0\). Dividing by \(\sqrt N\)
gives \(A_0\ge ca-C_a\sqrt L\), so \(L\) is bounded away
from zero. This proves the part of
Theorem~\ref{thm:zero-risk-frontier} that the additive constant
in Theorem~\ref{thm:joint} could obscure.

Now fix \(V_0>0\) and suppose \(V\le V_0\), \(L\le\ell\).
The squared scale of the response, divided by \(N\), is bounded
up to a constant by
\[
 z=\frac{(\sqrt{V_0}+\sqrt{N\ell})^2}{N}
 \asymp V_0/N+\ell.
\]
For small \(z\), choose \(p=a\sqrt{\log(1/z)/N}\) with \(a\)
small enough that \(Ca^2<1\). Since \(z\ge V_0/N\), this
choice satisfies \(p\le p_0\) for all sufficiently large
\(N\). The potential gain is of order
\(\sqrt{N\log(1/z)}\), while the response term is at most
\(C\sqrt N\,z^{(1-Ca^2)/2}\). This yields the small-loss lower
bound in Corollary~\ref{cor:near-efficiency}. At zero loss the
relevant scale is \(V_0/N\). A larger allowance for operating
loss can dominate that scale even when the allowance itself
tends to zero.

\paragraph{Attaining the two rates.}
At full efficiency the firm can align each department's
objective with total operating profit. It implements the
efficient policy on reports and credits each department
with its rivals' cumulative predicted profits, up to a fixed
centering constant. Against truthful rivals, any deviation
then changes the department's expected payoff by exactly
the change in total expected profit.

Let \(D_i^*\) be this centered team charge. Keeping only
the amount of \(|D_i^*|\) above \(T\), with its original sign,
changes any payoff comparison by at most \(2T\). Under
truth, concentration gives charge variance at most
\(CN\exp(-cT^2/N)\) (Lemma~\ref{lem:firstbest-contract}).
Taking \(T\) of order \(\sqrt{N\log N}\) with a sufficiently
large constant meets any fixed positive risk budget.

With some room for operating loss, the firm can intervene
earlier. At each report it adds the implied continuation
value to realized profit, subtracts the ex ante benchmark
\(u_0\), and removes the average across departments,
\[
 S_t=P\Big(\sum_{r<t}R_r+U_t(a_t)-u_0\Big).
\]
Under truth, the predictable part of the change in this
account is exactly \(PK_t(a_t,x_t)\), the relative payoff
adjustment that headquarters controls. Subtracting it leaves
a martingale difference. Over a block of \(q\) dates these
innovations have a sum of typical size \(\sqrt q\). The
next block can deliver an adjustment of order \(q\). The
firm lets the sum fluctuate within a radius \(b_q\) and uses
the next block's traffic to offset the excess up to capacity.

\paragraph{Capping relative income.}
Write \(Y=\sum_{t<N}R_t\) for cumulative operating profit
and \(\bar Y\) for its mean across departments. At the end
\(S_N=P(Y-u_0)\). The charge \(D_i=(S_{i,N}-T)_+\) gives
\[
 Y_i-D_i=\bar Y+(Pu_0)_i+\min\{S_{i,N},T\}.
\]
This holds after every deviation. A department can raise
the expected average \(\bar Y\) by at most \(L/n\), since
even the best deviation cannot generate more total profit
in expectation than full information. The only remaining
gain comes from the last term, which is capped at \(T\).

For geometrically decreasing blocks set
\(b_q=s(q/N)^{1/4}\) with \(s\ge\sqrt N\). Their total
allowance \(b_\Sigma=\sum_q b_q\) is \(O(s)\). Under truth,
\(\|S_N\|\le b_\Sigma+J\), where \(J\ge0\) has uniformly
bounded fourth moment (Lemma~\ref{lem:terminal-residual-tail}).
Set \(T=b_\Sigma+t_V\). Then \(D_i\le(J-t_V)_+\) under truth,
so a fixed \(t_V\) suffices for risk \(V_0\). The capped term
is at least \(-b_\Sigma-J\) under truth. Comparing the two
payoffs gives
\[
 \varepsilon(M)\le L/n+2b_\Sigma+t_V+\mathbb E J
\]
as in Lemma~\ref{lem:relative-contract}.

Why the fourth root in \(b_q\)? The allowances shrink fast
enough to sum to \(O(s)\), yet their size relative to
\(\sqrt q\) increases on shorter blocks. The expected cost
of correcting excesses is controlled, up to constants and
an arbitrarily small grid error, by
\[
 \sum_q e^{-cb_q^2/q}
 =\sum_q e^{-c(s^2/N)\sqrt{N/q}}\le C e^{-c's^2/N}
\]
(Lemma~\ref{lem:relative-block-cost}). Thus, for
\(1/N<\ell\le\ell_*\), a choice of \(s\) of order
\(\sqrt{N\log(C/\ell)}\) suffices. For smaller allowances
the fully efficient contract already attains the required
order. For a larger fixed \(\ell_0\), use the construction at
\(\ell_*\). The threshold in Section~\ref{sec:substitution}
implies the matching \(\Omega(\sqrt N)\) requirement on
manipulation at fixed risk (Appendix~\ref{app:finish-interior}).

\paragraph{What a fixed amount of lost profit buys.}
Return to the calculation in Appendix~\ref{sec:time-incentives}.
A relative payoff adjustment of size \(\sqrt N\) spread over
\(N\) dates costs only one unit in the quadratic problem.
This is precisely the scale of fluctuations over a long
block. With a small fixed loss allowance, the firm can choose
a sufficiently large constant multiple of \(\sqrt N\) as
its tolerance and correct only the excess. With zero loss,
Bellman curvature forces the efficient allocation almost surely
at every date under truth. The firm loses this way to manage
fluctuations, and the fixed charge variance alone leaves the
extra factor of \(\sqrt{\log N}\) in the manipulation bound.

\clearpage
\section{Technical Proofs}\label{sec:technical}

Assumption~\ref{ass:base} holds throughout. Each argument uses the
conditions from Assumption~\ref{ass:weak} indicated below.
Write $\mathbb E_0$ for expectation under truthful reporting,
$\mathcal T=\mathbf 1^\perp$, $P=I-\mathbf 1\mathbf 1^\top/n$, and
$u(h)=b\tanh h$.

\begin{center}
\small
\begin{tabular}{@{}p{0.26\linewidth}p{0.39\linewidth}p{0.29\linewidth}@{}}
\toprule
Inputs & What the proof establishes & Where it is used\\
\midrule
\textup{(B)} & \hyperref[app:continuation]{Continuation bounds} and \hyperref[lem:finite-shift]{finite-shift likelihood ratios}
 & Full-efficiency contracts and tests of deviations\\
$s_*>0$ & \hyperref[lem:public-gap]{Per-date loss without reports}
 & Report-free benchmark\\
\textup{(W1)--(W3)}, $m_r>0$ & \hyperref[lem:profitable-experiment]{Two-date upward deviation for each department}
 & Direction of a profitable report\\
\textup{(W1)--(W3)} & \hyperref[lem:signed-experiment]{One profitable report change within three dates}
 & \hyperref[lem:finite-menu]{A test with Lipschitz choice probabilities}\\
\textup{(W1)--(W3)} & \hyperref[lem:harmonic-lower-bound]{Tests over short blocks} and \hyperref[lem:full-horizon-lower-bound]{over the full horizon}
 & Joint and boundary lower bounds, including Theorems~\ref{thm:firstbest} and~\ref{thm:interior}\\
(W1)--(W4), local payoff adjustments, equilibrium implementation
 & \hyperref[app:source]{Source accounts with a logarithmic cost and zero charges}
 & Exact incentives at zero risk and small-budget upper bounds\\
Source accounts and audit estimates
 & \hyperref[lem:settlement-risk]{Risk-controlled settlements} and \hyperref[lem:zero-charge-family]{bounds on omitted charges}
 & The two boundary families and the joint frontier\\
Finite messages and individual income guarantees
 & \hyperref[app:profile-simulation]{Simulation of arbitrary profiles} and
 \hyperref[app:profile-choice]{choice among zero-charge rules}
 & Best and worst equilibrium loss in one direct mechanism\\
Continuation bounds and payoff comparisons
 & \hyperref[app:firstbest]{Tail charges}, \hyperref[app:interior]{relative-income control}, and \hyperref[app:general]{sparse audits}
 & The full-efficiency, fixed-risk, and general-feedback results\\
\bottomrule
\end{tabular}
\end{center}

Lemma~\ref{lem:stationary-benchmark} constructs the stationary benchmark.
Lemma~\ref{lem:signed-experiment} proves that some department can use
its own states and past allocations to choose when to change a report.
Lemma~\ref{lem:finite-menu} smooths the decision rule while preserving
strictly positive gain.
Lemma~\ref{lem:harmonic-lower-bound} tests that experiment over disjoint
blocks and sums the constraints on future allocations and charges.

\begingroup
\newcounter{designquestion}
\renewcommand{\thedesignquestion}{Q\arabic{designquestion}}
\renewcommand{\thesubsection}{Part \Roman{subsection}}
\renewcommand{\thesubsubsection}{\thesection.\Roman{subsection}.\arabic{subsubsection}}

\subsection{Bellman analysis and regularity}\label{part:bellman}
\subsubsection{Bellman identities, regularity, and local allocation adjustments}
\emph{Section Summary and Intuition}
A central difficulty in our dynamic environment is that changing today's allocation affects not only current operating profits but also future states and hence future profits. To analyze these effects without explicitly tracking different state trajectories, we first use Bellman residuals to express cumulative social and private payoff differences through local quantities evaluated along each mechanism's own state process (Lemma~\ref{lem:bellman-identities}).

We then establish regularity properties that hold uniformly over the horizon. In particular, deviations from the efficient allocation incur a quadratic operating loss, whereas their effects on private continuation payoffs are bounded to first order (Lemma~\ref{lem:regularity}). This distinction suggests that allocations themselves can serve as an incentive instrument. To make this idea constructive, we show that any sufficiently small adjustment to relative private payoffs can be realized through a feasible reallocation at a quadratic operating cost (Lemma~\ref{lem:local-realization}). These results allow us to quantify the cost of allocation distortions in the lower bounds and to use allocations in place of monetary transfers in our subsequent mechanism constructions.

\label{app:regularity}

Write $\pi_t=\pi_t^{\mathrm{FI}}$, $\mathcal T=\mathbf1^\perp$, and
$P=I-\mathbf1\mathbf1^\top/n$. Constants below are uniform in the date and
horizon, with dependence on the fixed primitives. We use the constants
in Section~\ref{sec:model} and Appendix~\ref{sec:parameters}.

\begin{lemma}[Social and private Bellman identities]
\label{lem:bellman-identities}
Under (B), for every state $h$ and feasible allocation
$x$, the private residuals satisfy
\[
K_{i,t}(h,\pi_t(h))=0,\qquad
\sum_i K_{i,t}(h,x)=Q_t(h,x)-W_t^{\mathrm{FI}}(h).
\]
For every causal strategy profile, under its induced
state and allocation law,
\[
\mathbb E\sum_{t<N}R_{i,t}
=u_{0,i}+\mathbb E\sum_{t<N}K_{i,t}(h_t,x_t),
\qquad
u_{0,i}=\mathbb E U_{i,0}(h_0).
\]
In particular, $u_{0,i}$ is independent of the
strategy profile, and
\[
\sum_i u_{0,i}=\mathrm{OPT}_N^{\mathrm{FI}}.
\]
Consequently, every admissible mechanism satisfies
\begin{equation}
\label{eq:bellman-loss}
L(M)=\mathbb E_{\mathrm{tr}}\sum_{t<N}
\bigl[W_t^{\mathrm{FI}}(h_t)-Q_t(h_t,x_t)\bigr].
\end{equation}
\end{lemma}

\begin{proof}
The private Bellman recursion gives
$K_{i,t}(h,\pi_t(h))=0$.
Since all private continuation values are evaluated
under the same full-information optimal policy,
backward induction gives
$\sum_i U_{i,t}(h)=W_t^{\mathrm{FI}}(h)$.
Summing the private residuals therefore yields
the second pointwise identity.

Let $\mathcal F_t$ denote the complete history through
the choice of $x_t$, including the true state $h_t$
but excluding the fresh innovations.
By the income and state transition equations,
\[
\begin{aligned}
K_{i,t}(h_t,x_t)
={}&\mathbb E\left[
R_{i,t}+U_{i,t+1}(h_{t+1})
\mid\mathcal F_t
\right]\\
&-U_{i,t}(h_t).
\end{aligned}
\]
Taking expectations and summing over dates,
using $U_{i,N}=0$, gives
\[
\mathbb E\sum_{t<N}R_{i,t}
=\mathbb E U_{i,0}(h_0)
+\mathbb E\sum_{t<N}K_{i,t}(h_t,x_t).
\]
The initial term depends only on the common initial
state distribution and the fixed benchmark policy.
Moreover,
\[
\sum_i u_{0,i}
=\mathbb E W_0^{\mathrm{FI}}(h_0)
=\mathrm{OPT}_N^{\mathrm{FI}}.
\]
Summing the private performance identity over
departments under truth and using the second
pointwise identity proves (\ref{eq:bellman-loss}).

All expectations are taken along the state process
induced by the strategy profile itself.
\end{proof}

\begin{lemma}[Uniform regularity]\label{lem:regularity}
Under (B), $W_t^{\mathrm{FI}}$ is $L_W$-Lipschitz, the negative action
Hessian of $Q_t$ on $\mathcal T$ lies between $mI$ and $M_QI$, and every
optimal action has coordinates at least $\underline x$. Under (W1), the
optimal action is unique and $L_\pi$-Lipschitz, and its closed-loop state
map is $\lambda$-Lipschitz. Under (W1) and (W3), the vector
$U_t=(U_{i,t})_i$ is $L_U$-Lipschitz.

Under (W1)--(W3), the policy, private continuation values, and residuals
have uniform first and second derivative bounds. If
$\alpha_t=\mathbb E_{\mathrm{tr}}\|x_t-\pi_t(h_t)\|^2$, then
\begin{equation}\label{eq:quadratic-performance}
 \frac m2\sum_t\alpha_t\le L(M)\le\frac{M_Q}2\sum_t\alpha_t,
 \qquad |K_{i,t}(h,x)|\le M_K\|x-\pi_t(h)\|.
\end{equation}
The lower quadratic inequality needs only (W1), the upper quadratic
inequality needs only (W2), and the residual inequality needs only
(W1) and (W3), in addition to (B).
\end{lemma}

\begin{proof}

Write $f(h,x)=\sum_i F_i(h_i,x_i)$. Since
$\|\nabla_h f(h,x)\|\le b$, the Bellman recursion gives
\[
\operatorname{Lip}(W_t^{\mathrm{FI}})
\le b+\rho\operatorname{Lip}(W_{t+1}^{\mathrm{FI}})
\le L_W.
\]
Gaussian integration by parts yields, for every unit vector $v$,
\[
v^\top\nabla^2J_{t+1}(z)v
=
\frac{1}{\tau_h}
\mathbb E\!\left[
D_vW_{t+1}^{\mathrm{FI}}(z+\tau_h Z)
\langle v,Z\rangle
\right].
\]
Hence $\|\nabla^2J_{t+1}\|_{\mathrm{op}}\le H_W$.
Together with the curvature bounds on $c_i$, this gives
\[
mI_T
\preceq
-\left.P\nabla^2_{xx}Q_t(h,x)P\right|_T
\preceq M_QI_T.
\]

The optimality inequalities for the static problem imply
\[
\|S(z)-S(z')\|
\le \frac{1}{\underline{\kappa}}\|z-z'\|.
\]
For any dynamic optimizer $p$, its first-order optimality
condition is that of the static problem with productivity
$u(h)+PB^\top g$, where
$g=\nabla J_{t+1}(\rho h+d+Bp)$. Thus
\[
\|p-S(u(h))\|
\le \frac{k_BL_W}{\underline{\kappa}},
\]
which gives $p_i\ge\underline{x}$.

Under (W1), strong concavity gives uniqueness. For
$p=\pi_t(h)$ and $q=\pi_t(h')$, the optimality inequalities
and strong concavity give
\[
\begin{aligned}
m\|p-q\|^2
&\le
\langle \nabla_xQ_t(h,q)-\nabla_xQ_t(h',q),p-q\rangle\\
&\le
(b+\rho k_BH_W)\|h-h'\|\|p-q\|.
\end{aligned}
\]
Consequently, $\pi_t$ is $L_\pi$-Lipschitz and the
closed-loop map $G_t(h)=\rho h+d+B\pi_t(h)$ is
$\lambda$-Lipschitz.

Write $F=(F_i)_i$ and
$\Psi_{t+1}(z)=\mathbb E U_{t+1}(z+\tau_h Z)$.
Under (W1) and (W3), the private Bellman recursion gives
\[
\operatorname{Lip}(U_t)
\le b+RL_\pi+\lambda\operatorname{Lip}(U_{t+1})
\le L_U.
\]
In particular,
\[
\|D_xK_t(h,x)|_T\|_{\mathrm{op}}
\le R+k_BL_U=M_K.
\]
Integrating along the segment from $\pi_t(h)$ to $x$
and using Lemma~\ref{lem:bellman-identities} gives the residual bound.

For higher-order regularity, let $\phi_{\tau_h}$ denote
the Gaussian density. For any Lipschitz function $g$
and nonzero multi-index $\beta$,
\[
D^\beta(g*\phi_{\tau_h})(z)
=
\int [g(y)-g(z)]D^\beta\phi_{\tau_h}(z-y)\,dy.
\]
The right-hand side is uniformly bounded by
$C_\beta\operatorname{Lip}(g)$. Applied to
$W_{t+1}^{\mathrm{FI}}$, this gives uniform bounds
on the derivatives of $Q_t$ through order three.

Under (W1) and (W2), the interior optimum satisfies
\[
P\nabla_xQ_t(h,\pi_t(h))=0,
\]
whose tangent Jacobian has inverse norm at most $1/m$.
The implicit function theorem and the preceding derivative
bounds therefore give uniform first and second derivative
bounds for $\pi_t$.
Under (W3), Gaussian smoothing of the $L_U$-Lipschitz
private values, followed by the chain rule in the private
Bellman recursion and the definition of $K_t$, gives the
corresponding bounds for $U_t$ and $K_t$.

Finally, the curvature bounds and the optimality
inequality imply, under (W1),
\[
W_t^{\mathrm{FI}}(h)-Q_t(h,x)
\ge \frac{m}{2}\|x-\pi_t(h)\|^2.
\]
Under (W2), the tangent gradient vanishes at the optimum,
so Taylor's theorem also gives
\[
W_t^{\mathrm{FI}}(h)-Q_t(h,x)
\le \frac{M_Q}{2}\|x-\pi_t(h)\|^2.
\]
Taking expectations, summing over dates, and applying
Lemma~\ref{lem:bellman-identities} proves \eqref{eq:quadratic-performance}.
\end{proof}

\begin{lemma}[Local realization]\label{lem:local-realization}
Under (B) and (W1)--(W4), there are constants
$r,C_0,C>0$, uniform in the date, reported state,
and horizon, such that every $w\in\mathcal T$ with
$\|w\|\le r$ is realized by a feasible allocation
$x=x_t(a,w)$, continuous in $w$ and measurable
in $(t,a)$, satisfying
\begin{equation}\label{eq:local-main}
    PK_t(a,x)=w,\qquad
    \|x-\pi_t(a)\|\le C\|w\|,\qquad
    K_{i,t}(a,x)\ge w_i-C_0\|w\|^2.
\end{equation}

Moreover, let $\widehat x$ be a nearest feasible
grid point satisfying $\|\widehat x-x\|\le C_n\eta$.
For sufficiently small $\eta$, the quantized allocation
satisfies
\[
    \|PK_t(a,\widehat x)-w\|\le C\eta,
    \qquad
    \|\widehat x-\pi_t(a)\|
    \le C(\|w\|+\eta),
\]
and
\[
    K_{i,t}(a,\widehat x)
    \ge w_i-C_0\|w\|^2-C\eta,
    \qquad
    \widehat x_i\ge \underline{x}/2.
\]
\end{lemma}

\begin{proof}
Fix $t,a$, and write $p=\pi_t(a)$ and
\[
G(z)=PK_t(a,p+z),\qquad
\mu=m_r-k_BL_U>0.
\]
By Lemma~\ref{lem:bellman-identities}, $G(0)=0$.
For any feasible tangent perturbations $z,z'$, the
lower bound $m_r$ on marginal operating profits and
the $L_U$-Lipschitz bound in Lemma~\ref{lem:regularity} give
\[
\begin{aligned}
\langle G(z)-G(z'),z-z'\rangle
&\ge m_r\|z-z'\|^2-k_BL_U\|z-z'\|^2\\
&=\mu\|z-z'\|^2.
\end{aligned}
\]

Set $\delta=\underline{x}/4$ and $r=\mu\delta/2$.
The closed tangent ball $\|z\|\le\delta$ is feasible.
For $\|w\|\le r$, on its boundary we have
\[
\langle G(z)-w,z\rangle
\ge \mu\delta^2-r\delta>0.
\]
Brouwer's fixed-point theorem therefore gives an interior
solution to $G(z)=w$: otherwise the continuous map
\[
z\longmapsto
-\delta\frac{G(z)-w}{\|G(z)-w\|}
\]
would have a fixed point on the boundary, contradicting
the preceding inequality.

Strong monotonicity gives uniqueness and
\[
\|z(w)-z(w')\|\le\mu^{-1}\|w-w'\|.
\]
In particular, $\|z(w)\|\le\mu^{-1}\|w\|$.
Continuity in $(a,w)$ for each $t$ follows from the
continuity of $G$ in its arguments, compactness of the
tangent ball, and uniqueness of the solution.
Set $x_t(a,w)=p+z(w)$.

Since $PK_t(a,x)=w$, Lemmas~\ref{lem:bellman-identities} and \ref{lem:regularity} yield
\[
\begin{aligned}
K_{i,t}(a,x)
&=w_i+\frac{Q_t(a,x)-W_t^{\mathrm{FI}}(a)}{n}\\
&\ge w_i-\frac{M_Q}{2n}\|x-p\|^2\\
&\ge w_i-\frac{M_Q}{2n\mu^2}\|w\|^2.
\end{aligned}
\]
This proves \eqref{eq:local-main}.

For a grid approximation $\widehat{x}$ satisfying
$\|\widehat{x}-x\|\le C_n\eta$, the action Lipschitz
bound for $K_t$ in Lemma~\ref{lem:regularity} and the triangle inequality
give all the stated approximation bounds.
Moreover, $x_i\ge 3\underline{x}/4$, so
$\widehat{x}_i\ge\underline{x}/2$ for sufficiently small
$\eta$. Deterministic grid tie-breaking preserves
measurability.
\end{proof}

\subsubsection{Continuation values under the base environment}\label{app:continuation}
\emph{Section Summary and Intuition} The preceding regularity arguments exploit weak feedback to control how state perturbations propagate over time. For our later extension to arbitrary fixed feedback, however, we need continuation-value bounds that do not rely on closed-loop contraction. We obtain such bounds through a coupling argument. Although allocations may amplify state differences, their effects on the state transition are bounded, and Gaussian innovations allow two sufficiently close state processes to coalesce with positive probability. Once they meet, their subsequent allocations and profits can be coupled to coincide. This bounds the cumulative effect of different initial states uniformly over the horizon and, through Gaussian smoothing, provides the continuation-value regularity needed for our general-feedback construction.

\begin{lemma}[Continuation values at arbitrary feedback]\label{lem:general-continuation}
For any common, possibly time-dependent Markov allocation kernel, let $U_{i,t}$ be its private operating continuation values. Under (B),
\[
 |U_{i,t}(z)-U_{i,t}(z')|\le C(1+\|z-z'\|),
\]
with a constant independent of the kernel and horizon. Their $\tau_h$-Gaussian convolutions have uniformly bounded first and second derivatives.
\end{lemma}

\begin{proof}
Couple two copies of the controlled process starting
from $H_t=z$ and $\widetilde H_t=z'$, using maximal
coupling of the Gaussian transitions conditional on
their actions. Once the states meet, use common action
randomization and innovations thereafter.

Let $D_s=\|H_s-\widetilde H_s\|$, and let
$\mathcal F_s$ denote the joint history through the
current states. Since the actions lie in the simplex,
their conditional transition means differ by at most
$\rho D_s+\sqrt{2}k_B$. Hence
\[
\mathbb E[D_{s+1}\mid\mathcal F_s]
\le \rho D_s+C_0
\]
for a uniform constant $C_0$.

Choose $D_*=(C_0+1)/(1-\rho)$. For $D_s>D_*$,
the distance has conditional drift at most $-1$.
For $0<D_s\le D_*$, the Gaussian overlap formula
gives
\[
\mathbb P(D_{s+1}=0\mid\mathcal F_s)
\ge
2\Phi\left(
-\frac{\rho D_*+\sqrt{2}k_B}{2\tau_h}
\right)
=:p_*>0.
\]
Thus, with $A_s=D_s+C_1\mathbf1_{\{D_s>0\}}$
and $C_1p_*\ge C_0+1$, absorption at zero gives
\[
\mathbb E[A_{s+1}\mid\mathcal F_s]
\le A_s-\mathbf1_{\{D_s>0\}}.
\]
Summing and using $A_N\ge0$, we obtain
\[
\mathbb E\sum_{s=t}^{N-1}\mathbf1_{\{D_s>0\}}
\le \|z-z'\|+C_1.
\]

The one-period operating rewards are uniformly bounded
and coincide after the coupling time. Consequently,
\[
|U_{i,t}(z)-U_{i,t}(z')|
\le C\mathbb E\sum_{s=t}^{N-1}\mathbf1_{\{D_s>0\}}
\le C(1+\|z-z'\|).
\]
Finally, using the Gaussian differentiation identity
from Lemma~\ref{lem:regularity}, for $1\le|\beta|\le2$,
\[
|D^\beta(U_{i,t}*\phi_{\tau_h})(z)|
\le C\int(1+\|v\|)
       |D^\beta\phi_{\tau_h}(v)|\,dv
\le C_\beta.
\]
All constants are independent of the allocation kernel,
date, and horizon.
\end{proof}

\subsection{Information and incentive lower bounds}\label{part:lower-bounds}
\subsubsection{Public learning at arbitrary fixed feedback}\label{app:public}
\noindent\textbf{Proof intuition.}
Before studying the cost of eliciting private information, 
we first ask whether the firm needs current reports at all. 
Even if the firm observes the previous true state, fresh 
state innovations and noisy profit observations leave 
irreducible posterior uncertainty about the current state.

However, uncertainty alone does not imply operating loss: 
different possible states might require similar allocations. 
The key observation is that, in extreme state regions, 
the saturation of $u(h)=b\tanh h$ makes the continuation 
value nearly insensitive to the current allocation. 
This allows us to identify two state regions with 
well-separated preferred allocations, even under arbitrary 
fixed feedback.

Since the posterior assigns positive probability to both 
regions on an event of uniformly positive probability, 
any report-independent allocation must incur a positive 
expected Bellman loss:
\[
    \mathbb{E}\big[
        W_t^{\mathrm{FI}}(h_t)-Q_t(h_t,x_t)
    \big] \geq c_B>0.
\]
Summing over dates through the Bellman identity yields
\[
    L_N^{\mathrm{pub}}=\Theta(N).
\]
Thus, ignoring current reports is fundamentally costly, 
which motivates our subsequent study of incentive-compatible 
information elicitation.

\begin{lemma}[Per-period loss without current reports]\label{lem:public-gap}
If $s_*>0$, every report-independent policy incurs expected Bellman loss
at least $c_B>0$ at each date, uniformly in the horizon.
\end{lemma}

\begin{proof}
Let $S$ be the firm's independent random seed.
For $t\ge1$, enlarge its information to
\[
\begin{aligned}
\mathcal H_t^-
&=\sigma(S,h_{t-1},x_{0:t-1},R_{0:t-2}),\\
\mathcal H_t
&=\mathcal H_t^-\vee\sigma(R_{t-1}),
\end{aligned}
\]
and set $\mathcal H_0=\sigma(S)$.
The report-independent action $x_t$ is
$\mathcal H_t$-measurable.

\emph{Posterior uncertainty.}
Conditional on $\mathcal H_t^-$, the preceding
income residuals are independent Gaussian observations
of the current state innovations. Gaussian conditioning
gives independent posterior state coordinates with
variances
\[
s_{i,t}^2=
\frac{\tau_h^2\sigma^2}
{\sigma^2+\tau_r^2x_{i,t-1}},
\qquad t\ge1,
\]
where the formula also holds at zero preceding flow.
At date zero, the variance is $\tau_0^2$. Thus
\[
h_t\mid\mathcal H_t\sim\mathcal N(\mu_t,\Sigma_t),
\qquad
\underline{s}^2 I_n\preceq\Sigma_t
\preceq\overline{s}^2 I_n,
\]
where
\[
\underline{s}^2=
\frac{\tau_h^2\sigma^2}{\sigma^2+\tau_r^2}>0,
\qquad
\overline{s}^2=\tau_0^2.
\]
The controlled drift is uniformly bounded, so the
state recursion gives $\sup_t\mathbb E\|h_t\|^2\le C$,
uniformly over policies and horizons.
By conditional Jensen's inequality, there exists
a fixed $R_*>0$ such that
\[
\mathbb P(\|\mu_t\|\le R_*)\ge\tfrac12.
\]

\emph{Continuation oscillation in extreme states.}
Write $f(h,x)=\sum_i F_i(h_i,x_i)$ and
$J^x=J_{t+1}(\rho h+d+Bx)$.
We show that, uniformly in $t,N$,
\begin{equation}\label{eq:saturation-oscillation}
\sup_{x,x'\in\Delta_n}|J^x-J^{x'}|
\longrightarrow0
\qquad\text{as }\min_i|h_i|\longrightarrow\infty.
\end{equation}

Couple the next states under $x$ and $x'$ using
common innovations. Let $H_j$ follow the optimal
continuation policy and let $\widetilde H_j$ use
the same subsequent actions $X_j$ and innovations.
Then
\[
H_j-\widetilde H_j
=\rho^{j-1}B(x-x'),\qquad j\ge1.
\]
The imitating policy is admissible since
\[
X_j=\pi_{t+j}\bigl(
\widetilde H_j+\rho^{j-1}B(x-x')\bigr).
\]
Optimality therefore implies
\[
J^x-J^{x'}
\le
\mathbb E\sum_{j=1}^{N-t-1}
|f(H_j,X_j)-f(\widetilde H_j,X_j)|.
\]

For every fixed $j$, both states equal $\rho^j h$
plus uniformly bounded controlled drifts and a common
Gaussian innovation sum of bounded variance.
Hence, as $\min_i|h_i|\to\infty$, saturation of
$u=b\tanh$ gives
\[
\mathbb E|f(H_j,X_j)-f(\widetilde H_j,X_j)|
\longrightarrow0
\]
uniformly over actions, dates, and horizons for which
the $j$th continuation date exists.
Moreover, by the state Lipschitz bound for $f$,
\[
|f(H_j,X_j)-f(\widetilde H_j,X_j)|
\le\sqrt{2}bk_B\rho^{j-1}.
\]
Extending the summands by zero beyond the horizon,
dominated convergence and the symmetric comparison
prove \eqref{eq:saturation-oscillation}.

\emph{Separated allocation regions.}
Consider fixed-radius cubes $C^\pm(M)$ centered at
$(M,-M,M,\ldots,M)$ and $(-M,M,M,\ldots,M)$,
respectively. Let
\[
z^+=b(1,-1,1,\ldots,1),\qquad
z^-=b(-1,1,1,\ldots,1),
\]
and set $p^\pm=S(z^\pm)$.
Since $s_*>0$, both optimizers are interior.
Their first-order conditions
$Pc'(p^\pm)=Pz^\pm$ imply $p^+\ne p^-$.
Write $\Delta_*=\|p^+-p^-\|>0$.

By continuity of $S$ and saturation of $u$,
for sufficiently large $M$,
\[
\sup_{h\in C^\pm(M)}
\|S(u(h))-p^\pm\|
\le\Delta_*/8.
\]
For every feasible action $x$, at least one of
$\|x-p^\pm\|$ is at least $\Delta_*/2$.
Throughout the corresponding cube, strong concavity
of the static objective gives
\[
f(h,S(u(h)))-f(h,x)
\ge \frac{\underline{\kappa}}{2}
     (3\Delta_*/8)^2
=:a_*>0.
\]
By \eqref{eq:saturation-oscillation}, increase $M$ so that the continuation
oscillation is at most $a_*/2$ throughout both cubes.
Fix these cubes. For every $x\in\Delta_n$, at least
one of them then satisfies
\[
W_t^{\mathrm{FI}}(h)-Q_t(h,x)
\ge Q_t(h,S(u(h)))-Q_t(h,x)
\ge a_*/2
\]
for every state in that cube, uniformly in $t,N$.

\emph{Expected Bellman loss.}
On $\{\|\mu_t\|\le R_*\}$, the posterior Gaussian
parameters range over a compact set with uniformly
positive definite covariance matrices.
Each fixed cube therefore has conditional probability
at least some $p_*>0$.
Since $x_t$ is $\mathcal H_t$-measurable and Bellman
loss is nonnegative,
\[
\mathbb E\!\left[
W_t^{\mathrm{FI}}(h_t)-Q_t(h_t,x_t)
\mid\mathcal H_t
\right]
\ge
\frac{a_*p_*}{2}
\mathbf1_{\{\|\mu_t\|\le R_*\}}.
\]
Taking expectations proves the claim with
$c_B=a_*p_*/4>0$.
\end{proof}

\subsubsection{Likelihood ratios and positive report incentives}
\label{app:likelihood}

\noindent\textbf{Proof intuition.}
Suppose department $i$ shifts its report by $s$ for $q$ consecutive
dates. How much can the firm deter this deviation through the terminal
charge $D_i$? The common record contains the reports, allocations,
realized incomes, and the mechanism's independent random seed. For
the comparison we augment it by the terminal true state $h_N$. Write
$P_0$ and $P_s$ for its laws under truth and the shift, respectively,
and $\mathbb E_0$ and $\mathbb E_s$ for the corresponding expectations.
The likelihood-ratio bound in Lemma~\ref{lem:finite-shift} implies
\[
    \bigl|\mathbb E_s D_i-\mathbb E_0 D_i\bigr|
    \leq \sqrt{\operatorname{Var}_0(D_i)}\,\sqrt{e^{Cqs^2}-1}.
\]
The first factor is the standard deviation of the department's charge
under truth. The second bounds how much the shift changes the
distribution of the record on which the firm bases its charge.
The bound holds even when allocations respond to the entire reporting
history. Thus, whenever $qs^2$ stays bounded, a firm that imposes
little charge risk also has little scope to deter the shift through
higher expected charges. Lemma~\ref{lem:deviation-identity} places
this charge response alongside the allocation response in the
department's incentive to deviate.

\begin{lemma}[Finite shifts]\label{lem:finite-shift}
Under (B), let $s_t=s$ on a consecutive block of $q\ge1$ dates and
$s_t=0$ elsewhere, with $s_N=0$. For any measurable adaptive mechanism,
let $P_s$ be the record law when department $i$ reports
$a_{i,t}=h_{i,t}+s_t$ and the other departments are truthful. There is
a fixed $C$ such that
\[
 P_s\ll P_0,\qquad
 \mathbb E_0\Lambda_s^2\le e^{Cqs^2},\qquad
 \Lambda_s=\frac{dP_s}{dP_0}.
\]
If the block starts at $a$, then $\Lambda_s-1$ is measurable by the
opening of date $a+q$ and is conditionally centered before the block's
first affected innovation. Centered likelihood ratios of alternating
nonoverlapping blocks are orthogonal.
\end{lemma}
\begin{proof}
Set $a_N=h_N$ and $s_N=0$, and let $\mathcal R_t$
be the common-record filtration through the opening
of date $t$, including the mechanism seed. Set
$\mathcal R_{-1}=\sigma(\mathrm{seed})$.

On the common record, the true state under $P_s$ is
$h_t=a_t-s_te_i$. Conditional on $\mathcal R_t$,
the allocation is fixed, so the controlled drift
cancels in the likelihood comparison.
Factoring the next innovation group into the density
of $a_{t+1}$ and the conditional density of $R_t$,
the respective standardized mean shifts are
\[
\delta_t=\frac{s_{t+1}-\rho s_t}{\tau_h},
\qquad
\eta_t=\frac{\sqrt{x_{i,t}}}{\sigma}
\left[
u(a_{i,t}-s_t)-u(a_{i,t})-\tau_r\delta_t
\right].
\]
At zero flow the income factor is one, with
$\eta_t=0$.

Thus, under $P_0$, the likelihood factor is
\[
\ell_t=
\exp\left(
\delta_t\omega_{i,t+1}+\eta_t\xi_{i,t}
-\frac{\delta_t^2+\eta_t^2}{2}
\right).
\]
Since both coefficients are $\mathcal R_t$-measurable,
the conditional Gaussian moment formula gives
\[
\mathbb E_0[\ell_t\mid\mathcal R_t]=1,
\qquad
\mathbb E_0[\ell_t^2\mid\mathcal R_t]
=e^{\delta_t^2+\eta_t^2}
\le e^{Cs^2},
\]
where we used the $b$-Lipschitz property of $u$.
The initial density factor, if affected, satisfies
the same bounds with standardized shift $s/\tau_0$.

The common mechanism kernels cancel, and only the
$q+1$ innovation groups indexed by
$a-1,\ldots,a+q-1$ can contribute nontrivial factors,
with the initial density replacing the first group
when $a=0$. Absolute continuity and iteration of
the conditional second-moment bound therefore give
\[
\mathbb E_0\Lambda_s^2
\le e^{C(q+1)s^2}
\le e^{C'qs^2}.
\]

Moreover, $\Lambda_s$ is $\mathcal R_{a+q}$-measurable,
and iteration of the conditional mean-one identity yields
\[
\mathbb E_0[\Lambda_s-1\mid\mathcal R_{a-1}]=0.
\]
For alternating blocks, the earlier likelihood ratio
is measurable before the first affected innovation
group of the later block. Conditional centering
then gives the claimed orthogonality.
\end{proof}

\subsubsection{Payoff comparison for finite reporting experiments}
\label{app:harmonic}

\noindent\textbf{Proof intuition.}
Lemma~\ref{lem:finite-shift} bounds how much a report shift changes the
distribution of the firm's record. To use that bound for incentives,
we need to know which part of the department's payoff can be read
from the record. Lemma~\ref{lem:deviation-identity} gives the decomposition
\[
    \Delta\Pi_i(b)=\Gamma_b+\mathbb E_0[(\Lambda_b-1)(H-D_i)].
\]
The first term, $\Gamma_b$, compares the private Bellman residual at the
true and reported states for the same allocation. It captures how the
department values that allocation, including its effect on future
profits. The second term measures how the deviation changes the
expected value of quantities on the firm's record: the cumulative
residual $H$ evaluated at reported states and the terminal charge $D_i$.

This distinction gives the lower bound two concrete tasks.
Lemma~\ref{lem:experiment-stability} shows how much of a profitable
experiment's true-state gain survives when allocations depart from
efficient control. Lemma~\ref{lem:harmonic-lower-bound} uses the
likelihood comparison to bound how much the mechanism can offset
through the second term. Here the timing conclusion of
Lemma~\ref{lem:deviation-identity} matters: a deviation beginning at
date $a$ leaves every allocation term before $a$ unchanged in expectation.

\begin{lemma}[Finite private-performance identity]\label{lem:deviation-identity}
Under (B), consider a unilateral reporting experiment on a finite window
$b$ starting at date $a$. The department reports truthfully outside $b$.
Suppose its common-record law $P_b$ admits a likelihood ratio
$\Lambda_b$ with respect to $P_0$, and the payoff terms below are
integrable. For $H=\sum_{t<N}K_{i,t}(a_t,x_t)$, its expected net gain is
\[
 \Delta\Pi_i(b)=\mathbb E_0[(\Lambda_b-1)(H-D_i)]
  +\sum_{t\in b}\mathbb E_b
       [K_{i,t}(h_t,x_t)-K_{i,t}(a_t,x_t)].
\]
For $t<a$, the term $\mathbb E_0[(\Lambda_b-1)K_{i,t}(a_t,x_t)]$
vanishes.
\end{lemma}

\begin{proof}
By Lemma~\ref{lem:bellman-identities}, the initial private continuation value
is the same under truth and the reporting experiment.
Since $h_t=a_t$ under truth and outside the
experimental window under $P_b$, we have
\[
\begin{aligned}
\Delta\Pi_i(b)
&=\mathbb E_b[H-D_i]-\mathbb E_0[H-D_i]\\
&\quad+\mathbb E_b\sum_{t\in b}
   [K_{i,t}(h_t,x_t)-K_{i,t}(a_t,x_t)]\\
&=\mathbb E_0[(\Lambda_b-1)(H-D_i)]\\
&\quad+\mathbb E_b\sum_{t\in b}
   [K_{i,t}(h_t,x_t)-K_{i,t}(a_t,x_t)],
\end{aligned}
\]
where the last equality follows because $H$ and $D_i$
are measurable on the common record.

By causality, $P_b$ and $P_0$ agree on
$\mathcal R_{a-1}$, so
\[
\mathbb E_0[\Lambda_b\mid\mathcal R_{a-1}]=1.
\]
For $t<a$, the residual $K_{i,t}(a_t,x_t)$ is
$\mathcal R_{a-1}$-measurable. Conditional centering
therefore gives
\[
\mathbb E_0[(\Lambda_b-1)K_{i,t}(a_t,x_t)]=0.
\]
\end{proof}

\begin{lemma}[A profitable terminal deviation]\label{lem:terminal-deviation}
If $s_*>0$ and $m_r>0$, there are constants $g_s,C_1,C_2>0$ such that every admissible
mechanism has $\varepsilon+C_1\sqrt L+C_2\sqrt V\ge g_s$.
\end{lemma}
\begin{proof}
Let $T=N-1$ and write $p(h)=S(u(h))$ for the
terminal full-information allocation.
By static strong concavity and Lemma~\ref{lem:bellman-identities},
\[
\mathbb E_0\|x_T-p(h_T)\|^2
\le \frac{2L}{\underline\kappa}.
\]

Fix a department $i$ and a shift $s>0$.
Since $s_*>0$, the static optimizer is interior
throughout the productivity box.
Writing $x=S(z)$ and $t_j=1/c_j''(x_j)$,
differentiation of the first-order conditions gives
\[
\frac{\partial S_i(z)}{\partial z_i}
=\frac{t_i\sum_{j\ne i}t_j}{\sum_jt_j}
\ge \frac{1-1/n}{\overline\kappa}.
\]
Hence
\[
p_i(h+se_i)-p_i(h)
\ge \frac{1-1/n}{\overline\kappa}
[u(h_i+s)-u(h_i)].
\]
Since $\partial_xF_i\ge m_r>0$, the expected gain
from this shift at the ideal allocations is at least
\[
\frac{m_r(1-1/n)}{\overline\kappa}
\mathbb E[u(h_{i,T}+s)-u(h_{i,T})].
\]

Under every feasible control law,
$h_{i,T}=G_{i,T}+q_{i,T}$, where
$G_{i,T}\sim\mathcal N(0,\tau_0^2)$ and
$|q_{i,T}|\le D_i^*$ for a fixed constant $D_i^*$.
The mean value theorem therefore bounds the ideal
gain below by
\[
g_s:=
\frac{m_r(1-1/n)sb}{\overline\kappa}
\mathbb E\!\left[
\operatorname{sech}^2(\tau_0|Z|+D_i^*+s)
\right]>0,
\]
where $Z\sim\mathcal N(0,1)$.

Now let the department report truthfully before $T$
and report $h_{i,T}+s$ at $T$.
The true state distribution at $T$ is unchanged.
By Lemma~\ref{lem:finite-shift}, its common-record likelihood ratio
$\Lambda_s$ satisfies
$\mathbb E_0\Lambda_s^2\le e^{Cs^2}$.
Consequently,
\[
\begin{aligned}
\mathbb E_s\|x_T-p(a_T)\|
&=\mathbb E_0[\Lambda_s\|x_T-p(a_T)\|]\\
&\le e^{Cs^2/2}
\left(\frac{2L}{\underline\kappa}\right)^{1/2}.
\end{aligned}
\]
The analogous truthful error is bounded by
$(2L/\underline\kappa)^{1/2}$.
By the action Lipschitz bound for $F_i$, replacing
the ideal allocations by the actual allocations
reduces the expected gain by at most $C_1\sqrt L$.

Finally, since $\mathbb E_0\Lambda_s=1$,
\[
\begin{aligned}
|\mathbb E_sD_i-\mathbb E_0D_i|
&\le
\sqrt{\operatorname{Var}_0(D_i)}
\sqrt{\mathbb E_0(\Lambda_s-1)^2}\\
&\le \sqrt{V(e^{Cs^2}-1)}.
\end{aligned}
\]
Earlier operating payoffs are unchanged by causality.
The definition of $\varepsilon$ thus gives
\[
\varepsilon+C_1\sqrt L+C_2\sqrt V\ge g_s,
\]
where $s>0$ is fixed.
\end{proof}

\subsubsection{The stationary full-information benchmark}
\label{sec:w5-stationary-test}

\noindent\textbf{Proof intuition.}
To use the same reporting experiment at several dates, we need to know
where the state starts and what a change in state is worth after truthful
reporting resumes. For the starting state,
Lemma~\ref{lem:stationary-benchmark} couples the full-information state
$H_t^*$ to a stationary state $\widetilde H_t$ with law $\mu$ so that
\[
    \mathbb E\|H_t^*-\widetilde H_t\|\longrightarrow 0
    \qquad\text{as}\qquad \min\{t,N-t\}\longrightarrow\infty .
\]
Both distances to the endpoints matter. A large $t$ lets the state lose
its dependence on the initial condition. A large $N-t$ lets the
efficient allocation rule approach $\bar\pi$ and private
continuation-value differences approach their stationary counterparts.
We can therefore evaluate an interior experiment using three objects.
Its starting state has benchmark law $\mu$, its reports induce
allocations through $\bar\pi$, and a change in its ending state from
$h$ to $h'$ has continuation value $\bar U_i(h')-\bar U_i(h)$
in the gain formula~\eqref{eq:experiment-gain}.
Lemma~\ref{lem:signed-experiment} proves that this benchmark admits
a profitable experiment under (W1)--(W3). Lemma~\ref{lem:experiment-stability}
uses the convergence in Lemma~\ref{lem:stationary-benchmark} to
recover a positive benchmark gain in finite-horizon interior windows.

Throughout the stationary benchmark and experiment arguments, we
assume (B) and (W1)--(W3). With $k$ dates remaining, write $W_k$,
$U_{i,k}$, and $\pi_k$ for the social value, department $i$'s
continuation value, and the efficient policy. Both values use that
policy, with $W_0=U_{i,0}=0$. Write $f(h,x)=\sum_i F_i(h_i,x_i)$ and
\[
    P_xv(h)=\mathbb E v(\rho h+d+Bx+\tau_h Z),\qquad
    \mathcal Bv(h)=\max_{x\in\Delta_n}\{f(h,x)+P_xv(h)\}.
\]
The operator $P_x$ extends to state-dependent actions and randomized
Markov policies by integration. With these indices, the Bellman
recursion~\eqref{eq:bellman} reads $W_{k+1}=\mathcal BW_k$.
For a policy $\pi$, write $f_{i,\pi}(h)=F_i(h_i,\pi_i(h))$.
The stationary mean operating profit of department $i$ is
$\bar r_i=\int f_{i,\bar\pi}\,d\mu$, and $c=\sum_i\bar r_i$.

\begin{lemma}[Stationary benchmark and convergence at interior dates]
\label{lem:stationary-benchmark}
The centered social values $W_k-W_k(0)$ and policies $\pi_k$ converge
locally uniformly to a relative value $w$ and a policy $\bar\pi$. The
policy has a unique invariant law $\mu$. It admits a Lipschitz private
relative value $\bar U_i$ for each department, with
$U_{i,k}-U_{i,k}(0)\to\bar U_i-\bar U_i(0)$ locally uniformly.
The finite-horizon full-information state can be coupled to one of law
$\mu$ with expected distance tending to zero uniformly as both elapsed
and remaining time tend to infinity.
\end{lemma}
\begin{proof}
\emph{Uniform mixing.}
Use the coupling of Lemma~\ref{lem:general-continuation} for any common sequence
of Markov allocation kernels, with
$D=\|H-\widetilde H\|$ and
$V(D)=D+A\mathbf1_{\{D>0\}}$.
As in that proof,
\[
\mathbb E[D'\mid H,\widetilde H]\le \rho D+C_0.
\]
Choose $D_*>2C_0/(1-\rho)$.
For $D>D_*$, the conditional drift of $V$ is at most
$-(1-\rho)D/2$.
For $0<D\le D_*$, the uniform Gaussian meeting
probability $p_*>0$ makes the drift at most $-1$
when $A p_*\ge C_0+1$.
Consequently, for some $\theta\in[\lambda,1)$,
\[
\mathbb E[V(D')\mid H,\widetilde H]
\le\theta V(D).
\]
By absorption at zero,
\[
\mathbb P(H_j\ne\widetilde H_j)
\le C\theta^j(1+\|h-h'\|),
\]
uniformly over the kernel sequence.

\emph{Social relative value and policy.}
For measurable maximizing actions $x_v,x_w$,
\[
P_{x_w}(v-w)
\le\mathcal Bv-\mathcal Bw
\le P_{x_v}(v-w).
\]
A measurable mixture of these actions therefore
represents $\mathcal Bv-\mathcal Bw$ as
$P_\gamma(v-w)$ for a Markov kernel $\gamma$.
Iteration represents $\mathcal B^jv-\mathcal B^jw$
as the expectation of $v-w$ under a common sequence
of Markov kernels.

Apply this representation to $v=W_1$ and $w=0$.
Since $W_1$ is bounded, the mixing estimate gives
\[
|\widehat W_{k+1}(h)-\widehat W_k(h)|
\le C\theta^k(1+\|h\|),
\qquad
\widehat W_k=W_k-W_k(0).
\]
Summing yields a limit $w$, with
\[
|\widehat W_k(h)-w(h)|
\le C\theta^k(1+\|h\|).
\]
By Lemma~\ref{lem:regularity}, $w$ is $L_W$-Lipschitz.
Passing to the limit in the centered Bellman recursion
gives
\[
w+c=\mathcal Bw,\qquad c=\mathcal Bw(0).
\]
Gaussian convolution preserves the weighted
convergence rate for every fixed derivative order.

The uniform strong concavity of the finite-horizon
objectives passes to $f+P_xw$.
Let $\bar\pi$ denote its unique maximizer.
The action-gradient comparison and the optimizer
sensitivity argument of Lemma~\ref{lem:regularity} give
\[
\|\pi_k(h)-\bar\pi(h)\|
\le C\theta^{k-1}(1+\|h\|).
\]
In particular, $\bar\pi$ inherits the interiority
and Lipschitz bounds of the finite-horizon policies.

\emph{Invariant law.}
The closed-loop mean map under $\bar\pi$ is
$\lambda$-Lipschitz. Synchronous coupling thus makes
$P_{\bar\pi}$ a contraction in the first Wasserstein
distance, yielding a unique invariant law $\mu$
with finite first moment.
The bounded controlled drift and Gaussian innovations
give uniform moments of every order for a chain
started at zero; passage to the invariant limit
gives the same moment finiteness for $\mu$.
Moreover, convergence from every deterministic
initial state and bounded convergence imply uniqueness
among all invariant laws.

\emph{Private relative values.}
Write $f_{i,\pi}(h)=F_i(h_i,\pi_i(h))$ and define
\[
\bar r_i=\int f_{i,\bar\pi}\,d\mu,
\qquad
\bar U_i(h)=
\sum_{j\ge0}
\left[P_{\bar\pi}^{\,j}f_{i,\bar\pi}(h)-\bar r_i\right].
\]
Synchronous contraction bounds the $j$th summand
by $C\lambda^j(1+\|h\|)$ and its Lipschitz constant
by $C\lambda^j$.
Thus $\bar U_i$ is Lipschitz and satisfies
\[
\bar U_i+\bar r_i
=f_{i,\bar\pi}+P_{\bar\pi}\bar U_i.
\]
Integrating the social Bellman equation under $\mu$
also gives $c=\sum_i\bar r_i$.

Set $E_k=U_{i,k}-k\bar r_i-\bar U_i$.
Subtracting the private Poisson equation from the
finite-horizon recursion yields
\[
E_k=P_{\pi_k}E_{k-1}+r_k,
\]
where
\[
r_k=f_{i,\pi_k}-f_{i,\bar\pi}
+(P_{\pi_k}-P_{\bar\pi})\bar U_i.
\]
The policy comparison gives
$|r_k(h)|\le C\theta^{k-1}(1+\|h\|)$.
Furthermore, Lemma~\ref{lem:regularity} implies that $E_k$ has a
uniformly bounded Lipschitz constant.

Iterate the recursion for $j=\lfloor k/2\rfloor$
steps, comparing initial states $h$ and $0$.
Synchronous contraction bounds the propagated
$E_{k-j}$ difference by $C\lambda^j\|h\|$.
The uniform state first-moment bound controls
the accumulated error terms by
$C\theta^{k-j}(1+\|h\|)$.
Hence
\[
|E_k(h)-E_k(0)|
\le C\theta^{k/2}(1+\|h\|).
\]
This proves the centered private-value convergence.
The corresponding Gaussian convolutions and all
fixed-order derivatives converge locally uniformly.

\emph{Interior-date convergence.}
Couple the $N$-date full-information process $H_t^*$
synchronously to a stationary $P_{\bar\pi}$ chain
$\widetilde H_t$.
The policy comparison and the uniform first-moment
bound imply
\[
\mathbb E\|H_{t+1}^*-\widetilde H_{t+1}\|
\le
\lambda\mathbb E\|H_t^*-\widetilde H_t\|
+C\theta^{N-t-1}.
\]
Iteration gives
\[
\mathbb E\|H_t^*-\widetilde H_t\|
\le C(\lambda^t+\theta^{N-t}),
\]
which proves the asserted uniform convergence at
interior dates.
\end{proof}

\subsubsection{A profitable two-date experiment}\label{app:profitable-experiment}

\noindent\textbf{Proof intuition.}
We first consider the case $m_r>0$, which includes (W4).
Lemma~\ref{lem:profitable-experiment} gives a deviation with a
prescribed direction in the stationary benchmark.
For each department $i$, it constructs a two-date strategy $\alpha_i$
whose gain in~\eqref{eq:experiment-gain} satisfies
$G_{i,2}(\alpha_i)>0$, including the payoff from returning to truth
afterward.

The first date supplies the information needed to act on the second.
Department $i$ reports truthfully and observes the public allocation.
For the given feedback matrix $B$, the lemma identifies a particular
split such that, when $i$'s own state is sufficiently high, observing
a split close to it implies that each rival is deep in a specified
upper or lower tail. The directions of these tails depend on $B$.
They are chosen so that feedback in the firm's allocation decision
cannot conceal a rival whose productivity is still far from its
designated extreme.

On the second date, $i$ reports a high state only if it saw this
signal and its own state has since fallen into a specified low
interval. Persistence makes the rivals likely to remain in their
tails for every first-date state consistent with the signal. Because
departments receive independent new shocks, this guarantee survives
conditioning on $i$'s own fall. In those tails, the high report
secures extra traffic with positive current marginal profit, while
changing the allocation has little effect on continuation profit.
The possible loss when a rival leaves its tail is bounded. The
trigger therefore has positive expected gain and occurs with positive
probability. Lemma~\ref{lem:signed-experiment} below allows
marginal profits of either sign.

\begin{lemma}[A profitable two-date reporting experiment]\label{lem:profitable-experiment}
Under \textup{(W1)--(W3)} and $m_r>0$, every department has a strictly
profitable two-date experiment. It reports truthfully on the first
date and uses the public allocation and its own states to decide
whether to report a higher state on the second date.
\end{lemma}
\begin{proof}
Use the stationary benchmark of Lemma~\ref{lem:stationary-benchmark}, and write
\[
p=\bar\pi,\qquad
J(y)=\mathbb E w(y+\tau_h Z),\qquad g=\nabla J,
\qquad
\bar\Psi_i(y)=\mathbb E\bar U_i(y+\tau_h Z).
\]

\emph{Marginal values in the tails.}
We first show that, for every $j$,
\begin{equation}\label{eq:pilot-marginal}
g_j(y)\ge0,\qquad
\lim_{L\to\infty}\sup_{|y_j|\ge L}|g_j(y)|=0.
\end{equation}
As in the imitating-policy comparison of Lemma~\ref{lem:public-gap},
compare optimal plans starting from $h$ and $h+ae_j$,
where $0<a\le1$, using common actions and innovations.
The state difference at date $s$ is $\rho^sae_j$.
Since $u$ is increasing, comparison in both directions
and the mean value theorem give
\[
0\le W_k(h+ae_j)-W_k(h)\le a q_j(h_j),
\]
where
\[
q_j(y)=b\sum_{s\ge0}\rho^s
\mathbb E\left[
\sup_{|q|\le D_j+1}
\operatorname{sech}^2(\rho^sy+G_{j,s}+q)
\right].
\]
Here $G_{j,s}$ is the Gaussian innovation sum and
$D_j$ is a uniform bound on the controlled drift
in coordinate $j$.
Dominated convergence gives $q_j(y)\to0$ as
$|y|\to\infty$.
Passing to the centered value limit in Lemma~\ref{lem:stationary-benchmark}
and differentiating after Gaussian convolution yields
\[
0\le g_j(y)\le
\mathbb E q_j(y_j+\tau_h Z_j),
\]
which proves \eqref{eq:pilot-marginal} uniformly over the other coordinates.

\emph{Corner limits.}
For $\epsilon\in\{-1,1\}^n$, define
\[
C_L(\epsilon)=\{h:\epsilon_jh_j\ge L
\text{ for all }j\}.
\]
We claim that, uniformly on $C_L(\epsilon)$ as
$L\to\infty$,
\begin{equation}\label{eq:pilot-corner}
\begin{gathered}
p(h)\longrightarrow S(b\epsilon),\\
\sup_{x,x'\in\Delta_n}
|\bar\Psi_i(\rho h+d+Bx)
-\bar\Psi_i(\rho h+d+Bx')|
\longrightarrow0.
\end{gathered}
\end{equation}

The stationary optimality condition gives
\[
p(h)=S\bigl(u(h)+PB^\top g(\rho h+d+Bp(h))\bigr).
\]
The first limit follows from \eqref{eq:pilot-marginal}, bounded controlled
drifts, and continuity of $S$.

Consequently, the truthful stage payoff
$l_i(h)=F_i(h_i,p_i(h))$ converges uniformly on
each corner to a constant.
For the second limit, couple two stationary-policy
chains starting from
$\rho h+d+Bx+\tau_h Z$ and
$\rho h+d+Bx'+\tau_h Z$
using common subsequent innovations.
Their expected stage-payoff difference at date $s$
is bounded in absolute value by $C\lambda^s$.
For each fixed $s$, both states remain in the
specified corner, with coordinate magnitudes tending
to infinity in probability as $L\to\infty$.
Their expected stage-payoff difference therefore
converges uniformly to zero.
Dominated convergence in the stationary series
for $\bar U_i$ proves the second limit.

\emph{A revealing corner.}
Fix department $i$ and set $\epsilon_i^+=1$.
We construct the rival signs recursively.
Let $\mathcal J$ denote the set of unassigned rivals,
initially $\{1,\ldots,n\}\setminus\{i\}$.

Write $T=\mathbf1^\perp$. At each step there exists $v\in T$ such that
\[
(Bv)_j\ge0\quad(j\in\mathcal J),
\qquad v_{\mathcal J}\ne0.
\]
Indeed, if the map $v\mapsto(Bv)_{\mathcal J}$ on $T$
has rank less than $|\mathcal J|$, its kernel has
dimension greater than $n-1-|\mathcal J|$, the
dimension of $\{v\in T:v_{\mathcal J}=0\}$.
Otherwise the map is surjective, and the preimage
of the positive orthant is a nonempty open subset
of $T$, not contained in the coordinate hyperplanes.

Record such a direction $v$, assign
$\epsilon_j^+=-\operatorname{sgn}(v_j)$
whenever $j\in\mathcal J$ and $v_j\ne0$,
and remove these indices from $\mathcal J$.
The construction terminates after finitely many steps.

Set $z^*=b\epsilon^+$ and $p^*=S(z^*)$.
We show that for every $H>0$ there exist $L_1,\delta>0$
such that
\begin{equation}\label{eq:pilot-signal}
h_i>L_1,\quad \|p(h)-p^*\|<\delta
\quad\Longrightarrow\quad
\epsilon_j^+h_j>H\quad(j\ne i).
\end{equation}

Consider any sequence $h^k$ such that
$h_i^k\to+\infty$ and $p(h^k)\to p^*$, and write
$g^k=g(\rho h^k+d+Bp(h^k))$.
By \eqref{eq:pilot-marginal}, $u(h_i^k)\to z_i^*$ and $g_i^k\to0$.

Proceed in the order of the recorded directions.
Suppose these two limits hold for every index
outside the current unassigned set $\mathcal J$.
By interiority, the dynamic and static first-order
conditions give
\[
v^\top c'(p(h^k))
=v^\top u(h^k)+(Bv)^\top g^k,
\qquad
v^\top c'(p^*)=v^\top z^*.
\]
Subtracting and using the limits on the already
assigned indices yields
\[
\sum_{j\in\mathcal J}
v_j[u(h_j^k)-z_j^*]
+
\sum_{j\in\mathcal J}(Bv)_jg_j^k
\longrightarrow0.
\]
Every summand is nonnegative by the construction
of $\epsilon^+$ and \eqref{eq:pilot-marginal}.
Hence $u(h_j^k)\to z_j^*$ for each newly assigned
index, implying $\epsilon_j^+h_j^k\to+\infty$
and, again by \eqref{eq:pilot-marginal}, $g_j^k\to0$.
Induction proves the tail divergence for all rivals.
The sequential characterization of \eqref{eq:pilot-signal} follows.

\emph{A profitable second-date report.}
Let $\epsilon^-$ agree with $\epsilon^+$ on all
rivals but have $\epsilon_i^-=-1$, and write
\[
p^\pm=S(b\epsilon^\pm),\qquad
d_*=p_i^+-p_i^-.
\]
Interiority and strict convexity imply $d_*>0$.
Indeed, if $p_i^+\le p_i^-$, the static first-order
conditions would require the common multiplier
to increase by at least $2b$, strictly decreasing
every rival share and contradicting feasibility.

By \eqref{eq:pilot-corner}, choose $L$ sufficiently large that whenever
\[
h_i\in[-L-1,-L],\qquad
\epsilon_j^+h_j\ge L\quad(j\ne i),
\]
replacing the report $h_i$ by $+L$ increases department
$i$'s allocation by at least $d_*/2$, while changing
its private continuation value by at most
$m_rd_*/4$ in absolute value.
Since $\partial_xF_i\ge m_r>0$, the resulting gain,
including truthful continuation, is at least
\[
a_*=\frac{m_rd_*}{4}>0.
\]
At any state, the absolute gain from changing the
current allocation and then returning to truth
is bounded by
\[
C_*=\sqrt{2}(R+k_BL_U),
\]
using the private Lipschitz bound inherited from
Lemma~\ref{lem:regularity}.

\emph{The observable experiment.}
Choose $\eta>0$ such that
$(1-\eta)a_*-\eta C_*>0$.
By persistence, bounded drift, and Gaussian tails,
choose $H$ sufficiently large that
\[
\epsilon_j^+h_{j,0}>H\quad(j\ne i)
\quad\Longrightarrow\quad
\mathbb P(K\mid h_0,x_0)\ge1-\eta,
\]
uniformly over $x_0$, where
\[
K=\{\epsilon_j^+h_{j,1}\ge L\text{ for all }j\ne i\}.
\]
Take $L_1,\delta$ from \eqref{eq:pilot-signal} for this $H$.

Department $i$ reports truthfully at date zero and
observes the event
\[
E=\{h_{i,0}>L_1,\ \|x_0-p^*\|<\delta\}.
\]
By \eqref{eq:pilot-signal}, this event implies the required rival tails.
Moreover, by \eqref{eq:pilot-corner}, $E$ contains a sufficiently deep
corner and hence has positive stationary probability:
$\mu$ has full support because the transition density
is everywhere positive.

At date one, let
\[
I=\{h_{i,1}\in[-L-1,-L]\},
\qquad \mathcal T=E\cap I.
\]
The department reports $+L$ on $\mathcal T$ and
truthfully otherwise, returning to truth thereafter.
This strategy uses only its observable history.

Conditional on $\mathcal F_0=\sigma(h_0,x_0)$,
the events $I$ and $K$ depend on independent
coordinate innovations. Therefore
\[
\begin{aligned}
\mathbb P(\mathcal T\cap K^c)
&=\mathbb E\left[
\mathbf1_E\mathbb P(I\mid\mathcal F_0)
\mathbb P(K^c\mid\mathcal F_0)\right]\\
&\le\eta\mathbb P(\mathcal T).
\end{aligned}
\]
Gaussian full support also gives
$\mathbb P(\mathcal T)>0$.
The experiment thus has expected gain at least
\[
\mathbb P(\mathcal T)
\bigl[(1-\eta)a_*-\eta C_*\bigr]>0,
\]
including the subsequent truthful continuation.
By the private Poisson equation, this is precisely
the gain in \eqref{eq:experiment-gain} relative to truthful play.
Since $i$ was arbitrary, every department admits
such an experiment.
\end{proof}

\subsubsection{A profitable experiment without a sign restriction}
\label{app:signed-experiment}

Lemma~\ref{lem:profitable-experiment} uses $m_r>0$ to obtain an
upward deviation for every department. For the lower bounds we need
one department and can use either direction. At a corner of the
state space the efficient split equalizes current marginal profits.
We show that the absence of profitable shifts would force this common
profit to have opposite signs for two departments at the same corner.
The information step is to obtain both restrictions from observable
histories, allowing different hidden states to produce the same split.

\begin{lemma}[A profitable report change within three dates]
\label{lem:signed-experiment}
Under (B) and (W1)--(W3), there exist a department $i$, a length
$k\le3$, an event determined by its own states through date $k-1$
and the public allocations strictly before that date, and a sign
$\zeta\in\{-1,1\}$ with the following property. For every sufficiently
small $a>0$, adding $\zeta a$ to the report at date $k-1$ on that
event and reporting truthfully otherwise gives
$G_{i,k}(\alpha_i)>0$ in~\eqref{eq:experiment-gain}.
\end{lemma}

\begin{proof}
Use the stationary objects of Lemma~\ref{lem:stationary-benchmark}. Write $p=\bar\pi$,
$U_j=\bar U_j$, $w$ for the social relative value, and $\mu$ for the invariant law.
Set
\[
 \begin{gathered}
 G(h)=\rho h+d+Bp(h),\quad
 (\mathsf P f)(h)=\mathbb E f(G(h)+\tau_h Z),\\
 J(y)=\mathbb E w(y+\tau_h Z),\quad g=\nabla J,\qquad Z\sim N(0,I_n).
 \end{gathered}
\]
We use the static policy $S$ in~\eqref{eq:static-program}.
By Lemmas~\ref{lem:regularity} and~\ref{lem:stationary-benchmark}, $p_j\ge\underline
x>0$ and $\operatorname{Lip}(G)\le\lambda<1$. The stationary policy has bounded first
and second derivatives by implicit differentiation as in Lemma~\ref{lem:regularity},
since $m>0$ and Gaussian smoothing of the Lipschitz $w$ bounds derivatives of $J$ of
orders one to three. The social first-order condition is
\begin{equation}\label{eq:signed-stat}
 v^\top c'(p(h))=v^\top u(h)+(Bv)^\top g(G(h))\qquad(v\in\mathcal T).
\end{equation}
Here $c'(x)$ and $u(h)$ are evaluated coordinatewise. Also $\sum_j
U_j=w+\mathrm{const}$ by the centered finite-horizon limits.

\emph{The observable first-order test.} Define the true one-step private return
followed by truth as
\[
 Q_i(h,x)=F_i(h_i,x_i)+\mathbb E U_i(\rho h+d+Bx+\tau_h Z),\qquad
 \psi_i(h)=\partial_i p(h)^\top \nabla_x Q_i(h,p(h)).
\]
Changing only the report at date $t$ by $\delta$ gives gain
$Q_i(h,p(h+\delta e_i))-Q_i(h,p(h))=\delta \psi_i(h)+O(\delta^2)$, uniformly by
Lemma~\ref{lem:regularity} and Gaussian smoothing. For a shift on an observable event $E$, the private Poisson
equation cancels the earlier truthful dates in~\eqref{eq:experiment-gain}.
The expected gain is therefore
$\delta\,\mathbb E[\mathbf1_E\psi_i(H_t)]+O(\delta^2)$.

Suppose the lemma fails. We number the experimental dates from zero. Under stationary
truth, let $\mathcal I_{i,t}$ be generated by own states through $t$ and public
allocations through $t-1$. Both signs of a shift on any event in this information set
are feasible. Therefore
\begin{equation}\label{eq:signed-test}
 \mathbb E[\psi_i(H_t)\mid\mathcal I_{i,t}]=0,\qquad t=0,1,2,\quad i=1,\dots,n .
\end{equation}
Indeed a nonzero conditional expectation on an event of positive probability gives a
strict gain for all sufficiently small shifts of the appropriate sign. In particular,
we only require a zero \emph{conditional} mean. The remainder of the proof derives restrictions on the statewise
derivative from these conditional means.

\par\smallskip\noindent\textbf{Limits at extreme states.}\enspace
Use the compact product $K=[-\infty,\infty]^n$. Adding any bounded vector leaves an
infinite coordinate unchanged. We need continuous extensions of the policy and of
certain \emph{derivatives} to $K$. The relative values themselves need no such
extension.

\emph{Continuity of the policy.} Let $\mathcal B$ be the social Bellman operator and
$W_k=\mathcal B^k0$. For inputs $V,W$ among the finite-horizon values and $w$, put
$\Delta=\|\nabla V-\nabla W\|_\infty$. Their greedy policies $p_V,p_W$ satisfy
\[
 \|p_V-p_W\|_\infty\le (k_B/m)\Delta,\qquad
 \|\nabla\mathcal B V-\nabla\mathcal B W\|_\infty
 \le \rho\Delta+(b+\rho k_B H_W)\|p_V-p_W\|_\infty\le\lambda\Delta.
\]
Here the supremum norms are uniform over states. The first inequality uses $m$-strong
concavity and the projected action-gradient difference at a common action. The second
follows by subtracting the two social envelope equations, using $\|Bv\|\le k_B\|v\|$
for $v\in\mathcal T$ and the $H_W$ bound on the smoothed Hessian. Since $\mathcal
Bw=w+\mathrm{const}$ and $\lambda<1$, the policies $p_{W_k}$ converge uniformly to $p$
on $\mathbb R^n$.

Every fixed-horizon value and greedy policy extends continuously to $K$. This follows
by induction from $W_0=0$, bounded convergence of the finite-horizon objectives along
converging state-action pairs, and uniqueness by strong concavity. Density of $\mathbb
R^n$ in $K$ transfers the uniform Cauchy bound to $K$. Hence $p$ extends. Its
uniformly bounded second derivatives make the difference quotients converge uniformly
to $\partial_jp$ on $\mathbb R^n$. Each quotient extends and vanishes at
$h_j=\pm\infty$, so the same holds for $\partial_jp$.

\emph{Private gradients.} Put $\ell_i(h)=F_i(h_i,p_i(h))$. Differentiate the
stationary series from Lemma~\ref{lem:stationary-benchmark} using common innovations.
The derivative of its date-$k$ term is bounded by $\|\nabla \ell_i\|_\infty\lambda^k$.
Each term's derivative extends by the chain rule and bounded convergence, because
$DG=\rho I+B Dp$ extends. When $h_j=\pm\infty$, the $j$th column of $DG$ is $\rho e_j$
along the entire path and $\partial_j \ell_i=0$. Uniform summability therefore gives
\begin{equation}\label{eq:signed-vanish}
 \nabla U_i\in C(K),\qquad \partial_j U_i(h)=0\quad\text{if } h_j=\pm\infty .
\end{equation}
Here and below this notation refers to the extension of the derivative. In particular
$\psi_i$ is continuous on $K$. At a full corner with signs
$\epsilon\in\{-1,1\}^n$,~\eqref{eq:signed-stat} and~\eqref{eq:signed-vanish} give
$p=S(b\epsilon)$.

\emph{A quantitative tail estimate.} By the social envelope equation,
$\partial_jw(h)=u'(h_j)p_j(h)+\rho\,\mathsf P(\partial_jw)(h)$.
Iterating from an initial Gaussian draw and using the bounded gradient
of $w$ gives
\begin{equation}\label{eq:signed-tail}
 g_j(y)=\sum_{k\ge0}\rho^k\mathbb E\!\left[u'(H_{j,k})p_j(H_k)\right],
 \quad H_0=y+\tau_h Z,\qquad
 \frac{c}{1+|y_j|}\le g_j(y)\le\frac{C}{1+|y_j|}.
\end{equation}
Indeed $H_{j,k}=\rho^ky_j+D_{j,k}+N_{j,k}$, where $D_{j,k}$ is uniformly bounded and
$N_{j,k}$ is a centered Gaussian with uniformly bounded variance. No independence of
these terms is needed. The first $k$ with $\rho^k|y_j|\le1$ gives the lower bound by
$p_j\ge\underline x$ and positivity of $u'$ on compact intervals, since then
$\rho^k\asymp (1+|y_j|)^{-1}$. For the upper bound use $u'(s)\le4b e^{-2|s|}$. Sum
$C\rho^k e^{-2\rho^k|y_j|}$, splitting at the same $k$ and using $e^{-2z}\le C z^{-2}$
for $z>1$. Bounded drift and the uniform Gaussian exponential moment justify this
termwise bound. The estimates are uniform in all other coordinates and also hold for
$g_j(G(h))$ with $|h_j|$ in the denominator.

\par\smallskip\noindent\textbf{Why a shared corner is impossible.}\enspace
Fix $i$ and rival signs $\eta\in\{-1,1\}^{n-1}$. Write $\mathcal
C_i(\eta)=\{(s,\eta\infty):s\in[-\infty,\infty]\}$, listing coordinate $i$ first.
Suppose
\begin{equation}\label{eq:signed-face}
 \psi_i=0\quad\text{on }\mathcal C_i(\eta).
\end{equation}
We derive a restriction on the static marginal profits at the two endpoints of this face.

\emph{The rivals' aggregate payoff.} Write $U_{-i}=\sum_{j\ne i}U_j$ and
$F_{-i}(h)=\sum_{j\ne i} F_j(h_j,p_j(h))$. Differentiating $U_{-i}=F_{-i}+\mathsf P
U_{-i}-\sum_{j\ne i}\bar r_j$ gives
\begin{equation}\label{eq:signed-envelope}
 \partial_iU_{-i}=-\psi_i+\rho\,\mathsf P(\partial_iU_{-i}).
\end{equation}
Indeed, the rivals have no direct dependence on $h_i$ at a fixed action. The action
derivative of their combined one-step return along $\partial_i p$ equals $-\psi_i$ by
social optimality in $\mathcal T$. The identity extends to $K$
by~\eqref{eq:signed-vanish}. The face is invariant since $\rho>0$.
Under~\eqref{eq:signed-face}, taking the supremum
norm of $\partial_iU_{-i}$ on this face in~\eqref{eq:signed-envelope} and using
$\rho<1$ gives $\partial_iU_{-i}=0$ there. All derivatives with respect to rival
coordinates vanish by~\eqref{eq:signed-vanish}, so $\nabla U_{-i}=0$ on the face. The
chain rule then gives $\partial_iF_{-i}=0$ there as well. More explicitly, its
extension equals $\partial_iU_{-i}-(\rho e_i+B\partial_i p)^\top\mathsf P(\nabla
U_{-i})$. Integrating over any finite own-state interval and sending the rival
coordinates to their tails proves constancy of $F_{-i}$ along the face.

Write $p^\pm=S(\pm b,b\eta)$ and $F^{\rm riv}_\eta(x)=\sum_{j\ne
i}[(A+b\eta_j)x_j-c_j(x_j)]$. Thus $F^{\rm riv}_\eta(p^+)=F^{\rm riv}_\eta(p^-)$. For
each sign vector $\epsilon$, define
\[
 \nu(\epsilon)=A+b\epsilon_k-c_k'(S_k(b\epsilon)),
\]
which is independent of $k$ by static interiority. Put $\Delta=p^+-p^-$. The two
splits differ, since changing only one productivity by $2b$ cannot leave all marginal
profits equal at a fixed interior split. Subtracting the static conditions and testing
with $\Delta$ gives
$2b\Delta_i=\Delta^\top(c'(p^+)-c'(p^-))\ge\underline\kappa\|\Delta\|^2>0$. Strong
concavity of the rivals' total payoff in rival shares at each endpoint gives
\[
 0\le-\nu(-,\eta)\Delta_i-\tfrac{\underline\kappa}{2}\|\Delta_{-i}\|^2,\qquad
 0\le \nu(+,\eta)\Delta_i-\tfrac{\underline\kappa}{2}\|\Delta_{-i}\|^2 .
\]
As $\Delta_i>0$ and $\sum_{j\ne i}\Delta_j=-\Delta_i$,~\eqref{eq:signed-face} implies
\begin{equation}\label{eq:signed-sign}
 \nu(-,\eta)<0<\nu(+,\eta).
\end{equation}
At a shared corner $\epsilon$, the condition in~\eqref{eq:signed-face} cannot hold for two departments
with opposite own signs. We show that the conditional restrictions
in~\eqref{eq:signed-test} force precisely this conflict. We distinguish two exhaustive
cases according to the image of $\mathcal T$ under $B$.

\par\smallskip\noindent\textbf{Case I. A nonzero $v\in\mathcal T$ satisfies
$Bv\ge0$.}\enspace
Choose $i,j$ with $v_i>0>v_j$ and set $\epsilon_k=-\operatorname{sgn} v_k$ on its
support. For a nonempty unassigned set $D$, choose $q\in\mathcal T$ with $(Bq)_D\ge0$
and $q_D\ne0$. If $q\mapsto(Bq)_D$ is onto, the preimage of the strict positive
orthant is open and meets $\{q_D\ne0\}$. Otherwise its kernel has dimension greater
than $n-1-|D|=\dim\{q\in\mathcal T:q_D=0\}$. Set $\epsilon_k=-\operatorname{sgn} q_k$
for newly supported indices and repeat.

Whenever $p(h)\to S(b\epsilon)$,~\eqref{eq:signed-stat} gives
$v^\top(u(h)-b\epsilon)+(Bv)^\top g(G(h))\to0$. All terms are nonnegative, forcing
supported states to their signed tails. Their $g_k$ vanish by~\eqref{eq:signed-tail}.
Using each subsequent $q$ in order now forces the remaining tails, since all
previously assigned terms tend to zero.

Thus a sufficiently small date-zero public split neighborhood forces all states into
the desired tails. It has positive probability by continuity at the corner and full
support of $\mu$ (the invariant law is a mixture of nondegenerate Gaussians). For
either observer, as the neighborhood shrinks, the probability
that each rival lies beyond any fixed cutoff in its assigned tail
at date one tends to one uniformly over compatible initial states.
This follows from $\rho>0$ and bounded drift. The estimate survives
conditioning on the observer's own new state in any nonempty bounded open
interval, since fresh shocks are independent and the estimate is
uniform in the initial state. If $\psi_i(s,\epsilon_{-i}\infty)\ne0$
for finite $s$, choose a small interval around $s$ on which the limit
has this sign and is bounded away from zero. Continuity on $K$ and
boundedness then give a nonzero conditional mean on the positive
probability event described above, contradicting~\eqref{eq:signed-test}.
Thus~\eqref{eq:signed-face}
holds for $i$ and, by the same argument, for $j$. Their signs differ,
contradicting~\eqref{eq:signed-sign}.

\par\smallskip\noindent\textbf{Case II. No nonzero $v\in\mathcal T$ satisfies
$Bv\ge0$.}\enspace
Fix $i$, write $I=\{1,\ldots,n\}\setminus\{i\}$, $m_0=|I|$, and use a fixed ordering
of $I$. Define
\[
 M_{jk}=B_{kj}-B_{ki}\quad (j,k\in I),\qquad \beta_j=B_{ij}-B_{ii}\quad (j\in I).
\]
The matrix $M$ is invertible. Otherwise $M^\top v_I=0$ for some nonzero $v_I$ and
$v_i=-\sum_{j\in I}v_j$ gives $(Bv)_I=0$. One of $v,-v$ would satisfy Case I.

Write $h=(s,z)$ with own coordinate first. Choose a vector $\alpha>0$ such that
$\gamma=M^{-\top}\alpha$ has no zero entry, avoiding finitely many hyperplanes. Set
$\eta_j=-\operatorname{sgn} \gamma_j$. The observer knows $s$ and $p(h)$ after the
split and so can calculate
\begin{align}
 r(s,z)&=M^{-1}\!\left[c'_I(p_I)-c_i'(p_i)\mathbf1+u(s)\mathbf1-b\eta\right]\label{eq:signed-signal}\\
 &=g_I(G(h))+M^{-1}(u(z)-b\eta)+M^{-1}\beta g_i(G(h)).\notag
\end{align}
The second line follows from~\eqref{eq:signed-stat}. For fixed $s$, $r$ determines $p$
since the projected cost gradient is injective on the simplex by strong convexity. We
allow several hidden states $z$ to generate the same $(s,r)$. Conditioning on the
first public allocation will change their relative likelihoods at the second date.

\emph{Controlling every preimage.} For large $L$, choose integer exponents $1\le
b_j\le m_0$ and restrict $s$ to $(L^{m_0+2},L^{m_0+2}+1)$. For constants $0<c_1<C_1$
consider observations
\begin{equation}\label{eq:signed-box}
 c_1 L^{-b_j}< r_j < C_1 L^{-b_j}\qquad (j\in I).
\end{equation}
Every compatible state satisfies $\eta_j z_j>0$ and $|z_j|\asymp L^{b_j}$. Indeed,
taking the scalar product with $\alpha$ in~\eqref{eq:signed-signal} gives
\[
 \sum_{j\in I}\alpha_jg_j(G(h))+\sum_{j\in I}\gamma_j(u(z_j)-b\eta_j)
 =\alpha^\top r-\gamma^\top\beta g_i(G(h))\le C/L.
\]
All summands on the left are nonnegative. Thus each sign is as claimed,
and~\eqref{eq:signed-tail} gives $|z_j|\ge cL$. Consequently
$r_j=g_j(G(h))+O(e^{-cL}+L^{-m_0-2})$. A second use of~\eqref{eq:signed-tail} proves
the claimed individual scales. Constants may depend on the chosen fixed box.

\emph{A neighborhood with finitely many inverse branches.} Take all $b_j=1$. On the
rectangle $L\le \eta_j z_j\le D L$ the error in $r_j-g_j(G(h))$ is $o(1/L)$. For $D$
sufficiently large,~\eqref{eq:signed-tail} separates the lower bound on each near face
from the upper bound on the opposite far face. Choose $0<c_1<C_1$ between the two
bounds after multiplying by $L$. For every target in~\eqref{eq:signed-box}, the
Poincar\'e--Miranda theorem applied to $r$ minus that target gives a preimage. Thus
$(s,z)\mapsto(s,r(s,z))$ covers an open box.

Fix a sufficiently large scale $L=L_*$ for the date-one observation. All preimages of
that box are bounded by the preceding estimates. Sard's theorem in equal dimensions
gives a regular value there. Its fiber is compact and discrete, hence finite. By the
inverse function theorem and compactness, a smaller product neighborhood $O$ has
exactly finitely many $C^1$ branches $z^k(s,r)$, with $\partial_r z^k$ invertible.
Indeed any additional preimages along a sequence approaching the regular value would
have a convergent subsequence at an existing branch.

For every branch on $O$ put $y_k(s,r)=\rho z^k(s,r)+d_I+B_{I,\cdot}p(s,z^k(s,r))$. For
fixed $s$ this is locally invertible in $r$. Its derivative is
\[
 \bigl(\rho I_{m_0}+B_{I,\cdot}D_zp(s,z^k)\bigr)\partial_r z^k .
\]
All coordinates of all preimages are deep in their tails. Since $Dp$ vanishes at full
corners, the first factor is invertible for sufficiently large $L_*$.

\emph{Date zero.} Keep $O$ fixed. Use~\eqref{eq:signed-box} at a new scale
$L\to\infty$, with distinct exponents $1,\ldots,m_0$ and the same own-state
restriction. For this event $E_L$ choose a wider pair $c_1,C_1$ if needed. It has
positive probability, since setting $z_j=\eta_j L^{b_j}$ satisfies the strict bounds
by~\eqref{eq:signed-tail} and~\eqref{eq:signed-signal}, and $\mu$ has full support.
All compatible initial states have these signs and scales up to fixed factors.

\emph{Date one.} Conditional on $E_L$, let $f_L(s,z)$ be the joint density of the next
state. It is a strictly positive continuous mixture of normals with means $G(H_0)$ and
covariance $\tau_h^2I_n$. At $(s,r)\in O$, the branch weights before normalization are
\[
 w_{L,k}(s,r)=f_L(s,z^k(s,r))\,|\det\partial_r z^k(s,r)|.
\]
At each fixed $(s,r)$ order the distinct branches lexicographically by $\eta_j z_j^k$,
starting with the largest exponent $b_j$. Let $k_*$ be the unique maximum. Against any
other branch $k$, the log density ratio for one Gaussian component equals
\[
 \frac{\rho}{\tau_h^2}\,H_{I,0}^\top(z^{k_*}-z^k)+O_{s,r}(1).
\]
The bounded error is uniform in the initial state because $d+Bp(H_0)$
is bounded and the observed coordinate $s$ is the same in both densities.
At the largest exponent for which the branches differ, the term in the
inner product is positive and dominates all smaller powers. Hence the ratio tends to
infinity uniformly over all initial states in $E_L$. Integration preserves the bound,
so the normalized weight of $k_*$ tends to one.

\emph{Date two.} At fixed $(s,r)$ the split is common to the branches. The observer's
new state $t$ therefore has the same conditional density on every branch. The rivals
have independent fresh shocks, with conditional mean vector $y_k$ for their new
states. For $Z_I\sim N(0,I_{m_0})$ put
\[
 A_t(y)=\mathbb E[\psi_i(t,y+\tau_h Z_I)].
\]
The event $E_L$, the date-one signal $(s,r)$ and the own state $t$ at date two are all
observable before the date-two report. Since the density of $t$ is common to all
branches, it cancels when
normalizing the conditional weights. The tower property applied to~\eqref{eq:signed-test}
therefore gives
\[
 \sum_k w_{L,k}(s,r) A_t(y_k(s,r))=0.
\]
Positivity of the density and continuity extend this equality from almost everywhere
to every point of $O\times\mathbb R$. Dividing by the sum of the weights and taking
$L\to\infty$ gives $A_t(y_{k_*}(s,r))=0$.

Fix $s$ in the projection of $O$ and $t\in\mathbb R$. The finitely many relatively
closed sets $\{r:A_t(y_k(s,r))=0\}$ cover the open $r$-box, so one has nonempty
interior. Local invertibility gives an open set of zeros of $A_t$. Gaussian
convolution of a bounded function is real analytic (the complexified kernel is locally
dominated by an integrable Gaussian). Thus $A_t$ vanishes everywhere. Sending $y$ to
any signed rival corner gives~\eqref{eq:signed-face} by bounded convergence. Thus the
signs of the limiting rivals in~\eqref{eq:signed-face} can be chosen freely,
independently of the auxiliary $\eta$ in~\eqref{eq:signed-signal}. This holds for
every $i$. Choose a corner $\epsilon$ with both signs and two departments
with $\epsilon_i=1$ and $\epsilon_j=-1$. Applying the sign restriction
\eqref{eq:signed-sign} to these two departments gives
$\nu(\epsilon)>0$ and $\nu(\epsilon)<0$, the desired contradiction.
\end{proof}

\subsubsection{Repeating a profitable reporting experiment}
\label{sec:w5-episodes}

We work under (B) and (W1)--(W3). To compare nearby state paths
we need a report rule whose choice probabilities vary continuously
with the department's observations. It suffices to smooth one decision.

\begin{lemma}[A profitable experiment with Lipschitz probabilities]
\label{lem:finite-menu}
For some department $i$ there is an experiment of duration $d\le3$
with $G_d:=G_{i,d}(\alpha_i)>0$. The department reports truthfully
until the last date. It then chooses a shift from $\{0,\delta\}$
with Lipschitz probabilities depending only on its own states and
the preceding public allocations in the window.
\end{lemma}
\begin{proof}
Take the experiment in Lemma~\ref{lem:signed-experiment}. Write $Y$
for the finite vector of observations before the last report and
$E$ for the set on which the department adds $\delta$ to its state.
Let $\Delta_i(H_{d-1})$ be the difference in one-step returns,
including continuation, between this shift and truth. It is bounded
by some $K<\infty$ by compactness of the action set, bounded stage
profits and the Lipschitz property of $\bar U_i$. Its expected
contribution $\mathbb E[\mathbf1_E(Y)\Delta_i(H_{d-1})]$ is positive.

Under the law of $Y$, approximate $\mathbf1_E$ in $L^1$ by a
Lipschitz function $q$ taking values in $[0,1]$. Indeed, choose
a compact subset of $E$ and an open superset with arbitrarily small
probability between them. A truncated distance function can equal
one on the compact set and zero outside the open set. Using a fresh
private uniform, choose $\delta$ with probability $q(Y)$ and zero
otherwise. The law of $Y$ is unchanged and the gain changes by at most
$K\mathbb E|q(Y)-\mathbf1_E(Y)|$. A sufficiently close approximation
therefore preserves positive gain.
\end{proof}

\noindent\textbf{Repeating the experiment.}
Fix the experiment of Lemma~\ref{lem:finite-menu} with duration $d$
and stationary gain $G_d$.
To use it in the lower bound, the department independently activates
each of $q$ interior windows with probability $p$. Each window consists
of $d$ dates followed by one truthful spacer date. On activation the
department uses only observations from that window and fresh private
randomization. It reports truthfully at all other dates. The tested
block $b$ starts at $t_b$ and has length $s=(d+1)q$. Write $P_b$ for
the resulting common-record law and $\Lambda_b=dP_b/dP_0$ for its
likelihood ratio.

The two relevant scales are $qp$, the expected number of active
windows, and $qp^2$, which controls the likelihood-ratio second
moment in Lemma~\ref{lem:experiment-likelihood}. At the activation
rate $p=\eta/\sqrt q$ used in Lemma~\ref{lem:harmonic-lower-bound},
for small fixed $\eta>0$, Lemmas~\ref{lem:experiment-likelihood}
and~\ref{lem:experiment-stability} give
\[
    \mathbb E_0[\Lambda_b^2]\leq C,\qquad
    \Gamma_b\geq c_0\sqrt q-E_b .
\]
The first bound says that the statistical evidence in the whole
block stays bounded as the number of windows grows. The second
identifies what accumulates on the payoff side. The true-state
correction $\Gamma_b$ in Lemma~\ref{lem:deviation-identity} gains
a term of order $\sqrt q$, with a shortfall $E_b$ because the actual
states and allocations can differ from the efficient benchmark.
Across disjoint blocks tested separately,
Lemma~\ref{lem:experiment-stability} controls these shortfalls by
$\sum_b E_b^2\leq C L(M)$. This lets
Lemma~\ref{lem:harmonic-lower-bound} combine the blockwise incentive
constraints using the firm's total operating loss.

For a window starting at $a$, write $P_{b,a}$ for the law when that
window is forced active and all other activation probabilities stay
the same. Expectations under $P_b$ and $P_{b,a}$ include physical
states and private randomization whenever needed. We return to
calendar-time indices for $\pi_t$ and $K_{i,t}$. On the common
record, the allocation error is $A_t=\|x_t-\pi_t(a_t)\|$, with
$\alpha_t=\mathbb E_0[A_t^2]$. Under truth $a_t=h_t$, so
\eqref{eq:quadratic-performance} gives $\sum_{t<N}\alpha_t\leq 2L(M)/m$.
Constants may depend on the fixed experiment and are independent of
the mechanism, horizon, and deviation parameters.

\begin{lemma}[Repeated-experiment likelihood bound]
\label{lem:experiment-likelihood}
There is a constant $C>0$ such that the likelihood
ratio of a tested block satisfies
\[
\mathbb E_0\Lambda_b^2\le \exp(Cqp^2).
\]
Moreover, the forced-window likelihood ratio
$\Lambda_{b,a}=dP_{b,a}/dP_0$ satisfies
\[
\mathbb E_0\Lambda_{b,a}^2
\le C\exp(Cqp^2).
\]
The same bounds hold for the corresponding record
prefixes. Centered likelihood ratios of separately
tested blocks are orthogonal whenever their affected
innovation groups are disjoint.
\end{lemma}

\begin{proof}
Consider a window starting at date $a$, and use the
record filtration $\mathcal R_t$ of Lemma~\ref{lem:finite-shift}.

For each deterministic translation sequence
$\boldsymbol s$ from the finite menus, let
$\Lambda_a^{\boldsymbol s}$ denote its local likelihood
ratio. The Gaussian factorization in Lemma~\ref{lem:finite-shift} applies
to arbitrary deterministic translation sequences:
the standardized state and conditional-income shifts are
\[
\delta_t=\frac{s_{t+1}-\rho s_t}{\tau_h},
\qquad
\eta_t=
\frac{\sqrt{x_{i,t}}}{\sigma}
\left[
u(a_{i,t}-s_t)-u(a_{i,t})-\tau_r\delta_t
\right].
\]
Both are uniformly bounded because the translation menus
are finite. At most $d+1$ innovation groups are affected,
with the initial density replacing the first group if
$a=0$. Consequently, the conditional second-moment
estimate of Lemma~\ref{lem:finite-shift} gives
\[
\mathbb E_0[
(\Lambda_a^{\boldsymbol s})^2
\mid\mathcal R_{a-1}]
\le C.
\]

For the adaptive experiment, let
$\gamma_{r,s_r}(\mathcal O_{a+r}^{\boldsymbol s})$
denote the probability of selecting translation $s_r$
at the private history reconstructed on branch
$\boldsymbol s$.
Factoring the joint law of the record and translation
choices, and summing over all branches, gives the
local likelihood ratio
\[
\mathcal L_a
=
\sum_{\boldsymbol s}
\Lambda_a^{\boldsymbol s}
\prod_{r=0}^{d-1}
\gamma_{r,s_r}(\mathcal O_{a+r}^{\boldsymbol s}).
\]
Since each probability weight lies in $[0,1]$ and the
number of branches is fixed and finite,
\[
\mathbb E_0[\mathcal L_a^2\mid\mathcal R_{a-1}]
\le C.
\]
As the conditional likelihood ratio of a probability
kernel, $\mathcal L_a$ also satisfies
\[
\mathbb E_0[\mathcal L_a\mid\mathcal R_{a-1}]=1.
\]

Independent activation with probability $p$ replaces
the local factor by $1+p(\mathcal L_a-1)$. Hence
\[
\begin{aligned}
&\mathbb E_0[
(1+p(\mathcal L_a-1))^2
\mid\mathcal R_{a-1}]\\
&\qquad=
1+p^2\mathbb E_0[
(\mathcal L_a-1)^2\mid\mathcal R_{a-1}]
\le 1+Cp^2.
\end{aligned}
\]

The truthful spacers separate the affected innovation
groups: the likelihood factor of a window starting at
$a$ is $\mathcal R_{a+d}$-measurable, and its conditional
mean is one given $\mathcal R_{a-1}$.
Since each experiment is restarted with fresh private
randomization, the block likelihood factors into the
successive local mixture factors. Iterating the
conditional second-moment estimate yields
\[
\mathbb E_0\Lambda_b^2
\le(1+Cp^2)^q
\le e^{Cqp^2}.
\]
Forcing one window active replaces its mixture factor
by $\mathcal L_a$, and therefore
\[
\mathbb E_0\Lambda_{b,a}^2
\le C(1+Cp^2)^{q-1}
\le Ce^{Cqp^2}.
\]
The prefix estimates follow by conditional Jensen's
inequality.

Finally, each block likelihood is measurable at the
end of its affected innovation groups and conditionally
mean one before they begin. For two blocks with
disjoint affected groups, the earlier centered likelihood
is therefore measurable with respect to the conditioning
history of the later one. Conditional centering gives
\[
\mathbb E_0[
(\Lambda_b-1)(\Lambda_{b'}-1)]
=0.
\]
\end{proof}

\begin{lemma}[Stability of experimental gains]
\label{lem:experiment-stability}
There exist constants $g,C>0$ and a fixed integer
$K\ge1$ such that, for every tested block $b$
contained in the interior dates
$\{K,\ldots,N-K-1\}$, its expected true-state
correction
\[
\Gamma_b
:=
\mathbb E_b\sum_{t\in b}
\bigl[K_{i,t}(h_t,x_t)-K_{i,t}(a_t,x_t)\bigr]
\]
satisfies
\[
\Gamma_b
\ge gpq-C\left[
p\delta_b
+pe^{Cqp^2}\sqrt{q\sum_{t\in b}\alpha_t}
+qp^2
\right],
\]
where $\delta_b$ is the expected state discrepancy
between the truthful mechanism and the full-information
reference process at the block's onset under synchronous
coupling.

For separately tested disjoint blocks,
\[
\sum_b\delta_b^2\le CL(M).
\]
\end{lemma}

\begin{proof}
\emph{Ideal finite-horizon gains.}
Let $H_t^*$ denote the truthful full-information
reference process. Consider the prescribed experiment
starting at $H_a^*$ and using the reported-state
optimal allocation $\pi_t(a_t)$ throughout the window.
Its reported-state residual vanishes identically.

By Lemma~\ref{lem:stationary-benchmark}, the reference state at interior dates
converges in mean distance to the stationary law,
the policies converge locally uniformly, and the
centered private values and their Gaussian convolutions
converge locally uniformly. In particular, the private
Bellman residuals converge locally uniformly to
\[
\overline K_i(h,x)
=
F_i(h_i,x_i)+P_x\overline U_i(h)
-\overline U_i(h)-\overline r_i.
\]
The additive value-normalization constants cancel
in the residual by the private Bellman equation.

Couple the finite-horizon and stationary experiments
using common physical innovations and maximal couplings
of their successive finite-menu choices.
The Lipschitz choice probabilities and continuity
of the physical transition and observation maps
propagate convergence in probability over the fixed
$d$ dates. The uniform residual bound in Lemma~\ref{lem:regularity}
then gives convergence of the expected ideal correction
to the stationary expected correction, which equals
$G_d$ by the private Poisson equation.

Hence there is a fixed endpoint strip $K$ such that
every ideal window contained in the interior dates has
expected correction at least
\[
g=G_d/2>0.
\]

\emph{Reference-state discrepancies.}
Couple the truthful mechanism process to $H_t^*$
using the same initial state and physical innovations.
Writing
\[
\delta_t^0=\mathbb E_0\|h_t-H_t^*\|,
\]
the closed-loop contraction in Lemma~\ref{lem:regularity} gives
\[
\delta_{t+1}^0
\le \lambda\delta_t^0+C\sqrt{\alpha_t}.
\]
Since $\delta_0^0=0$,
\[
\delta_t^0
\le C\sum_{j<t}\lambda^{t-1-j}\sqrt{\alpha_j}.
\]
Young's inequality for discrete convolution yields
\[
\sum_{t<N}(\delta_t^0)^2
\le C\sum_{t<N}\alpha_t
\le CL(M).
\]
Before a separately tested block, reporting is truthful.
Thus its onset discrepancy is
$\delta_b=\delta_{t_b}^0$, proving the asserted
sum-of-squares bound.

Within a tested block, use the same synchronous coupling
and write
\[
e_t=\mathbb E_b\|h_t-H_t^*\|.
\]
The state recursion, policy Lipschitz bound, and
closed-loop contraction imply
\[
e_{t+1}
\le\lambda e_t+
C\mathbb E_b[A_t+\|a_t-h_t\|].
\]
By Lemma~\ref{lem:experiment-likelihood} and
Cauchy--Schwarz,
\[
\mathbb E_b A_t
\le Ce^{Cqp^2}\sqrt{\alpha_t}.
\]
Moreover, translations are uniformly bounded and occur
only in activated windows, so
$\mathbb E_b\|a_t-h_t\|\le Cp$.
Consequently,
\[
e_{t+1}
\le\lambda e_t+
C\left(e^{Cqp^2}\sqrt{\alpha_t}+p\right),
\qquad e_{t_b}=\delta_b.
\]

\emph{Forced-window comparison.}
Fix a window starting at date $a$ and condition on its
activation. Independence of the activation coin implies
that this does not change the onset-state law or its
coupling to the reference process. Start an ideal
finite-horizon experiment from $H_a^*$.

Use common physical innovations and maximal couplings
of the successive menu choices. Let $D_t^{\rm obs}$
denote the sum of expected discrepancies in the current
full states, the private observations, and the previous
translation choices accumulated within the window.
Initially, $D_a^{\rm obs}=e_a$.

By the Lipschitz choice probabilities and the finite
menus, the expected translation discrepancy is bounded
by $CD_t^{\rm obs}$. The policy Lipschitz estimate
therefore gives
\[
\mathbb E_{b,a}\|x_t-\widetilde x_t\|
\le \mathbb E_{b,a}A_t+CD_t^{\rm obs},
\]
where $\widetilde x_t$ is the ideal experiment's
allocation.

The state transition is Lipschitz in states and actions.
For the income observations, the ideal allocation floor
in Lemma~\ref{lem:regularity} gives
\[
|\sqrt{x_{i,t}}-\sqrt{\widetilde x_{i,t}}|
\le
\frac{|x_{i,t}-\widetilde x_{i,t}|}
{\sqrt{\underline x}}.
\]
Since the fresh Gaussian innovations have bounded first
moments and are independent of the current actions,
the expected income discrepancy is likewise bounded
linearly by the expected state and action discrepancies.
Thus
\[
D_{t+1}^{\rm obs}
\le C\left(D_t^{\rm obs}+\mathbb E_{b,a}A_t\right).
\]

By the uniform Lipschitz bounds for the private residuals
in Lemma~\ref{lem:regularity}, iteration over the fixed $d$ dates bounds
the difference between the actual and ideal expected
corrections by
\[
C\left(
e_a+\sum_{t\text{ in window}}\mathbb E_{b,a}A_t
\right).
\]
The forced-window likelihood estimate gives
\[
\mathbb E_{b,a}A_t
\le Ce^{Cqp^2}\sqrt{\alpha_t}.
\]
Hence the conditional expected correction in the
activated window is at least
\[
g-C\left(
e_a+e^{Cqp^2}
\sum_{t\text{ in window}}\sqrt{\alpha_t}
\right).
\]

\emph{Summing over windows.}
The in-block discrepancy recursion and $\lambda<1$
imply
\[
\sum_{a\text{ window start}}e_a
\le C\left(
\delta_b
+e^{Cqp^2}\sum_{t\in b}\sqrt{\alpha_t}
+qp
\right).
\]
Inactive windows and spacer dates have zero true-state
correction. Multiplying the forced-window estimates by
their activation probability $p$ and summing gives
\[
\Gamma_b
\ge gpq-C\left[
p\delta_b+
pe^{Cqp^2}\sum_{t\in b}\sqrt{\alpha_t}
+qp^2
\right].
\]
Since $|b|=(d+1)q$, Cauchy--Schwarz yields
\[
\sum_{t\in b}\sqrt{\alpha_t}
\le C\sqrt{q\sum_{t\in b}\alpha_t},
\]
which proves the claim.
\end{proof}

\noindent\textbf{Proof intuition: from local deviations
to a harmonic lower bound.}
A profitable experiment in one block gives one incentive constraint.
Lemma~\ref{lem:harmonic-lower-bound} asks what it costs a single
mechanism to satisfy that constraint at every possible starting date.
Consider a block of $q$ experimental windows.
Lemma~\ref{lem:experiment-likelihood} lets the department activate
the experiment at random while keeping the likelihood ratio's second
moment bounded. Lemma~\ref{lem:experiment-stability} gives a benchmark
gain of order $\sqrt q$ and bounds how much allocation errors can
erode it. A block of length proportional to $1+\varepsilon^2$, with
a sufficiently large constant, therefore offers a benchmark gain
above the manipulation tolerance $\varepsilon$.

Now consider the same test with $r$ dates left. By
Lemma~\ref{lem:deviation-identity}, only those $r$ allocations and the
terminal charge can offset its gain. The charge can respond to several
possible deviations, but its truthful variance $V$ is shared across
all the tests. Orthogonality across alternating blocks bounds the sum
of its squared responses. When the incentive constraints are combined,
the test with $r$ dates left receives weight proportional to
\[
    \frac{q}{1+V+r}.
\]
Counting backward from the terminal date, $r$ increases by a block
length proportional to $q$ at each step. The weights thus form a
shifted harmonic sum. Its logarithm gives the lower bound in
Theorem~\ref{thm:joint}, and the two budgets enter at scale
$1+V+\varepsilon^2$.

\begin{lemma}[Harmonic lower bound]
\label{lem:harmonic-lower-bound}
Under (B) and (W1)--(W3), there exist constants
$c,C>0$ such that every admissible mechanism satisfies
\[
L(M)\ge
c\log\left(
1+\frac{N}{1+V(M)+\varepsilon(M)^2}
\right)-C.
\]
\end{lemma}

\begin{proof}
Write $L=L(M)$, $V=V(M)$, and
$\varepsilon=\varepsilon(M)$.
It suffices to consider finite $V$ and $\varepsilon$.

For a block of $q$ windows, take
$p=\eta/\sqrt q$, with $\eta>0$ sufficiently small
and fixed.
Lemmas~\ref{lem:experiment-likelihood}
and \ref{lem:experiment-stability} give
\[
\mathbb E_0\Lambda_b^2\le C,
\qquad
\Gamma_b\ge c_0\sqrt q-E_b,
\]
where
\[
E_b=C\left(
\delta_b+\sqrt{\sum_{t\in b}\alpha_t}
\right).
\]
For separately tested disjoint blocks,
\[
\sum_b E_b^2\le CL.
\]

Choose
\[
q=\max\left\{
1,\left\lceil(2\varepsilon/c_0)^2\right\rceil
\right\},
\qquad s=(d+1)q.
\]
Then
\[
c_0\sqrt q-\varepsilon
\ge \frac{c_0}{2}\sqrt q.
\]

Let $K$ be the fixed endpoint strip in
Lemma~\ref{lem:experiment-stability}.
Use the last
\[
J=\left\lfloor\frac{N-2K}{s}\right\rfloor
\]
complete interior blocks, indexed backward from the
end of the horizon, with starting dates
\[
t_b=N-K-bs,\qquad b=1,\ldots,J.
\]
If $N<4K$ or $s>N-2K$, the target logarithm is bounded
by a fixed constant, since $s=O(1+\varepsilon^2)$.
The conclusion then follows by increasing $C$.
Thus assume $N\ge4K$ and $s\le N-2K$.

Test each block as a separate unilateral deviation and
define
\[
\begin{aligned}
Z_b&=\Lambda_b-1,\\
P_b&=\mathbb E_0[D_iZ_b],\\
C_{bt}&=\mathbb E_0[K_{i,t}(a_t,x_t)Z_b].
\end{aligned}
\]
The $Z_b$ are centered and have uniformly bounded
second moments. Within each parity of block indices,
they are orthogonal by
Lemma~\ref{lem:experiment-likelihood}.
Applying Bessel's inequality separately to the two
parity classes yields
\[
\sum_bP_b^2\le CV,
\qquad
\sum_bC_{bt}^2
\le C\mathbb E_0|K_{i,t}(a_t,x_t)|^2
\le C\alpha_t,
\]
where the first estimate uses the centered charge and
the last uses the residual bound in Lemma~\ref{lem:regularity}.

By Lemma~\ref{lem:deviation-identity}, $C_{bt}=0$ for $t<t_b$, and the net
gain of block $b$ is
\[
\Gamma_b+\sum_{t\ge t_b}C_{bt}-P_b.
\]
Since this gain is at most $\varepsilon$, the
preceding correction bound implies
\[
(c\sqrt q-E_b)_+
\le |P_b|+\sum_{t\ge t_b}|C_{bt}|.
\]

Set $z=1+V$. Weighted Cauchy--Schwarz gives
\[
\frac{(c\sqrt q-E_b)_+^2}{z+N-t_b}
\le
\frac{P_b^2}{z}
+\sum_{t\ge t_b}C_{bt}^2.
\]
Using $(x-y)_+^2\ge x^2/2-y^2$ for $x,y\ge0$
and summing over blocks, we obtain
\[
\begin{aligned}
cq\sum_{b=1}^J\frac1{z+N-t_b}
&\le C\left(
\frac{V}{z}
+\sum_{t<N}\alpha_t
+\sum_bE_b^2
\right)\\
&\le C(1+L).
\end{aligned}
\]
Since $N-t_b=K+bs$ and $q/s=1/(d+1)$, this gives
\[
\sum_{b=1}^J
\frac1{b+(z+K)/s}
\le C(1+L).
\]

Integral comparison yields
\[
\sum_{b=1}^J
\frac1{b+(z+K)/s}
\ge
\log\left(1+\frac{Js}{s+z+K}\right).
\]
Under the standing case assumptions,
\[
Js\ge (N-2K)/2\ge N/4.
\]
Moreover, $s=O(1+\varepsilon^2)$ and $K$ is fixed.
It follows that
\[
\log\left(
1+\frac{N}{1+V+\varepsilon^2}
\right)
\le C(1+L),
\]
which proves the asserted lower bound.
\end{proof}

\noindent\textbf{Proof intuition: a full-horizon test.}
Suppose $V(M)=0$ and the firm tolerates a manipulation gain of
$A_0\sqrt N$. Can its operating loss tend to zero? Evaluated at this
tolerance, the logarithmic term in Lemma~\ref{lem:harmonic-lower-bound}
is only of constant order, and the additive constant can absorb the
entire bound. Lemma~\ref{lem:full-horizon-lower-bound} tests one
deviation across $q\asymp N$ interior windows. Taking the activation
probability $p=a/\sqrt N$ in~\eqref{eq:full-horizon-manipulation} gives,
for all sufficiently large $N$,
\[
    \frac{\varepsilon(M)}{\sqrt N}\geq ca-C_a\sqrt{L(M)},
\]
where $a>0$ is fixed and $C_a$ is independent of $N$. The term $ca$
is the benchmark gain on the firm's tolerance scale. Once $a$ is
large enough that $ca>A_0$, keeping manipulation within tolerance
requires an operating loss bounded away from zero. This supplies the
positive loss floor that Lemma~\ref{lem:harmonic-lower-bound} leaves
open. Keeping $p$ free in~\eqref{eq:full-horizon-manipulation} also
lets Theorems~\ref{thm:firstbest} and~\ref{thm:interior} use the same
test at and near full efficiency.

\begin{lemma}[Full-horizon manipulation bound]
\label{lem:full-horizon-lower-bound}
Under (B) and (W1)--(W3), there exist constants
$c,C,p_0>0$ and $N_0$ such that, for every $N\ge N_0$,
every admissible mechanism with finite truthful risk,
and every $0<p\le p_0$,
\begin{equation}
\label{eq:full-horizon-manipulation}
\begin{aligned}
\varepsilon(M)
\ge {}& cNp\\
&-\left(\sqrt{V(M)}+C\sqrt{NL(M)}\right)
\sqrt{\exp(CNp^2)-1}.
\end{aligned}
\end{equation}

Moreover, for every fixed $A_0>0$, there exist
$\ell_{A_0}>0$ and $N_{A_0}$ such that, for every
$N\ge N_{A_0}$,
\[
V(M)=0,\qquad
\varepsilon(M)\le A_0\sqrt N
\quad\Longrightarrow\quad
L(M)\ge\ell_{A_0}.
\]
\end{lemma}

\begin{proof}
Write $L=L(M)$ and $V=V(M)$.
Use a single interior block containing
\[
q=\left\lfloor\frac{N-2K}{d+1}\right\rfloor
\asymp N
\]
windows, with truthful reporting outside the block.

By Lemma~\ref{lem:experiment-stability},
\[
\Gamma_b
\ge gpq-C\left[
p\delta_b+
pe^{Cqp^2}\sqrt{q\sum_{t\in b}\alpha_t}
+qp^2
\right].
\]
Since $\delta_b\le C\sqrt L$ and
$\sum_t\alpha_t\le CL$, choosing $p_0\in(0,1]$
sufficiently small absorbs the last term into the
leading gain. Thus, for sufficiently large $N$,
\[
\Gamma_b
\ge cNp-Cpe^{CNp^2}\sqrt{NL}.
\]

On the common record, set
\[
H=\sum_{t<N}K_{i,t}(a_t,x_t).
\]
By the residual bound in Lemma~\ref{lem:regularity} and
Cauchy--Schwarz,
\[
\|H\|_{L^2(P_0)}
\le M_K\sum_{t<N}\sqrt{\alpha_t}
\le C\sqrt{NL}.
\]
Lemma~\ref{lem:experiment-likelihood} also gives
\[
\|\Lambda_b-1\|_{L^2(P_0)}
\le\sqrt{e^{CNp^2}-1}.
\]
Since $\mathbb E_0(\Lambda_b-1)=0$, centering the
charge and applying Cauchy--Schwarz yields
\[
\begin{aligned}
&\left|\mathbb E_0[
(\Lambda_b-1)(H-D_i)]\right|\\
&\qquad\le
(\sqrt V+C\sqrt{NL})\sqrt{e^{CNp^2}-1}.
\end{aligned}
\]

Combining this estimate with the payoff identity in
Lemma~\ref{lem:deviation-identity} gives
\[
\begin{aligned}
\varepsilon(M)
&\ge cNp-Cpe^{CNp^2}\sqrt{NL}\\
&\quad-(\sqrt V+C\sqrt{NL})
\sqrt{e^{CNp^2}-1}.
\end{aligned}
\]
For $x=Np^2$, since $p\le\sqrt x$,
\[
pe^{Cx}
\le\sqrt{xe^{2Cx}}
\le\sqrt{e^{(2C+1)x}-1}.
\]
Enlarging the constants therefore absorbs the remaining
action-error term and proves
\eqref{eq:full-horizon-manipulation}.

Finally, suppose $V=0$ and
$\varepsilon(M)\le A_0\sqrt N$.
Choose a fixed $a>A_0/c$ and set $p=a/\sqrt N$,
which is admissible for sufficiently large $N$.
Dividing \eqref{eq:full-horizon-manipulation} by
$\sqrt N$ gives
\[
A_0\ge ca-C\sqrt L\sqrt{e^{Ca^2}-1}.
\]
Consequently,
\[
L\ge
\frac{(ca-A_0)^2}{C^2(e^{Ca^2}-1)}
=:\ell_{A_0}>0,
\]
as required.
\end{proof}

\subsection{Source-account mechanisms}
\subsubsection{Equilibrium existence and direct implementation}
\label{app:implementation}
\noindent\textbf{Mechanism overview.}
How can the firm use tomorrow's traffic allocation to correct the
payoff effects of a report made today? Lemma~\ref{lem:local-realization}
supplies the instrument. A small change in allocation can deliver a
prescribed change in relative payoffs at a quadratic operating cost.
The zero-charge mechanism keeps a separate account
$v_t^j=(v_{1,t}^j,\ldots,v_{n,t}^j)$ for each reporting source $j$.
Each account starts at zero and lies in the zero-sum space
$T=\mathcal T=\mathbf 1^\perp$. Its entry $v_{i,t}^j$ is the payoff
adjustment scheduled for department $i$ at date $t$ because of earlier
audits of source $j$.

Each date begins with the active departments reporting their states on
a finite grid. The firm uses those reports, simulated states for
replaced sources, and the existing accounts to allocate traffic. Only
then does it observe operating incomes. It compares each active
source's income with the income predicted by its report and, when
future dates remain, records the resulting audit adjustment. Thus
today's allocation delivers adjustments already scheduled, while today's
income can change what the firm schedules next.

The construction must protect a department that reports honestly even
when its opponents choose their reports strategically.
Lemma~\ref{lem:source-security} shows that this strategy secures the
department's full-information income up to an $O(\log(2+N))$ shortfall
in expectation. Lemma~\ref{lem:direct-implementation} explains why that
unilateral guarantee suffices. Implementing an equilibrium of the
account mechanism gives the firm exact ex ante Bayesian IC with zero
charges and logarithmic operating loss, as stated in
Lemma~\ref{lem:zero-charge-upper}.

\noindent\textbf{Design questions.}
Several difficulties must be addressed to make the
above construction work. We organize the subsequent
analysis around the following questions.

\begin{enumerate}
    \item How can individual payoff guarantees be
    converted into an exactly incentive-compatible
    direct mechanism?

    \item How can future allocations deliver prescribed
    payoff adjustments at low operating cost?

    \item How can the cost of allocation adjustments
    be assigned to their respective reporting sources,
    so that honest departments are protected against
    strategic opponents?

    \item How can noisy profit observations be used
    to correct the payoff effects of reporting errors
    without observing the true states?

    \item How should the resulting payoff obligations
    be distributed over time to obtain logarithmic
    cumulative operating cost?

    \item How can feasibility be maintained on every
    reporting history, including histories generated
    by arbitrary strategic behavior?

    \item How can the availability of charge-risk or
    manipulation budgets be used to further reduce
    operating loss?
\end{enumerate}

The first six questions lead to our zero-charge,
exactly incentive-compatible construction.
The final question leads to the two budget-dependent
boundary mechanisms.

\noindent\refstepcounter{designquestion}\label{question:implementation}\textbf{\thedesignquestion: From individual security to exact
incentive compatibility.}
With zero deductions, each department's payoff is its operating income.
Let $u_{0,i}=\mathbb E U_{i,0}(h_0)$ be department $i$'s expected
income under full-information optimal control. Suppose it has a strategy
$q_i$ that guarantees
\[
    \inf_{\sigma_{-i}}\mathbb E^{(q_i,\sigma_{-i})}
    \left[\sum_{t<N}R_{i,t}\right]\geq u_{0,i}-\ell_i .
\]
At any equilibrium, department $i$ must earn at least this amount
because it can always switch to $q_i$. This observation leaves us free
to choose $q_i$ for the guarantee it provides, regardless of which
strategy the department uses in equilibrium. Since the full-information
incomes sum to $\mathrm{OPT}^{\mathrm{FI}}_N$, the individual guarantees
bound equilibrium operating loss by $\sum_i\ell_i$.

Lemma~\ref{lem:direct-implementation} connects this argument to truthful
reporting. For the finite-message mechanism with finite public outcomes
used below, it establishes equilibrium existence and shows how a
direct mechanism can reproduce a selected equilibrium from truthful
state reports. Any profitable reporting deviation would give the
department a profitable deviation in that equilibrium. The direct
mechanism therefore has exact ex ante Bayesian IC and inherits the
same operating loss. What remains for the construction is to supply
the individual guarantee above. Lemma~\ref{lem:source-security} does so
for the source accounts.

\begin{lemma}[Equilibrium existence and direct implementation]
\label{lem:direct-implementation}
Fix a finite horizon and an indirect mechanism with measurable rules
and deductions identically zero. Suppose every indirect action and
every publicly disclosed outcome belongs to a finite set, including
allocations and replacement indicators. Then the induced game has a
behavioral Bayes--Nash equilibrium. Any selected equilibrium can be
implemented by a direct mechanism with exact ex ante Bayesian IC and
the same joint distribution of allocations and operating incomes.
If each department \(i\) can secure \(w_i-e_i\) against every opponent
profile and \(\sum_iw_i=\operatorname{OPT}^{\mathrm{FI}}_N\), this
implementation has \(L\le\sum_i e_i\).
\end{lemma}

\begin{proof}
\emph{Private information.}
Let
\[
Z_i=(h_{i,0},\omega_{i,1:N},\xi_{i,0:N-1}),
\qquad
Z_i^{\le t}=(h_{i,0},\omega_{i,1:t},\xi_{i,0:t-1}),
\]
with law $\mu_i$. Under (B), the sources $Z_i$ are
mutually independent and independent of the company seed.

Given its consecutive states and the public allocation,
department $i$ recovers
\[
\omega_{i,t}
=\frac{h_{i,t}-\rho h_{i,t-1}-d_i-(Bx_{t-1})_i}
{\tau_h}.
\]
At positive preceding flow, it also recovers
\[
\xi_{i,t-1}
=\frac{R_{i,t-1}-F_i(h_{i,t-1},x_{i,t-1})
-\tau_r x_{i,t-1}\omega_{i,t}}
{\sigma\sqrt{x_{i,t-1}}}.
\]
At zero flow, the unused income innovation may
equivalently be supplied by independent private
randomization.

Conversely, the source prefix and public allocation
history reconstruct the department's observed states
and incomes. Its information is thus equivalently
represented by $Z_i^{\le t}$ and its finite history
of own messages and public outcomes.

\emph{Realization plans.}
For each candidate finite history $\eta$ at date $t$
and legal action $b$, let $r_{i,t}(\eta,b;z_i)$ be
the realization weight of the department's own actions
along that history, including $b$.
These weights take values in $[0,1]$, are measurable
with respect to $\mathcal G_{i,t}=\sigma(Z_i^{\le t})$,
and satisfy the root and flow equations
\[
\sum_b r_{i,0}(\varnothing,b)=1,
\]
\[
\sum_b r_{i,t}((\eta,b',o),b)
=r_{i,t-1}(\eta,b')
\]
for every candidate parent and subsequent public
observation $o$.

Conversely, any such weights define a behavioral
strategy by dividing child weights by their parent
weight, with an arbitrary legal distribution at
zero-weight parents.
Strategies with persistent private randomization
are also represented by these weights, after averaging
their realization probabilities over the private seed.

Equip the finite product of $L^\infty(\mu_i)$
unit balls with the product weak-star topology.
The bound and flow constraints are weak-star closed.
Prefix measurability is likewise closed, since
$r=\mathbb E[r\mid\mathcal G_{i,t}]$ is equivalent to
\[
\int rg\,d\mu_i
=\int r\,\mathbb E[g\mid\mathcal G_{i,t}]\,d\mu_i
\qquad(g\in L^1(\mu_i)).
\]
Banach--Alaoglu therefore makes the feasible
realization-plan set compact. It is nonempty and
convex by its defining linear constraints.
Choose prefix-measurable representatives and legal
behavioral versions at all exceptional prefixes.

\emph{Equilibrium existence.}
Let $\mathcal H$ be the finite set of complete
candidate message and public-outcome histories.
For $H\in\mathcal H$, reconstruct the physical
states and incomes from the original sources $z$
and the allocations specified by $H$.
Let $I_H(z,s)$ indicate that replaying the company
rules with seed $s$ is consistent with $H$, and put
\[
k_{i,H}(z)=
\mathbb E_s\left[I_H(z,s)\sum_{t<N}R_{i,t}^H(z)\right].
\]
Bounded operating means and integrable income
innovations imply $k_{i,H}\in L^1(\mu)$, where
$\mu=\bigotimes_j\mu_j$.

Writing $r_{j,H}$ for the terminal realization weight
along $H$, independence gives
\begin{equation}\label{eq:realization-payoff}
\mathbb E\Pi_i
=\sum_{H\in\mathcal H}
\int k_{i,H}(z)\prod_j r_{j,H}(z_j)\,d\mu(z).
\end{equation}
This functional is affine in each player's own plan.
For a rectangle kernel $k(z)=\prod_j\mathbf1_{A_j}(z_j)$,
the corresponding integral factors into
\[
\prod_j\int_{A_j}r_{j,H}\,d\mu_j,
\]
which is jointly weak-star continuous.
Finite linear combinations of rectangle indicators
are dense in $L^1(\mu)$, and their approximation
errors are uniform over the realization plans because
$0\le r_{j,H}\le1$.
Thus \eqref{eq:realization-payoff} is jointly continuous.

The Fan--Glicksberg theorem now gives an equilibrium
in realization plans, and the ratio construction
recovers a behavioral Bayes--Nash equilibrium.

\emph{Direct implementation.}
Fix a selected equilibrium $\sigma^*$ with
everywhere-defined legal behavioral kernels.
The direct mechanism treats the reported state
history as the department's private state history,
combines it with verified incomes and public
allocations, and reconstructs the corresponding
private source prefix as above.
It maintains simulated own-message histories, samples
the equilibrium messages, and executes the original
company rules, using independent fillers at zero flow.

Under truthful reporting, induction over dates shows
that this procedure reproduces the equilibrium joint
law of allocations and operating incomes.

For any adaptive direct deviation $\alpha_i$, construct
an indirect deviation $\beta_i$ that runs $\alpha_i$
on its actual observations, treats the resulting
reports as fabricated states, reconstructs the same
private prefix, and privately samples the corresponding
message from $\sigma_i^*$.
All inputs are observable or privately generated.

Coupling the physical innovations and simulation
randomness shows, by induction over dates, that
the two deviations induce identical physical
outcome laws. Hence
\[
\begin{aligned}
\mathbb E_{\rm direct,(\alpha_i,\mathrm{tr}_{-i})}\Pi_i
&=\mathbb E_{\rm indirect,(\beta_i,\sigma_{-i}^*)}\Pi_i\\
&\le\mathbb E_{\rm indirect,\sigma^*}\Pi_i\\
&=\mathbb E_{\rm direct,tr}\Pi_i.
\end{aligned}
\]
Thus the direct implementation is exactly ex ante
Bayesian IC, with deductions identically zero.

Finally, the unilateral guarantees and equilibrium
optimality give $\mathbb E_{\sigma^*}\Pi_i\ge w_i-e_i$.
Summing, using zero deductions and
$\sum_i w_i=\mathrm{OPT}_N^{\mathrm{FI}}$, yields
$L\le\sum_i e_i$ for the direct implementation.
\end{proof}

\subsubsection{Source accounts with zero deductions}\label{app:source}
\noindent\refstepcounter{designquestion}\label{question:intertemporal}\textbf{\thedesignquestion: Allocations as an intertemporal
payoff-adjustment instrument.}
Having reduced the construction to individual security
guarantees, we now ask how the firm can deliver the
required payoff adjustments without monetary transfers.

The local realization result in Lemma~\ref{lem:local-realization} provides
the basic instrument.
For any sufficiently small relative-payoff target
$w\in T$, we can construct a feasible allocation
$x=x_t(a,w)$ such that
\[
    PK_t(a,x)=w,
    \qquad
    \|x-\pi_t(a)\|\leq C\|w\|.
\]
Moreover, the reported-state Bellman loss satisfies
\[
    W_t^{\mathrm{FI}}(a)-Q_t(a,x)
    \leq C\|w\|^2.
\]
Thus, the allocation delivers the desired relative
payoff adjustment at a quadratic operating cost.

This first-order versus second-order distinction
suggests an intertemporal approach to settling payoff
obligations.
Consider, for intuition, a zero-sum payoff obligation
$z\in T$ that can be distributed over $k$ future dates.
The corresponding idealized quadratic-cost problem is
\[
    \min_{\substack{
        w_1,\ldots,w_k\in T\\
        \sum_{s=1}^k w_s=z
    }}
    \sum_{s=1}^k\|w_s\|^2
    =
    \frac{\|z\|^2}{k},
\]
with the minimum attained by
\[
    w_s=\frac{z}{k},
    \qquad s=1,\ldots,k.
\]
Provided that the individual targets remain within
the local realization region, spreading the obligation
evenly over future allocations therefore yields a
quadratic-cost bound of order $\|z\|^2/k$.

This observation motivates our account-based construction.
Instead of settling each payoff obligation immediately,
the firm records it and distributes the corresponding
adjustments across the remaining operating dates.
Since realized profits are observed only after the
current allocation, the obligations generated by
these observations must be fulfilled through subsequent
allocations.

The difficulty is that new obligations arrive over time,
are affected by noisy observations, and may be generated
by strategic reporting.
We must therefore design an accounting system that
both settles these obligations and protects honest
departments from the costs generated by other sources.

Throughout this subsection, assume (B) and (W1)--(W4).
Condition (W4) enters only through Lemma~\ref{lem:local-realization}.
We first construct an indirect mechanism providing
the individual security guarantees required by
Lemma~\ref{lem:direct-implementation}.

\noindent\refstepcounter{designquestion}\label{question:attribution}\textbf{\thedesignquestion: Assigning adjustment costs to
their reporting sources.}
Suppose only source $j$ has a nonzero account and department $i\ne j$
is due a positive adjustment $v_i^j$. Department $i$'s own account
is zero. Yet if the firm simply asks for the aggregate target
$w=\sum_j v^j$, the guarantee from Lemma~\ref{lem:local-realization}
allows a shortfall of order $\|v^j\|^2$ in $i$'s payoff. An honest
department can control its own reports, but its opponents determine
what they report. Its guarantee must therefore cover the cost of
adjustments generated by those reports.

The target in~\eqref{eq:source-main} gives each other department a
credit proportional to $\|v^j\|^2$ and assigns the balancing debit to
source $j$. For the resulting grid allocation,
Lemma~\ref{lem:source-cost} gives the reported-state
guarantee~\eqref{eq:source-cost-main},
\[
    K_{i,t}(a,x)\geq \sum_j v_i^j-C\|v^i\|^2-C\eta,
\]
where $\eta$ is the grid precision. In the example, $i$'s scheduled
adjustment is now covered up to grid error. More generally, the
only quadratic term left in its guarantee comes from its own account.
This is why Lemma~\ref{lem:source-moments} can control that cost by
studying one honest source, whatever its opponents do.
\ref{question:auditing} addresses the remaining issue. The allocation
guarantee is evaluated at the reported state, while operating income
depends on the actual state.

\begin{lemma}[Assigning the allocation cost to its source]
\label{lem:source-cost}
For each source \(j\), let \(v^j\in\mathcal T\), and let
\(e_j^j=-(n-1)\) and \(e_i^j=1\) for \(i\ne j\).
There are fixed \(D_0,a_*>0\) such that, whenever
\(\|v^j\|\le2a_*\), the local allocation for the target
\begin{equation}\label{eq:source-main}
 w=\sum_j\bigl(v^j+D_0\|v^j\|^2e^j\bigr)
\end{equation}
is feasible. Its nearest feasible grid approximation of precision
\(\eta\) satisfies
\begin{equation}\label{eq:source-cost-main}
 K_{i,t}(a,x)\ge\sum_jv_i^j-C\|v^i\|^2-C\eta.
\end{equation}
For sufficiently small \(\eta\), every implemented coordinate is
at least \(\underline x/2\).
\end{lemma}
\begin{proof}
Let $r,C_0$ be the realization radius and quadratic
remainder constant in Lemma~\ref{lem:local-realization}.
Choose $D_0\ge4nC_0$, and then take $a_*>0$
sufficiently small that, whenever $\|v^j\|\le2a_*$,
\[
\|w\|
\le2\sum_j\|v^j\|
\le4na_*\le r.
\]
Since $v^j,e^j\in T$, the target $w$ belongs to $T$,
and Lemma~\ref{lem:local-realization} supplies a feasible local allocation.
Moreover,
\[
C_0\|w\|^2
\le4nC_0\sum_j\|v^j\|^2
\le D_0\sum_j\|v^j\|^2.
\]
By the definition of $e^j$ and the grid version
of Lemma~\ref{lem:local-realization},
\[
\begin{aligned}
K_{i,t}(a,x)
&\ge w_i-C_0\|w\|^2-C\eta\\
&\ge \sum_jv_i^j
   +D_0\sum_{j\ne i}\|v^j\|^2
   -(n-1)D_0\|v^i\|^2\\
&\quad-D_0\sum_j\|v^j\|^2-C\eta\\
&=\sum_jv_i^j-nD_0\|v^i\|^2-C\eta.
\end{aligned}
\]
The allocation floor follows directly from
Lemma~\ref{lem:local-realization} for sufficiently small $\eta$.
\end{proof}

\noindent\refstepcounter{designquestion}\label{question:auditing}\textbf{\thedesignquestion: Correcting reporting errors through
noisy observations.}
Lemma~\ref{lem:source-cost} gives department $i$ an allocation guarantee
evaluated at the reported state. If another department $j$ overstates
its productivity, the same allocation can be worth less to $i$ than
that guarantee suggests. How can the firm correct the shortfall when
it observes income but cannot observe $j$'s true state? For an active
source $j$, the normalized income residual
$Y_j=(R_{j,t}-F_j(a_j,x_j))/x_j$ gives two signals about the
productivity error $\Delta_j=u(h_j)-u(a_j)$. Conditional on the full
pre-income history $\mathcal F_t$, including the current states,
reports, and allocation,
\[
    \mathbb E[Y_j\mid\mathcal F_t]=\Delta_j,\qquad
    \mathbb E[Y_j^2-s_j^2\mid\mathcal F_t]=\Delta_j^2,
\]
where $s_j^2=\sigma^2/x_j+\tau_r^2$ is the noise variance known before
income is realized. Even an accurate report produces a squared residual
of mean $s_j^2$. Subtracting this variance makes the second signal
zero on average when the report is accurate.

Lemma~\ref{lem:source-weighted-correction} explains why these are the
two quantities the firm needs. In~\eqref{eq:weighted-taylor}, the effect
of $j$'s report on $i$'s payoff has a signed term proportional to
$\Delta_j$ and a possible shortfall bounded by a weighted multiple
of $\Delta_j^2$. The audit in~\eqref{eq:source-audit} uses the first
signal to offset the signed term and the second to cover the shortfall
in expectation. It records the adjustments for the affected departments
and assigns the balancing entry to source $j$.
Lemma~\ref{lem:source-audits} shows what survives after clipping. In
the one-date guarantee~\eqref{eq:audited-guarantee}, the only reporting
error that appears explicitly is $i$'s own. \ref{question:settlement}
explains how future allocations deliver the recorded adjustments.

\begin{lemma}[Weighted correction of the reported state]
\label{lem:source-weighted-correction}
Fix an action \(x\), an effective report vector \(a\), and activity
indicators \(I_j\). Let \(\bar y_j=h_j\) for active coordinates and
\(\bar y_j=a_j\) for inactive coordinates. Put
\[
 r_j=(b-|u(a_j)|)^{-1},\quad
 c_{ij}=\frac{\partial_{h_j}K_{i,t}(a,x)}{u'(a_j)},\quad
 \Delta_j=u(h_j)-u(a_j),\quad d_j^*=r_j\Delta_j.
\]
There is a uniform constant \(C_T\) such that
\begin{equation}\label{eq:weighted-taylor}
 K_{i,t}(\bar y,x)\ge K_{i,t}(a,x)
  +\sum_j I_jc_{ij}\Delta_j-C_T\sum_j I_j(d_j^*)^2.
\end{equation}
Moreover, \(|c_{ij}|\le Cr_j\).
\end{lemma}

\begin{proof}
By Lemma~\ref{lem:regularity}, $K_{i,t}$ and its first two state
derivatives are uniformly bounded.
Since
\[
u'(a)=\frac{(b-|u(a)|)(b+|u(a)|)}{b}
\ge b-|u(a)|,
\]
we have $|c_{ij}|\le Cr_j$.

Suppose first that $|d_j^*|\le1/2$ for every active
coordinate. Define
\[
\Phi(z)=K_{i,t}(u^{-1}(z),x),
\qquad
z_j^0=u(a_j),\qquad z_j^1=z_j^0+I_j\Delta_j.
\]
Along the segment from $z^0$ to $z^1$, every active
coordinate satisfies
\[
b-|z_j|\ge(2r_j)^{-1}.
\]
The derivatives of $u^{-1}$ therefore satisfy
\[
|(u^{-1})'(z_j)|\le Cr_j,\qquad
|(u^{-1})''(z_j)|\le Cr_j^2.
\]
By the chain rule and Lemma~\ref{lem:regularity},
\[
|\partial^2_{z_jz_\ell}\Phi(z)|
\le Cr_jr_\ell
\]
for all active pairs.
Taylor's theorem gives
\[
\Phi(z^1)-\Phi(z^0)
=\sum_jI_jc_{ij}\Delta_j+\mathcal R,
\]
with
\[
|\mathcal R|
\le C\left(\sum_j I_jr_j|\Delta_j|\right)^2
\le C\sum_jI_j(d_j^*)^2.
\]

Otherwise, put $D=\sum_jI_j(d_j^*)^2\ge1/4$.
Uniform boundedness of $K_{i,t}$ and the coefficient
bound imply
\[
\begin{aligned}
\left|K_{i,t}(\bar y,x)-K_{i,t}(a,x)
-\sum_jI_jc_{ij}\Delta_j\right|
&\le C+C\sum_j I_j|d_j^*|\\
&\le C(1+\sqrt D)
\le C'D.
\end{aligned}
\]
Combining the two cases proves \eqref{eq:weighted-taylor}.
\end{proof}

\noindent\refstepcounter{designquestion}\label{question:settlement}\textbf{\thedesignquestion: Settling payoff obligations over time.}
When income arrives at date $t$, the firm has already allocated that
date's traffic. If $k=N-t$ dates remain including today, a new audit
entry can therefore affect only the next $k-1$ allocations. Let $v_t^j$
be the daily payoff adjustment already scheduled for source $j$, with
outstanding balance $B_t^j=kv_t^j$. Rule~\eqref{eq:account-main}
spreads the newly recorded, clipped entry $\widehat Z_t^j$ evenly
over those remaining dates:
\[
    v_{t+1}^j=v_t^j+\frac{\widehat Z_t^j}{k-1},\qquad k\geq 2 .
\]
On the last date the firm makes the scheduled adjustment and records
no new entry. Thus every recorded entry is matched, on each path, by
adjustments scheduled through future allocations.

What does settlement cost a department that reports honestly? Even an
honest source accumulates random audit entries because its income is
noisy. Write $v^i(k)=v_{N-k}^i$ for its daily adjustment with $k$
dates left. Lemma~\ref{lem:source-moments} shows
in~\eqref{eq:account-moment-main} that its expected squared norm is at
most $C/k$, uniformly over the other departments' strategies. The
allocation cost assigned to that source is quadratic, so its expected
cumulative cost is at most of order $H_N=\sum_{k=1}^N 1/k$.
Lemma~\ref{lem:source-security} uses both properties. Settlement
cancels the linear account entries when the one-date guarantees are
added, and the moment bound controls the quadratic cost that remains.
The result is the individual income guarantee $u_{0,i}-CH_N$
in~\eqref{eq:security-main}, precisely the guarantee needed
in~\ref{question:implementation}.

\paragraph{Mechanism and timing.}
Initialize \(v_0^j=0\), with every source active. Take
\(\eta=c_\eta(2+N)^{-4}\), with \(c_\eta>0\) sufficiently small.
With \(k=N-t\) dates remaining, active departments report on a finite
grid of \([-\Lambda_k,\Lambda_k]\) that includes both endpoints and
has mesh at most \(\eta\), where
\[
 \Lambda_k=C_H\sqrt{\log(2+k)}.
\]
Here \(\Lambda_k\) is a truncation radius, while
\(H_N=\sum_{k=1}^N1/k\) denotes the harmonic sum. A replaced source
supplies the truncated and quantized value of a company-simulated
state. A simulation starts at zero on the date of replacement and
then follows the actual drift \(d+Bx_t\) with a fresh independent
Gaussian innovation stream. The company publishes only the
implemented finite allocation and replacement indicators.

After receiving the effective reports \(a\), the company implements
the grid allocation in Lemma~\ref{lem:source-cost}. Before the
current income innovation, it computes \(r_j,c_{ij}\) and
\(s_j^2=\sigma^2/x_j+\tau_r^2\) for every active source. Once income
is observed, it computes
\[
 Y_j=\frac{R_{j,t}-F_j(a_j,x_j)}{x_j}.
\]
Let \(\mathcal F_t\) contain the complete pre-income history,
current actual and simulated states, effective reports, and the
implemented action. Then
\[
 Y_j=\Delta_j+\zeta_j,\qquad
 \zeta_j\mid\mathcal F_t\sim N(0,s_j^2).
\]
The means \(\Delta_j\) and variances \(s_j^2\) are uniformly bounded.

Fix \(D_1\ge C_T\). For active sources and \(k\ge2\), form the
zero-sum audit
\begin{equation}\label{eq:source-audit}
 Z_i^j=-c_{ij}Y_j+D_1r_j^2(Y_j^2-s_j^2)\quad(i\ne j),
 \qquad Z_j^j=-\sum_{i\ne j}Z_i^j.
\end{equation}
Project \(Z^j\) radially onto the ball of radius \(a_*(k-1)\) in
\(\mathcal T\), obtaining \(\widehat Z^j\), and update
\begin{equation}\label{eq:account-main}
 v_{t+1}^j=v_t^j+\frac{\widehat Z_t^j}{k-1},\qquad k\ge2.
\end{equation}
If the updated norm exceeds \(a_*\), freeze this account and
replace its source on the next date. Freezing preserves the current
balance and sets all subsequent audit increments to zero.
At \(k=1\), implement the allocation and set every audit increment
to zero. Deductions are identically zero throughout.

\noindent\refstepcounter{designquestion}\label{question:feasibility}\textbf{\thedesignquestion: Maintaining feasibility on every
reporting history.}
A single unusually high income can generate a large audit entry even
when the department reports honestly. The allocation rule must still
be able to deliver the next day's scheduled adjustment. The firm
therefore clips each update to size $a_*$ and freezes an account the
first time its norm exceeds $a_*$. Together these rules give the
pathwise bound $\|v_t^j\|\leq 2a_*$ in Lemma~\ref{lem:source-audits}.
Freezing stops new entries. The daily adjustment already promised
continues through the remaining dates, so the settlement rule
in~\ref{question:settlement} still holds.

Once a source is replaced, the firm also needs a state to use in
future allocation decisions. It initializes the replacement coordinate
at zero and then evolves it using the actual allocations and fresh
Gaussian innovations. Between resets, the resulting proxy state
follows the transition law in the private Bellman equation.
Lemma~\ref{lem:source-security} can therefore account for each
replacement by a single change in continuation value
in~\eqref{eq:proxy-reset-payoff}. A replacement can also affect the
department's operating income on subsequent dates.
Lemma~\ref{lem:source-moments} controls this second cost. When the
department follows its honest reporting strategy, it spends at most
$CH_N$ dates in replacement in expectation, whatever the other
departments report.

\begin{lemma}[Feasible audits and the one-date guarantee]
\label{lem:source-audits}
These rules are feasible after every report history. All accounts
remain in the ball of radius \(2a_*\), and for \(k\ge2\),
\begin{equation}\label{eq:audit-clipping}
 \|Z^j\|\le Ce^{4\Lambda_k}(1+Y_j^2),\qquad
 \mathbb E[\|Z^j-\widehat Z^j\|\mid\mathcal F_t]
 \le C(2+k)^{-4}.
\end{equation}
Let \(y_j=h_j\) while source \(j\) is active and let \(y_j\) be
its unquantized simulated state after replacement. Let \(\bar y\)
replace only simulated coordinates by their effective grid letters.
Then
\begin{equation}\label{eq:audited-guarantee}
\begin{split}
 \mathbb E\left[K_{i,t}(y,x)+\sum_j\widehat Z_i^j
                  \mid\mathcal F_t\right]
 \ge{}&\sum_jv_i^j-C\|v^i\|^2
       -CI_i(|d_i^*|+(d_i^*)^2)\\
 &-C\bigl[\eta+(2+k)^{-4}+\|y-\bar y\|\bigr].
\end{split}
\end{equation}
At the last date the same lower bound holds with an additional
fixed constant error.
\end{lemma}

\begin{proof}
\emph{Feasibility.}
Every active account satisfies $\|v_t^j\|\le a_*$,
and the clipping rule gives
\[
\|v_{t+1}^j-v_t^j\|
=\frac{\|\widehat Z_t^j\|}{k-1}\le a_*.
\]
Accounts crossing $a_*$ are frozen, so induction
gives $\|v_t^j\|\le2a_*$ on every path.
The zero-sum definition of $Z^j$ and radial clipping
preserve membership in $T$.
Thus Lemma~\ref{lem:source-cost} applies at every date.
Set $Z^j=\widehat Z^j=0$ for inactive sources.

\emph{Audit size and clipping.}
For an active source, $|a_j|\le\Lambda_k$ gives
\[
r_j=\frac{1+e^{2|a_j|}}{2b}\le Ce^{2\Lambda_k}.
\]
By Lemma~\ref{lem:source-weighted-correction}, $|c_{ij}|\le Cr_j$.
The uniform allocation floor from Lemma~\ref{lem:source-cost}
also bounds $s_j^2$ uniformly.
Consequently, \eqref{eq:source-audit} gives
\[
\|Z^j\|
\le C\bigl(r_j|Y_j|+r_j^2(1+Y_j^2)\bigr)
\le Ce^{4\Lambda_k}(1+Y_j^2).
\]
Conditional on $\mathcal F_t$, $Y_j$ is Gaussian
with uniformly bounded mean and variance. Hence
\[
\mathbb E[\|Z^j\|^6\mid\mathcal F_t]
\le Ce^{24\Lambda_k}.
\]
Writing $L_k=a_*(k-1)$, radial clipping implies
\[
\|Z^j-\widehat Z^j\|
\le\|Z^j\|\mathbf1_{\{\|Z^j\|>L_k\}}
\le\frac{\|Z^j\|^6}{L_k^5}.
\]
Since $e^{24\Lambda_k}=(2+k)^{o(1)}$, we obtain
\[
\mathbb E[\|Z^j-\widehat Z^j\|\mid\mathcal F_t]
\le C\frac{e^{24\Lambda_k}}{(k-1)^5}
\le C(2+k)^{-4},
\]
proving \eqref{eq:audit-clipping}.

\emph{Conditional payoff correction.}
The conditional Gaussian moments give
\[
\mathbb E[Y_j\mid\mathcal F_t]=\Delta_j,
\qquad
\mathbb E[Y_j^2-s_j^2\mid\mathcal F_t]=\Delta_j^2.
\]
Thus, for $j\ne i$,
\[
\mathbb E[Z_i^j\mid\mathcal F_t]
=I_j\bigl(-c_{ij}\Delta_j+D_1(d_j^*)^2\bigr),
\]
while the zero-sum condition gives
\[
\mathbb E[Z_i^i\mid\mathcal F_t]
=I_i\left(
\sum_{\ell\ne i}c_{\ell i}\Delta_i
-(n-1)D_1(d_i^*)^2
\right).
\]
Adding these identities to \eqref{eq:weighted-taylor} yields
\[
\begin{aligned}
K_{i,t}(\bar y,x)
+\sum_j\mathbb E[Z_i^j\mid\mathcal F_t]
&\ge K_{i,t}(a,x)
+I_i\left(\sum_\ell c_{\ell i}\right)\Delta_i\\
&\quad+(D_1-C_T)\sum_{j\ne i}I_j(d_j^*)^2\\
&\quad-(C_T+(n-1)D_1)I_i(d_i^*)^2.
\end{aligned}
\]
Since $D_1\ge C_T$ and $|c_{\ell i}|\le Cr_i$,
the right-hand side is bounded below by
\[
K_{i,t}(a,x)-CI_i\bigl(|d_i^*|+(d_i^*)^2\bigr).
\]

Finally, apply the allocation guarantee of
Lemma~\ref{lem:source-cost}, the clipping bound \eqref{eq:audit-clipping}, and the
state Lipschitz bound
\[
K_{i,t}(y,x)
\ge K_{i,t}(\bar y,x)-C\|y-\bar y\|
\]
from Lemma~\ref{lem:regularity}. Combining these estimates proves \eqref{eq:audited-guarantee}.

At the last date, all audits are zero.
Uniform boundedness of the residual and the accounts
gives
\[
K_{i,N-1}(y,x)\ge\sum_jv_{i,N-1}^j-C,
\]
which proves the stated terminal-date bound.
\end{proof}

\begin{lemma}[Moments of an honest source account]
\label{lem:source-moments}
Fix department \(i\) and let \(q_i\) report its true state rounded
to the nearest grid point, with truncation at the endpoints, whenever
it is active. Uniformly over opponents' strategies,
\begin{equation}\label{eq:source-second-moment}
 \|v^i(k)\|_{L^2}\le
 C\left(\sum_{r=k+1}^N(r-1)^{-2}\right)^{1/2}
 +C\sum_{r=k+1}^N\frac{(2+r)^{-2}}{r-1}
 \le C/\sqrt k.
\end{equation}
More precisely,
\begin{equation}\label{eq:account-moment-main}
 \mathbb E\|v^i(k)\|^2
 \le C\sum_{r=k+1}^N(r-1)^{-2}+Ck^{-4}\le C/k.
\end{equation}
The expected sum of squared account norms and the expected number
of dates after replacement are both at most \(CH_N\).
\end{lemma}

\begin{proof}
Fix department $i$ using the strategy $q_i$,
with arbitrary opponents' strategies.

\emph{Reporting moments.}
Under any feasible control law, the state recursion
gives
\[
h_{i,t}=G_{i,t}
+\sum_{s<t}\rho^{t-1-s}\bigl(d_i+(Bx_s)_i\bigr),
\qquad
G_{i,t}\sim\mathcal N(0,\tau_0^2).
\]
Since the controlled drift is uniformly bounded,
\[
\mathbb E e^{\alpha|h_{i,t}|}\le C_\alpha
\qquad(\alpha>0).
\]
For sufficiently large fixed $C_H$, the truncation
radius $\Lambda_k=C_H\sqrt{\log(2+k)}$ satisfies
\[
\mathbb P(|h_{i,t}|>\Lambda_k)
\le C(2+k)^{-10}.
\]

When source $i$ is active and no truncation occurs,
$|h_{i,t}-a_i|\le\eta$. Since
\[
|(\log u')'(z)|\le2,
\qquad r_i u'(a_i)\le2,
\]
the mean value theorem gives
\[
|d_i^*|
=r_i|u(h_{i,t})-u(a_i)|
\le 2e^{2\eta}\eta.
\]
On the truncation event, monotonicity and saturation
of $u$ give $|d_i^*|\le1$.
Consequently,
\[
\left\|I_{i,t}
\bigl(|d_i^*|+(d_i^*)^2\bigr)\right\|_{L^2}
\le C\bigl(\eta+(2+k)^{-5}\bigr)
\le C(2+k)^{-4}.
\]
Moreover, honest rounding and truncation imply
$|a_i|\le|h_{i,t}|+\eta$ whenever $I_{i,t}=1$.
Since $r_i=(1+e^{2|a_i|})/(2b)$, the exponential
moment bound gives
\[
\mathbb E[I_{i,t}r_i^4]\le C.
\]

\emph{Audit moments.}
By \eqref{eq:source-audit}, the coefficient bound in Lemma~\ref{lem:source-weighted-correction},
and the uniformly bounded conditional Gaussian
moments of $Y_i$,
\[
\mathbb E[\|Z_t^i\|^2\mid\mathcal F_t]
\le CI_{i,t}(r_i^2+r_i^4).
\]
Radial clipping therefore gives
$\mathbb E\|\widehat Z_t^i\|^2\le C$.

The conditional audit means in Lemma~\ref{lem:source-audits} satisfy
\[
\|\mathbb E[Z_t^i\mid\mathcal F_t]\|
\le CI_{i,t}\bigl(|d_i^*|+(d_i^*)^2\bigr).
\]
Together with the reporting estimate and \eqref{eq:audit-clipping},
this yields
\[
\|\mathbb E[\widehat Z_t^i\mid\mathcal F_t]\|_{L^2}
\le C(2+k)^{-4}.
\]
These bounds also hold after freezing, when
all subsequent audits are zero.

\emph{Account moments.}
Write
\[
\widehat Z_t^i=d_t+\mu_t,
\qquad
\mu_t=\mathbb E[\widehat Z_t^i\mid\mathcal F_t].
\]
Then the $d_t$ are orthogonal martingale differences
with uniformly bounded second moments.
Writing $v^i(k)=v_{N-k}^i$, the update rule gives
\[
v^i(k)=
\sum_{r=k+1}^N\frac{d_{N-r}+\mu_{N-r}}{r-1}.
\]
By orthogonality and the $L^2$ triangle inequality,
\[
\begin{aligned}
\|v^i(k)\|_{L^2}
&\le C\left(\sum_{r=k+1}^N(r-1)^{-2}\right)^{1/2}
+C\sum_{r=k+1}^N\frac{(2+r)^{-2}}{r-1}\\
&\le Ck^{-1/2},
\end{aligned}
\]
proving \eqref{eq:source-second-moment}. Since the second sum is $O(k^{-2})$,
squaring also gives \eqref{eq:account-moment-main}:
\[
\mathbb E\|v^i(k)\|^2
\le C\sum_{r=k+1}^N(r-1)^{-2}+Ck^{-4}
\le C/k.
\]

A frozen account retains norm greater than $a_*$.
Hence
\[
\mathbb P(I_{i,N-k}=0)
\le a_*^{-2}\mathbb E\|v^i(k)\|^2
\le C/k.
\]
Summing over $k$ proves
\[
\mathbb E\sum_{t<N}\|v_t^i\|^2
+\mathbb E\sum_{t<N}(1-I_{i,t})
\le CH_N.
\]
All estimates are uniform over opponents' strategies.
\end{proof}

\begin{lemma}[Operating security from the two account identities]
\label{lem:source-security}
The strategy \(q_i\) in Lemma~\ref{lem:source-moments} satisfies
\begin{equation}\label{eq:security-main}
 \inf_{\sigma_{-i}}\mathbb E_{(q_i,\sigma_{-i})}
       \sum_{t<N}R_{i,t}
 \ge \mathbb E U_{i,0}(h_0)-CH_N.
\end{equation}
\end{lemma}

\begin{proof}
Fix department $i$ using $q_i$, with arbitrary
opponents' strategies.

\emph{Account settlement.}
Define the outstanding balance
$B_t^j=(N-t)v_t^j$, with $B_N^j=0$.
The update rule \eqref{eq:account-main}, including frozen accounts
and the zero terminal audit, gives
\[
B_{t+1}^j=B_t^j-v_t^j+\widehat Z_t^j.
\]
Since $B_0^j=B_N^j=0$, summing yields the pathwise
identity
\[
\sum_{t<N}v_t^j=\sum_{t<N}\widehat Z_t^j.
\]

\emph{Proxy-state Bellman identity.}
Let $\widehat y_{t+1}$ denote the next proxy state
before newly triggered resets, with coordinates
\[
\widehat y_{j,t+1}
=\rho y_{j,t}+d_j+(Bx_t)_j
+\tau_h\bigl(
I_{j,t}\omega_{j,t+1}
+(1-I_{j,t})\nu_{j,t+1}
\bigr),
\]
where the $\nu$ are independent simulated innovations.
Since the activity indicators are $\mathcal F_t$-measurable,
the conditional transition law of $\widehat y_{t+1}$
is precisely the Gaussian kernel in the private
Bellman equation.

The actual next proxy state $y_{t+1}$ is obtained
by resetting newly replaced coordinates to zero.
Define
\[
\delta_{i,t}
=U_{i,t+1}(y_{t+1})
-U_{i,t+1}(\widehat y_{t+1}).
\]
By the definition of $K_{i,t}$,
\[
\begin{aligned}
F_i(y_{i,t},x_{i,t})-K_{i,t}(y_t,x_t)
&=U_{i,t}(y_t)
-\mathbb E[U_{i,t+1}(\widehat y_{t+1})
\mid\mathcal F_t].
\end{aligned}
\]
Taking expectations and telescoping, using
$y_0=h_0$ and $U_{i,N}=0$, gives
\begin{equation}\label{eq:proxy-reset-payoff}
\mathbb E\sum_{t<N}F_i(y_{i,t},x_{i,t})
=u_{0,i}
+\mathbb E\sum_{t<N}K_{i,t}(y_t,x_t)
+\mathbb E\sum_{t<N}\delta_{i,t}.
\end{equation}

\emph{Reset and quantization errors.}
By Lemma~\ref{lem:regularity},
\[
|\delta_{i,t}|
\le L_U\|y_{t+1}-\widehat y_{t+1}\|.
\]
Each coordinate is reset at most once, and immediately
before its reset it equals the corresponding actual
state. Hence
\[
\sum_{t<N}|\delta_{i,t}|
\le C\sum_j\max_{0\le s\le N}|h_{j,s}|.
\]
Using the Gaussian-plus-bounded-drift decomposition
from Lemma~\ref{lem:source-moments} and a Gaussian union bound,
\[
\mathbb E\max_{0\le s\le N}|h_{j,s}|
\le C\sqrt{\log(2+N)}.
\]
Consequently,
\[
\mathbb E\sum_{t<N}|\delta_{i,t}|
\le C\sqrt{\log(2+N)}.
\]

For each replaced source $j$, condition on its
replacement time $T_j$ and the replacement history.
The simulated state starts at zero and subsequently
follows the state recursion with fresh independent
Gaussian innovations. Its Gaussian component has
variance at most $\tau_0^2$, and its controlled drift
is uniformly bounded.

Since
\[
|y_{j,t}-\bar y_{j,t}|
\le\eta+(|y_{j,t}|-\Lambda_k)_+,
\]
the conditional Gaussian tail bound gives
\[
\mathbb E[|y_{j,t}-\bar y_{j,t}|
\mid\text{replacement history}]
\le C\eta+C(2+k)^{-4},
\qquad t\ge T_j.
\]
Summing conditional on the replacement history,
then removing the conditioning and summing over
sources, yields
\[
\mathbb E\sum_{t<N}\|y_t-\bar y_t\|
\le C\left(N\eta+\sum_{k=1}^N(2+k)^{-4}\right)
\le C.
\]

\emph{Operating security.}
Taking expectations in \eqref{eq:audited-guarantee}, summing over dates,
and including the fixed terminal-date error, gives
\[
\begin{aligned}
\mathbb E\sum_{t<N}K_{i,t}(y_t,x_t)
&\ge
\mathbb E\sum_{t<N}\sum_j
(v_{i,t}^j-\widehat Z_{i,t}^j)\\
&\quad-C\mathbb E\sum_{t<N}\|v_t^i\|^2\\
&\quad-C\mathbb E\sum_{t<N}
I_{i,t}\bigl(|d_i^*|+(d_i^*)^2\bigr)\\
&\quad-C\mathbb E\sum_{t<N}\|y_t-\bar y_t\|\\
&\quad-CN\eta-C\sum_{k=1}^N(2+k)^{-4}-C.
\end{aligned}
\]
The first term vanishes by account settlement.
Lemma~\ref{lem:source-moments} and the preceding error estimates therefore
give
\[
\mathbb E\sum_{t<N}K_{i,t}(y_t,x_t)
\ge-CH_N.
\]
Substituting into \eqref{eq:proxy-reset-payoff} and using the reset bound,
\[
\mathbb E\sum_{t<N}F_i(y_{i,t},x_{i,t})
\ge u_{0,i}-CH_N-C\sqrt{\log(2+N)}.
\]

Finally, $y_{i,t}=h_{i,t}$ while source $i$ is active.
After replacement, boundedness of $u$ gives
\[
|F_i(h_{i,t},x_{i,t})
-F_i(y_{i,t},x_{i,t})|
\le2b.
\]
Since actual income noise has conditional mean zero,
Lemma~\ref{lem:source-moments} implies
\[
\begin{aligned}
\mathbb E\sum_{t<N}R_{i,t}
&=\mathbb E\sum_{t<N}F_i(h_{i,t},x_{i,t})\\
&\ge\mathbb E\sum_{t<N}F_i(y_{i,t},x_{i,t})
-2b\mathbb E\sum_{t<N}(1-I_{i,t})\\
&\ge u_{0,i}-CH_N.
\end{aligned}
\]
The estimates are uniform over opponents' strategies,
which proves \eqref{eq:security-main}.
\end{proof}

\noindent\textbf{Putting the construction together.}
Equation~\eqref{eq:security-main} supplies the guarantee required
in~\ref{question:implementation}. Department $i$ can secure expected
operating income of at least $u_{0,i}-CH_N$ against any strategies
of the other departments. Every equilibrium must give it at least that
much, since it can switch to its security strategy. The benchmarks
$u_{0,i}$ sum to full-information operating income, so these guarantees
bound total operating loss. Lemma~\ref{lem:direct-implementation}
implements a selected equilibrium through truthful reporting and
preserves its allocation and income distribution.
Lemma~\ref{lem:zero-charge-upper} thus gives zero deductions, exact
ex ante Bayesian IC, and operating loss $O(H_N)$.

\begin{lemma}[Zero deductions with logarithmic loss]
\label{lem:zero-charge-upper}
For every horizon \(N\ge1\), there is a direct mechanism with
\[
 D_i\equiv0,\qquad \varepsilon(M)=0,\qquad L(M)\le CH_N.
\]
\end{lemma}

\begin{proof}
The source-account indirect mechanism has finite
message and public-outcome sets, measurable rules,
and identically zero deductions.
By Lemma~\ref{lem:source-security}, each department $i$ can secure
$u_{0,i}-CH_N$ against arbitrary opponents.

Since $\sum_i u_{0,i}=\mathrm{OPT}_N^{\mathrm{FI}}$,
Lemma~\ref{lem:direct-implementation} supplies an exactly ex ante Bayesian IC
direct implementation with identically zero deductions
and operating loss at most $CnH_N$.
Absorbing the fixed department count into the constant
proves the claim.
\end{proof}

\subsubsection{Budget-dependent boundary mechanisms}

\noindent\refstepcounter{designquestion}\label{question:budgets}\textbf{\thedesignquestion: Relaxing the settlement requirement
under additional budgets.}
An audit entry recorded late in the horizon is expensive to settle
through traffic because few allocation dates remain.
\ref{question:settlement} requires every entry to be settled by the
last date. With a charge-risk or manipulation budget, the firm can make
smaller adjustments on those dates and leave a balance outstanding.
Equation~\eqref{eq:common-settlement} identifies that balance for
each source $j$:
\[
    C_{\mathrm{bal}}^j=\sum_{t<N}\bigl(\widehat Z_t^j-v_t^j\bigr).
\]
It is the difference between the audit entries the firm recorded and
the adjustments it scheduled through allocations. The complete
settlement $C^j$ also includes compensation for the change in
continuation payoffs when source $j$ is replaced. The common guarantee
in~\eqref{eq:common-source-security} then protects an honest
department's operating income \emph{including its settlement credits}.
What the firm does with those credits determines which budget it uses.

In \hyperref[lem:settlement-risk]{\ref*{question:budgets}(a)}, the
firm settles the credits through actual terminal charges.
Lemma~\ref{lem:settlement-risk} must therefore control charge variance
under the equilibrium the firm implements while preserving exact ex
ante Bayesian IC. In
\hyperref[lem:zero-charge-family]{\ref*{question:budgets}(b)}, actual
charges are zero and the credits enter only the payoff comparison.
A deviating department can change which histories occur, so
Lemma~\ref{lem:zero-charge-family} must bound the omitted settlement
on every history. That bound is what turns the common income guarantee
into a bound on the gain from manipulation.

\paragraph{Common audit and settlement estimates.}
Throughout the following constructions, assume (B)
and (W1)--(W4), and write
\[
u_{0,i}=\mathbb E U_{i,0}(h_0),\qquad
Y_i=\sum_{t<N}R_{i,t},\qquad
\Lambda_N(K)=1+\log(1+N/K).
\]
All constants are uniform in the horizon and mechanism
parameters over the stated ranges.

For each source $j$, let $e^j\in T$ have coordinate
$-(n-1)$ at $j$ and coordinate $1$ elsewhere.
Use the source-specific allocation rule of Lemma~\ref{lem:source-cost}
with target
\[
w_t=\sum_j
\left(v_t^j+D_0\|v_t^j\|^2e^j\right).
\]
Whenever the source accounts lie in the prescribed
realization ball, its grid implementation satisfies
\[
K_{i,t}(a_t,x_t)
\ge\sum_jv_{i,t}^j-C\|v_t^i\|^2-C\eta,
\qquad
x_{i,t}\ge\underline{x}/2.
\]

Let $\ell_t\in[1,2N]$ be a deterministic scale,
fix $\gamma\ge4$, and use report cutoff and grid
precision
\[
H_{\ell_t}=C_H\sqrt{\log(2+\ell_t)},\qquad
\eta=c_\eta(2+N)^{-(\gamma+2)}.
\]
An active source supplies an effective report on the
grid of $[-H_{\ell_t},H_{\ell_t}]$.
After permanent replacement, its effective reports
are generated by truncating and rounding a simulated
state, initialized at zero and subsequently propagated
with the actual controlled drift and fresh independent
Gaussian innovations.

Let $I_{j,t}$ denote activity and let $\mathcal F_t$
be the complete pre-income history, including current
actual and simulated states, reports, and allocations,
but excluding the fresh innovations.
For an active source define
\[
r_j=(b-|u(a_j)|)^{-1},\qquad
c_{ij}=\frac{\partial_{h_j}K_{i,t}(a,x)}{u'(a_j)},
\]
\[
Y_{j,t}=\frac{R_{j,t}-F_j(a_j,x_j)}{x_j},
\qquad
s_j^2=\frac{\sigma^2}{x_j}+\tau_r^2.
\]
Use the audit of Lemma~\ref{lem:source-audits}:
\[
Z_{i,t}^j
=-c_{ij}Y_{j,t}+D_1r_j^2(Y_{j,t}^2-s_j^2),
\quad i\ne j,
\qquad
Z_{j,t}^j=-\sum_{i\ne j}Z_{i,t}^j,
\]
where $D_1\ge C_T$ is fixed.
Set all increments to zero after replacement.

Let $\widehat Z_t^j$ be the radial projection of
$Z_t^j$ onto a ball of radius $\chi_t$, where
$\chi_t\ge c_*\ell_t^{1/4}$ for a fixed $c_*>0$.
As in Lemma~\ref{lem:source-audits},
\[
\|Z_t^j\|\le Ce^{4H_{\ell_t}}(1+Y_{j,t}^2).
\]
The conditional Gaussian moments of $Y_{j,t}$ are
uniformly bounded under arbitrary reports.
Consequently, for every fixed integer $a\ge2$,
\[
\begin{aligned}
\mathbb E[\|Z_t^j-\widehat Z_t^j\|\mid\mathcal F_t]
&\le
\chi_t^{1-a}
\mathbb E[\|Z_t^j\|^a\mid\mathcal F_t]\\
&\le C_a\chi_t^{1-a}e^{4aH_{\ell_t}}.
\end{aligned}
\]
Since $e^{4aH_\ell}=(2+\ell)^{o(1)}$, choosing
$a>4(\gamma+1)+1$ gives
\begin{equation}
\label{eq:common-clipping}
\mathbb E[\|Z_t^j-\widehat Z_t^j\|\mid\mathcal F_t]
\le C(2+\ell_t)^{-\gamma}.
\end{equation}

\emph{Honest-source moments.}
Fix a department $i$ whose effective report is its
truncated and rounded true state whenever active,
with arbitrary opponents' strategies.
By the controlled-state decomposition in Lemma~\ref{lem:source-moments},
\[
\sup_t\mathbb E e^{a|h_{i,t}|}\le C_a
\qquad(a>0).
\]
Choose $C_H$ sufficiently large that
\[
\mathbb P(|h_{i,t}|>H_{\ell_t})
\le C(2+\ell_t)^{-4\gamma}.
\]
Put $d_i^*=r_i[u(h_{i,t})-u(a_i)]$ on active dates.
The rounding estimate in Lemma~\ref{lem:source-moments} gives
$|d_i^*|\le C\eta$ without truncation, while
$|d_i^*|\le1$ on the truncation event. Thus
\[
\left\|I_{i,t}
\bigl(|d_i^*|+(d_i^*)^2\bigr)\right\|_{L^4}
\le C(2+\ell_t)^{-\gamma}.
\]
Moreover, $r_i\le Ce^{2|h_{i,t}|+2\eta}$ on active
dates, so $\mathbb E[I_{i,t}r_i^8]\le C$.

The audit formula, conditional Gaussian moments,
and \eqref{eq:common-clipping} therefore give
\begin{equation}
\label{eq:common-audit-moments}
\mathbb E\|\widehat Z_t^i\|^4\le C,\qquad
\|\mathbb E[\widehat Z_t^i\mid\mathcal F_t]\|_{L^4}
\le C(2+\ell_t)^{-\gamma}.
\end{equation}
These bounds remain valid after stopping, since the
subsequent increments are zero.

\emph{Audited residual inequality.}
Let $y_t$ use actual states in active coordinates
and simulated states in inactive coordinates.
Let $\bar y_t$ replace the inactive coordinates
by their effective report letters.

The argument of Lemma~\ref{lem:source-audits}, using the weighted Taylor
bound in Lemma~\ref{lem:source-weighted-correction} and the present clipping estimate,
gives
\begin{equation}
\label{eq:common-audited-residual}
\mathbb E\left[
K_{i,t}(y_t,x_t)+\sum_j\widehat Z_{i,t}^j
\mid\mathcal F_t
\right]
\ge
\sum_jv_{i,t}^j-C\|v_t^i\|^2-E_{i,t},
\end{equation}
where
\[
E_{i,t}
=C\left[
I_{i,t}\bigl(|d_i^*|+(d_i^*)^2\bigr)
+\eta+(2+\ell_t)^{-\gamma}
+\|y_t-\bar y_t\|
\right].
\]
In particular, the opponent-source linear errors
cancel against the audit means, and their quadratic
remainders are covered by the $D_1$ terms.

Conditional on each replacement time and its history,
the corresponding simulated state is a Gaussian
autoregressive sum plus a uniformly bounded drift.
The same truncation estimate therefore gives
\[
\mathbb E\|y_t-\bar y_t\|
\le C\bigl[\eta+(2+\ell_t)^{-\gamma}\bigr].
\]
For the honest source $i$, it follows that
\begin{equation}
\label{eq:common-error-sum}
\mathbb E\sum_{t<N}E_{i,t}
\le CN\eta+C\sum_{t<N}(2+\ell_t)^{-\gamma}.
\end{equation}

\emph{Settlement and reset compensation.}
Suppose terminal outstanding balances
$C_{\rm bal}^j\in T$ satisfy the pathwise identity
\begin{equation}
\label{eq:common-settlement}
\sum_{t<N}(v_t^j-\widehat Z_t^j)+C_{\rm bal}^j=0
\qquad\text{for each }j.
\end{equation}
Let $J_j$ indicate whether source $j$ ever triggers
replacement, including a possible terminal trigger.
Choose
\[
H_N^g=C_g\sqrt{\log(2+N)},\qquad B_N=L_UH_N^g,
\]
with $C_g$ sufficiently large that, uniformly over
all strategy profiles,
\[
\mathbb P\left(\max_{j,t\le N}|h_{j,t}|>H_N^g\right)
\le C(2+N)^{-8}.
\]
Define the complete source settlement by
\[
C^j=C_{\rm bal}^j+B_NJ_je^j.
\]

Let $\widehat y_{t+1}$ denote the next proxy state
before resetting newly replaced coordinates.
As in Lemma~\ref{lem:source-security}, its conditional transition law is
the Gaussian kernel in the private Bellman equation.
Consequently,
\[
\begin{aligned}
\mathbb E\sum_{t<N}F_i(y_{i,t},x_{i,t})-u_{0,i}
={}&\mathbb E\sum_{t<N}K_{i,t}(y_t,x_t)\\
&+\mathbb E\sum_{t<N}
\left[
U_{i,t+1}(y_{t+1})
-U_{i,t+1}(\widehat y_{t+1})
\right].
\end{aligned}
\]

On the event $\max_{j,t\le N}|h_{j,t}|\le H_N^g$,
each coordinate reset changes any private continuation
value by at most $B_N$, by Lemma~\ref{lem:regularity}.
Separate simultaneous resets coordinatewise.
The credit $B_NJ_j$ from each opponent source
$j\ne i$ covers its possible continuation loss.
The honest source's own reset and corresponding
debit cost at most $nB_NJ_i$.

On the exceptional event, use
$|U_{i,t}|\le R(N-t)$ and at most one reset per source.
The remaining expected reset loss is $O(1)$.
Thus, writing
\[
\delta_{i,t}
=U_{i,t+1}(y_{t+1})
-U_{i,t+1}(\widehat y_{t+1}),
\]
we have
\[
\mathbb E\left[
\sum_{t<N}\delta_{i,t}
+B_N\sum_jJ_je_i^j
\right]
\ge-CB_N\mathbb P(J_i=1)-C.
\]

Summing \eqref{eq:common-audited-residual} and using
\eqref{eq:common-settlement} gives
\[
\mathbb E\left[
\sum_{t<N}K_{i,t}(y_t,x_t)
+\sum_jC_{{\rm bal},i}^j
\right]
\ge
-C\mathbb E\sum_{t<N}\|v_t^i\|^2
-\mathbb E\sum_{t<N}E_{i,t}.
\]
Finally, actual and proxy operating means coincide
while source $i$ is active and differ by at most
$2b$ thereafter. Actual income noise has conditional
mean zero. Combining these estimates yields the
common security inequality
\begin{equation}
\label{eq:common-source-security}
\begin{aligned}
\mathbb E\left[Y_i+\sum_jC_i^j\right]
\ge{}&u_{0,i}
-C\mathbb E\sum_{t<N}\|v_t^i\|^2\\
&-C\mathbb E\sum_{t<N}(1-I_{i,t})\\
&-CB_N\mathbb P(J_i=1)
-\mathbb E\sum_{t<N}E_{i,t}-C.
\end{aligned}
\end{equation}
All estimates for the honest source are uniform
over the opponents' strategies.

\noindent\textbf{\thedesignquestion(a): Reducing allocation costs through
risk-controlled terminal settlements.}
With $k$ dates left, an audit made today has only $k-1$ future
allocations through which to settle. A terminal charge gives the firm
another way to deliver the obligation. Dividing the audit entry by
$k+K-1$ spreads it as if there were $K$ additional operating dates.
The actual dates then carry smaller adjustments, and the balance
$Kv_N^j$ assigned to the extra dates is settled at the horizon.
This shifts the harmonic allocation cost to the scale
$\Lambda_N(K)=1+\log(1+N/K)$.

The remaining question is whose settlement risk the firm must
control. Equation~\eqref{eq:honest-settlement-moment} bounds the
settlement of a department that uses its honest security strategy.
Truthful reporting in the direct mechanism, however, reproduces a
selected equilibrium of the indirect mechanism. To control risk
under that equilibrium, the firm uses the charge
\[
    D_i=-\sum_j C_i^j+\frac{\|C^i\|^2}{K},
\]
where $C^j$ includes source $j$'s outstanding balance and its reset
compensation. The linear term settles the obligations between
departments. The quadratic fee costs an honest source only $O(1)$ in
expectation. When equilibrium payoffs are summed, the linear
settlements cancel and the fees remain.
Equation~\eqref{eq:equilibrium-loss-settlements} thus bounds both
operating loss and the size of settlements under the equilibrium
the firm implements. For the admissible $K$,
Lemma~\ref{lem:settlement-risk} obtains exact ex ante Bayesian IC
with operating loss $O(\Lambda_N(K))$ and charge variance
$O(K\Lambda_N(K))$.

\begin{lemma}[Operating loss and settlement risk]
\label{lem:settlement-risk}
Under (B) and (W1)--(W4), there exist constants
$C,C_0,N_0>0$ such that, for every $N\ge N_0$
and integer
\[
K_{\min}(N):=
\left\lceil C_0\sqrt{\log(2+N)}\right\rceil
\le K\le N,
\]
there is an indirect mechanism with finite messages
and finite public outcomes admitting a behavioral
Bayes--Nash equilibrium.

Every such equilibrium $\sigma$ satisfies
\[
L^\sigma\le C\Lambda_N(K),\qquad
\max_i\operatorname{Var}_\sigma(D_i)
\le CK\Lambda_N(K),
\]
where
\[
L^\sigma=\mathrm{OPT}_N^{\mathrm{FI}}
-\mathbb E_\sigma\sum_iY_i.
\]
Moreover, $|D_i|\le CK$ on every path.
Any selected equilibrium admits an exactly ex ante
Bayesian IC direct implementation preserving the
joint distribution of operating outcomes and charges.
\end{lemma}

\begin{proof}
\emph{Mechanism.}
Use the common source-account construction with
$\gamma=4$ and scale
\[
r_t=N-t+K,\qquad \ell_t=r_t.
\]
Initialize every account at zero and every source
as active. Clip the source audits at radius
$a_*(r_t-1)$ and update
\[
v_{t+1}^j
=v_t^j+\frac{\widehat Z_t^j}{r_t-1}.
\]
When an updated account exceeds $a_*$ in norm,
freeze its balance and replace the source from
the next operating date onward.
The crossing increment has norm at most $a_*$,
so every account remains in the radius-$2a_*$
realization ball.

The final date is also audited, with update
denominator $K$. Record any terminal trigger.

For each source define
\[
C^j=Kv_N^j+B_NJ_je^j,
\qquad
D_i=-\sum_jC_i^j+\frac{\|C^i\|^2}{K}.
\]
Choose $C_0$ sufficiently large that $K\ge B_N$
throughout the stated range.
All rules are measurable, and the local allocation
rule guarantees feasibility on every path.
Only the finite implemented allocations and activity
indicators are publicly disclosed.

\emph{Honest-account estimates.}
Fix a source $i$ using its truncated and rounded
truthful strategy $q_i$ against arbitrary opponents.

Write
\[
\widehat Z_t^i=d_t+\mu_t,\qquad
\mu_t=\mathbb E[\widehat Z_t^i\mid\mathcal F_t].
\]
By \eqref{eq:common-audit-moments}, the martingale
differences $d_t$ have uniformly bounded second
moments, and
\[
\|\mu_t\|_{L^2}\le C(r_t+2)^{-2}.
\]
Orthogonality and the $L^2$ triangle inequality give,
for $0\le t\le N$,
\[
\begin{aligned}
\|v_t^i\|_{L^2}
&\le
C\left(\sum_{q=r_t}^{N+K-1}q^{-2}\right)^{1/2}
+C\sum_{q=r_t}^{N+K-1}q^{-3}\\
&\le Cr_t^{-1/2}.
\end{aligned}
\]
In particular,
\[
\mathbb E\|v_t^i\|^2\le\frac{C}{N-t+K},
\qquad
\mathbb E\|v_N^i\|^2\le\frac CK.
\]

Since a frozen account retains norm greater than
$a_*$, Markov's inequality gives
\[
\mathbb P(J_i=1)\le C/K,\qquad
\mathbb P(I_{i,t}=0)\le C/(N-t+K).
\]
Summing,
\[
\mathbb E\sum_{t<N}
\left[\|v_t^i\|^2+(1-I_{i,t})\right]
\le C\log(1+N/K).
\]
The terminal settlement therefore satisfies
\begin{equation}
\label{eq:honest-settlement-moment}
\mathbb E\|C^i\|^2
\le C\left(K+\frac{B_N^2}{K}\right)
\le CK,
\end{equation}
uniformly over opponents.

Without any honest-reporting restriction, feasibility
and $B_N\le K$ also give the deterministic bound
\begin{equation}
\label{eq:pathwise-settlement-bound}
\|C^j\|\le2a_*K+B_N\|e^j\|\le CK.
\end{equation}

\emph{Individual security.}
The outstanding-balance recursion is
\[
(r_t-1)v_{t+1}^j
=r_tv_t^j-v_t^j+\widehat Z_t^j.
\]
Summing yields
\[
\sum_{t<N}(v_t^j-\widehat Z_t^j)+Kv_N^j=0.
\]
Thus \eqref{eq:common-settlement} holds with
$C_{\rm bal}^j=Kv_N^j$.

Moreover,
\[
\sum_{t<N}(r_t+2)^{-4}\le C,\qquad
N\eta\le C,
\]
so \eqref{eq:common-error-sum} gives
$\mathbb E\sum_tE_{i,t}\le C$.
The reset term satisfies
$B_N\mathbb P(J_i=1)\le C$.

Applying \eqref{eq:common-source-security} and the
honest-account estimates therefore yields
\[
\inf_{\sigma_{-i}}
\mathbb E_{(q_i,\sigma_{-i})}
\left[Y_i+\sum_jC_i^j\right]
\ge u_{0,i}-C\Lambda_N(K).
\]
By \eqref{eq:honest-settlement-moment}, the expected
own-source fee $\|C^i\|^2/K$ is uniformly bounded.
Consequently,
\begin{equation}
\label{eq:settlement-individual-security}
\inf_{\sigma_{-i}}
\mathbb E_{(q_i,\sigma_{-i})}\Pi_i
\ge u_{0,i}-C\Lambda_N(K).
\end{equation}

\emph{Equilibrium loss and risk.}
At any behavioral Bayes--Nash equilibrium $\sigma$,
the best-response property and
\eqref{eq:settlement-individual-security} give
\[
\mathbb E_\sigma\Pi_i
\ge u_{0,i}-C\Lambda_N(K).
\]
Since every $C^j$ belongs to $T$, the source
settlements cancel upon summation:
\[
\sum_i\Pi_i
=\sum_iY_i-\frac1K\sum_i\|C^i\|^2.
\]
Using $\sum_i u_{0,i}=\mathrm{OPT}_N^{\mathrm{FI}}$,
we obtain
\begin{equation}
\label{eq:equilibrium-loss-settlements}
L^\sigma+\frac1K
\sum_i\mathbb E_\sigma\|C^i\|^2
\le C\Lambda_N(K).
\end{equation}
Because every strategy profile induces a feasible
causal allocation, $L^\sigma\ge0$.
In particular,
\[
L^\sigma\le C\Lambda_N(K),\qquad
\sum_i\mathbb E_\sigma\|C^i\|^2
\le CK\Lambda_N(K).
\]

By \eqref{eq:pathwise-settlement-bound},
\[
\frac{\|C^i\|^4}{K^2}\le C\|C^i\|^2.
\]
Hence the complete charge, including its source fee,
satisfies
\[
\begin{aligned}
D_i^2
&\le 2n\sum_j(C_i^j)^2
+\frac{2\|C^i\|^4}{K^2}\\
&\le C\sum_j\|C^j\|^2.
\end{aligned}
\]
Taking equilibrium expectations and applying
\eqref{eq:equilibrium-loss-settlements} gives
\[
\max_i\operatorname{Var}_\sigma(D_i)
\le CK\Lambda_N(K).
\]
The same deterministic settlement bound also gives
$|D_i|\le CK$ on every path.

\emph{Existence and direct implementation.}
For fixed $N,K$, the indirect mechanism has finite
message and public-outcome sets and bounded measurable
terminal charges.

The realization-plan proof of Lemma~\ref{lem:direct-implementation} extends
unchanged to these charges: its feasible compact
convex strategy sets are independent of payoffs,
and replacing each operating-income kernel by the
corresponding net-payoff kernel preserves integrability,
joint weak-star continuity, and affinity in each
player's own plan.
The Fan--Glicksberg theorem therefore supplies a
behavioral Bayes--Nash equilibrium.

The direct simulation in Lemma~\ref{lem:direct-implementation} likewise preserves
the joint law of operating outcomes and terminal
charges, since the latter are measurable functions
of the simulated mechanism record.
Every adaptive direct deviation is reproducible
by an admissible indirect deviation.
Thus any selected equilibrium has an exactly ex ante
Bayesian IC direct implementation, with the stated
truthful operating loss and charge variance.
\end{proof}

\noindent\textbf{\thedesignquestion(b): Reducing allocation costs through
bounded omitted settlements.}
Suppose the firm must set every charge to zero. How much could a
department gain by steering the mechanism toward a history on which
it would otherwise owe a large settlement? The equilibrium variance
bound in Lemma~\ref{lem:settlement-risk} does not answer this
question. Its pathwise bound on the charge is of order $K$. To use $K$ on
the scale of the squared manipulation budget $e^2$, we need the
amount omitted on every history to be of order $\sqrt K$.

Lemma~\ref{lem:zero-charge-family} groups dates into successively
shorter blocks. A long block settles its full audit balance through
the next block's allocations. A short nonterminal block of length
$m<K$ retains the projection $A_m^j=\Pi_{2b_m}(Q_m^j)$ of its
balance $Q_m^j$ onto the ball of radius $2b_m$ in $\mathcal T$,
where $b_m=(Km)^{1/4}$. It settles only the excess. As the block lengths decrease geometrically, these caps
sum to $O(\sqrt K)$, while settling the excess costs an honest source
only $O(1)$ in expectation across all short blocks. Including the
final balance and reset compensation,
\eqref{eq:bounded-auxiliary-settlements} gives
\[
    |D_i^{\mathrm{aux}}|\leq C\sqrt K
    \qquad\text{on every history.}
\]

The auxiliary deductions are accounting entries used to compare
payoffs. They sum to zero, and the firm never collects them. If one
department deviates, the others retain their guarantees
in~\eqref{eq:auxiliary-individual-security}. Since total expected
operating income is bounded by the full-information optimum, those
guarantees leave the deviator at most $O(\Lambda_N(K))$ in additional
expected payoff when the auxiliary entries are included. Omitting
the entries changes the comparison between deviation and truth by at
most $2C\sqrt K$. This explains both terms in the manipulation bound
of Lemma~\ref{lem:zero-charge-family} and why $K$ can be chosen on
the scale of $e^2$ once the budget also covers the logarithmic term.

\begin{lemma}[Zero-charge family]
\label{lem:zero-charge-family}
Under (B) and (W1)--(W4), there exist constants
$C,C_0,N_0>0$ such that, for every $N\ge N_0$
and integer
\[
\left\lceil C_0\log(2+N)\right\rceil
\le K\le N,
\]
there is a direct mechanism $M_{N,K}^{0}$ satisfying
\[
D_i\equiv0,\qquad
L(M_{N,K}^{0})\le C\Lambda_N(K),
\]
and
\[
\varepsilon(M_{N,K}^{0})
\le C\Lambda_N(K)+C\sqrt K.
\]
All constants are uniform over the stated range.
\end{lemma}

\begin{proof}
\emph{Mechanism and pathwise feasibility.}
Partition the horizon into geometrically decreasing
blocks by repeatedly taking the first $\lceil s/2\rceil$
dates from the $s$ remaining dates.
Adjacent block lengths $m,m'$ satisfy
\[
m/3\le m'\le m,
\]
and each dyadic scale contains a bounded number
of blocks.

For every block, including the last, define
\[
b_m=
\begin{cases}
0,&m\ge K,\\
(Km)^{1/4},&m<K,
\end{cases}
\qquad
s_m=r_*m+b_m.
\]
Choose $r_*>0$ sufficiently small that the local
allocation rule in Lemma~\ref{lem:source-cost} is feasible whenever
$\|v_t^j\|\le6r_*$ for every source.

Use the common audit construction with a fixed
$\gamma\ge10$, scale $\ell_t=m+K$ within a block
of length $m$, and clipping radius $\chi_t=s_m$.
Real-valued direct reports are truncated and rounded
before entering the allocation and audit rules.

Every source starts each block with partial sum zero.
Add its clipped audits until the partial sum first
exceeds $s_m$ in norm, at which point the source is
permanently stopped from the next date onward.
Retain the crossing increment and set all subsequent
increments to zero.
Let $Q_m^j$ denote the final partial sum.
Since both the pre-crossing partial sum and the
crossing increment have norm at most $s_m$,
\[
\|Q_m^j\|\le2s_m
\]
on every path.

For each nonterminal block, retain
\[
A_m^j=\Pi_{2b_m}(Q_m^j)
\]
and use the constant daily credit
\[
v_{\rm next}^j=\frac{Q_m^j-A_m^j}{m'}
\]
throughout its successor.
The first block has zero credits.
Since
\[
\|Q_m^j-A_m^j\|
=(\|Q_m^j\|-2b_m)_+
\le2r_*m,
\]
we have $\|v_{\rm next}^j\|\le6r_*$.
Thus all allocations are feasible on every path.
Stopping does not cancel already generated credits.

The final one-date block also performs its audit.
No financial charge is actually imposed.

\emph{Honest-source maximal moments.}
Fix a truthful source $i$ with arbitrary opponents.
The clipping radius satisfies
\[
s_m\ge c(m+K)^{1/4}:
\]
for $m\ge K$ this follows from $s_m=r_*m$,
and for $m<K$ from $s_m\ge(Km)^{1/4}$.
Hence the common clipping and moment estimates apply.

Within a block, write
\[
\widehat Z_t^i=d_t+\mu_t,\qquad
\mu_t=\mathbb E[\widehat Z_t^i\mid\mathcal F_t].
\]
By \eqref{eq:common-audit-moments},
\[
\mathbb E\|d_t\|^4\le C,\qquad
\|\mu_t\|_{L^4}\le C(m+K)^{-\gamma}.
\]
The fourth-moment maximal martingale inequality
and Cauchy--Schwarz give
\[
\begin{aligned}
\mathbb E\max_{\ell\le m}
\left\|\sum_{t=1}^{\ell}d_t\right\|^4
&\le C\mathbb E
\left(\sum_{t=1}^m\|d_t\|^2\right)^2\\
&\le Cm\sum_{t=1}^m\mathbb E\|d_t\|^4\\
&\le Cm^2,
\end{aligned}
\]
where the indices are local to the block.
The predictable means satisfy
\[
\left\|
\max_{\ell\le m}
\left\|\sum_{t=1}^{\ell}\mu_t\right\|
\right\|_{L^4}
\le Cm(m+K)^{-\gamma}.
\]
Consequently,
\begin{equation}
\label{eq:block-maximal-moment}
\mathbb E\max_{\ell\le m}
\left\|\sum_{t=1}^{\ell}\widehat Z_t^i\right\|^4
\le Cm^2,\qquad
\mathbb E\|Q_m^i\|^2\le Cm.
\end{equation}

\emph{False stopping and allocation costs.}
By \eqref{eq:block-maximal-moment},
\[
\mathbb P(i\text{ stops in block }m)
\le\frac{Cm^2}{s_m^4}
\le
\begin{cases}
Cm^{-2},&m\ge K,\\
C\min\{m^{-2},m/K\},&m<K.
\end{cases}
\]
For the short blocks, split the geometric sums at
$m=K^{1/3}$. This gives
\[
\sum_{m<K}\min\{m^{-2},m/K\}\le CK^{-2/3},
\]
and
\[
\sum_{m<K}m\min\{m^{-2},m/K\}\le CK^{-1/3}.
\]
The corresponding long-block sums are $O(K^{-2})$
and $O(K^{-1})$, respectively.

Since at most $2m$ operating dates remain when a
source stops in a block of length $m$, we obtain
\begin{equation}
\label{eq:block-false-stopping}
\mathbb P(J_i=1)\le CK^{-2/3},\qquad
\mathbb E\sum_{t<N}(1-I_{i,t})\le CK^{-1/3}.
\end{equation}

For a long nonterminal block, $b_m=0$, so
\[
m'\mathbb E\|v_{\rm next}^i\|^2
=\frac{\mathbb E\|Q_m^i\|^2}{m'}
\le C.
\]
For a short nonterminal block, using
\eqref{eq:block-maximal-moment},
\[
\begin{aligned}
m'\mathbb E\|v_{\rm next}^i\|^2
&\le\frac Cm
\mathbb E(\|Q_m^i\|-2b_m)_+^2\\
&\le\frac{C\mathbb E\|Q_m^i\|^4}{mb_m^2}\\
&\le C\sqrt{m/K}.
\end{aligned}
\]
The short-block contributions have bounded geometric
sum, and there are at most $C\Lambda_N(K)$ long
blocks. Hence
\begin{equation}
\label{eq:block-account-cost}
\mathbb E\sum_{t<N}\|v_t^i\|^2
\le C\Lambda_N(K).
\end{equation}

\emph{Auxiliary settlements.}
For each nonterminal block,
\[
Q_m^j=m'v_{\rm next}^j+A_m^j.
\]
Since the first-block credits are zero, summing over
blocks gives the pathwise identity
\[
\sum_{t<N}(v_t^j-\widehat Z_t^j)
+\sum_{m\ {\rm nonterminal}}A_m^j
+Q_{\rm last}^j=0.
\]
Thus \eqref{eq:common-settlement} holds with
\[
C_{\rm bal}^j
=\sum_{m\ {\rm nonterminal}}A_m^j+Q_{\rm last}^j.
\]
Define the complete auxiliary source settlements
and deductions by
\[
C^j=C_{\rm bal}^j+B_NJ_je^j,\qquad
D_i^{\rm aux}=-\sum_jC_i^j.
\]
Each source settlement belongs to $T$, so
$\sum_iD_i^{\rm aux}=0$ pathwise.

Only short blocks have nonzero retained amounts.
The geometric block lengths give
\[
\sum_{m<K}\|A_m^j\|
\le2\sum_{m<K}(Km)^{1/4}
\le C\sqrt K.
\]
Moreover,
\[
\|Q_{\rm last}^j\|\le2r_*+2K^{1/4}.
\]
Since $K\ge C_0\log(2+N)$ also implies
$B_N\le C\sqrt K$, we obtain the deterministic
settlement bounds
\begin{equation}
\label{eq:bounded-auxiliary-settlements}
\|C^j\|\le C\sqrt K,\qquad
|D_i^{\rm aux}|\le C\sqrt K.
\end{equation}

\emph{Uniform individual security.}
The geometric block lengths imply
\[
\sum_{t<N}(2+\ell_t)^{-\gamma}
=\sum_m m(2+m+K)^{-\gamma}
\le CK^{1-\gamma}.
\]
Indeed, long blocks contribute a geometric sum of
$m^{1-\gamma}$, while the total length of short
blocks is $O(K)$.

Together with $N\eta\le C$,
\eqref{eq:common-error-sum} gives
$\mathbb E\sum_tE_{i,t}\le C$.
Furthermore, by \eqref{eq:block-false-stopping},
\[
B_N\mathbb P(J_i=1)
\le C\sqrt{\log(2+N)}K^{-2/3}
\le C.
\]
Applying \eqref{eq:common-source-security},
\eqref{eq:block-false-stopping}, and
\eqref{eq:block-account-cost}, we obtain
\begin{equation}
\label{eq:auxiliary-individual-security}
\inf_{\alpha_{-i}}
\mathbb E_{({\rm tr}_i,\alpha_{-i})}
[Y_i-D_i^{\rm aux}]
\ge u_{0,i}-C\Lambda_N(K).
\end{equation}
The guarantee is uniform over all adaptive
opponents' strategies.

\emph{Operating loss and manipulation.}
Under truth, summing
\eqref{eq:auxiliary-individual-security} and using
the zero-sum auxiliary deductions gives
\[
\mathbb E_{\rm tr}\sum_iY_i
\ge\mathrm{OPT}_N^{\mathrm{FI}}-C\Lambda_N(K).
\]
Thus the actual zero-charge mechanism has
$L\le C\Lambda_N(K)$.

Now fix any unilateral deviation by department $i$.
All other departments retain their guarantees in
\eqref{eq:auxiliary-individual-security}.
Since the induced allocation is feasible and causal,
and the auxiliary deductions sum to zero,
\[
\mathbb E_{\rm dev}\sum_j
(Y_j-D_j^{\rm aux})
\le\mathrm{OPT}_N^{\mathrm{FI}}.
\]
Subtracting the other departments' guarantees gives
\[
\mathbb E_{\rm dev}[Y_i-D_i^{\rm aux}]
\le u_{0,i}+C\Lambda_N(K).
\]
Under truth, the same quantity has expectation at
least $u_{0,i}-C\Lambda_N(K)$.
Consequently, using
\eqref{eq:bounded-auxiliary-settlements},
\[
\begin{aligned}
\mathbb E_{\rm dev}Y_i-\mathbb E_{\rm tr}Y_i
&\le C\Lambda_N(K)
+\mathbb E_{\rm dev}D_i^{\rm aux}
-\mathbb E_{\rm tr}D_i^{\rm aux}\\
&\le C\Lambda_N(K)+C\sqrt K.
\end{aligned}
\]
Taking the supremum over unilateral deviations
and the maximum over departments proves the
manipulation bound.

The auxiliary deductions are never executed.
Thus the actual mechanism has $D_i\equiv0$
on every path, completing the proof.
\end{proof}

\noindent\textbf{Summary of the upper-bound constructions.}
The three mechanisms developed in this part share
the same source-specific allocation and statistical
payoff-correction principles.
Their differences concern how the resulting payoff
obligations are settled over time.

At zero budgets, all recorded obligations are
fulfilled through future allocations, yielding
\[
    L=O(H_N),
    \qquad
    V=\varepsilon=0.
\]

With a positive charge-risk budget, the mechanism
reduces allocation adjustments by introducing
terminal financial settlements, obtaining
\[
    L\leq C\Lambda_N(K),
    \qquad
    V\leq CK\Lambda_N(K),
    \qquad
    \varepsilon=0.
\]

With a positive manipulation budget, the mechanism
instead uses geometric settlement blocks and
bounded auxiliary settlements that are never
executed, obtaining
\[
    L\leq C\Lambda_N(K),
    \qquad
    V=0,
    \qquad
    \varepsilon
    \leq C_1\Lambda_N(K)+C_2\sqrt K.
\]

Appropriate choices of $K$, together with the
zero-budget construction for small budgets, give
the two boundary upper bounds
\[
    L_N(V,0)
    \leq
    C\log\left(1+\frac{N}{1+V}\right)
\]
and
\[
    L_N(0,e)
    \leq
    C\log\left(1+\frac{N}{1+e^2}\right)
\]
over their respective budget ranges.

For the joint frontier, it is sufficient to use
the boundary construction corresponding to the
larger of $V$ and $e^2$, since
\[
    \max\{V,e^2\}
    \leq V+e^2
    \leq 2\max\{V,e^2\}.
\]
This yields the joint upper bound
\[
    L_N(V,e)
    \leq
    C\log\left(
        1+\frac{N}{1+V+e^2}
    \right)
\]
in the stated low-total-budget region, matching
the lower bound established in \ref{part:lower-bounds}.

\clearpage
\subsection{Performance across equilibria}\label{part:profiles}

We prove Proposition~\ref{prop:profile-frontier} by simulation.
For Theorem~\ref{thm:equilibrium-extremes} we combine the finite
games of Lemma~\ref{lem:zero-charge-family} and preserve every
department's option to play its own strategy.

\subsubsection{Simulating a given strategy profile}
\label{app:profile-simulation}

\begin{proof}[Proof of Proposition~\ref{prop:profile-frontier}]
Fix $M$ and an admissible profile $s$ as in Section~\ref{sec:model}.
Strategies specify behavior even at histories reached only under
deviations. We use the same payoff and integrability requirements
throughout.

\emph{Running the strategies inside the mechanism.}
Write $p_{<t}$ for the public history before the date-$t$ reports,
including past allocations and disclosed modes. Let $b_{i,t}$ denote
a message to $M$. With $\zeta_i$ an independent private random seed,
the original strategy can be written as
\[
 b_{i,t}=s_{i,t}\big(h_{i,0:t},R_{i,<t},b_{i,<t},p_{<t},\zeta_i\big).
\]
A seed may contain a sequence of independent uniforms for sampling
behavioral rules. Retaining the seed also allows private randomization
to persist across dates.

Define a direct mechanism $M[s]$. Headquarters draws independent copies
of the seeds, independently of the physical innovations, initial states
and original mechanism randomization. On receiving real-valued reports
$a_t$, it generates
\[
 b_{i,t}=s_{i,t}\big(a_{i,0:t},R_{i,<t},b_{i,<t},p_{<t},\zeta_i\big)
\]
for each department. It sends only $b_t$ to the original rules of $M$,
implements the resulting allocations, disclosures and charges, and
keeps the simulated seeds and message histories private. The profits
in the simulation are the verified profits actually realized under the
implemented allocation, including zero profit at zero traffic. In
particular the simulation uses no counterfactual profit observations.

Couple the initial states, physical innovations and all seeds in
$(M,s)$ and $(M[s],\mathrm{tr})$. At the first date the inputs to each
strategy agree. Equality of messages gives the same allocation, hence
the same actual profits and next states. Induction gives the same
states, allocations, public outcomes, profits and terminal charges on
both paths. Consequently
\[
 L(M[s])=L^s(M),\qquad V(M[s])=V^s(M).
\]

\emph{Replaying deviations.}
Given a direct deviation $\alpha_i$, department $i$ in the original
game can maintain two message histories. With an additional independent
seed $\xi'_i$, it computes
\[
 \begin{aligned}
 a_{i,t}&=\alpha_{i,t}\big(h_{i,0:t},R_{i,<t},a_{i,<t},p_{<t},\xi'_i\big),\\
 b_{i,t}&=s_{i,t}\big(a_{i,0:t},R_{i,<t},b_{i,<t},p_{<t},\zeta_i\big)
 \end{aligned}
\]
and sends $b_{i,t}$ to $M$. Call this strategy $\beta_i$. The first
line has no access to the simulated messages or seed. The second
uses the fictitious state reports, even when they disagree with the
observed states. Couple the private copy of $\zeta_i$ with the
simulator's seed for $i$. Induction now follows the histories generated
by the deviation itself. The other departments run $s_{-i}$ on these
histories in the original game, exactly as their simulators do under
truthful reporting in the direct game. Thus
\[
 \mathbb E_{M[s],(\alpha_i,\mathrm{tr}_{-i})}\Pi_i
 =\mathbb E_{M,(\beta_i,s_{-i})}\Pi_i,\qquad
 \varepsilon(M[s])\le e^s(M).
\]
Replaying all departments at once also preserves well-defined payoffs.
The inequality can be strict. If $s_i$ always sends a fixed message,
no direct deviation can induce another message.

\emph{Taking infima.}
Each feasible pair $(M,s)$ therefore gives a direct mechanism with the
same loss and risk and weakly smaller gain from deviation. Conversely,
pairing any direct mechanism with $\mathrm{tr}$ preserves all three
quantities. These comparisons prove both equalities, without any
equilibrium existence or attainment assumption. Under (W1)--(W3),
Lemma~\ref{lem:harmonic-lower-bound} applied to $M[s]$ and monotonicity
of $f_N$ give
\[
 L^s(M)\ge c f_N\big(V(M[s])+\varepsilon(M[s])^2\big)-C
 \ge c f_N\big(V^s(M)+(e^s(M))^2\big)-C .
\]
For infinite gain or risk the bound holds with $f_N(+\infty)=0$.
\end{proof}

\subsubsection{Lower bounds for both equilibrium criteria}
\label{app:profile-lower}

Assume (W1)--(W4) for the rest of this part. Fix $M\in\mathcal C_N$.

\paragraph{A lower bound for each approximate equilibrium.}
Take $s\in\mathcal S_M(e)$ with $e\le A_0\sqrt N$. The simulation
has zero charges and $\varepsilon(M[s])\le e$. By
Lemma~\ref{lem:harmonic-lower-bound}, $L^s(M)\ge c f_N(e^2)-C$.
For sufficiently large $N$, Lemma~\ref{lem:full-horizon-lower-bound}
also gives $L^s(M)\ge\ell_{A_0}>0$. Use the first bound when
$f_N(e^2)\ge 2C/c$ and the second otherwise. This proves
$\underline L_M(e)\ge c_{A_0} f_N(e^2)$ throughout the stated range.
In particular truthful play costs at least $c'H_N$ for large $N$.
For the finitely many shorter horizons the same conclusion, with a
smaller constant, follows from Lemma~\ref{lem:terminal-deviation} at
$V=\varepsilon=0$. Truth belongs to every $\mathcal S_M(e)$, so
$\overline L_M(e)\ge c'H_N$ for all $e$.

\paragraph{The cost of losing one department's current report.}
Fix a department $i$. Suppose it sends the same constant at every
date while its rivals report truthfully. We show that this profile
incurs loss at least $c_*N$ uniformly in the mechanism and horizon.
Lemma~\ref{lem:public-gap} supplies the argument with two changes.

First, let $\mathcal H_t$ contain the independent mechanism seeds,
the full history through allocation at $t-1$ (including past true
states), and the profits realized at $t-1$. Conditional on
$\mathcal H_t$ the coordinates of $h_t$ are independent Gaussians
with mean vector $\mu_t$ and variances
\[
 \frac{\tau_h^2\sigma^2}{\sigma^2+\tau_r^2 x_{j,t-1}}
 \ \ge\ \frac{\tau_h^2\sigma^2}{\sigma^2+\tau_r^2}>0.
\]
At $t=0$ reveal only the independent seeds and use the initial
variance $\tau_0^2$. All variances are uniformly bounded above as
well. Uniform state second moments and conditional Jensen give a fixed
$R_*$ with $\Pr(\|\mu_t\|\le R_*)\ge 1/2$. Revealing $h_{-i,t}$
now determines $x_t$ without changing the conditional law of $h_{i,t}$.

Second, choose two fixed-radius cubes centered at $m\mathbf1$
and $m\mathbf1-2m\mathbf e_i$, where $\mathbf e_i$ is the $i$th
coordinate vector. Their projections onto the other coordinates
coincide. The limiting productivity vectors are $z^+=b\mathbf1$
and $z^-=b\mathbf1-2b\mathbf e_i$. By (W2) both static optimizers
are interior. They are distinct since $P(z^+-z^-)=2bP\mathbf e_i\ne0$
and the projected first-order conditions give $Pc'(S(z))=Pz$.
Static strong concavity and the uniform continuation bound
\eqref{eq:saturation-oscillation} now give, for sufficiently large
fixed $m$, a positive lower bound on the Bellman loss of each
allocation throughout at least one of the two cubes.

On $\{\|\mu_t\|\le R_*\}$, the common projection has conditional
probability bounded below. Given any $h_{-i,t}$ in that projection,
the allocation is fixed. The remaining coordinate has probability
bounded below of falling in the interval on the costly side for that
allocation. Both bounds follow from the compact mean and variance
ranges and the fixed intervals. Thus each date incurs a uniformly
positive expected Bellman loss. Sum using
Lemma~\ref{lem:bellman-identities}.

\paragraph{A private randomization at the outset.}
Let $B_F=\max_j\sup_{h,\,x\in[0,1]}|F_j(h,x)|$. Each department's
expected operating profit under any profile lies in $[-B_FN,B_FN]$
because allocations precede the mean-zero profit innovations.
Let $i$ draw an independent private coin at the outset. With
probability $p=\min\{1,e/(2B_FN)\}$ it always sends the constant
message, and otherwise reports truthfully. All rivals remain truthful.

For any rival and any fixed adaptive deviation, its gain conditional
on the truthful branch is nonpositive by exact IC. On the constant
branch the gain is at most $2B_FN$. Conditioning on the coin simply
fixes the strategy of $i$, and the deviation may still react to the
resulting public history. For $i$ itself, the opponents remain
truthful, so its best attainable payoff is its truthful payoff. Its
loss relative to that payoff under the mixture is at most $2B_FNp$.
The mixture is therefore an $e$-BNE. Its expected operating loss is
at least $pc_*N$ by nonnegativity of truthful loss. Taking the larger
of this bound and $c'H_N$ proves
\[
 \overline L_M(e)\ge c''\big(H_N+\min\{e,N\}\big).
\]

\subsubsection{A default rule that any department can enforce}
\label{app:profile-default}

For sufficiently large $N$, set $K_0=\lceil C_0\log(2+N)\rceil$
with $C_0$ from Lemma~\ref{lem:zero-charge-family}. For each integer
$K_0\le k\le N$ let $G_k$ be the game on the effective report grids
of that lemma. Write $q_i^k$ for the strategy that sends the prescribed
truncation and rounding of the true state while active, with an arbitrary
legal message when its report is ignored. The report and allocation grids and the public modes are finite,
even though profits and accounts are continuous. Put
\[
 \Lambda_k=1+\log(1+N/k),\qquad r_k=\Lambda_k+\sqrt k,\qquad
 Y_i=\sum_{t<N}R_{i,t},\qquad u_{0,i}=\mathbb E U_{i,0}(h_0).
\]
The loss bound of Lemma~\ref{lem:zero-charge-family} and
\eqref{eq:bounded-auxiliary-settlements}--\eqref{eq:auxiliary-individual-security}
give
\[
 L^{q^k}(G_k)\le C\Lambda_k,\qquad
 \inf_{\alpha_{-i}}\mathbb E_{G_k,(q_i^k,\alpha_{-i})}Y_i
 \ge u_{0,i}-Cr_k.
\]
In particular $r_{K_0}=O(H_N)$. No branch charges any department.

\paragraph{Combining the games.}
In one simultaneous sealed message at date zero, each department
submits a first message for $G_{K_0}$ and either selects the default
or proposes an integer $K>K_0$ from the menu. A proposal also includes
a first message for $G_K$. Only if every department proposes the same
$K$ does headquarters run $G_K$. In every other case it runs $G_{K_0}$.
It uses the submitted messages for the selected game to allocate the
first day's traffic. It discloses the selected index and the game's
usual public outcomes. Unused messages and the reason for selecting
the default are kept private and have no effect on subsequent play.
From the next date on, play continues in the selected game. Denote
the resulting finite-message game by $G$.

\paragraph{An exact equilibrium and a uniform guarantee.}
Choose an exact equilibrium of $G_{K_0}$, which exists by
Lemma~\ref{lem:direct-implementation}. All departments select the
default and play this equilibrium. Since $n\ge2$, a single deviator
cannot activate any other game. The deviator's unused proposal and
messages can be generated and stored privately in $G_{K_0}$, so the
profile is an exact equilibrium of $G$.

Against any rivals, department $i$ can also insist on the default
and play $q_i^{K_0}$ from the outset. The rivals' strategies in this
case can be executed in $G_{K_0}$ by keeping their unused submissions
as private memory. Thus for every profile $s$ of $G$,
\[
 \mathbb E_{G,s}Y_i\ge u_{0,i}-Cr_{K_0}-e_i^s(G),\qquad
 L^s(G)\le C'H_N+\sum_i e_i^s(G).
\]
Together with $L^s(G)\le2nB_FN$ this proves the worst-case upper
bound for every $e$.

\subsubsection{Unanimous choice after observing private states}
\label{app:profile-choice}

For $K>K_0$ consider the profile $s^K$ in which all departments
propose $K$. They submit the initial messages of $q_i^K$ and
$q_i^{K_0}$ for the respective branches, then follow the strategy
for the selected branch. Assign legal actions at all other histories.
This gives $L^{s^K}(G)\le C\Lambda_K$. A deviator can condition its
choice between $K$ and the default on its first private observation.
We need a bound that accounts for this selection.

\paragraph{An income guarantee on an initial event.}
Fix a game $G_k$ on the full probability space, with $j$ using $q_j^k$
and arbitrary opponent strategies. Let $B$ be any event determined by
the initial states and the departments' independent private seeds.
We claim that
\begin{equation}\label{eq:profile-weighted}
 \mathbb E\!\left[\mathbf1_B\big(Y_j-U_{j,0}(h_0)\big)\right]
 \ge -C\Lambda_k-C\sqrt k\,\Pr(B).
\end{equation}
The benchmark here is random because the event can select particular
initial states.

To see this, include the initial states and private seeds in the
analyst's information throughout. The fresh physical innovations
and the independent innovations generating replacement states retain
their conditional laws. Multiply the conditional audit inequality
\eqref{eq:common-audited-residual} by $\mathbf1_B$ before taking
expectations. The same indicator can be inserted in the proxy
Bellman identity and in the zero-mean profit innovations. Telescoping
now leaves the initial term $\mathbb E[\mathbf1_B U_{j,0}(h_0)]$.
The settlement identity \eqref{eq:common-settlement} still cancels the
account entries path by path.

In \eqref{eq:common-source-security}, bound the costs of the account,
inactive dates, replacements and audit errors by the same nonnegative
terms as in its proof. In particular, on the event of bounded states
the replacement credits cover the other sources' reset costs, and the
absolute error on its complement has the same integrable upper bound.
Dropping $\mathbf1_B$ from these nonnegative error bounds allows us
to use the original unconditional estimates
\eqref{eq:common-error-sum}, \eqref{eq:block-false-stopping}
and \eqref{eq:block-account-cost}. Their total is $O(\Lambda_k)$,
including $B_N\Pr(J_j=1)=O(1)$. This proves
\[
 \mathbb E\!\left[\mathbf1_B
 (Y_j-D_j^{\rm aux}-U_{j,0}(h_0))\right]\ge-C\Lambda_k .
\]
Only the last step, removing the auxiliary charge via the pathwise
bound \eqref{eq:bounded-auxiliary-settlements}, incurs
$C\sqrt k\,\Pr(B)$. This proves \eqref{eq:profile-weighted}
without dividing by the probability of the event.

\paragraph{A deviation can reach only two branches.}
Fix a deviating department $i$. Let $A$ be the event that it proposes
$K$ so that unanimity holds. Otherwise the default is selected.
The event $A$ depends only on $i$'s initial state and private seed.
For each pair $(B,k)=(A,K),(A^c,K_0)$ extend the deviator's play to a
strategy in $G_k$ on the full probability space. Generate the original
submission locally, fill in a legal first message if the one for $k$
is absent, and continue with the deviator's rule given the announcement
of $k$. On $B$ the resulting path coincides with the actual deviating
path. The other departments use $q_j^k$ throughout this extended game.

Weighting the social Bellman identity of
Lemma~\ref{lem:bellman-identities} by $\mathbf1_B$ gives
$\mathbb E[\mathbf1_B\sum_jY_j]\le
\mathbb E[\mathbf1_B W_0^{\mathrm{FI}}(h_0)]$.
Subtract \eqref{eq:profile-weighted} for each $j\ne i$ and use
$\sum_jU_{j,0}(h_0)=W_0^{\mathrm{FI}}(h_0)$ to obtain
\[
 \mathbb E[\mathbf1_B Y_i^{\rm dev}]
 \le \mathbb E[\mathbf1_B U_{i,0}(h_0)]+Cr_k .
\]
The two initial terms add to $u_{0,i}$. At $s^K$, department $i$
earns at least $u_{0,i}-Cr_K$. Thus, uniformly in the menu size,
\[
 e^{s^K}(G)\le C_*\big(H_N+\Lambda_K+\sqrt K\big).
\]

\paragraph{Selecting a profile for each tolerance.}
Fix $A_0>0$. If $e\le D H_N$, the default exact equilibrium has
loss $O(H_N)=O(f_N(e^2))$ for all sufficiently large $N$.
For $D H_N<e\le A_0\sqrt N$ use $K=\lfloor\delta e^2\rfloor$.
First choose $\delta>0$ with $\delta A_0^2\le1$ and
$C_*\sqrt\delta\le1/2$. Then choose $D$ large enough that
$C_*(H_N+1+\log(1+N))\le D H_N/2$. Uniformly over this range
for large $N$ we have $K_0<K\le N$, $K\ge\delta e^2/2$ and
$e^{s^K}(G)\le e$. Hence
\[
 L^{s^K}(G)\le C\Lambda_K
 \le C\left(1+\log\!\left(1+\frac{2N}{\delta e^2}\right)\right)
 \le C_{A_0} f_N(e^2).
\]
Here $e\ge1$ and $f_N(e^2)$ is bounded away from zero on this range.
Only the profile depends on $e$.

\subsubsection{Preserving all equilibrium outcomes under direct reporting}
\label{app:profile-implementation}

The simulation in Appendix~\ref{app:profile-simulation} can restrict
the deviations available in the direct game. To retain the individual
guarantees and the profiles just constructed, we give each department
the option of sending its own messages in $G$.

For each department reserve one distinct real number for each possible
first message of $G$, including all components of the sealed submission.
If its first report is outside this finite set, headquarters runs its
part of the selected default equilibrium by the simulation in
Lemma~\ref{lem:direct-implementation}. If its first report is a
reserved number, headquarters uses the corresponding message and
subsequently decodes that department's reports using finite codebooks
for the selected game. Invalid later codes give a fixed legal message.
The choice of how to supply messages is private. The mechanism
discloses exactly what $G$ discloses and never makes a charge.
Call this direct mechanism $M_N$.

For a direct strategy $\alpha_i$ let $T_i\alpha_i$ denote the strategy
in $G$ that privately reproduces both the direct reports and the rule
turning them into messages. It uses an independent private copy of any
simulation seed, hidden from the part computing $\alpha_i$. With
$T\alpha=(T_i\alpha_i)_i$, induction as in
Appendix~\ref{app:profile-simulation} gives identical physical outcomes
under $\alpha$ and $T\alpha$. Conversely, any strategy of a department
in $G$ can be executed in $M_N$ by encoding the actual first message
it wishes to send and continuing with the corresponding codes. This
works against any fixed direct opponents, whose strategies in $G$ are
their respective private replays. Therefore the same unilateral payoff
opportunities are available in both directions, and
\[
 L^\alpha(M_N)=L^{T\alpha}(G),\qquad
 e_i^\alpha(M_N)=e_i^{T\alpha}(G)\quad\text{for every }i.
\]
Every profile of $G$ is attainable through the codes. Since initial
states are atomless, truthful reporting almost surely runs the selected
exact equilibrium of $G$. Thus $M_N\in\mathcal C_N$. Its worst and
best equilibrium losses inherit the bounds for $G$ at every tolerance.
For the finitely many horizons before the menu is available, use a
fixed report-independent allocation with zero charges and enlarge the
constant in the worst-case upper bound. Together with
Appendix~\ref{app:profile-lower}, this completes the proof of
Theorem~\ref{thm:equilibrium-extremes}.
\clearpage

\subsection{Full and near-efficient contracts}
\subsubsection{First-best deductions and their tails}\label{app:firstbest}

\begin{lemma}[Team deduction and tail contracts]
\label{lem:firstbest-contract}
Under (B), there is a mechanism with $L=\varepsilon=0$ and
$V\le C_BN$ for a fixed $C_B$. More generally, for every $T\ge0$
there is a mechanism with
\[
 L=0,\qquad \varepsilon\le2T,\qquad
 V\le CN e^{-cT^2/N}.
\]
There is also a mechanism with $L=V=0$ and $\varepsilon\le CN$.
Consequently, for every fixed sufficiently small $v\in(0,1)$ and
$0<V\le vN$,
\[
 \mathcal E_N(V,0)
 \le C\min\{N,\sqrt{N\log(N/V)}\}.
\]
\end{lemma}
\begin{proof}
\emph{Team deductions.}
Implement $x_t=\pi_t(a_t)$ and define
\[
D_i^*=-\sum_{t<N}\sum_{j\ne i}F_j(a_{j,t},x_{j,t})
+d_i^*,
\]
where $d_i^*$ centers the deduction under truth.
Against truthful opponents, every unilateral deviation
satisfies
\[
\mathbb E\Pi_i
=\mathbb E\sum_{t<N}\sum_j F_j(h_{j,t},x_{j,t})
-d_i^*
\le \mathrm{OPT}_N^{\mathrm{FI}}-d_i^*.
\]
Truthful reporting attains equality. Thus $L=\varepsilon=0$.

\emph{Concentration under truth.}
Set
\[
f_t(h)=\sum_{j\ne i}F_j(h_j,\pi_{j,t}(h)),
\qquad Q_{i,t}(h)=\sum_{j\ne i}U_{j,t}(h).
\]
By Lemma~\ref{lem:general-continuation},
\[
|Q_{i,t}(z)-Q_{i,t}(z')|
\le C(1+\|z-z'\|).
\]
With $\mathcal F_t=\sigma(h_0,\omega_1,\ldots,\omega_t)$
and $\mathcal F_{-1}$ trivial, define
\[
X_t=Q_{i,t}(h_t)
-\mathbb E[Q_{i,t}(h_t)\mid\mathcal F_{t-1}].
\]
The private Bellman recursion and terminal condition
give the martingale decomposition
\[
\sum_{t<N}f_t(h_t)
-\mathbb E\sum_{t<N}f_t(h_t)
=\sum_{t<N}X_t,
\]
so $D_i^*=-\sum_{t<N}X_t$ under truth.

Conditional on $\mathcal F_{t-1}$, let
$h_t=\mu+\tau Z$, with $\tau=\tau_h$ for $t\ge1$
and $\tau=\tau_0$ at date zero.
For an independent conditional copy $Z'$, put
\[
\Delta=Q_{i,t}(\mu+\tau Z)
-Q_{i,t}(\mu+\tau Z').
\]
The oscillation bound gives
$|\Delta|\le C(1+\tau\|Z-Z'\|)$.
Hence, for some uniform $K$,
\[
\mathbb E[e^{\Delta^2/K^2}\mid\mathcal F_{t-1}]
\le2.
\]
By conditional symmetrization, symmetry of $\Delta$,
and expansion of the hyperbolic cosine,
\[
\begin{aligned}
\mathbb E[e^{\theta X_t}\mid\mathcal F_{t-1}]
&\le\mathbb E[\cosh(\theta\Delta)
              \mid\mathcal F_{t-1}]\\
&\le1+2\sum_{k\ge1}
  \frac{k!(K^2\theta^2)^k}{(2k)!}\\
&\le 2e^{K^2\theta^2}-1
\le e^{2K^2\theta^2}.
\end{aligned}
\]
Iterating the conditional bound yields
\[
\mathbb E_{\rm tr}e^{\theta D_i^*}
\le e^{CN\theta^2/2}.
\]
In particular,
$\operatorname{Var}_{\rm tr}(D_i^*)\le C_BN$ and
\[
\mathbb P_{\rm tr}(|D_i^*|>u)\le2e^{-cu^2/N}.
\]

\emph{Tail deductions.}
Keep the allocation rule and replace $D_i^*$ by
\[
D_i^T=\operatorname{sgn}(D_i^*)(|D_i^*|-T)_+.
\]
Since $|D_i^T-D_i^*|\le T$ pathwise, exact IC of
the team contract gives $\varepsilon\le2T$.
The truthful allocation remains efficient.

Moreover, tail integration yields
\[
\begin{aligned}
\mathbb E_{\rm tr}(D_i^T)^2
&=2\int_0^\infty
v\,\mathbb P_{\rm tr}(|D_i^*|>T+v)\,dv\\
&\le4\int_0^\infty ve^{-c(T+v)^2/N}\,dv\\
&\le CNe^{-cT^2/N}.
\end{aligned}
\]
This also bounds the truthful variance.

For $0<V\le vN$, choosing
$T=C'\sqrt{N\log(C''N/V)}$ with sufficiently large
constants meets the risk budget.
Alternatively, zero deductions give $L=V=0$
and $\varepsilon\le CN$ by bounded operating means.
Taking the better contract proves
\[
E_N(V,0)\le C\min\{N,\sqrt{N\log(N/V)}\}.
\]
\end{proof}

\subsubsection{Relative-income control with positive charge risk}
\label{app:interior}
Fix \(V_0>0\). The contract lemma below uses (B) and its stated
moment hypothesis. The subsequent allocation construction assumes
(W1)--(W4) and uses continuous state reports. Its allocations can
be implemented on an arbitrarily fine finite grid. The contract
comparison directly bounds every unilateral reporting deviation.

\begin{lemma}[Terminal relative-income contract]
\label{lem:relative-contract}
Let \(u_0=\mathbb E U_0(h_0)\), \(Y=\sum_{t<N}R_t\), and
\(S_N=P(Y-u_0)\). Suppose an allocation rule satisfies
\(\|S_N\|\le b_\Sigma+J\) under truth, where \(b_\Sigma\ge0\)
is deterministic, \(J\ge0\), and \(\mathbb EJ^4\le C\).
There is a terminal deduction with
\[
 V(M)\le V_0,\qquad
 \varepsilon(M)\le L(M)/n+2b_\Sigma+C_{V_0}.
\]
If also \(\Pr(J>s)\le A_Je^{-c_Js}\) for \(s\ge0\), one may take
\[
 C_{V_0}\le C\bigl(1+\log_+(1/V_0)\bigr),\qquad
 \log_+z=\max\{0,\log z\},
\]
where \(C\) depends only on the residual-tail constants.
\end{lemma}
\begin{proof}
Write $\bar Y=n^{-1}\sum_jY_j$ and define
\[
D_i=(S_{i,N}-T)_+,\qquad T=b_\Sigma+t_V,
\]
where $t_V\ge0$ is chosen below.
Since $S_N=P(Y-u_0)$, under every report profile,
\begin{equation}\label{eq:relative-net-payoff}
Y_i-D_i
=\bar Y+(Pu_0)_i+\min\{S_{i,N},T\}.
\end{equation}

Under truth, $D_i\le(J-t_V)_+$, and hence
\[
\operatorname{Var}_{\rm tr}(D_i)
\le\mathbb E_{\rm tr}D_i^2
\le\mathbb E(J-t_V)_+^2
\le\frac{\mathbb EJ^4}{t_V^2}
\]
for $t_V>0$. Thus a sufficiently large $t_V$,
depending only on $V_0$ and the moment bound,
ensures $V(M)\le V_0$.

Every unilateral deviation induces a feasible causal
allocation policy, so its expected payoff in \eqref{eq:relative-net-payoff}
is at most
\[
\frac{\mathrm{OPT}_N^{\mathrm{FI}}}{n}
+(Pu_0)_i+b_\Sigma+t_V.
\]
Under truth,
$\mathbb E\bar Y=(\mathrm{OPT}_N^{\mathrm{FI}}-L(M))/n$
and $\min\{S_{i,N},T\}\ge-b_\Sigma-J$.
Subtracting the truthful payoff lower bound gives
\begin{equation}\label{eq:relative-incentive}
\varepsilon(M)
\le\frac{L(M)}n+2b_\Sigma+t_V+\mathbb EJ.
\end{equation}
The fourth-moment hypothesis proves the first claim.

If $\mathbb P(J>s)\le A_Je^{-c_Js}$, then
\[
\mathbb E(J-t_V)_+^2
=2\int_0^\infty u\,\mathbb P(J>t_V+u)\,du
\le\frac{2A_J}{c_J^2}e^{-c_Jt_V}.
\]
Consequently,
\[
t_V=\frac1{c_J}
\log^+\left(\frac{2A_J}{c_J^2V_0}\right)
\]
suffices. Together with $\mathbb EJ\le A_J/c_J$,
equation \eqref{eq:relative-incentive} proves the asserted logarithmic
dependence on $V_0$.
\end{proof}

\paragraph{The observable relative-income account.}
After receiving the current reports, compute
\[
 S_t=P\left(\sum_{s<t}R_s+U_t(a_t)-u_0\right),\qquad
 M_{t+1}=S_{t+1}-S_t-PK_t(a_t,x_t).
\]
Set \(U_N=0\), so the terminal account requires no terminal state
report and equals \(P(Y-u_0)\). The increment \(M_{t+1}\) becomes
observable when the next report arrives, or after terminal income
when \(t=N-1\).

\begin{lemma}[Concentration of the relative-income innovations]
\label{lem:relative-innovation}
Under truthful reports and any causal allocation rule, the
\(M_{t+1}\) are martingale differences. For any deterministic
block of \(q\) dates,
\begin{equation}\label{eq:block-tail-appendix}
 \Pr_{\mathrm{tr}}\left(
   \left\|\sum_{t\text{ in the block}}M_{t+1}\right\|>s\right)
 \le C_n\exp[-s^2/(Cq)],\qquad s\ge0.
\end{equation}
Also \(\|\|S_0\|\|_{L^p}\le C\sqrt p\) for every \(p\ge1\).
\end{lemma}

\begin{proof}
Let $\mathcal F_t$ denote the history through the
choice of $x_t$, including the current state but
excluding the fresh innovations.
Under truth, the definition of $S_t$ and the
private Bellman residual give
\[
M_{t+1}
=P\left(
R_t-F(h_t,x_t)
+U_{t+1}(h_{t+1})
-\mathbb E[U_{t+1}(h_{t+1})\mid\mathcal F_t]
\right).
\]
In particular,
$\mathbb E[M_{t+1}\mid\mathcal F_t]=0$.

Conditional on $\mathcal F_t$,
\[
\begin{aligned}
R_t-F(h_t,x_t)
&=\sigma\operatorname{diag}(\sqrt{x_t})\xi_t
+\tau_r\operatorname{diag}(x_t)\omega_{t+1},\\
h_{t+1}
&=\rho h_t+d+Bx_t+\tau_h\omega_{t+1}.
\end{aligned}
\]
By the uniform Lipschitz bound for $U_{t+1}$
in Lemma~\ref{lem:regularity}, every unit projection
$\theta^\top M_{t+1}$ is a centered Lipschitz
function of the joint standard Gaussian vector
$(\xi_t,\omega_{t+1})$, with a uniform Lipschitz
constant. Gaussian concentration therefore gives
\[
\mathbb E[e^{\gamma\theta^\top M_{t+1}}
\mid\mathcal F_t]
\le e^{C\gamma^2},
\qquad \gamma\in\mathbb R.
\]

Iterating this conditional bound over a deterministic
block $\mathcal B$ of length $q$ yields
\[
\mathbb E\exp\left(
\gamma\sum_{t\in\mathcal B}\theta^\top M_{t+1}
\right)
\le e^{Cq\gamma^2}.
\]
A Chernoff bound and a coordinate union bound
then give \eqref{eq:block-tail-appendix}.

Finally,
\[
S_0=P\bigl(U_0(h_0)-\mathbb E U_0(h_0)\bigr).
\]
Applying the same Gaussian concentration argument
to $S_0$ and integrating the resulting tail bound
gives
\[
\bigl\|\|S_0\|\bigr\|_{L^p}\le C\sqrt p,
\qquad p\ge1.
\]
\end{proof}

\paragraph{Block control with bounded adjustment rates.}
Partition the horizon by taking the first \(\lceil s/2\rceil\)
dates from the \(s\) remaining dates and repeating until the final
block has length one. For adjacent lengths \(q,q'\),
\[
 q/3\le q'\le q,
\]
and each dyadic scale contains only a bounded number of blocks.
Assign a deterministic width \(b_q\ge0\) to each nonterminal block,
distinguishing blocks of the same length when necessary.
For \(z\in\mathcal T\), let \(\Pi_a(z)\) denote its Euclidean
projection onto the ball of radius \(a\).

During the first block, use the local allocation with target
\(w=0\). At the start of the successor of a block of length \(q\),
compute its innovation \(Z_q=\sum M_{t+1}\) from verified incomes
and the new report. Throughout the successor of length \(q'\),
use the constant target
\begin{equation}\label{eq:interior-control}
 w=-\frac1{q'}\Pi_{rq'}\bigl(Z_q-\Pi_{b_q}(Z_q)\bigr),
\end{equation}
where \(r\) is the radius in Lemma~\ref{lem:local-realization}.
Since \(\|w\|\le r\), the rule is causal and feasible for every
report history. 

The block controller exploits the difference between
the typical size of an accumulated innovation and
the available settlement capacity. A block of length
$q$ generates an innovation of order $\sqrt q$,
whereas its successor can accommodate a cumulative
adjustment of order $q$. Thus capacity overflows
are exponentially unlikely on large blocks.
The widths $b_q$ determine how much of each
innovation is deliberately retained, trading lower
operating loss against a larger terminal
relative-income allowance.

\begin{lemma}[Terminal residual of the block controller]
\label{lem:relative-terminal-decomposition}
For the preceding rule,
\[
 \|S_N\|\le b_\Sigma+J,\qquad b_\Sigma=\sum_qb_q,
\]
where
\[
 J=\|S_0\|+\|Z_{\mathrm{last}}\|
       +\sum_q(\|Z_q\|-rq')_++CN\eta.
\]
The sums over \(q\) run over nonterminal blocks, and
\(Z_{\mathrm{last}}\) is the final one-date innovation.
\end{lemma}

\begin{proof}
For a nonterminal block of length $q$, write $w_q$
for the constant target used throughout its successor
of length $q'$. By~\eqref{eq:interior-control},
\[
q'w_q=-\Pi_{rq'}(Z_q-\Pi_{b_q}(Z_q)).
\]
Since both projections are radial, writing
$z=\|Z_q\|$ gives
\[
\begin{aligned}
\|Z_q+q'w_q\|
&=z-\min\{(z-b_q)_+,rq'\}\\
&\le b_q+(z-rq')_+.
\end{aligned}
\]

By the grid approximation in Lemma~\ref{lem:local-realization}, the
implemented allocation satisfies
\[
PK_t(a_t,x_t)=w_t+e_t,
\qquad \|e_t\|\le C\eta.
\]
Summing the account recursion
\[
S_{t+1}-S_t=w_t+e_t+M_{t+1}
\]
and using the zero target in the first block yields
\[
S_N=S_0+Z_{\mathrm{last}}
+\sum_q(Z_q+q'w_q)+\sum_{t<N}e_t,
\]
where the sum runs over nonterminal blocks,
counted separately even when their lengths coincide.

The preceding single-block estimate and the
triangle inequality therefore give
\[
\|S_N\|
\le
\sum_q b_q+\|S_0\|+\|Z_{\mathrm{last}}\|
+\sum_q(\|Z_q\|-rq')_++CN\eta.
\]
This is the desired pathwise bound.
\end{proof}

\begin{lemma}[Uniform exponential tail of the terminal residual]
\label{lem:terminal-residual-tail}
If \(N\eta\le1\), the preceding residual satisfies
\[
 \|J\|_{L^p}\le Cp\quad(p\ge1),\qquad
 \Pr(J>s)\le A_Je^{-c_Js}\quad(s\ge0).
\]
The constants are independent of the horizon, the nonnegative
block widths, and the positive risk budget.
\end{lemma}

\begin{proof}
Work under truthful reporting and write
\[
W_q=(\|Z_q\|-rq')_+.
\]
Let $\mathcal F_{t_q}$ denote the pre-income
filtration at the opening of the block of length $q$.

Iterating the conditional moment-generating-function
bound in the proof of Lemma~\ref{lem:relative-innovation} gives the
conditional block concentration estimate
\[
\mathbb P(\|Z_q\|>s\mid\mathcal F_{t_q})
\le C\exp\left(-\frac{s^2}{Cq}\right).
\]
Since $q'\ge q/3$, for $a=r/3$ and $u\ge0$,
\[
\begin{aligned}
\mathbb P(W_q>u\mid\mathcal F_{t_q})
&\le C\exp\left(-\frac{(aq+u)^2}{Cq}\right)\\
&\le Ce^{-cq-cu}.
\end{aligned}
\]
Thus, for a sufficiently small fixed $\beta>0$,
\[
\begin{aligned}
\mathbb E[e^{\beta W_q}\mid\mathcal F_{t_q}]
&=1+\beta\int_0^\infty e^{\beta u}
\mathbb P(W_q>u\mid\mathcal F_{t_q})\,du\\
&\le1+Ce^{-cq}.
\end{aligned}
\]

The overflow of each block is measurable at the
opening of its successor. Moreover, conditional
block concentration for the final one-date block
gives a uniformly bounded conditional exponential
moment of $\|Z_{\mathrm{last}}\|$.

Since $S_0$ is measurable at the initial opening,
successive conditioning over the blocks yields
\[
\begin{aligned}
\mathbb E e^{\beta J}
&\le
Ce^{C\beta N\eta}
\mathbb E e^{\beta\|S_0\|}
\prod_q(1+Ce^{-cq})\\
&\le
C\exp\left(C\sum_qe^{-cq}\right)
\le C.
\end{aligned}
\]
Here we used $N\eta\le1$, Gaussian concentration
of $S_0$ from Lemma~\ref{lem:relative-innovation}, and the fact that there
are only a bounded number of blocks at each
dyadic scale.

Markov's inequality therefore gives
\[
\mathbb P(J>s)\le A_Je^{-c_Js}.
\]
Integrating this tail bound,
\[
\mathbb E J^p
\le A_Jc_J^{-p}\Gamma(p+1),
\qquad p\ge1,
\]
and hence $\|J\|_{L^p}\le Cp$.

All constants are independent of the horizon,
the block widths, and the risk budget.
\end{proof}

\begin{lemma}[Operating cost of block control]
\label{lem:relative-block-cost}
The preceding allocation rule satisfies
\begin{equation}\label{eq:interior-cost}
 L\le C\sum_q\exp(-cb_q^2/q)+CN\eta^2.
\end{equation}
In particular, for \(N\eta\le1\), the combined terminal
and cost estimates are
\begin{equation}\label{eq:block-tradeoff-main}
 b_\Sigma=\sum_qb_q,\qquad
 \mathbb EJ^4\le C,\qquad
 L\le C\sum_qe^{-cb_q^2/q}+CN\eta^2.
\end{equation}
\end{lemma}

\begin{proof}
Consider a nonterminal block of length $q$ and
its successor of length $q'$.
By~\eqref{eq:interior-control} and nonexpansiveness of radial projection,
\[
\|w_q\|
\le\frac{1}{q'}(\|Z_q\|-b_q)_+.
\]
Under truth, Lemma~\ref{lem:local-realization} gives
\[
\|x_t-\pi_t(h_t)\|
\le C(\|w_q\|+\eta)
\]
throughout the successor.
The quadratic loss bound in Lemma~\ref{lem:regularity} therefore
bounds its expected operating loss by
\[
\frac{C}{q'}\mathbb E(\|Z_q\|-b_q)_+^2
+Cq'\eta^2.
\]

By~\eqref{eq:block-tail-appendix} and tail integration,
\[
\begin{aligned}
\mathbb E(\|Z_q\|-b_q)_+^2
&=2\int_0^\infty
u\,\mathbb P(\|Z_q\|>b_q+u)\,du\\
&\le C\int_0^\infty
u e^{-c(b_q+u)^2/q}\,du\\
&\le Cq e^{-cb_q^2/q}.
\end{aligned}
\]
Since $q'\asymp q$, the expected loss of the
successor is at most
\[
Ce^{-cb_q^2/q}+Cq'\eta^2.
\]

The first block has zero target and contributes
only its grid approximation cost.
Summing over the blocks yields
\[
L(M)\le C\sum_qe^{-cb_q^2/q}+CN\eta^2,
\]
which proves~\eqref{eq:interior-cost}.
The remaining assertions in~\eqref{eq:block-tradeoff-main} follow from
Lemmas~\ref{lem:relative-terminal-decomposition} and \ref{lem:terminal-residual-tail}.
\end{proof}

The block controller therefore satisfies the stronger hypothesis
of Lemma~\ref{lem:relative-contract}. Its additive contract cost
is \(O(1+\log_+(1/V_0))\) for each \(V_0>0\), uniformly in the
chosen widths and the horizon. The zero-charge construction
handles the separate endpoint \(V_0=0\).

\subsection{General-feedback extension}\label{app:general}
\begin{lemma}[Operating guarantees from sparse audits]
\label{lem:sparse-audits}
Under (B), there exist zero-charge, exactly ex ante
Bayesian IC direct mechanisms with
\[
L\le CN^{4/5}\log^{1/5}(2+N).
\]
If (W1) and (W2) also hold, there exist such mechanisms
with
\[
L\le C\sqrt{N\log(2+N)}.
\]
\end{lemma}

\begin{proof}
\emph{Reference policy and smoothing cost.}
First assume (B) only.
Let $\pi_t^*$ be a measurable full-information optimal
selection and let $G_\eta$ be a finite simplex-grid
quantizer with maximum error $C_n\eta$.
For $p\in(0,1/2]$ and $\delta\in(0,1]$, define the
reference allocation kernel $P_t^\delta(a,dx)$ by
choosing equal allocation with probability $p$ and
otherwise implementing
\[
G_\eta(\pi_t^*(a+\delta Z)),
\qquad Z\sim\mathcal N(0,I_n).
\]
The randomization is independent of current reports
and fresh physical innovations.

We first bound the operating loss of this kernel
when applied to the true states.
Lemma~\ref{lem:regularity} gives uniform Lipschitz continuity of
$W_t^{\mathrm{FI}}$ without weak feedback.
Gaussian smoothing also gives uniform first and
second state derivatives of $Q_t(h,x)$ and a uniform
action Lipschitz bound.

Condition before the innovation generating the
current state, so that
\[
H=m_0+sZ_0,\qquad J=H+\delta Z,
\]
where $s=\tau_h$, or $s=\tau_0$ initially.
Coupling their Gaussian marginal distributions gives
\[
\left|
\mathbb E W_t^{\mathrm{FI}}(H)
-\mathbb E W_t^{\mathrm{FI}}(J)
\right|
\le
L_W\mathbb E\|Z_0\|
(\sqrt{s^2+\delta^2}-s)
\le C\delta^2.
\]
Moreover,
\[
\mathbb E[H-J\mid J,m_0]
=-\frac{\delta^2}{s^2+\delta^2}(J-m_0),
\qquad
\mathbb E\|H-J\|^2=n\delta^2.
\]
Taylor expansion of $Q_t(H,\pi_t^*(J))$ in its
state argument, holding $\pi_t^*(J)$ fixed, therefore
gives
\[
\left|
\mathbb E Q_t(H,\pi_t^*(J))
-\mathbb E Q_t(J,\pi_t^*(J))
\right|
\le C\delta^2.
\]
Since $Q_t(J,\pi_t^*(J))=W_t^{\mathrm{FI}}(J)$,
the smoothing cost is $O(\delta^2)$ per date.
Equal-allocation audits and grid rounding contribute
$O(p)$ and $O(\eta)$, respectively.
Lemma~\ref{lem:bellman-identities} thus gives the reference-policy loss bound
\[
L^{\mathrm{ref}}\le CN(p+\delta^2+\eta).
\]

\emph{Reference-value regularity.}
Let $U_{i,t}^{\mathrm{ref}}$ denote the private
continuation value under the reference kernel, and
write $\Psi_{i,t+1}^{\mathrm{ref}}$ for its Gaussian
convolution. Define
\[
A_{i,t}(z,x)
=F_i(z_i,x_i)
+\Psi_{i,t+1}^{\mathrm{ref}}(\rho z+d+Bx),
\]
and
\[
K_{i,t}^{\delta}(z,a)
=\int A_{i,t}(z,x)P_t^\delta(a,dx)
-U_{i,t}^{\mathrm{ref}}(z).
\]
The reference Bellman equation gives
$K_{i,t}^{\delta}(a,a)=0$.

By Lemma~\ref{lem:general-continuation}, the oscillation of $A_{i,t}(z,\cdot)$
and its first two state derivatives are uniformly
bounded.
The first and second derivatives of the smoothed
allocation kernel have total variation norms
$O(\delta^{-1})$ and $O(\delta^{-2})$ and total
mass zero.
In terms involving these derivatives, subtract
$A_{i,t}(z,\mathbf1/n)$.
Differentiating the reference Bellman equation
therefore yields
\begin{equation}
\label{eq:sparse-audit-regularity}
\begin{gathered}
K_{i,t}^{\delta}(a,a)=0,\qquad
|K_{i,t}^{\delta}(z,a)|\le C,\\
\|D_zK_{i,t}^{\delta}\|\le C/\delta,\qquad
\|D_z^2K_{i,t}^{\delta}\|\le C/\delta^2,\\
\operatorname{Lip}(U_{i,t}^{\mathrm{ref}})
\le C/\delta.
\end{gathered}
\end{equation}
All bounds are uniform in the date and horizon.

\emph{Audit mechanism and stopped statistics.}
Use finite report grids on $[-H,H]$, where
\[
H=C_H\sqrt{\log(2+N)},\qquad \eta=N^{-2}.
\]
Initially every source is active.
A replaced source supplies the truncated and rounded
value of a simulated state, initialized at zero and
subsequently propagated with the actual controlled
drift and fresh independent Gaussian innovations.

Given the effective reports $a$, draw the allocation
from $P_t^\delta(a,dx)$.
Let $C_t$ be the equal-allocation audit indicator,
drawn after the reports are submitted.
For each active source $j$, define
\[
r_j=(b-|u(a_j)|)^{-1},
\qquad
c_{ij}=
\frac{\partial_{z_j}K_{i,t}^{\delta}(a,a)}
{u'(a_j)},
\qquad
\Delta_j=u(h_{j,t})-u(a_j),
\]
where the derivative is taken in the first argument
of $K_{i,t}^{\delta}$.
By \eqref{eq:sparse-audit-regularity},
$\delta|c_{ij}|\le Cr_j$.

On an audit date, put
\[
Y_j=n[R_{j,t}-F_j(a_j,1/n)],
\qquad s_a^2=n\sigma^2+\tau_r^2.
\]
Conditional on the pre-coin history and $C_t=1$,
$Y_j$ is Gaussian with mean $\Delta_j$ and variance
$s_a^2$.

For each source, accumulate the squared and signed
statistics with increments
\[
I_{j,t}C_t r_j^2(Y_j^2-s_a^2),
\qquad
I_{j,t}C_t\delta c_{ij}Y_j,
\quad i=1,\ldots,n,
\]
where $I_{j,t}$ indicates activity before the
current audit.
The increments are zero on non-audit dates.

Set
\[
T_N=C_T\sqrt{Np\log(2+N)}.
\]
Permanently replace source $j$ from the next date
once its squared statistic exceeds $T_N$ or any
signed statistic exceeds $T_N$ in absolute value.
Retain the crossing increment and set subsequent
increments to zero.
No charges are imposed.

Let $\mathcal G_t$ be the complete history through
the effective reports, before the audit coin and
fresh innovations.
The conditional means of the increments are
\[
pI_{j,t}r_j^2\Delta_j^2,
\qquad
pI_{j,t}\delta c_{ij}\Delta_j.
\]
Since $r_j\le Ce^{2H}$, the expected maximum
single-jump magnitudes of the two types of
statistics are bounded by
\[
Ce^{4H}\log(2+N),
\qquad
Ce^{2H}\sqrt{\log(2+N)},
\]
respectively, by the uniform conditional Gaussian
tails of the audit observations.
For the choice of $p$ below, both are $o(T_N)$.

The terminal squared statistic is bounded above
by $T_N$ plus its maximum jump magnitude.
Likewise, each terminal signed statistic is bounded
in absolute value by $T_N$ plus its maximum jump
magnitude.
Taking expectations and using the conditional means
gives, uniformly over all adaptive reports,
\begin{equation}
\label{eq:sparse-stopped-audit-bounds}
\begin{aligned}
\mathbb E\sum_{t<N}I_{j,t}r_j^2\Delta_j^2
&\le CT_N/p,\\
\left|
\mathbb E\sum_{t<N}I_{j,t}c_{ij}\Delta_j
\right|
&\le CT_N/(p\delta).
\end{aligned}
\end{equation}

\emph{Truthful false-stopping probability.}
Fix a source $j$ using truncated and rounded
truthful reports, with arbitrary opponents.
By the controlled-state decomposition of
Lemma~\ref{lem:source-moments},
\[
|h_{j,t}|\le |G_t|+C,
\]
where $(G_t)_{t<N}$ is a stationary Gaussian
AR process whose covariance operator has uniformly
bounded norm.

Choose $C_H$ sufficiently large that
\[
\mathbb P\left(\max_{t<N}|h_{j,t}|>H\right)
\le C(2+N)^{-5}.
\]
Moreover, honest truncation and rounding give
\[
\sum_{t<N}I_{j,t}r_j^4
\le C\sum_{t<N}e^{8\min\{|G_t|,H+C\}}.
\]
The right-hand side has expectation $O(N)$ and
Euclidean Lipschitz constant at most
$C\sqrt N e^{8H}$.
Gaussian concentration therefore gives, for a
sufficiently large fixed $C_0$,
\[
\mathbb P\left(
\sum_{t<N}I_{j,t}r_j^4>C_0N
\right)
\le e^{-cNe^{-16H}}
\le C(2+N)^{-5}.
\]

Let $X_t$ denote any one of the squared or signed
statistic increments, and write
\[
\mu_t=\mathbb E[X_t\mid\mathcal G_t],
\qquad d_t=X_t-\mu_t.
\]
The conditional Gaussian moment bounds and
$\delta|c_{ij}|\le Cr_j$ imply
\[
\mathbb E[e^{\nu d_t}\mid\mathcal G_t]
\le
\exp(Cp\nu^2I_{j,t}r_j^4)
\]
whenever $|\nu|e^{4H}$ is sufficiently small.
Indeed, conditional on auditing, the absolute
moments of the uncentered increment are bounded
by $k!(Cr_j^2)^k$; mixing with the zero increment
of probability $1-p$ multiplies the resulting
second-order moment-generating-function remainder
by $p$.

Consequently,
\[
\exp\left(
\nu\sum_{t<\ell}d_t
-Cp\nu^2\sum_{t<\ell}I_{j,t}r_j^4
\right)
\]
is a nonnegative supermartingale.
The maximal exponential inequality, applied with
both signs of $\nu$, gives
\[
\begin{aligned}
&\mathbb P\left(
\max_{\ell\le N}\left|\sum_{t<\ell}d_t\right|
>T_N/2,\,
\sum_{t<N}I_{j,t}r_j^4\le C_0N
\right)\\
&\qquad\le
2\exp(-|\nu|T_N/2+Cp\nu^2C_0N).
\end{aligned}
\]
Take
\[
|\nu|\asymp
\sqrt{\frac{\log(2+N)}{Np}}.
\]
For the choice of $p$ below,
$|\nu|e^{4H}=o(1)$, so the conditional bound applies.
Increasing $C_T$ makes the preceding probability
$O((2+N)^{-4})$.

On the no-truncation event, the honest-rounding
estimate of Lemma~\ref{lem:source-moments} gives
$r_j|\Delta_j|\le C\eta$.
Thus the cumulative predictable drift of each
statistic is bounded in absolute value by
$CNp(\eta+\eta^2)=o(T_N)$.

Combining the maximal inequality with the two
exceptional-event bounds and taking a union over
the fixed number of statistics yields
\begin{equation}
\label{eq:sparse-false-stopping}
\sup_{\sigma_{-j}}
\mathbb P_{(q_j,\sigma_{-j})}
(j\text{ is replaced})
\le C(2+N)^{-3}.
\end{equation}
The exceptional events are added only after
applying the supermartingale inequality; no
innovation is conditioned on a future good event.

\emph{Operating security.}
Let $y_t$ use actual states in active coordinates
and simulated states in inactive coordinates.
Let $\bar y_t$ replace only the inactive coordinates
by their effective report letters.

Applying the weighted Taylor argument of
Lemma~\ref{lem:source-weighted-correction} to $\delta^2K_{i,t}^{\delta}$ and using
\eqref{eq:sparse-audit-regularity} gives
\[
\left|
K_{i,t}^{\delta}(\bar y_t,a_t)
-\sum_jI_{j,t}c_{ij}\Delta_j
\right|
\le C\delta^{-2}
\sum_jI_{j,t}r_j^2\Delta_j^2.
\]
Hence \eqref{eq:sparse-stopped-audit-bounds} implies
\[
\mathbb E\sum_{t<N}
K_{i,t}^{\delta}(\bar y_t,a_t)
\ge-\frac{CT_N}{p\delta^2}.
\]

As in Lemma~\ref{lem:source-security}, conditioning on each simulated
state's replacement time and history gives
\[
\mathbb E\sum_{t<N}\|y_t-\bar y_t\|\le C.
\]
The residual Lipschitz bound therefore yields
\[
\mathbb E\sum_{t<N}K_{i,t}^{\delta}(y_t,a_t)
\ge-\frac{CT_N}{p\delta^2}-C/\delta.
\]

Let $\widehat y_{t+1}$ denote the propagated proxy
state before newly triggered resets.
Conditional on $\mathcal G_t$, the action is drawn
from the reference kernel and is independent of
the fresh physical innovations.
Thus the proxy-state Bellman identity of
Lemma~\ref{lem:source-security}, now averaged over the reference kernel,
gives
\[
\begin{aligned}
&\mathbb E\sum_{t<N}F_i(y_{i,t},x_{i,t})
-\mathbb E U_{i,0}^{\mathrm{ref}}(h_0)\\
&\qquad=
\mathbb E\sum_{t<N}K_{i,t}^{\delta}(y_t,a_t)\\
&\qquad\quad+
\mathbb E\sum_{t<N}
\left[
U_{i,t+1}^{\mathrm{ref}}(y_{t+1})
-U_{i,t+1}^{\mathrm{ref}}(\widehat y_{t+1})
\right].
\end{aligned}
\]
Each coordinate resets at most once.
The private-value Lipschitz bound and the Gaussian
maximal estimate in Lemma~\ref{lem:source-security} bound the expected
absolute reset correction by
\[
C\delta^{-1}\sqrt{\log(2+N)}.
\]

Fix department $i$ using the rounded truthful
strategy $q_i$.
Its actual and proxy operating means coincide
until replacement and differ by at most $2b$
thereafter.
By \eqref{eq:sparse-false-stopping}, this discrepancy
costs at most
$2bN\mathbb P(i\text{ is replaced})=O(N^{-2})$.
Using the conditional mean-zero property of the
actual income noise, we obtain the uniform guarantee
\[
\begin{aligned}
\inf_{\sigma_{-i}}
\mathbb E_{(q_i,\sigma_{-i})}\sum_{t<N}R_{i,t}
\ge{}&
\mathbb E U_{i,0}^{\mathrm{ref}}(h_0)\\
&-\frac{CT_N}{p\delta^2}
-\frac{C\sqrt{\log(2+N)}}{\delta}.
\end{aligned}
\]

\emph{Equilibrium implementation and parameter choice.}
The indirect mechanism has finite messages and
public outcomes, measurable rules, and identically
zero charges.
Apply Lemma~\ref{lem:direct-implementation} to obtain an equilibrium and its
exactly IC direct implementation.
At equilibrium, each department receives at least
its unilateral guarantee.
Summing these guarantees and adding the reference
operating loss gives
\begin{equation}
\label{eq:sparse-audit-loss}
L\le C\left[
N(p+\delta^2+\eta)
+\frac{\sqrt{N\log(2+N)}}{\sqrt p\,\delta^2}
+\frac{\sqrt{\log(2+N)}}{\delta}
\right].
\end{equation}
Taking, for all sufficiently large $N$,
\[
p=\delta^2=
\left(\frac{\log(2+N)}{N}\right)^{1/5},
\qquad \eta=N^{-2},
\]
satisfies the preceding overshoot and exponential
moment conditions and proves
\[
L\le CN^{4/5}\log^{1/5}(2+N).
\]
Finitely many smaller horizons are covered by
increasing $C$ and using a report-independent
zero-charge allocation.

\emph{The stronger bound under (W1) and (W2).}
Now suppose (W1) and (W2) hold.
Use the deterministic full-information optimal
policy as the reference allocation rule, without
input smoothing or equal-allocation randomization.

The interior first-order condition and Gaussian
smoothing in Lemma~\ref{lem:regularity} give uniformly bounded first
and second derivatives of $\pi_t$ without (W3).
Lemma~\ref{lem:general-continuation} gives uniformly bounded derivatives of
the Gaussian convolutions of the private values.
Substitution into the private Bellman recursion
therefore gives \eqref{eq:sparse-audit-regularity}
with $\delta=1$.

By uniform interiority, every implemented share is
bounded away from zero.
Audit every date using
\[
Y_j=\frac{R_{j,t}-F_j(a_j,x_j)}{x_j},
\qquad
s_{j,t}^2=\frac{\sigma^2}{x_j}+\tau_r^2.
\]
The conditional audit means remain unchanged,
and the conditional variances are uniformly bounded.
Thus the preceding signed and squared statistic
arguments apply with $p=\delta=1$ and threshold
\[
T_N=C_T\sqrt{N\log(2+N)}.
\]
Here $\delta=1$ is only a bookkeeping convention
in the regularity and audit estimates; no smoothing
is performed.

The reference loss is zero, and the resulting
individual security error is $O(\sqrt{N\log(2+N)})$.
For each fixed horizon, the finite report alphabet
induces finitely many public allocations.
Applying Lemma~\ref{lem:direct-implementation} proves the stronger bound.
\end{proof}

\subsection{Proofs of the loss frontiers and additional results}\label{app:assemble}
Theorem~\ref{thm:joint} follows from the block bound in
Lemma~\ref{lem:harmonic-lower-bound}. The two boundary constructions give the
upper bound in Theorem~\ref{thm:characterization}. Its lower bound follows by absorbing the additive
constant in Theorem~\ref{thm:joint} at low budgets. For the lower bounds
at and near full efficiency, Theorems~\ref{thm:firstbest}
and~\ref{thm:interior} use the full-horizon inequality in Lemma~\ref{lem:full-horizon-lower-bound}.

\subsubsection{The common lower bound and the zero-budget endpoint}
\label{proof:common}

\begin{proof}[Proof of Theorem~\ref{thm:joint}]
Fix an admissible mechanism and write $V=V(M)$ and
$\varepsilon=\varepsilon(M)$. Under (W1)--(W3), Lemmas~\ref{lem:signed-experiment}
and~\ref{lem:finite-menu} give a fixed experiment with positive gain.
Lemma~\ref{lem:harmonic-lower-bound} then gives
$L(M)\ge c f_N(V+\varepsilon^2)-C$. The constants are independent of
the mechanism and the horizon.
\end{proof}

\begin{proof}[Proof of Theorem~\ref{thm:zero}]
For the lower bound assume (W1)--(W3). Then setting
$V=\varepsilon=0$ in Theorem~\ref{thm:joint} gives
$L\ge c\log(1+N)-C$. Since $H_N\asymp\log(1+N)$, this bounds $L$
below by a fixed multiple of $H_N$ for all sufficiently large $N$.
For the finitely many shorter horizons, add $m_r>0$. By (W2), $s_*>0$, so Lemma~\ref{lem:terminal-deviation}
gives $L\ge(g_s/C_1)^2$ at each such horizon. Reduce the comparison constant to cover them. Taking the infimum preserves the bound.
For the upper bound assume (W1)--(W4). Lemma~\ref{lem:zero-charge-upper}
gives an exactly IC direct mechanism with $D_i\equiv0$ on every path
and $L\le C H_N$. This mechanism is feasible at zero truthful charge variance.
\end{proof}

\subsubsection{The exact-incentive risk frontier}

\begin{proof}[Proof of Theorem~\ref{thm:exact-risk-frontier}]
\emph{Upper bound.}\enspace
Assume (W1)--(W4).
Fix the constant in the risk bound of Lemma~\ref{lem:settlement-risk}.
Choose a fixed \(v\in(0,1)\), to be reduced for the lower bound below.
For \(1\le V\le vN\), put
\[
 A_V=1+\log(1+N/V),\qquad
 x_V=\delta V/A_V,\qquad K^*=\lfloor x_V\rfloor,
\]
where \(\delta\in(0,1)\) is a fixed sufficiently small constant.
If \(K^*\ge K_{\min}(N)\), use the settlement mechanism with \(K=K^*\).
Then \(1\le K\le N\) and \(x_V/2\le K\le x_V\).
The function
\[
 f(x)=x[1+\log(1+N/x)],\qquad x>0,
\]
is increasing, since
\(f'(x)=1+\log(1+N/x)-(N/x)/(1+N/x)>0\).
Moreover, because \(A_V/\delta\ge1\),
\[
 1+\log(1+N/x_V)
 \le A_V+\log(A_V/\delta)
 \le [2+\log(1/\delta)]A_V.
\]
Choose \(\delta\) so that the risk-bound constant times
\(\delta[2+\log(1/\delta)]\) is at most one.
Monotonicity of \(f\) then gives
\[
 CK\Lambda_N(K)\le Cf(x_V)\le V.
\]
Also
\[
 \Lambda_N(K)\le1+\log(1+2N/x_V)\le C_\delta A_V.
\]
For \(1\le V\le vN\) and sufficiently large \(N\),
\[
 A_V\asymp_v\log\left(1+\frac{N}{1+V}\right).
\]
Indeed \(1+V\le2V\), and the target logarithm is bounded below
by a positive constant depending only on \(v\).
This proves the desired loss upper bound in this case.

If \(V<1\), use the zero-charge exactly IC mechanism of
Theorem~\ref{thm:zero}.
Use the same mechanism when \(V\ge1\) but \(K^*<K_{\min}(N)\).
In the latter case,
\[
 V\le\delta^{-1}[K_{\min}(N)+1]A_V
        \le C[\log(2+N)]^{3/2}.
\]
Uniformly over these budgets and all sufficiently large \(N\),
\[
 \log\left(1+\frac{N}{1+V}\right)\asymp\log(2+N).
\]
The zero-charge loss \(O(H_N)\) therefore has the required order.
These cases cover every \(0\le V\le vN\) without leaving a budget gap.
They prove the upper bound in~\eqref{eq:result-exact-risk}
under (W1)--(W4).

\par\smallskip\noindent\emph{Lower bound.}\enspace
Assume (W1)--(W3).
Theorem~\ref{thm:joint}, with exact IC and truthful risk at most \(V\),
gives
\[
 L(M)\ge c_0\log\left(1+\frac{N}{1+V}\right)-C_1
\]
for every admissible mechanism in the defining infimum.
Decrease \(v>0\) until
\[
 \log(1+1/(2v))\ge2C_1/c_0.
\]
For \(N\ge1/v\) and \(V\le vN\), one has \(1+V\le2vN\).
The additive constant is therefore absorbed uniformly, giving
\[
 L(M)\ge\frac{c_0}{2}\log\left(1+\frac{N}{1+V}\right).
\]
Taking the infimum proves the lower bound and completes
Theorem~\ref{thm:exact-risk-frontier}.
The restriction to a sufficiently small fixed linear risk budget is
part of the result. The efficient team mechanism can attain zero loss
at a sufficiently large linear risk budget by
Lemma~\ref{lem:firstbest-contract}.
\end{proof}

\subsubsection{The zero-risk manipulation frontier}

The upper bound uses (W1)--(W4), and the lower bound uses
(W1)--(W3). Constants may also depend on the fixed window
parameter \(A_0\), as indicated below.

\begin{proof}[Upper bound in Theorem~\ref{thm:zero-risk-frontier}]
Fix $A_0>0$, and write the manipulation bound in
Lemma~\ref{lem:zero-charge-family} as
$C_1\Lambda_N(K)+C_2\sqrt K$. Choose
\[
 0<\delta\le
 \min\{(4C_2)^{-2},(2A_0^2)^{-1}\}.
\]
Choose a fixed $D$ so large that
$C_1[1+\log(1+N)]\le(D/2)\log(2+N)$ for every $N\ge1$.
If
$D\log(2+N)\le e\le A_0\sqrt N$, set
$K=\lfloor\delta e^2\rfloor$.
For all sufficiently large $N$, uniformly in this budget range,
\[
 \lceil C_0\log(2+N)\rceil\le K\le N,\qquad
 K\ge\delta e^2/2.
\]
The choices imply
$C_2\sqrt K\le e/4$ and $C_1\Lambda_N(K)\le e/2$.
Thus the constructed mechanism meets the exact budget
$\varepsilon\le e$. Moreover,
\[
 \Lambda_N(K)
 \le1+\log\left(1+\frac{2N}{\delta e^2}\right)
 \le C_{A_0}\log\left(1+\frac{N}{1+e^2}\right).
\]
For the last comparison use $e\ge1$ and the uniform positive lower
bound on the target logarithm when $e\le A_0\sqrt N$.

If $0\le e<D\log(2+N)$, use the exactly IC zero-charge direct
mechanism from Theorem~\ref{thm:zero}. Its loss is $O(\log(2+N))$.
In this budget range $e^2=O(\log^2 N)$, so
\[
 \log\left(1+\frac{N}{1+e^2}\right)\asymp\log(2+N)
\]
uniformly for sufficiently large $N$. This proves the upper bound
over the entire displayed window. The small-budget branch uses the
equilibrium implementation in Section~\ref{app:implementation}.
The family in Lemma~\ref{lem:zero-charge-family} is analyzed directly.
\end{proof}

\begin{proof}[Lower bound in Theorem~\ref{thm:zero-risk-frontier}]
Let $M$ satisfy $V(M)=0$ and $\varepsilon(M)\le e$.
Theorem~\ref{thm:joint} gives
\begin{equation}\label{eq:zrf-log-lower}
 L(M)\ge c_0\log\left(1+\frac{N}{1+e^2}\right)-C_0'.
\end{equation}
For each fixed $A_0>0$, the second part of
Lemma~\ref{lem:full-horizon-lower-bound} supplies $\ell_{A_0}>0$ such that,
for all sufficiently large $N$,
\begin{equation}\label{eq:zrf-positive-lower}
  L(M)\ge\ell_{A_0}\qquad(0\le e\le A_0\sqrt N).
\end{equation}
Let $q=\log(1+N/(1+e^2))$.
For $q\ge\max\{1,2C_0'/c_0\}$,
\eqref{eq:zrf-log-lower} gives $L(M)\ge c_0q/2$.
For the remaining bounded range of $q$,
\eqref{eq:zrf-positive-lower} gives
$L(M)\ge c_{A_0}q$ after decreasing $c_{A_0}$.
Taking the infimum over all admissible $M$ proves the uniform
lower bound.
\end{proof}

\subsubsection{The joint frontier at low budgets}\label{proof:joint-corollary}
\begin{proof}[Proof of Theorem~\ref{thm:characterization}]
Set $S=V+e^2$. Under (W1)--(W3), Theorem~\ref{thm:joint} applies
to every feasible mechanism. Since $f_N$ is decreasing, taking the
infimum gives $\mathcal L_N(V,e)\ge c_0 f_N(S)-C_0$.
Choose $\bar v>0$ small enough that
$\log(1+1/(2\bar v))\ge2C_0/c_0$. For $N\ge1/\bar v$ and
$S\le\bar v N$, we have $1+S\le2\bar v N$. Thus
\[
 \mathcal L_N(V,e)\ge (c_0/2)f_N(S),
\]
which proves~\eqref{eq:result-joint-low-budget}.

Now assume (W4) as well. Reduce $\bar v$ to at most $\min\{v,1\}$,
where $v$ is given by Theorem~\ref{thm:exact-risk-frontier}.
Take $N_0$ large enough for that theorem and
Theorem~\ref{thm:zero-risk-frontier} with $A_0=1$. Both boundary
mechanisms are then feasible. For $M=\max\{V,e^2\}$, choosing the
one associated with the larger budget gives
\[
 \mathcal L_N(V,e)\le C f_N(M)\le2C f_N(S).
\]
The last inequality follows from $1+M\ge(1+S)/2$ and
$\log(1+2z)\le2\log(1+z)$ for $z\ge0$.
\end{proof}

\subsubsection{The public benchmark, polynomial budgets, and the extensions}
\label{proof:additional}

\begin{proof}[Proof of Theorem~\ref{thm:public}]
When $s_*>0$, Lemma~\ref{lem:public-gap} gives expected Bellman loss at
least $c_B$ at each date for every report-independent policy. Summing
over the $N$ dates in~\eqref{eq:bellman-loss} and taking the infimum gives
$L_N^{\mathrm{pub}}\ge c_B N$. For the upper bound, use the feasible
equal-allocation policy at every date. The operating means are uniformly
bounded under this policy and under the full-information benchmark, so
their expected totals differ by at most $C_B N$.
\end{proof}

\begin{proof}[Proof of Corollary~\ref{cor:polynomial}]
For the upper bound, the exactly IC zero-charge mechanism from
Lemma~\ref{lem:zero-charge-upper} is feasible at every pair of nonnegative budgets
and has loss at most $C H_N$. For the lower bound, fix
$\alpha\in(0,1)$ and put $S=V+e^2\le N^{1-\alpha}$. Then
$1+S\le 2N^{1-\alpha}$ and
$f_N(S)\ge\log(1+N^\alpha/2)$. Theorem~\ref{thm:joint} and the
monotonicity of $f_N$ give a lower bound of order
$\alpha\log(1+N)$ for all sufficiently large $N$, uniformly in this region.
\end{proof}

\begin{proof}[Proof of Theorem~\ref{thm:firstbest}]
At $L=0$, Lemma~\ref{lem:firstbest-contract} gives a centered team charge
with exact incentives and variance $O(N)$. Retaining only its tails
above $T=C\sqrt{N\log(CN/V)}$ gives variance at most $V$ and deviation
gain at most $2T$. Alternatively, using the same allocation with zero
charges gives deviation gain $O(N)$. For $0<V\le vN$ with $v$ small,
the better of these two choices gives $C T_N(V)$. At $V=0$ use the
zero-charge choice. These upper bounds use (B).
For the lower bounds assume (W1)--(W3). At $L=0$,
\eqref{eq:full-horizon-manipulation} gives constants $g,C,p_0>0$
such that, for all sufficiently large $N$ and $0<p\le p_0$,
\[
 \varepsilon(M)\ge gNp-C\sqrt{V(M)}\sqrt{\exp(CNp^2)-1}.
\]
For $0<V\le vN$, use $V(M)\le V$ in this inequality and write $r=\log(N/V)$.
Choose a fixed $a\in(0,p_0]$ with $Ca^2\le1/2$ and set
$p=a\min\{1,\sqrt{r/N}\}$. Then $Np^2\le a^2 r$, and hence the
charge term is at most $C\sqrt N\exp(-r/4)$.
Choose $v$ sufficiently small that $r\ge\log(1/v)\ge1$ implies
$C\exp(-r/4)\le ga/2$. Since
$Np=a\min\{N,\sqrt{Nr}\}\ge a\sqrt N$, we obtain
$\varepsilon(M)\ge (ga/2)\min\{N,\sqrt{Nr}\}$.

If $L=V(M)=0$, choosing $p=a$ gives $\varepsilon(M)\ge gaN$.
If $L=\varepsilon(M)=0$, choosing $p=a/\sqrt N$ instead gives
\[
 V(M)\ge \frac{g^2a^2}{C^2(\exp(Ca^2)-1)}N .
\]
Together with the team and zero-charge constructions above, these
bounds give both endpoints. The constants here can depend on the
profitable experiment.
\end{proof}

\begin{proof}[Proof of Theorem~\ref{thm:general}]
Under (B), the first construction in Lemma~\ref{lem:sparse-audits}
gives the rate in~\eqref{eq:result-general}. With (W1) and (W2), the
second construction in the same lemma gives~\eqref{eq:result-interior-feedback}.
Both constructions have exact incentives and zero charges.
When $s_*>0$ and $m_r>0$, Lemma~\ref{lem:terminal-deviation} gives~\eqref{eq:result-terminal}.
In particular, setting $\varepsilon=V=0$ gives
$L\ge(g_s/C_1)^2$.
\end{proof}

\subsubsection{Fixed-positive-risk tradeoffs}
\label{app:finish-interior}
\begin{proof}[Proof of Theorem~\ref{thm:interior}]
Fix \(V_0>0\). We first prove the upper bounds under (W1)--(W4)
using the block controller of Section~\ref{app:interior}.
For the lower bounds, (W1)--(W3) give the long-block
inequality~\eqref{eq:full-horizon-manipulation} and the joint lower
bound of Theorem~\ref{thm:joint}.
All comparisons below hold for sufficiently
large \(N\), with thresholds allowed to depend on fixed \(V_0\).

\par\smallskip\noindent\emph{Upper bound near efficiency.}\enspace
Choose
\[
 b_q=s(q/N)^{1/4},\qquad s\ge\sqrt N.
\]
The geometric block lengths give
\[
 \sum_qb_q\le Cs,\qquad
 \sum_qe^{-cb_q^2/q}
 =\sum_qe^{-c(s^2/N)(N/q)^{1/2}}
 \le Ce^{-c's^2/N}.
\]
For \(1/N<\ell\le\ell_*\), take
\[
 s=C_1\sqrt{N\log(C_2/\ell)}
\]
with sufficiently large fixed constants. Choose a finite allocation
grid with \(N\eta\le1\) and \(CN\eta^2\le\ell/2\).
Lemma~\ref{lem:relative-block-cost} gives \(L\le\ell\).
Lemmas~\ref{lem:terminal-residual-tail} and
\ref{lem:relative-contract} then give
\[
 V\le V_0,\qquad
 \varepsilon\le L/n+Cs+C(1+\log_+(1/V_0)).
\]
For fixed \(V_0>0\), this has the required order
\(\sqrt{N\log(1+1/(\ell+V_0/N))}\), uniformly on this interval.
For \(0\le\ell\le1/N\), the strictly efficient tail contract
in Lemma~\ref{lem:firstbest-contract} gives
\(O_{V_0}(\sqrt{N\log(2+N)})\), which has the same order as
the claimed expression. For any larger fixed budget \(\ell_0>0\),
use the construction with budget \(\min\{\ell_0,\ell_*\}\).
It gives \(\varepsilon=O_{V_0,\ell_0}(\sqrt N)\).

\par\smallskip\noindent\emph{Upper bound for a prescribed manipulation budget.}\enspace
Fix \(1\le K\le N\). Set \(b_q=0\) for \(q\ge K\), and
\[
 b_q=\sqrt K(q/K)^{1/4}\quad\text{for }q<K.
\]
There are \(O(1+\log(N/K))\) long blocks. On shorter blocks,
\(b_q^2/q=(K/q)^{1/2}\), so their contributions to
\eqref{eq:interior-cost} sum to a constant. Their total width
is \(O(\sqrt K)\). Taking a sufficiently fine grid and applying
the relative-income contract gives
\begin{equation}\label{eq:interior-K}
 L\le C[1+\log(N/K)],\qquad
 \varepsilon\le C_{V_0}[1+\log(N/K)+\sqrt K].
\end{equation}

For a fixed \(A_0>0\), choose a sufficiently small
\(\alpha>0\), depending on \(V_0,A_0\), with
\(\alpha A_0^2\le1/2\). For
\(B_{V_0,A_0}\log(2+N)\le e\le A_0\sqrt N\), set
\(K=\lfloor\alpha e^2\rfloor\). For large \(N\), this lies in
\([1,N]\) and is comparable to \(\alpha e^2\).
Choose \(\alpha\) so that the \(\sqrt K\) term in
\eqref{eq:interior-K} is at most \(e/2\), then choose \(B_{V_0,A_0}\)
so that the logarithmic term is also at most \(e/2\).
The resulting loss is
\[
 L\le C_{V_0,A_0}\log\left(1+\frac{N}{1+e^2}\right).
\]
For \(e<B_{V_0,A_0}\log(2+N)\), the logarithm on the right is
comparable to \(\log(2+N)\). The exactly IC, zero-deduction
mechanism in Lemma~\ref{lem:zero-charge-upper} is feasible and supplies
the required upper bound.

\par\smallskip\noindent\emph{Lower bound near efficiency.}\enspace
Consider any mechanism with \(V(M)\le V_0\) and \(L(M)\le\ell\).
By~\eqref{eq:full-horizon-manipulation}, there are fixed $g,C,p_0>0$ such that
\[
 \varepsilon(M)\ge
 gNp-C\bigl(\sqrt{V_0}+\sqrt{N\ell}\bigr)
             \sqrt{e^{CNp^2}-1},\qquad 0<p\le p_0.
\]
Put
\[
 z=\frac{(\sqrt{V_0}+\sqrt{N\ell})^2}{N},\qquad
 p=\delta\sqrt{\frac{\log(1/z)}{N}}.
\]
Choose a fixed \(\delta>0\) with \(C\delta^2<1\).
For a sufficiently small \(\ell_*>0\) and sufficiently large
\(N\), \(z\) is uniformly small for \(0\le\ell\le\ell_*\).
Also \(z\ge V_0/N\), so fixed positive \(V_0\) ensures
\(p\le p_0\) for all such \(\ell\) once \(N\) is large.
The negative term is bounded by
\[
 C\sqrt N\,z^{(1-C\delta^2)/2},
\]
whereas the positive term is
\(g\delta\sqrt{N\log(1/z)}\). Shrinking \(\ell_*\) absorbs
the negative term uniformly. Since
\[
 z\asymp \ell+V_0/N,
\]
this proves the lower bound in~\eqref{eq:result-interior-small}.

For a fixed \(\ell_0>0\), Theorem~\ref{thm:joint} implies
\[
 e^2\ge c_{\ell_0,V_0}N-O_{V_0}(1)
\]
for every mechanism with \(L\le\ell_0\) and \(V\le V_0\).
Together with the upper bound already proved, this gives
\eqref{eq:result-interior-fixed}.

\par\smallskip\noindent\emph{Lower bound for a prescribed manipulation budget.}\enspace
Choose a sufficiently small fixed \(a>0\). If
\(e\le a\sqrt N\), the logarithmic term in
Theorem~\ref{thm:joint} is large enough to absorb its additive
constant. Since \(V_0\) is fixed, the result is
\[
 L\ge c_{V_0,A_0}
       \log\left(1+\frac{N}{1+e^2}\right).
\]
For the remaining interval \(a\sqrt N\le e\le A_0\sqrt N\),
the near-efficient lower bound just proved supplies a fixed
\(\ell_A\in(0,\ell_*]\) such that every mechanism with
\(V\le V_0\) and \(L\le\ell_A\) has manipulation greater than
\(A_0\sqrt N\), for sufficiently large \(N\).
Thus a feasible mechanism in this interval has \(L>\ell_A\).
The claimed logarithm is bounded above and below by positive
constants on this interval. This completes
\eqref{eq:result-interior-inverse} and the theorem.
\end{proof}

\endgroup

\clearpage
\section{A Comparison of Transfer-Free Allocation Mechanisms}
\label{app:gup}

What does it buy the firm to move traffic slightly away from the efficient
split? We compare two ways of protecting an agent against adverse reports
by others. The transfer-free Guaranteed Utility Mechanism (NTU-GUM) of
\citet[Sections 5--6]{csokaLiu2026} changes whose reports determine the
efficient split. We adapt the accounts of Appendix~\ref{app:source} to
change the split itself. We use the same information, feasible allocations,
and utility criterion for both mechanisms.

\paragraph{Common environment.}
We specialize the model of \citet[Section 4]{csokaLiu2026}.
There are $n$ fixed agents and $N$ dates with private information.
We omit the known initial date, whose efficient payoff can be added to
each guarantee. At each date agents privately observe independent types
$\theta_i\sim P_i$, drawn afresh across dates. They report simultaneously.
Reports and allocations are then public. A mechanism may use the public
history and independent randomization. It chooses $x\in\Delta_n$ without
transfers. Agent $i$ earns $f_i(\theta_i,x_i)$ and has cumulative utility
$\Pi_i$. Unlike the operating model of Section~\ref{sec:model}, this comparison
has exogenous i.i.d.\ types and no verifiable profit signal.

Write $p(\theta)$ for the efficient split, $g_i(\theta)=f_i(\theta_i,p_i(\theta))$,
$m_i=\mathbb E g_i(\theta)$, and $W(\theta)=\sum_i g_i(\theta)$.
The full-information benchmark is $N\sum_i m_i$.

\paragraph{Guaranteed utility.}
For a mechanism $M$, let $R_N(M)$ be the infimum of $R$ for which there
exist strategies $q$ and guarantees $(C_i)_i$ satisfying
\begin{equation}\label{eq:gup-definition}
 \mathbb E^{q_i,\bar s_{-i}}\Pi_i\ge C_i
 \quad\text{for every $i$ and every coordinated $\bar s_{-i}$},
 \qquad \sum_i C_i\ge N\sum_i m_i-R .
\end{equation}
The opponents can pool their private histories and current types before
reporting. They cannot observe $i$'s current type or report in advance.
This is the approximate Guaranteed Utility Property (GUP) of
\citet[p.~15]{csokaLiu2026}. The strategies $q_i$ need not be equilibrium
strategies. When all agents use $q$, the expected total loss is at most
$R$, and $C_i\le\mathbb E^q\Pi_i\le C_i+R$. Thus any opponents can reduce
$i$'s expected utility from this profile by at most $R$.

\paragraph{Report externalities.}
Process the adopted reports $a$ in a fixed order. Put
\[
 G_{i,j}(a_{\le j})=\int g_i(a_{\le j},z_{>j})\,dP_{>j}(z_{>j}),
 \qquad \gamma_i^j=G_{i,j}-G_{i,j-1},
 \qquad g_i(a)=m_i+\sum_j\gamma_i^j .
\]
Here $G_{i,0}=m_i$ and $P_{>j}$ is the product prior of the remaining
agents. In this environment $\gamma_i^j$ is the sequential externality
$\gamma^{j\to i}$ in equation~(6) of \citet{csokaLiu2026}. Its mean over
$a_j\sim P_j$ is zero for each fixed prefix. Let $D$ bound the absolute
increments as in their Theorem~2.

For threshold $B\ge0$, NTU-GUM, denoted $M_B$, chooses $p(a)$.
If $\sum_{s\le t}\gamma_i^j(a_s)<-B$ for any $i\ne j$, then from date
$t+1$ onward the mechanism replaces $j$'s reports by independent draws
from $P_j$. No further test is applied to that source.

\begin{proposition}[Two agents with binary demand]\label{prop:gup-comparison}
Let each agent independently draw $\theta_i=\pm b$ with equal probabilities,
where $b>0$, $\kappa>2b$, $A>\kappa+b$, and
\[
 f_i(\theta_i,x_i)=(A+\theta_i)x_i-\tfrac{\kappa}{2}x_i^2,\qquad
 p_1(\theta)=\tfrac12+\tfrac{\theta_1-\theta_2}{2\kappa},
 \qquad p_2=1-p_1 .
\]
For $B_N=D\sqrt{N\log(2N)}$ as in Theorem~2 of \citet{csokaLiu2026},
the three rates are given by
\[
 R_N(M_{B_N})=\Theta(\sqrt{N\log N}),\qquad
 \inf_{B\ge0}R_N(M_B)=\Theta(\sqrt N),\qquad
 R_N(M_{\rm acc})\asymp\inf_M R_N(M)\asymp\log N .
\]
Here $M_{\rm acc}$ is the account mechanism below, and the last
infimum ranges over all transfer-free mechanisms in this environment.
\end{proposition}

For any threshold, NTU-GUM gives agent 1 one of three shares,
$1/2$ or $1/2\pm b/\kappa$. The account mechanism can also use nearby
shares to deliver small utility adjustments. The comparison concerns
guarantees against other reports. Under truthful play, NTU-GUM itself
implements the efficient split up to the first replacement.

\subsection{Spreading utility adjustments over future allocations}
\label{app:gup-accounts}

Suppose each $f_i$ is measurable in type and twice continuously differentiable
in share, with $|f_i|+|\partial_x f_i|\le U$ and
$0<\mu\le-\partial^2_{xx}f_i\le K$ uniformly.
Assume $p_i(\theta)\ge\delta>0$ and the common marginal utility
$\lambda(\theta)=\partial_x f_i(\theta_i,p_i(\theta))\ge\lambda_0>0$
for every type profile. In particular we may bound the increments by $2U$.

\begin{lemma}\label{lem:gup-account}
Under these conditions, $M_{\rm acc}$ satisfies~\eqref{eq:gup-definition}
with $q$ truthful and $R=O(\log(2+N))$.
\end{lemma}

\begin{proof}
\emph{Delivering today's adjustments.}
Each source $j$ has a vector $v^j$ with $\sum_i v_i^j=0$.
Its $i$th entry is the adjustment due to $i$ today from earlier reports
by $j$. Using the cost assignment in Lemma~\ref{lem:source-cost}, set
$e^j=\mathbf 1-n\mathbf e_j$, where $\mathbf e_j$ is the $j$th unit vector,
and choose
\[
 x=p(a)+\frac{1}{\lambda(a)}
      \sum_j\bigl(v^j+C_0\|v^j\|^2e^j\bigr),
 \qquad C_0=2nK/\lambda_0^2 .
\]
Choose $a_*>0$ small enough that whenever $\|v^j\|\le2a_*$ for all $j$,
each summand has norm at most $2\|v^j\|$ and the split stays interior.
The coordinates still sum to one. Since
$\|x-p(a)\|^2\le(4n/\lambda_0^2)\sum_j\|v^j\|^2$, Taylor's inequality gives
\begin{equation}\label{eq:gup-source}
 f_i(a_i,x_i)-g_i(a)\ge\sum_j v_i^j-nC_0\|v^i\|^2 .
\end{equation}
The quadratic credits to $i$ from other sources cover their contribution
to the Taylor remainder. Only $i$'s own account enters its cost bound.

\emph{Recording new obligations.}
All sources start active with zero accounts. Use the actual report of
each active source and an independent prior draw for each replaced source.
For every active $j$, define a zero-sum vector
\[
 Z_i^j=-\gamma_i^j(a)\quad(i\ne j),\qquad
 Z_j^j=\sum_{\ell\ne j}\gamma_\ell^j(a).
\]
Let $k_t=N-t+1$ include the current date. Fix an integer $k_0\ge1$ with
$\sup\|Z^j\|/k_0\le a_*$ for all $j$. After allocating, if $k_t>k_0$,
add $Z_t^j/(k_t-1)$ to each active account $v_t^j$.
If the new norm exceeds $a_*$, replace the source permanently from
tomorrow and freeze its account at the new value. Other accounts
without updates keep their values. Every norm stays below or equal to
$2a_*$. A frozen account still pays out at every remaining date.
Each increment therefore enters exactly $k_t-1$ subsequent allocations,
so pathwise
\begin{equation}\label{eq:gup-settle}
 \sum_{t=1}^N v_{i,t}^j
   =\sum_{t:\,j\ {\rm active},\,k_t>k_0} Z_{i,t}^j .
\end{equation}

\emph{Protecting an honest agent.}
Fix truthful $i$ and arbitrary coordinated opponents. While $i$ is active,
its current type has law $P_i$ conditional on the past and the current
prefix of adopted reports. Hence $\gamma_i^i$ and $Z^i$ have conditional
mean zero. The increments $\gamma_i^j$ of replaced sources also have
conditional mean zero. For every other active source,
\eqref{eq:gup-settle} cancels its contribution to $g_i(a)$ except on the
last $k_0$ dates. If $i$ has itself been replaced, the difference between
its actual and reported utility is at most $2U$. Thus \eqref{eq:gup-source}
implies
\[
 \mathbb E\Pi_i\ge Nm_i-O(1)
 -nC_0\sum_t\mathbb E\|v_t^i\|^2
 -2U\sum_t\Pr(i\text{ is replaced at date }t).
\]
The account of $i$ is a stopped martingale. Orthogonality of its increments
and freezing after a crossing give
\[
 \mathbb E\|v_t^i\|^2\le C\sum_{s=k_t+1}^N(s-1)^{-2}\le C'/k_t,
 \qquad
 \Pr(i\text{ is replaced at date }t)\le a_*^{-2}\mathbb E\|v_t^i\|^2 .
\]
Summing gives $C_i=Nm_i-O(H_N)$ uniformly over opponents, where
$H_N=\sum_{k=1}^N1/k$. The agent count is fixed.
\end{proof}

\subsection{A lower bound for any transfer-free mechanism}
\label{app:gup-necessity}

\begin{lemma}\label{lem:gup-lower}
Under the conditions of Appendix~\ref{app:gup-accounts}, suppose that for
some $i\ne j$, $h(\theta_j)=\mathbb E[g_i(\theta)\mid\theta_j]$ is not
almost surely constant. Then $\inf_M R_N(M)=\Omega(\log N)$.
\end{lemma}

\begin{proof}
Fix any witness $(q,C)$ to \eqref{eq:gup-definition} with error $R$.
Write $\alpha_t=\mathbb E^q\|x_t-p(\theta_t)\|^2$. By strong concavity,
the common marginal utility at the efficient split, and the total guarantee,
\[
 \frac{\mu}{2}\sum_t\alpha_t
 \le \mathbb E^q\sum_t\left[W(\theta_t)-\sum_i f_i(\theta_{i,t},x_{i,t})\right]
 \le R .
\]
Let $z=(m_i-h)/\|m_i-h\|_\infty$, so $|z|\le1$, $\mathbb E z=0$ and
$d=-\mathbb E[z(\theta_j)g_i(\theta)]>0$.

For each $1\le m\le N$, let $j$ follow $q_j$ until the last $m$ dates.
Thereafter it draws fictitious types independently with density
$1+z/\sqrt m$ relative to $P_j$ and continues to run $q_j$ using those
types, its preceding history, and the actual public record. All other agents
continue to use $q$. This is a feasible deviation because $j$'s actual
types on these dates affect neither other agents' payoffs directly nor any
observation through verification or state transitions.

For agent $i$'s payoff, this deviation is equivalent to running $q$ with a
change of measure on its type inputs for agent $j$. The likelihood ratio is
\[
 Z_m=\prod_{t=N-m+1}^N\left(1+\frac{z(\theta_{j,t})}{\sqrt m}\right),
 \qquad \mathbb E Z_m^2=(1+\mathbb E z^2/m)^m\le \exp(1).
\]
Evaluated at these inputs, $i$'s expected efficient payoff falls by
$d\sqrt m$. Its actual expected payoff can fall by at most $R$.
At each date the absolute difference between the two payoffs is bounded
by $U\|x_t-p(\theta_t)\|$. Cauchy--Schwarz under the original law bounds
the expected difference under the changed law by
$U\sqrt{\exp(1)\alpha_t}$. The two laws agree before the last $m$ dates.
Consequently
\[
 d\sqrt m\le R+C\sum_{t=N-m+1}^N\sqrt{\alpha_t}.
\]
Divide by $\sqrt m$ and sum over $m=1,2,4,\ldots,2^{\lfloor\log_2 N\rfloor}$.
A date with $s$ dates left receives weight at most
$\sum_{k:\,2^k\ge s}2^{-k/2}\le C/\sqrt s$. Thus
\[
 d(1+\lfloor\log_2 N\rfloor)
 \le CR+C\sum_{s=1}^N\sqrt{\alpha_{N-s+1}/s}
 \le CR+C\sqrt{RH_N}.
\]
This forces $R=\Omega(\log N)$.
\end{proof}

\subsection{The prescribed threshold in NTU-GUM}
\label{app:gup-original}

Return to Proposition~\ref{prop:gup-comparison} and process agent 1 first.
Write $r$ for the reports adopted by $M_B$, including replacements. Put
$c_*=b^2/\kappa$ and $d_0=b(A-\kappa/2)/(2\kappa)$. Substitution gives
\begin{equation}\label{eq:gup-binary}
 \gamma_2^1(r)=-d_0\operatorname{sgn}(r_1),\qquad
 \gamma_1^2(r)=-\bigl(d_0+(c_*/4)\operatorname{sgn}(r_1)\bigr)
                      \operatorname{sgn}(r_2).
\end{equation}
In particular $d_0-c_*/4>0$, $D$ is a positive constant, and
$\mathbb E[g_2\mid\theta_1]$ varies with $\theta_1$. The efficient shares
are bounded away from zero, and marginal utility is positive even at
share one. Lemmas~\ref{lem:gup-account} and~\ref{lem:gup-lower}
therefore establish the claim about $M_{\rm acc}$ and the optimum.

We use two facts about $M_B$. First, under any strategies,
\begin{equation}\label{eq:gup-crossing}
 \mathbb E\sum_t\gamma_i^j(r_t)\ge -B-D\quad(i\ne j).
\end{equation}
At a first crossing the overshoot is at most $D$, and subsequent
independent replacements have zero expected increments
\citep[Appendix B.4, equation~(20)]{csokaLiu2026}.
Second, at any split used by $M_B$, let
$\ell(\theta,x)=W(\theta)-\sum_i f_i(\theta_i,x_i)$.
Then $\ell=\kappa(x_1-p_1(\theta))^2$ is either zero or at least $c_*$.
For $K_1=2U/c_*$ this gives
\begin{equation}\label{eq:gup-discrete}
 |f_i(\theta_i,x_i)-g_i(\theta)|\le K_1\ell(\theta,x).
\end{equation}

\paragraph{A bound for every strategy.}
Set $B=B_N$. Let agent 1 report $+b$ at every date. By
\eqref{eq:gup-binary}, it crosses the threshold after
$\lfloor B/d_0\rfloor+1$ dates, before the end for large $N$.
Hence $\mathbb E\sum_t\gamma_2^1(r_t)\le-B$. Against this strategy,
consider any strategy of agent 2. Let
$J=\mathbb E\sum_t\mathbf1_{\{r_{2,t}\ne\theta_{2,t}\}}$.
A mismatch moves the efficient share for $(r_1,\theta_2)$ by $b/\kappa$.
Thus, date by date,
\[
 f_2(\theta_2,p_2(r))=
 W(r_1,\theta_2)-g_1(r)-c_*\mathbf1_{\{r_2\ne\theta_2\}} .
\]
Conditional on the past and $r_1$, agent 2's type is still uniform.
The conditional mean of $W(r_1,\theta_2)$ is
$m_1+m_2+\gamma_1^1(r)+\gamma_2^1(r)$.
Expanding $g_1(r)$ cancels $\gamma_1^1$ and gives
\[
 \mathbb E\Pi_2=Nm_2+\mathbb E\sum_t
       \bigl(\gamma_2^1(r_t)-\gamma_1^2(r_t)\bigr)-c_*J .
\]
Replacing $r_2$ by $\theta_2$ in $\gamma_1^2$ gives a conditionally
centered increment and changes its value by at most $2D$ per mismatch.
Together with \eqref{eq:gup-crossing}, this gives, for
$\eta=\min\{1,c_*/(2D)\}$,
\[
 Nm_2-\mathbb E\Pi_2
 \ge B-\min\{B+D,2DJ\}+c_*J
 \ge \eta B-(1-\eta)D .
\]
This bounds every possible $C_2$ from above. When both agents use their
guarantee strategies, \eqref{eq:gup-discrete} and total loss at most $R$
give $C_1\le Nm_1+K_1R$. Adding the two bounds shows that
$(1+K_1)R\ge\eta B-(1-\eta)D$.

\paragraph{Matching upper bound.}
For truthful $i$, the cumulative outgoing externality stopped at the first
crossing is a martingale with increments bounded by $D$. The maximal Azuma
inequality bounds the crossing probability by
$\exp(-B^2/(2ND^2))=(2N)^{-1/2}$, giving $O(\sqrt N)$ expected replacement
dates. Each costs $i$ at most $2U$ relative to $g_i(r)$. Since $\gamma_i^i$
is centered under truth or replacement, \eqref{eq:gup-crossing} gives
$Nm_i-O(B+\sqrt N)$ as in \citet[Theorem~2]{csokaLiu2026}.

\subsection{What if the threshold is chosen optimally?}
\label{app:gup-tuned}

\paragraph{The cost of using only three shares.}
Consider any mechanism restricted to the three shares in
Proposition~\ref{prop:gup-comparison}. Fix a witness $(q,C)$ with error
$R$. Let $S=\sum_t\operatorname{sgn}(\theta_{1,t})$. Agent 1 can privately
draw a fictitious type path at the outset with density
$Z=1+\operatorname{sgn}(S)$ relative to its product prior and run $q_1$
using this path and the public history. With $\operatorname{sgn}(0)=0$,
symmetry gives $\mathbb E Z=1$ and $0\le Z\le2$.
By \eqref{eq:gup-binary}, agent 2's expected efficient payoff evaluated
at these inputs falls by $d_0\mathbb E|S|$. By \eqref{eq:gup-discrete},
the expected absolute discrepancy from that benchmark is at most $K_1R$
under $q$ and $2K_1R$ under the change of measure. The guarantee implies
\[
 (1+3K_1)R\ge d_0\mathbb E|S|\ge d_0\sqrt{N/3},
\]
by H\"older's inequality, $\mathbb E S^2=N$ and $\mathbb E S^4=3N^2-2N$.

\paragraph{A strategy attaining the square-root rate.}
Choose $B=D$. For $j\ne i$ let
$S_{i,t}=\sum_{s\le t}\gamma_j^i(r_s)$, with $S_{i,0}=0$.
Agent $i$ reports truthfully if $S_{i,t-1}\ge0$ and reports $-b$
otherwise. It can compute the balance from the public record. Indeed,
while active it can recover the other adopted report from its own report
and the allocation. By \eqref{eq:gup-binary}, a truthful step from a
nonnegative balance leaves at least $-D$, and a low report increases a
negative balance. Thus $i$ is never replaced.

Form $M_t$ from $S_{i,t}$ by substituting $i$'s true type in each
increment, keeping the opponent's adopted reports fixed. Simultaneity and
independence make $M_t$ a martingale with increments bounded by $D$.
By \eqref{eq:gup-binary}, $K_t=S_{i,t}-M_t$ increases by an amount in
$[2(d_0-c_*/4),2D]$ on each misreport and is constant otherwise.
Just before the last increase, if any, $K_{t-1}<-M_{t-1}$ since
$S_{i,t-1}<0$. This gives the first bound below, and the $L^2$ maximal
inequality gives the second.
\[
 K_N\le\max_{t\le N}|M_t|+2D,\qquad
 \mathbb E K_N\le 2D\sqrt N+2D .
\]
Thus $i$ misreports on $O(\sqrt N)$ dates in expectation. Only then can
its payoff differ from $g_i(r)$ or $\gamma_i^i(r)$ differ from its
centered truthful counterpart, by at most $2U$ and $4U$, respectively.
By \eqref{eq:gup-crossing} each agent secures $Nm_i-O(\sqrt N)$,
completing Proposition~\ref{prop:gup-comparison}.

\begingroup
\setlength{\abovedisplayskip}{6pt plus 2pt minus 2pt}
\setlength{\belowdisplayskip}{6pt plus 2pt minus 2pt}
\setlength{\belowdisplayshortskip}{4pt plus 1pt minus 2pt}
\setlength{\parskip}{0pt plus .5pt}
\clearpage
\subsection{Resolving Blanchard and Jaillet's Open Question 1 for two agents with uniform values}
\label{app:bj-uniform}

\citet[arXiv v2, p.~29]{blanchard2026} conjecture that the optimal
average welfare gap for two agents with independent uniform values
has order \(\log(T+1)/T\). We prove their conjecture by adapting
Lemma~\ref{lem:harmonic-lower-bound}. Both proofs ask how much a single
future allocation can do to deter deviations at many earlier dates.
In our traffic model, Bellman curvature bounds the cost of an
allocation response. Here each agent's payoff is linear in its
winning probability. We obtain the quadratic welfare bound by
averaging over the rival's value.

\paragraph{Setting.}
We use the model of \citet[Sections~2.1--2.2]{blanchard2026}.
For $t=1,\ldots,T$, agents privately observe $u_t,w_t$, independent
uniform draws on $[0,1]$ across agents and dates. Each reports as a
function of the public history and its current value. Given
the history and both reports, the planner selects probabilities
$p_t,q_t\ge0$ with $p_t+q_t\le1$. The item may go unallocated.
Reports and probabilities then become public. There are no transfers.
Fix any allocation rule and any perfect Bayesian equilibrium (PBE)
of its reporting game. Write
\[
 \ell_t=\max\{u_t,w_t\}-u_tp_t-w_tq_t,\qquad L_t=\mathbb E\ell_t .
\]
The social welfare gap $\operatorname{SWG}(T)$ is the infimum of $T^{-1}\sum_t L_t$ over all such pairs of rules and equilibria.

\begin{proposition}[Welfare loss for two agents with uniform values]\label{prop:bj-uniform}
For any rule and PBE as above and any $T\ge1$,
\[
 \sum_{t=1}^T L_t\ge\frac{H_T}{96},
 \qquad H_T=\sum_{k=1}^T\frac1k .
\]
Consequently, for a constant $C$ independent of $T$,
\[
 \frac{H_T}{96T}\le \operatorname{SWG}(T)
 \le C\frac{\log(T+1)}{T},\qquad
 \operatorname{SWG}(T)=\Theta\!\left(\frac{\log(T+1)}{T}\right).
\]
\end{proposition}

\begin{proof}
\emph{The welfare cost of changing a winning probability.}
Let $\mathcal F_{s-1}$ be generated by past true values and the public
history through date $s-1$. We use this information only for analysis.
Set $\mathcal G_s=\sigma(\mathcal F_{s-1},u_s)$ and define
\[
 p_s^*=\mathbf1_{\{w_s<u_s\}},\quad d_s=p_s-p_s^*,\quad
 r_s=\mathbb E[p_s\mid\mathcal G_s],\quad
 h_s=\mathbb E[d_s\mid\mathcal G_s]=r_s-u_s .
\]
Conditional on $\mathcal G_s$, $w_s$ is uniform. Among allocations giving
agent 1 probability $r_s$ on average, assigning the item to that agent
when $w_s<r_s$ minimizes the value forgone by agent 2. Indeed,
$(w_s-r_s)(p_s-\mathbf1_{\{w_s<r_s\}})\ge0$ pointwise, and both allocation
terms have conditional mean $r_s$. Hence
$\mathbb E[w_sp_s\mid\mathcal G_s]\ge r_s^2/2$. Using $q_s\le1-p_s$ gives
\begin{equation}\label{eq:bj-price}
 \mathbb E[\ell_s\mid\mathcal G_s]
 \ge \frac{u_s^2}{2}-u_sr_s+\frac{r_s^2}{2}
 =\frac{h_s^2}{2},
 \qquad \mathbb E h_s^2\le2L_s .
\end{equation}

\emph{A deviation at a single date.}
At date $t$, agent 1 uses its equilibrium strategy with
$\phi(u_t)=(1+u_t)/2$ in place of $u_t$. It resumes the equilibrium
strategy thereafter, using the public history actually generated by
the deviation. This is feasible even if equilibrium reports are not
truthful. Under the efficient rule applied to the substituted values,
the winning probability rises from $u_t$ to $\phi(u_t)$, giving a gain of
\[
 \mathbb E[u_t(\phi(u_t)-u_t)]=\frac1{12}.
\]
For the actual allocation, change variables $v=\phi(u_t)$ in the
deviating payoff. The density of $v$ is $2\,\mathbf1_{\{v\ge1/2\}}$,
and agent 1 values a win at $2v-1$. Thus the expected current gain is
\[
 \frac1{12}+\mathbb E[a(u_t)d_t]
 =\frac1{12}+\mathbb E[a(u_t)h_t],\qquad
 a(v)=2(2v-1)\mathbf1_{\{v\ge1/2\}}-v .
\]

\emph{How one deviation affects later allocations.}
Write $X$ for the full sequence of value pairs and $\tau_tX$ for the
sequence with only $u_t$ replaced by $\phi(u_t)$. If $p_s(X)$ denotes
the equilibrium allocation, the deviating allocation is $p_s(\tau_tX)$
for $s\ge t$. This follows by induction since each subsequent report
uses the resulting public history and the current private value.
The law of $\tau_tX$ has density $1+Z_t$ relative to the law of $X$, where
$Z_t=2\,\mathbf1_{\{u_t\ge1/2\}}-1$. For $s>t$, the deviation leaves
$u_s$ unchanged. The expected gain at date $s$ is therefore
\[
 \mathbb E[u_s(p_s(\tau_tX)-p_s(X))]
 =\mathbb E[Z_tu_sp_s]
 =\mathbb E[Z_tu_sd_s]
 =\mathbb E[Z_tu_sh_s].
\]
The efficient term vanishes by independence. The last equality uses
the fact that $Z_t$ is measurable with respect to $\mathcal F_{s-1}$.

\emph{How much can one future allocation offset?}
As in Lemma~\ref{lem:harmonic-lower-bound}, we test deviations separately
and bound how much a single allocation can contribute to deterring all of
them. In that proof, centered likelihood ratios are orthogonal within
each parity class of blocks. Here independence gives orthogonality
across all dates, so we can use one deviation per date.
Define the triangular array
\[
 b_{t,s}=
 \begin{cases}
  \mathbb E[a(u_s)h_s],& t=s,\\
  \mathbb E[Z_tu_sh_s],& t<s .
 \end{cases}
\]
Each row corresponds to one deviation. Multiply the conditional PBE
inequality by the number of remaining dates and average over the
history and current type. We obtain $1/12+\sum_{s=t}^T b_{t,s}\le0$.
Cauchy--Schwarz applied to each row yields
\[
 \sum_{s=t}^T b_{t,s}^2\ge\frac{1}{144(T-t+1)} .
\]
Each column measures how the same allocation at date $s$ responds to
all deviations up to that date. Since $u_s$ is independent of the
mutually independent, centered signs $Z_1,\ldots,Z_{s-1}$, the variables
$a(u_s),Z_1u_s,\ldots,Z_{s-1}u_s$ are pairwise orthogonal in $L^2$.
Their squared norms are at most $\mathbb E u_s^2=1/3$ since
$|a(v)|\le v$ on $[0,1]$. Applying Bessel's inequality to
$h_s$ and using \eqref{eq:bj-price} gives
\[
 \sum_{t=1}^s b_{t,s}^2\le\frac13\mathbb E h_s^2\le\frac23 L_s .
\]
Summing the row bounds and then the column bounds gives
\[
 \frac{H_T}{144}\le\sum_{t=1}^T\sum_{s=t}^T b_{t,s}^2
 =\sum_{s=1}^T\sum_{t=1}^s b_{t,s}^2
 \le\frac23\sum_{s=1}^T L_s .
\]
This proves the cumulative lower bound. Dividing by $T$ and taking
the infimum gives the lower bound on $\operatorname{SWG}(T)$.

For the upper bound, the uniform densities equal one. The best
one-period equilibrium welfare is $1/2$ since the no-information
set coincides with the one-period utility set for these distributions
\citep[Section~2.2]{blanchard2026}. Full information yields
$\mathbb E\max\{u_1,w_1\}=2/3$. Thus the static utility set contains
no full-information welfare maximizer. The upper bound now follows
from \citet[Corollary~7.2]{blanchard2026}.
\end{proof}

\paragraph{Beyond uniform values.}
The cheapest way to change a winning probability is to reallocate
the good when the two values are close. For heterogeneous agents,
which value distributions yield logarithmic cumulative loss, and
how does the rate depend on the frequency of near ties for the
highest value? We leave this analysis to separate work.

\endgroup
\end{document}